\documentclass[12pt]{article}
\usepackage[margin=0.8in]{geometry}
\usepackage{amsmath,amssymb,amsthm,mathtools}
\usepackage{enumitem}
\usepackage{float}
\usepackage{booktabs}
\usepackage{array}
\usepackage{longtable}
\usepackage{url}
\usepackage{xcolor}
\usepackage{tikz}
\usetikzlibrary{arrows.meta,calc}
\usepackage{etoolbox}
\usepackage[intoc]{nomencl}
\makenomenclature
\usepackage[hypertexnames=false]{hyperref}
\makeatletter
\newcommand{\doilink}{\begingroup\catcode`\_=12 \doilink@}
\newcommand{\doilink@}[1]{\href{https://doi.org/#1}{doi:\nolinkurl{#1}}\endgroup}
\newcommand{\arxivlink}[1]{\href{https://arxiv.org/abs/#1}{arXiv:\nolinkurl{#1}}}
\makeatother
\numberwithin{equation}{section}
\theoremstyle{definition}\newtheorem{theorem}{Theorem}[section]
\newtheorem{proposition}[theorem]{Proposition}
\newtheorem{lemma}[theorem]{Lemma}
\newtheorem{corollary}[theorem]{Corollary}

\newtheorem{fact}[theorem]{Fact}

\newtheorem{definition}[theorem]{Definition}
\newtheorem{setting}[theorem]{Setting}

\newtheorem{notation}[theorem]{Notation}
\newtheorem{example}[theorem]{Example}

\newtheorem{remark}[theorem]{Remark}
\newtheorem{any}[theorem]{}

\newcommand{\Q}{\mathbb{Q}}
\newcommand{\Z}{\mathbb{Z}}
\newcommand{\C}{\mathbb{C}}
\newcommand{\R}{\mathbb{R}}
\newcommand{\F}{\mathbb{F}}
\newcommand{\PP}{\mathbb{P}}

\newcommand{\Qlb}{\overline{\mathbb{Q}}_\ell}
\newcommand{\Qb}{\overline{\mathbb{Q}}}
\newcommand{\Gal}{\operatorname{Gal}}
\newcommand{\GL}{\operatorname{GL}}

\newcommand{\Ind}{\operatorname{Ind}}
\newcommand{\Frob}{\operatorname{Frob}}
\newcommand{\tr}{\operatorname{tr}}
\newcommand{\sgn}{\operatorname{sgn}}
\newcommand{\St}{\widetilde{S}}
\newcommand{\cA}{\mathcal{A}}
\newcommand{\cL}{\mathcal{L}}
\newcommand{\cR}{\mathcal{R}}
\newcommand{\cO}{\mathcal{O}}
\newcommand{\cS}{\mathcal{S}}
\newcommand{\fp}{\mathfrak{p}}
\newcommand{\fq}{\mathfrak{q}}
\newcommand{\ff}{\mathfrak{f}}
\newcommand{\et}{\mathrm{\acute et}}
\newcommand{\cris}{\mathrm{cris}}
\newcommand{\dR}{\mathrm{dR}}
\newcommand{\eps}{\epsilon}
\newcommand{\vs}{\varsigma}
\newcommand{\bk}{\mathbf{k}}
\newcommand{\ba}{\mathbf{a}}
\newcommand{\bb}{\mathbf{b}}
\newcommand{\bl}{\mathbf{l}}
\newcommand{\one}{\mathbf{1}}
\newcommand{\qd}{\mathsf{q}}
\newcommand{\Teich}{\boldsymbol{\omega}}

\newcommand{\nomdef}[1]{\hfill\mbox{\small #1}}
\renewcommand\nomgroup[1]{
  \item[\bfseries
  \ifstrequal{#1}{A}{Conventions}{
  \ifstrequal{#1}{B}{Minimal models}{
  \ifstrequal{#1}{C}{Gepner models and branes}{
  \ifstrequal{#1}{D}{Galois action}{
  \ifstrequal{#1}{E}{Geometry}{
  \ifstrequal{#1}{F}{Finite fields, Jacobi sums and defects}{
  \ifstrequal{#1}{G}{Galois representations and modular forms}{
  \ifstrequal{#1}{H}{$p$-adic analysis and amplitudes}{
  \ifstrequal{#1}{I}{Simple current fixed point model $(6,6,2,2,2)$}{}}}}}}}}}]\mbox{}}

\begin{document}
  \begin{titlepage}
    \centering
    \phantom{hahhah} \vspace{1.3cm}
    \begin{center}
{\huge Motives, $L$-Functions, and \\[0.3cm] Rational Conformal Field Theory - I}\\[0.4cm]
{\LARGE \'Etale and Crystalline Realizations of Gepner Models} \\[1.4cm]
{\Large Abhiram Kidambi\footnote{
\noindent Max Planck Institute for Gravitational Physics, Potsdam, Germany \& \\
\phantom{\textit{Ia}:} Max Planck Institute for Mathematics in the Sciences, Leipzig, Germany \\[0.2cm]
\noindent \phantom{lala}\textit{Email}: \href{mailto:mkabhiram@duck.com}{mkabhiram@duck.com}}}
\vspace{1cm}
\begin{abstract} 
From the Gepner model associated to a diagonal Fermat hypersurface $X$ in weighted projective space, together with a model of $X$ over $\Q$, we explicitly construct and compute the $\ell$-adic and crystalline realizations of the primitive middle cohomology of $X$. The construction starts with the lattice spanned by the D-brane charges, for which the Galois symmetry of the modular $S$-matrix is represented by integral operators on this lattice. These operators permute the lines of Ramond ground states in the same way as the Galois group permutes the eigenlines of $H^d(X)$. We prove that twisting these operators by Hecke characters gives a representation of $\Gal(\Qb/\Q)$ isomorphic to the primitive $\ell$-adic cohomology of $X$, and that Euler factors can be read off from Ramond ground state labels. Depending on the Gepner model, at primes $p\neq 2$ of ``good reduction'', the same operators twisted with values of the $p$-adic Gamma function ($p$-adic values of brane periods) give a filtered $\varphi$-module isomorphic to the corresponding crystalline cohomology.
The \'etale and crystalline cohomology of these varieties is classical, and we provide realizations of it from a conformal field theory point of view. We also explain how to identify CM newforms from Gepner data. This makes the CM case of Langlands reciprocity constructible in conformal field theory. We express Mumford--Tate and Sato--Tate groups through the $U(1)$ charges.

We apply the construction to all $14$ diagonal K3 Fermat-type Gepner models and to $141$ of the $147$ diagonal Calabi--Yau threefold Fermat-type Gepner models, and tabulate Cardy lattices, Euler factors, Newton polygons, Hodge number of crepant resolutions, Mumford--Tate groups, CM newforms and factorizations of $L$-functions, and Sato--Tate moments.

\end{abstract}
\end{center}
  \end{titlepage}

\setcounter{tocdepth}{2}
\tableofcontents

\section*{Index of notation}
\addcontentsline{toc}{section}{Index of notation}
\begingroup
\small
\renewcommand{\arraystretch}{1.15}
\begin{longtable}{@{}>{\raggedright\arraybackslash}p{3.3cm}>{\raggedright\arraybackslash}p{\dimexpr\textwidth-3.3cm-2\tabcolsep\relax}@{}}
\endfirsthead
\endhead
\multicolumn{2}{@{}l}{\bfseries Conventions}\\[2pt]
$\zeta_n$ & Primitive $n$-th root of unity\\
$\mu_n$ & Group of $n$-th roots of unity\\
$\sigma_t$ & Galois automorphism with $\sigma_t(\zeta_n)=\zeta_n^t$\\
$\omega$ & $\zeta_3$\\
$i$ & $\zeta_4$\\
$\langle x\rangle$ & Fractional part\\
$\lvert\mathbf A\rvert$ & $\sum_iA_i/m$ for a tuple modulo $m$\\
$G_K$ & Absolute Galois group of $K$\\
$\Frob_p$ & Geometric Frobenius element at $p$\\
$\chi_N$ & Mod-$N$ cyclotomic character, $\chi_N(\Frob_p)=p^{-1}$\\
$\chi_{\mathrm{cyc}}$ & Mod-$m$ cyclotomic character\\
$\mathbf e_q$ & Additive character of $\F_q$\\
$g(\chi)$ & Gauss sum over $\F_q$\\
\addlinespace[4pt]
\multicolumn{2}{@{}l}{\bfseries Minimal models}\\[2pt]
$k$ & Level of a minimal model\nomdef{\S\ref{sec:minimal}}\\
$h$ & $k+2$\nomdef{\S\ref{sec:minimal}}\\
$c$ & Central charge $3k/h$\nomdef{\S\ref{sec:minimal}}\\
$(l,\mu,s)$ & Label of a primary field of a minimal model\nomdef{\S\ref{sec:minimal}}\\
$\cL_k$ & Ramond labels\nomdef{Def.~\ref{def:labels}}\\
$\iota$ & Field identification\nomdef{Def.~\ref{def:labels}}\\
$\rho(a)$ & Ramond ground state $(a-1,a)$\nomdef{Lem.~\ref{lem:ground}}\\
$\tilde\chi_x$ & Supercharacter\nomdef{Def.~\ref{def:labels}}\\
$\St$ & Supercharacter $S$-matrix\nomdef{Def.~\ref{def:labels}}\\
$\vs_t$ & Galois permutation of labels\nomdef{Lem.~\ref{lem:galois-St}}\\
$\eps_t$ & Galois sign of labels\nomdef{Lem.~\ref{lem:galois-St}}\\
$V^{(k)}_\C$ & Space of ground states of a minimal model\nomdef{\S\ref{sec:lattice-min}}\\
$e_a$ & Basis vector of the ground state $\rho(a)$\nomdef{\S\ref{sec:lattice-min}}\\
$v_A$ & Projected Cardy vector\nomdef{\S\ref{sec:lattice-min}}\\
$c_a$ & Coordinates of the wedge vector $w_0$\nomdef{Prop.~\ref{prop:LGlattice}}\\
$\chi(v,w)$ & Cardy pairing of a minimal model\nomdef{Def.~\ref{def:pairing}}\\
\addlinespace[4pt]
\multicolumn{2}{@{}l}{\bfseries Gepner models and branes}\\[2pt]
$\bk$ & Levels of a Gepner model\nomdef{\ref{any:gepner}}\\
$r$ & Number of factors of a Gepner model\nomdef{\ref{any:gepner}}\\
$h_i$ & $k_i+2$\nomdef{\ref{any:gepner}}\\
$m$ & $\mathrm{lcm}(h_1,\cdots, h_r)$\nomdef{\ref{any:gepner}}\\
$N$ & $\mathrm{lcm}(4h_1,\cdots,4h_r)$\nomdef{\ref{any:gepner}}\\
$w_i$ & $m/h_i$\nomdef{\ref{any:gepner}}\\
$d$ & $r-2$ \nomdef{\ref{any:gepner}}\\
$\cR(\bk)$ & Ground state labels\nomdef{Def.~\ref{def:gepner-labels}}\\
$\qd(\ba)$ & Degree of a ground state label\nomdef{Def.~\ref{def:gepner-labels}}\\
$\one$ & The label $(1,\dots,1)$\nomdef{\S\ref{sec:quintic}}\\
$A$ & Boundary label\nomdef{Def.~\ref{def:gepner-lattice}}\\
$S_{A,\ba}$ & $\prod_i\St_{A_i,\rho(a_i)}$\nomdef{Def.~\ref{def:gepner-lattice}}\\
$V_\C$ & Space of ground states of a Gepner model\nomdef{Def.~\ref{def:gepner-lattice}}\\
$e_\ba$ & Basis vector of the ground state $\ba$\nomdef{Def.~\ref{def:gepner-lattice}}\\
$b_A$ & Cardy charge\nomdef{Def.~\ref{def:gepner-lattice}}\\
$V_\Z$ & Lattice of Cardy charges\nomdef{Def.~\ref{def:gepner-lattice}}\\
$V_\Q$ & $\Q$-span of the Cardy charges\nomdef{Def.~\ref{def:gepner-lattice}}\\
$w_M$ & Wedge vector of a wedge label\nomdef{Def.~\ref{def:wedge}}\\
$R_M$ & Ray in $\C$\nomdef{\S\ref{sec:arch-sub}}\\
$\gamma_M$ & Lefschetz thimble of $x^h$\nomdef{\S\ref{sec:arch-sub}}\\
$U_i$ & Shift of the $i$-th factor, $i^{th}$ generator of brane shift algebra\nomdef{Def.~\ref{def:shift}}\\
$\cS$ & Brane shift algebra\nomdef{Def.~\ref{def:shift}}\\
$b_{\mathrm{ref}}$ & Reference wedge brane\nomdef{Prop.~\ref{prop:shift-algebra}}\\
$\chi_G(v,w)$ & Cardy pairing of a Gepner model\nomdef{Def.~\ref{def:pairing-gepner}}\\
\addlinespace[4pt]
\multicolumn{2}{@{}l}{\bfseries Galois action}\\[2pt]
$t\ba$ & Galois action on labels\nomdef{Def.~\ref{def:orbits}}\\
$O$ & Galois orbit\nomdef{Def.~\ref{def:orbits}}\\
$m_O$ & Reduced modulus of an orbit\nomdef{Def.~\ref{def:orbits}}\\
$\ba_O$ & Base point of an orbit\nomdef{\S\ref{sec:shapiro-sub}}\\
$K_O$ & $\Q(\zeta_{m_O})$\nomdef{\S\ref{sec:shapiro-sub}}\\
$\mathbf B_O$ & Reduced tuple of an orbit\nomdef{Rem.~\ref{rem:reducedmodulus}}\\
$\Phi_\sigma$ & Descent operator of $\sigma$\nomdef{Thm.~\ref{thm:descent}}\\
$\Phi_t$ & Descent operator of $\sigma_t$\nomdef{Thm.~\ref{thm:descent}}\\
\addlinespace[4pt]
\multicolumn{2}{@{}l}{\bfseries Geometry}\\[2pt]
$X$ & Weighted Fermat hypersurface\nomdef{\S\ref{sec:weighted}}\\
$X_\bk$ & $X$, with the model specified\nomdef{\S\ref{sec:weighted}}\\
$F$ & Fermat hypersurface\nomdef{\S\ref{sec:weighted}}\\
$G_w$ & Finite group with $X=F/G_w$\nomdef{\S\ref{sec:weighted}}\\
$\mathbf A$ & Fermat character\nomdef{\S\ref{sec:fermat}}\\
$\mathfrak A$ & Set of Fermat characters\nomdef{\S\ref{sec:fermat}}\\
$V_{\mathbf A}$ & Eigenline of a Fermat character\nomdef{Prop.\ref{prop:weighted-lines}}\\
$w\ba$ & Fermat character of a Gepner label\nomdef{Prop.~\ref{prop:weighted-lines}}\\
$F_q$ & Geometric Frobenius on cohomology\nomdef{\S\ref{sec:eigen-sub}}\\
$\omega_\ba$ & Griffiths residue form of a chiral primary\nomdef{\S\ref{sec:crys-sub}}\\
\addlinespace[4pt]
\multicolumn{2}{@{}l}{\bfseries Finite fields, Jacobi sums and defects}\\[2pt]
$q$ & $p^f$\nomdef{Not.~\ref{not:residue}}\\
$\mathfrak P$ & Prime of $\Qb$ above $p$\nomdef{Not.~\ref{not:residue}}\\
$\widetilde x$ & Teichm\"uller representative\nomdef{Not.~\ref{not:residue}}\\
$\chi_{q,c}$ & Power residue character\nomdef{Not.~\ref{not:residue}}\\
$j_q(\mathbf A)$ & Normalized Jacobi sum\nomdef{Not.~\ref{not:residue}}\\
$J$ & Jacobi sum of several characters over $u_1+\dots+u_n=1$\nomdef{Def.~\ref{def:jacobi}}\\
$J_0$ & Jacobi sum of several characters over $u_1+\dots+u_n=0$\nomdef{Def.~\ref{def:jacobi}}\\
$n(x)$ & Compatible discrete logarithm\nomdef{\S\ref{sec:split-sub}}\\
$g_{\mathbf n}$ & Symmetry defect\nomdef{Prop.~\ref{prop:defect}}\\
$D_p$ & Frobenius as a defect\nomdef{Prop.~\ref{prop:defect}}\\
$I(g)$ & Twisted Witten index of a Gepner model\nomdef{Lem.~\ref{lem:twisted-index}}\\
$I_h(n)$ & Twisted Witten index of a minimal model\nomdef{\ref{any:wittenminimal}}\\
$S_p$ & $\F_p$-points of $x_1+\dots+x_{r-1}=-1$ in $(\F_p^\times)^{r-1}$\nomdef{\S\ref{sec:defect-sub}}\\
$N_p(\mathbf n)$ & Number of points of $S_p$ in the class $\mathbf n$\nomdef{\S\ref{sec:defect-sub}}\\
$\kappa_{\mathbf c}$ & Kummer class of a model\nomdef{\ref{any:modelsQ}}\\
$g_{\mathbf c,p}$ & Holonomy of $\kappa_{\mathbf c}$ at $p$\nomdef{\S\ref{sec:defect-sub}}\\
\addlinespace[4pt]
\multicolumn{2}{@{}l}{\bfseries Galois representations and modular forms}\\[2pt]
$\mathcal J_\ba$ & Jacobi sum Hecke character of Weil\nomdef{Fact~\ref{fact:weil-hecke}}\\
$\psi_O$ & Orbit character\nomdef{Def.~\ref{def:construction}}\\
$\rho^{\mathcal G}_\ell$ & \'Etale realization\nomdef{Def.~\ref{def:construction}}\\
$\varphi$ & Crystalline Frobenius\nomdef{\S\ref{sec:crys-sub}}\\
$\varphi_q$ & $\varphi^f$\nomdef{\S\ref{sec:crys-sub}}\\
$\gamma_p(\ba)$ & Crystalline coefficient of a label\nomdef{Def.~\ref{def:gamma-p}}\\
$D^{\mathcal G}$ & Crystalline realization\nomdef{Def.~\ref{def:cris-construction}}\\
$\varphi_{\mathcal G}$ & Frobenius of the crystalline realization\nomdef{Def.~\ref{def:cris-construction}}\\
$\psi_{\mathrm{CFT}}$ & CFT character from Jacobi sums\nomdef{\S\ref{sec:hecke-sub}}\\
$\alpha$ & Primary generator of an ideal\nomdef{Thm.~\ref{thm:eigenforms}}\\
$\psi_k$ & Hecke character of $\Q(\omega)$\nomdef{Thm.~\ref{thm:eigenforms}}\\
$\psi_{(2)}$ & Hecke character of $\Q(i)$\nomdef{Thm.~\ref{thm:eigenforms}}\\
$\mathrm{MT}$ & Mumford--Tate group\nomdef{\S\ref{sec:mt-sub}}\\
$\mathrm{Hg}$ & Hodge group\nomdef{\S\ref{sec:mt-sub}}\\
$\mathrm{ST}$ & Sato--Tate group\nomdef{\S\ref{sec:st-sub}}\\
\addlinespace[4pt]
\multicolumn{2}{@{}l}{\bfseries $p$-adic analysis and amplitudes}\\[2pt]
$\Teich$ & Teichm\"uller character\nomdef{\S\ref{sec:padic}}\\
$\pi$ & Root of $\pi^{p-1}=-p$\nomdef{\S\ref{sec:dwork-sub}}\\
$\theta$ & Dwork's splitting function\nomdef{Def.~\ref{def:theta}}\\
$\lambda_n$ & Coefficients of $\theta$\nomdef{Def.~\ref{def:theta}}\\
$\Gamma_p$ & Morita's $p$-adic Gamma function\nomdef{Def.~\ref{def:morita}}\\
$\mathbf e_\pi$ & Additive character from $\theta$\nomdef{Thm.~\ref{thm:GK}}\\
$g_\pi$ & Gauss sum with respect to $\mathbf e_\pi$\nomdef{Thm.~\ref{thm:GK}}\\
$Z_\infty$ & Archimedean amplitude\nomdef{\S\ref{sec:arch-sub}}\\
$G_h(\xi)$ & Finite field amplitude\nomdef{\S\ref{sec:finite-sub}}\\
$Z_p$ & $p$-adic amplitude\nomdef{\S\ref{sec:padic-sub}}\\
\end{longtable}
\endgroup
\section{Introduction}\label{sec:intro}
\begin{any}
Let $X$ be a Calabi--Yau variety of dimension $d$, and suppose that the sigma model with target $X$ flows in the infrared to a \emph{rational} two-dimensional $\mathcal N=(2,2)$ superconformal field theory. In this situation the superconformal field theory determines the rational Hodge structure on $H^d(X)$, and it does so in two ways.
\begin{itemize}
\item By spectral flow, the Ramond ground states correspond to the chiral primary fields, and the $U(1)$ charges of a chiral primary give the Hodge type of the corresponding cohomology class \cite{LVW89}.
\item A D-brane wrapping a middle-dimensional cycle of $X$ has a charge, and charges of all branes span a lattice in the space of Ramond ground states, which plays the role of $H^d(X,\Z)$ \cite{RecknagelSchomerus98,GJS00,FSW00,BDLR00,HIV00}, and its $\Q$-span is the rational structure.
\end{itemize}
\end{any}
\begin{any}
Rationality of conformal field theories is a strong condition on the target $X$. For rational superconformal field theories this Hodge structure is expected to be of complex multiplication (CM) type with CM type constraints on its mirror, too \cite{Moore98,GukovVafa04,KOW22a,KOW22b,KOW24,KW19}. The simplest instance of this is the sigma model on an elliptic curve with CM, which is rational only for special values of the K\"ahler modulus \cite{Moore98}.
\end{any}
\begin{any}
Recently, Jockers, Kuusela and Sarve \cite{JKS25} constructed this Hodge structure directly from the data of a rational $\mathcal N=(2,2)$ theory. Let us recall the part of their construction that we need.
Let $V_\C$ be the space of Ramond ground states, with the Hodge decomposition given by the $U(1)$ charges, and let $V_\Q$ be the $\Q$-span of the projected Cardy states  \cite{Cardy89}. Then $(V_\Q,V_\C)$ is a rational Hodge structure \cite{JKS25} of CM type (under certain assumptions which we do not need right now). So the conformal field theory alone produces a Hodge structure that can play the role of the middle cohomology of a Calabi--Yau motive.
\end{any}

\begin{any}(Motivic realizations of rational conformal field theories)
In the language of motives, $(V_\Q,V_\C)$ is a candidate for the \emph{Betti} realization of a motive. A motive over $\Q$ carries more information than its Hodge structure, however. It has two further realizations which carry its arithmetic.
\begin{itemize}
\item An \emph{$\ell$-adic} or \emph{\'etale} realization, which is a finite-dimensional $\Q_\ell$-vector space with a continuous action of $G_\Q=\Gal(\Qb/\Q)$. For the motive of a variety it is $\ell$-adic cohomology, from which the Grothendieck--Lefschetz trace formula computes the numbers of points of the variety over finite fields \cite{Deligne77,Milne80}.
\item At a prime $p$ where the motive has good reduction, the \emph{crystalline} realization is a finite-dimensional $\Q_p$-vector space $D$ with a decreasing filtration (\emph{Hodge filtration}) and a bijective linear map $\varphi:D\to D$ (\emph{crystalline Frobenius}). For the motive of a variety with good reduction at $p$, $D$ is the crystalline cohomology of the reduction modulo $p$, tensored with $\Q_p$. It is isomorphic to the algebraic de Rham cohomology over $\Q_p$, and this isomorphism carries the Hodge filtration to the Hodge filtration of de Rham cohomology \cite{BerthelotOgus78}.
\end{itemize}
\end{any}

\begin{any}
This brings us to the question that motivates the present paper.
\begin{center}
\emph{Can the \'etale and crystalline realizations also be built from conformal field theory data?}
\end{center}
Versions of this question have long been asked in string theory \cite{Moore98,GukovVafa04,SchimmrigkUnderwood02,Schimmrigk06, Kadir:2004zb, Schimmrigk:2006dy, Kharel:2008tht, schimmrigk2013, Schimmrigk:2011emergent}.
\end{any}

\begin{any}[Related work]
    The closest antecedents of the present paper are the works of Schimmrigk \cite{Schimmrigk:2006dy,Schimmrigk:2011emergent} and of Kharel, Lynker and Schimmrigk \cite{Kharel:2008tht}. They study the $\Omega$-motive of a Fermat type variety, that is, the piece of the middle cohomology that contains the holomorphic top form together with its Galois conjugates, and relate its $L$-function to modular forms that arise in the underlying rational conformal field theory. In \cite{Schimmrigk:2006dy}, for example, the model $(4,4,4,0)$ that we consider was also studied. In \cite{Schimmrigk:2011emergent} the approach is extended to Calabi--Yau varieties of dimensions two, three and four and to some motives of higher rank, and the resulting modular forms are compared with characters of rational conformal field theories. In \cite{Kharel:2008tht} the Tate twisted $\Omega$-motive of the cubic sevenfold, which is the model $1^9$ of Subsection~\ref{sec:19}, is identified with the weight $4$, level $9$ CM form $\eta(3\tau)^8$. A different string theoretic realization is due to Kondo and Watari \cite{KW19, Kondo:2019jpi}. For elliptic curves with complex multiplication they show that the weight $2$ modular form of the curve is a Boltzmann weighted sum of $U(1)$ charges, computed in the Ramond sector of a rational $\mathcal N=(2,2)$ superconformal field theory with target $T^2$ \cite{KW19}, and in \cite{Kondo:2019jpi} they argue that chiral correlation functions of Type II string theory with this target reproduce the Hecke theta functions obtained by pulling back the holomorphic $1$-form along the modular parametrization. These works are precedents for the arithmetic ingredients we use, and some of our examples overlap with theirs with the intention of comparison. The construction in this paper is different. We build the \'etale and crystalline realizations themselves, for any Gepner model of Fermat type, on the lattice $V_\Z$ of Cardy charges, and on all of the middle cohomology rather than only on its $\Omega$-motive.
\end{any}

\begin{any}
In this paper we construct these realizations for Gepner models attached to hypersurfaces of Fermat type in weighted projective space. To keep the discussion concrete, we work out the cases listed in Table~\ref{tab:models} in detail. We have chosen them because they are the simplest examples in which the less obvious aspects of the construction become visible. Between them they cover diagonal Fermat hypersurfaces with equal and with unequal weights, Gepner models with a factor of level $0$, the dimensions $d=1,2,3$, and a model that does not satisfy the Calabi--Yau condition \eqref{eq:CY} (and has $d=7$). Further, since some of these examples have been studied in \cite{KW19, Kondo:2019jpi, Schimmrigk:2006dy, Kharel:2008tht}, choosing these examples to work out thoroughly makes it easier to compare results. We highlight that the construction presented here works for any Gepner model associated to a diagonal hypersurface, and this is tabulated in Appendix \ref{sec:diagK3} and \ref{sec:diagCY3}.
\end{any}

\begin{table}[ht]
\centering
\small
\renewcommand{\arraystretch}{1.15}
\caption{Gepner models worked out thoroughly in the main text. Here, $N=\mathrm{lcm}(4h_i)$.}\label{tab:models}
\begin{tabular}{|l|l|c|c|l|c|>{\raggedright\arraybackslash}p{5.2cm}|}
\hline
Gepner Model & $h$ & $m$ & $N$ & $w$ & $d$ & Variety $X$\\
\hline
$(1,1,1)$ & $(3,3,3)$ & $3$ & $12$ & $(1,1,1)$ & $1$ & Cubic in $\PP^2$, elliptic with $j=0$\\
\hline
$(2,2,0)$ & $(4,4,2)$ & $4$ & $16$ & $(1,1,2)$ & $1$ & Quartic in $\PP(1,1,2)$ of genus one\\
\hline
$(3^5)$ & $(5^5)$ & $5$ & $20$ & $(1^5)$ & $3$ & Quintic threefold in $\PP^4$\\
\hline
$(6,6,2,2,2)$ & $(8,8,4,4,4)$ & $8$ & $32$ & $(1,1,2,2,2)$ & $3$ & $X_{(6,6,2,2,2)}$ of degree $8$ in $\PP(1,1,2,2,2)$, singular along a curve\\
\hline
$(4,4,4,0)$ & $(6,6,6,2)$ & $6$ & $24$ & $(1,1,1,3)$ & $2$ & K3 surface in $\PP(1,1,1,3)$ (double sextic)\\
\hline
$1^9$ & $(3^9)$ & $3$ & $12$ & $(1^9)$ & $7$ & Cubic sevenfold in $\PP^8$, not Calabi--Yau ($\sum_i1/h_i=3$)\\
\hline
\end{tabular}
\end{table}

\subsection{Summary of the paper}\label{sec:summary}
We begin in Section~\ref{sec:rcft} with the modular data of $\mathcal N=2$ minimal models and Gepner models and with their Galois symmetry, and we explain there in which sense we speak of Galois symmetry in this paper. In Section~\ref{sec:cardy} we then build the lattice $V_\Z$ of Cardy charges, together with its integral pairing and the descent operators $\Phi_t$. The \'etale realization on $V_\Z$ is built in Section~\ref{sec:fermat}, where we compare it with $H^d_\et(X)$ (Theorem~\ref{thm:etale}) and write Frobenius at primes $p\equiv1\pmod m$ as a sum of symmetry defects (Proposition~\ref{prop:defect}). We then turn to $p$-adic questions. In Section~\ref{sec:dwork} we compute the periods of the Landau--Ginzburg branes, which are values of $\Gamma$ at the $U(1)$ charges, and their $p$-adic counterparts, which are values of Morita's $\Gamma_p$ by the Gross--Koblitz formula. These values enter the crystalline realization, which we construct in Section~\ref{sec:crys} (Theorem~\ref{thm:cris-real}). In Sections~\ref{sec:forms} and~\ref{sec:mtst} we identify CM newforms and the Mumford--Tate and Sato--Tate groups. The examples of Table~\ref{tab:models} are worked out in Section~\ref{sec:examples}. In Appendix~\ref{sec:arith}, we collect a minimal amount of arithmetic background that may aid in reading this paper. Appendix~\ref{sec:tables} contains tables of Euler factors and Hecke eigenvalues. Appendix \ref{sec:diagK3} and \ref{sec:diagCY3} contains all the relevant data obtained from applying the construction of this paper to 14 diagonal Fermat-type K3 Gepner models and $141$ of the $147$ diagonal Fermat-type Calabi--Yau Gepner models.

\begin{any}[Note to the reader]
    We have deliberately written this paper in a detailed and explicit way. Several calculations and proofs follow from applications of classical results in  arithmetic geometry and number theory, but are still explained in detail for readers without this background. One of the motivations behind this project and the style of the paper is to attempt to establish a \textit{rigorous} dictionary between arithmetic geometry, number theory and rational conformal field theory. As the reader will see in Appendix \ref{sec:diagK3} and \ref{sec:diagCY3}, there are a few examples or data points which have not been added solely due to computational limitations. This manuscript as well as the author's webpage will be updated once these computations have been tabulated and cleaned. The computations were performed in PARI/GP. The code used to generate the data presented in this paper is being developed into a package, which will be released separately. An undocumented preliminary version of the code, intended to reproduce the data in the appendices, is available at \url{https://abhirammk.github.io/files/GepnerAppendix.txt}.
\end{any}

\subsection{Dictionary of concepts}\label{sec:dict}
We summarize the dictionary between arithmetic geometry and conformal field theory here. This includes results of this paper. This dictionary is superficial and \emph{does not} summarize the technicalities, caveats, and conditional statements underlying these correspondences. 
\begingroup
\small
\renewcommand{\arraystretch}{1.25}

\begin{longtable}{|>{\raggedright\arraybackslash}p{7.6cm}|>{\raggedright\arraybackslash}p{7.6cm}|}
\caption{Arithmetic Geometry and Conformal Field Theory.}
\label{tab:arithmetic-cft}\\
\hline
\textbf{Arithmetic Geometry} & \textbf{Conformal Field Theory}\\
\hline\hline
\endfirsthead

\hline
\textbf{Arithmetic Geometry} & \textbf{Conformal Field Theory}\\
\hline\hline
\endhead

\hline
\multicolumn{2}{|r|}{\textit{Continued on next page}}\\
\hline
\endfoot

\hline
\endlastfoot

Line $V_{w\ba}\subset H^d(X)$ in de Rham cohomology \cite{Weil49,ShiodaKatsura79}
&
Ramond ground state $\rho(\ba)$ \cite{LVW89,Martinec89,VafaWarner89,GVW89}\\
\hline

Hodge degree \cite{Stickelberger1890,Mazur72}
&
$U(1)$ charge $\qd(\ba)$ \cite{LVW89,GVW89}\\
\hline
Hodge filtration on de Rham and crystalline cohomology
&
{Grading of chiral ring by $U(1)$ charge}\\
\hline

Integral structure $V_\Z$
&
Lattice spanned by Cardy charges $b_A$ \cite{RecknagelSchomerus98,BDLR00,JKS25}\\
\hline

Descent datum $\Phi$
&
Galois symmetry of $\St$ \cite{deBoerGoeree91,CosteGannon94,HarveyWu18}\\
\hline
$\ell$-adic realization $\rho^{\mathcal G}_\ell$
&
{Lattice of Cardy charges with Hecke twisted labels}\\
\hline

{Crystalline realization $D^{\mathcal G}$ at $p$}
&
{Lattice of Cardy charges with $U(1)$ grading and semilinear Frobenius}\\
\hline
$G_\Q$-orbit of lines \cite{Weil52}
&
Galois orbit of labels\\
\hline

Frobenius at $p$ \cite{Weil49}
&
Multiplication of labels by $p$\\
\hline

Frobenius at $p\equiv1\pmod m$
&
Sum of brane shifts\\
\hline

Crystalline Frobenius
&
Descent operator of $\sigma_p$ twisted by $\gamma_p(\ba)$, \\
\hline

{Strongly divisible lattice \cite{Mazur72,FontaineLaffaille82}}
&
{Lattice of Cardy charges}\\
\hline

Hecke eigenvalue $a_p$
&
Trace of $F_p$ on an orbit, up to a root of unity\\
\hline

Complex periods \cite{ChowlaSelberg67,Gross78}
&
Brane periods \cite{HIV00,BDLR00}\\
\hline

{Gauss sums as values of $\Gamma_p$} \cite{Dwork60,GrossKoblitz79}
&
{Landau--Ginzburg sums over Teichm\"uller points}\\
\hline

{Comparison between \'etale and the crystalline realizations}
&
{Analogue of period map between brane charges and the chiral ring }\\
\hline

CM newform \cite{Ribet77}
&
Orbit $\{\ba,-\ba\}$ with $K_O$ imaginary quadratic\cite{Moore98,GukovVafa04,SchimmrigkUnderwood02,KW19}\\
\hline

Artin representation times a Tate twist \cite{ShiodaKatsura79,DMOS82}
&
Orbit of constant charge\\
\hline
Mumford--Tate group \cite{DMOS82}
&
Torus generated by $U(1)$ charges and Galois conjugates\\
\hline

Sato--Tate group \cite{Sutherland19}
&
Distribution of phases of $F_p$ on Ramond ground states\\
\hline

\end{longtable}
\endgroup

\subsection*{Acknowledgements}
I thank Mohammed Elmi for discussions about the physical meaning of Hecke eigenvalues, Daniel Roggenkamp for insight on topics related to rationality and defects, Suresh Govindarajan for  discussions on string theoretic aspects of this project and related work, Maik Sarve for explanations about \cite{JKS25}, Pyry Kuusela, Michael Stepniczka and Michael Lathwood for discussions on $p$-adic methods and Newton polygons, and Eric Pichon and Axel Kleinschmidt for feedback on the draft. Parts of this project were presented in the workshop on Arithmetic of Calabi--Yau manifolds (Mainz, March 2025), and the Indian Strings Meeting (Bhubaneshwar, December 2025) and we thank participants for their engagement. Progress on this project was made at ICTP Trieste, MITP Mainz, Kavli IPMU and INI Cambridge, and I thank them for their hospitality.

\paragraph{Funding:} This work is funded by the European Union (ERC, MaScAmp, 101167287).
Views and opinions expressed are, however, those of the author only and do not necessarily reflect those of the European Union or the European Research Council. Neither the European Union nor the granting authority can be held responsible for them. The author also thanks support from the Max Planck Society.

 \paragraph{Declaration of AI usage:}  This was meant to be a set of three papers to be released simultaneously  \textit{without} AI assistance (one on \'Etale realization, one on crystalline realization and one on computational $p$-adic and $\ell$-adic methods for Calabi--Yau varieties with  applications to the physical problems in this paper). Due to rapid developments in AI-assisted mathematics, I have edited and merged key parts of all projects into a single manuscript. 

The code to generate data was originally written by me in Pari/GP, then optimized more recently with ChatGPT 6.1. Bash scripts to handle and organize data as represented in Appendix \ref{sec:diagK3} and \ref{sec:diagCY3} have been entirely vibe coded with ChatGPT 5.6 and 6.1. 
 
 The editing of this post-merger manuscript is AI-assisted. This includes using AI tools to (a) (re)check for inconsistencies (broken references, typos, bad grammar and repeated arguments), (b) to \textit{rephrase and simplify} complicated sentences, proofs and remarks to increase readability, which I hope benefits the readers from both physical and mathematical backgrounds, (c) generate the index of notations, which was then edited and verified, and (d) to generate TikZ pictures based on my doodles, because life is too short to learn TikZ.

\section{\texorpdfstring{$\mathcal N=2$}{N=2} minimal models and Gepner models}\label{sec:rcft}
In this section we recall the ideas and quantities from conformal field theory that we need, and we do so with the main construction already in mind. The picture to keep in mind is the following. Columns of the modular $S$-matrix will index lines of a cohomology group, its rows will give integral classes, and Galois conjugation of its entries will turn out to be related to the action of $G_\Q$ on cohomology.

\subsection{Modular data}
\begin{any}
A rational conformal field theory has a chiral algebra with finitely many irreducible representations $\mathcal H_a$, labelled by a finite set $\Lambda$ containing the vacuum $0$. Let $\Delta_a$ be the conformal weight of the primary $a$ and $c$ the central charge. For $\mathcal H_a$ the space of states of the representation $a$, let $L_0$ be the zero mode of the Virasoro algebra which acts on the highest weight vector of $\mathcal H_a$ by $\Delta_a$. The characters $\chi_a(\tau)=\mathrm{Tr}_{\mathcal H_a}e^{2\pi i\tau(L_0-c/24)}$, where $\tau \in \mathbb H$, span a representation of $\mathrm{SL}_2(\Z)$ as\footnote{The modular $T$-matrix is the matrix $T=\mathrm{diag}\big(e^{2\pi i(\Delta_a-c/24)}\big)_{a\in\Lambda}$ of the transformation $\tau\mapsto\tau+1$.}
\begin{equation}
\chi_a(-1/\tau)=\sum_{b\in\Lambda}S_{ab}\,\chi_b(\tau), \ \   \chi_a(\tau+1)=e^{2\pi i(\Delta_a-c/24)}\chi_a(\tau).
\end{equation}
The modular $S$-matrix is symmetric and unitary, and $S_{0a}>0 \ \forall \ a$ if the theory is unitary. $S^2 = C$ acts as a charge conjugation permutation. Here $C$ is the permutation matrix of $a\mapsto a^\vee$, where $a^\vee$ is the conjugate representation.
\end{any}

\begin{fact}[Verlinde formula \cite{Verlinde88}]\label{fact:verlinde}
The fusion coefficients $N_{ab}^c\in\Z_{\ge0}$ (the multiplicity of $c$ in the fusion product of $a$ and $b$) satisfy $N_{ab}^c=\sum_d S_{ad}S_{bd}\overline{S_{cd}}/S_{0d}$. Equivalently, the matrices $(N_a)_{bc}=N_{ab}^c$ are simultaneously diagonalised by $S$ as $N_a=S\Lambda_aS^{-1}$ with $\Lambda_a=\mathrm{diag}(S_{ad}/S_{0d})_d$.
\end{fact}

In other words, the columns of $S$ are simultaneous eigenvectors of the integer matrices $N_a$. This is where arithmetic first enters the picture, since the eigenvalues of integer matrices are algebraic numbers and can be Galois conjugated. As we shall see next, Galois conjugation permutes these eigenvectors up to sign (Proposition~\ref{prop:galois-general}).

\subsection{Galois symmetry}

\begin{proposition}\label{prop:galois-general}
Let $F=\Q(\{S_{ab}\})$. Then $F\subset\Q(\zeta_N)$, where $N$ is the order of the modular $T$-matrix, and for each $\sigma\in\Gal(F/\Q)$ there are a permutation $\vs_\sigma$ of $\Lambda$ and signs $\eps_\sigma(b)\in\{\pm1\}$ with $\sigma(S_{ab})=\eps_\sigma(b)S_{a,\vs_\sigma(b)}$ for all $a,b$.
\end{proposition}

\begin{proof}
We follow \cite{CosteGannon94} and \cite{deBoerGoeree91}. Let $R$ be a fusion ring, with $\Z$-basis $\Lambda$ and $a\cdot b=\sum_cN_{ab}^c\,c$. For $d\in\Lambda$ let $\varphi_d:R\otimes\Q\to\C$, $a\mapsto S_{ad}/S_{0d}$. By Fact~\ref{fact:verlinde}, $\varphi_d$ is a ring homomorphism. The $\varphi_d$ are pairwise distinct, because the columns of $S$ are linearly independent. Since $\dim_\Q R\otimes\Q=|\Lambda|$, they are all the homomorphisms $R\otimes\Q\to\C$. In particular their values are algebraic. Let $\sigma\in\Gal(\Qb/\Q)$. Then $\sigma\circ\varphi_d$ is again a homomorphism, so $\sigma\circ\varphi_d=\varphi_{\vs_\sigma(d)}$ for a unique $\vs_\sigma(d)\in\Lambda$. Since $S$ is unitary and $\overline{S_{ad}}=S_{a^\vee d}$ (as $\bar S=S^{-1}=CS$), we have
\begin{equation}
S_{0d}^{-2}=\sum_a\frac{S_{ad}\,S_{a^\vee d}}{S_{0d}^2}=\varphi_d(z),\ \ z=\sum_{a\in\Lambda}a\,a^\vee\in R.
\end{equation}
Hence $\sigma(S_{0d})^{-2}=\varphi_{\vs_\sigma(d)}(z)=S_{0,\vs_\sigma(d)}^{-2}$, i.e.\ $\sigma(S_{0d})=\eps_\sigma(d)S_{0,\vs_\sigma(d)}$ with $\eps_\sigma(d)=\pm1$. Then $\sigma(S_{ad})=\sigma(\varphi_d(a))\,\sigma(S_{0d})=\eps_\sigma(d)S_{a,\vs_\sigma(d)}$. In particular $F$ is stable under $\Gal(\Qb/\Q)$, so these maps depend only on $\sigma|_F$.

The inclusion $F\subset\Q(\zeta_N)$ is proved in \cite{CosteGannon94} assuming that the kernel of the representation of $\mathrm{SL}_2(\Z)$ on the characters is a congruence subgroup. This congruence property holds for every modular tensor category \cite{NgSchauenburg10,DLN15}. For the characters of a rational and $C_2$-cofinite vertex operator algebra the kernel is a congruence subgroup by \cite{DLN15}.
\end{proof}

\begin{remark}
    Bantay showed that the kernel is a congruence subgroup whose level is the order of $T$, bounded this order in terms of the number of primaries, and derived further arithmetic properties of the modular matrix elements and their Galois action \cite{Bantay:2001ni}.
\end{remark}

\begin{remark}
    For minimal models, $\St$ is given explicitly in Definition~\ref{def:labels}, with entries in $\Q(\zeta_{4h})$.
\end{remark}

\begin{remark}[Meaning of action of Galois group]
A word of caution is in order here. In general $\vs_\sigma$ moves the vacuum and changes conformal weights, so Galois conjugation is a symmetry of the modular data but not of the theory, and the Galois conjugate of a unitary theory is usually not unitary. Conditions under which Galois conjugation preserves unitarity are given in \cite{BuicanRadhakrishnan22}. In a related but slightly different setting, Harvey and Wu defined Hecke operators $T_p$, $p\nmid N$, on the characters of a rational conformal field theory \cite{HarveyWu18}. They extend the Galois symmetry of the modular data to relations between the characters of theories with different central charges, and the Hecke image carries modular data Galois conjugate to the original ones \cite{HarveyHuWu20}. To avoid any confusion, whenever we speak of the Galois group acting in this paper, we mean its action on the lattice of brane charges.
\end{remark}

\begin{example}[$SU(2)_2$]\label{ex:su2-2}
For $SU(2)_k$ with labels given by $l=0,\dots,k$, we have $\Delta_l=\frac{l(l+2)}{4(k+2)}$ and $S_{ll'}=\sqrt{\frac2{k+2}}\sin\frac{\pi(l+1)(l'+1)}{k+2}$ \cite{DMS97}. For $k=2$,
\begin{equation}
S=\frac12\begin{pmatrix}1&\sqrt2&1\\\sqrt2&0&-\sqrt2\\1&-\sqrt2&1\end{pmatrix}.
\end{equation}
Since $S$ is real, the Verlinde formula gives $N_{11}^c=\sum_dS_{1d}^2S_{cd}/S_{0d}$. The term $d=1$ vanishes, and $S_{1d}^2/S_{0d}=1$ for $d=0,2$. Hence $N_{11}^c=S_{c0}+S_{c2}$, which is $1,0,1$ for $c=0,1,2$. Here $F=\Q(\sqrt2)$, and the nontrivial $\sigma\in\Gal(F/\Q)$ acts on the columns of $S$ by
\begin{equation}
\sigma(S_{\bullet0})=S_{\bullet2}, \ \   \sigma(S_{\bullet1})=-S_{\bullet1}, \ \   \sigma(S_{\bullet2})=S_{\bullet0}.
\end{equation}
So $\vs_\sigma=(0\,2)$ and $\eps_\sigma=(+,-,+)$. The permutation $\vs_\sigma$ moves the vacuum, and $\sigma(S_{01})=-\frac{\sqrt2}2<0$, so the Galois conjugate theory is not unitary.
\end{example}

\begin{any}
Since $S$ is symmetric, Galois conjugation also permutes its rows up to sign. As we recall next, the rows are the coefficients of Cardy states, so Galois conjugation acts on brane charges. We stress once more that this is not a physical symmetry of the theory.
\end{any}

\begin{any}[Boundary states]
    Assume that the theory is diagonal, i.e.\ that its torus partition function is $\sum_{a\in\Lambda}|\chi_a|^2$. {Its space of states is then $\mathcal H=\bigoplus_{b\in\Lambda}\mathcal H_b\otimes\overline{\mathcal H_b}$, where $\overline{\mathcal H_b}$ is the complex conjugate vector space of $\mathcal H_b$, on which the antiholomorphic Virasoro generators act by $\bar L_n\bar v=\overline{L_nv}$. Let $\widehat{\mathcal H}$ be the completion of $\mathcal H$ consisting of formal sums of eigenvectors of $L_0+\bar L_0$. A \emph{boundary state} preserving the chiral algebra is a vector $|B\rangle\in\widehat{\mathcal H}$ such that $(L_n-\bar L_{-n})|B\rangle=0$ for all $n\in\Z$, together with the analogous gluing conditions for the other generators of the chiral algebra \cite{Ishibashi89,RecknagelSchomerus13}. It describes a conformal boundary condition by the state that this boundary condition produces on a circle parallel to the boundary.}
The solutions in the completion of $\mathcal H_b\otimes\overline{\mathcal H_b}$ form the line spanned by $
|b\rangle\!\rangle=\sum_Ne_N\otimes\overline{e_N},
$
where $(e_N)$ is any orthonormal basis of $\mathcal H_b$ consisting of eigenvectors of $L_0$. This is the \emph{Ishibashi state} of $b$ \cite{Ishibashi89}. Every boundary state is therefore of the form $|B\rangle=\sum_{b}\psi^b|b\rangle\!\rangle$ with $\psi^b\in\C$, and
\begin{equation}
\langle\!\langle a|\,\tilde q^{\frac12(L_0+\bar L_0-\frac c{12})}\,|b\rangle\!\rangle=\delta_{ab}\,\chi_b(\tilde\tau),\ \ \tilde q=e^{2\pi i\tilde\tau}.
\end{equation}
For boundary states $|B\rangle=\sum_b\psi^b|b\rangle\!\rangle$, $|B'\rangle=\sum_b\psi'^b|b\rangle\!\rangle$ and $\tau \in \mathbb H$, the \emph{cylinder amplitude} is
\begin{equation}
Z_{BB'}(\tau)=\langle B|\,\tilde q^{\frac12(L_0+\bar L_0-\frac c{12})}\,|B'\rangle\big|_{\tilde\tau=-1/\tau}=\sum_{b\in\Lambda}\overline{\psi^b}\,\psi'^b\,\chi_b(-1/\tau)=\sum_{c\in\Lambda}\Big(\sum_{b\in\Lambda}\overline{\psi^b}\,\psi'^bS_{bc}\Big)\chi_c(\tau).
\end{equation}
Let $\mathcal H_{BB'}$ be the space of states on the strip with boundary conditions $B$ and $B'$. Since $\mathcal H_{BB'}$ is a direct sum of representations $\mathcal H_c$, the coefficients $n_{BB'}^c$ must be non-negative integers. This is the Cardy condition, one of the sewing constraints \cite{CardyLewellen91,Lewellen92}. In this case, the sewing constraints give boundary states labelled by $A\in\Lambda$ \cite{Cardy89}:
\begin{equation}
|B_A\rangle=\sum_{b\in\Lambda}\frac{S_{Ab}}{\sqrt{S_{0b}}}\,|b\rangle\!\rangle.
\end{equation} The cylinder amplitude between $|B_A\rangle$ and $|B_{A'}\rangle$ is $\sum_cN_{A^\vee A'}^{c}\chi_c$, where $A^\vee$ is the conjugate label. {Indeed, $\overline{S_{Ab}}=S_{A^\vee b}$, $S_{bc}=\overline{S_{c^\vee b}}$ and Fact~\ref{fact:verlinde} give $n^c_{B_AB_{A'}}=\sum_bS_{A^\vee b}S_{A'b}\overline{S_{c^\vee b}}/S_{0b}=N_{A^\vee A'}^{c^\vee}$, and $\chi_{c^\vee}=\chi_c$ as functions of $\tau$. For $A=0$ the amplitude is the single character $\chi_{A'}$.} The factor $1/\sqrt{S_{0b}}$ is simply a rescaling and does not affect the $\Q$-spans (Remark~\ref{rmk:rescale}).
\end{any}

\begin{any}[Brane charges]
{The coefficient vector of $|B_A\rangle$ in the basis of Ishibashi states is the row $(S_{Ab})_{b\in\Lambda}$ up to rescaling. By Proposition~\ref{prop:galois-general}, $\Gal(F/\Q)$ acts on these rows by signed permutations of the coordinates. In an $\mathcal N=2$ theory, the open-string Witten index $\mathrm{Tr}_{\mathcal H^R_{BB'}}(-1)^Fq^{L_0-c/24}$, where $\mathcal H^R_{BB'}$ is the Ramond sector of $\mathcal H_{BB'}$, is an integer independent of $\tau$. In the closed string setting, it is an overlap of the Ramond--Ramond components of $|B\rangle$ and $|B'\rangle$, to which only the Ramond ground states contribute \cite{HIV00}. It therefore depends only on the projections of $|B\rangle$ and $|B'\rangle$ onto the span of the Ramond ground states. These projections are the brane charges of Section~\ref{sec:cardy}.}
\end{any}

\subsection{\texorpdfstring{$\mathcal N=2$}{N=2} minimal models}\label{sec:minimal}
Gepner models are built out of tensor products of $\mathcal N=2$ minimal models, so we start with a review of minimal models.

\begin{any}
Before going into details, let us explain why these models are relevant for us. The $\mathcal N=2$ superconformal algebra contains a $U(1)$ current, and its charge $Q$ on the Ramond ground states will become the Hodge grading. Furthermore, the minimal model of level $k$ is the infrared fixed point of the Landau--Ginzburg model with superpotential $W=x^{k+2}$ \cite{VafaWarner89,Martinec89}. Its Ramond ground states $\rho(a)$, $1\le a\le k+1$, correspond under spectral flow to the basis $1,x,\dots,x^{k}$ of the chiral ring $\C[x]/(x^{k+1})$ (c.f. Lemma~\ref{lem:ground} and the subsequent remark). On a diagonal Fermat hypersurface $\sum_ix_i^{h_i}=0$, Griffiths' residue construction attaches to the monomial $\prod_ix_i^{a_i-1}$ a cohomology class on which $\prod_i\mu_{h_i}$, acting by $x_i\mapsto\zeta_ix_i$, acts by the character $(\zeta_i)_i\mapsto\prod_i\zeta_i^{a_i}$ \cite{Griffiths69} (Section~\ref{sec:fermat}). So the label $a$ of $\rho(a)$ determines the character $\zeta\mapsto\zeta^a$ of $\mu_{k+2}$, and this is the first entry of our dictionary.
\end{any}

\begin{any}[Minimal models of level $k$]
   Fix $k>0$ and set $h=k+2$. The $\mathcal N=2$ minimal model of level $k$ is the coset $SU(2)_k\times U(1)_2/U(1)_h$, {built from the $SU(2)$ Wess--Zumino--Witten model at level $k$, the free boson $U(1)_2$ and the $U(1)$ theory $U(1)_h$ at level $h$,} and has central charge $c=3k/h$ \cite{Gepner88,DMS97}. Its primaries are labelled by triples $(l,\mu,s)$ with
\(
0\le l\le k,\  \mu\in\Z/2h\Z,\ s\in\Z/4\Z,\ l+\mu+s\equiv0\pmod2,
\)
modulo the field identification $(l,\mu,s)\sim(k-l,\mu+h,s+2)$. The labels $l$, $\mu$ and $s$ are the $SU(2)_k$ spin, the $U(1)_h$ charge and the $U(1)_2$ (free fermion) label. The Neveu--Schwarz sector is $s\in\{0,2\}$, and the Ramond sector is $s\in\{1,3\}=\{\pm1\} \bmod{2}$. For labels in the range $|\mu-s|\le l$ the conformal weight and the $U(1)$ charge are
\begin{equation}
\Delta_{l,\mu,s}=\frac{l(l+2)-\mu^2}{4h}+\frac{s^2}{8}, \ \   Q_{l,\mu,s}=\frac{s}{2}-\frac{\mu}{h}\pmod 2.
\end{equation}
These are the eigenvalues on the primary vector of $L_0$ and of the zero mode $J_0$ of the $U(1)$ current of the $\mathcal N=2$ algebra.
For $k=0$ the model is trivial ($c=0$).

\end{any}

\begin{lemma}\label{lem:ground}
For $1\le a\le h-1$ the Ramond primary $\rho(a)=(a-1,a,1)$ has $\Delta_{\rho(a)}=\frac c{24}$ and $Q_{\rho(a)}=\frac12-\frac ah$. Up to field identification these $h-1$ states are the Ramond ground states, and the Witten index \cite{Witten82} is $\mathrm{Tr}_{\mathcal H_R}(-1)^F=\pm(h-1)$, where $\mathcal H_R$ is the Ramond sector of the space of states and $F$ is the fermion number.\footnote{These Ramond primaries are BPS states. Since we are working only in the BPS sector, we drop the BPS adjective throughout. The manuscript can be read without knowing anything about BPS states.}
\end{lemma}

\begin{proof}
Since $|\mu-s|=a-1\le l$, $\Delta_{\rho(a)}=\frac{(a-1)(a+1)-a^2}{4h}+\frac18=\frac{h-2}{8h}=\frac{c}{24}$ and $Q_{\rho(a)}=\frac12-\frac ah$. In a unitary $\mathcal N=2$ theory every Ramond state has $\Delta\ge c/24$, with equality exactly for the ground states. The fact that there are no further ground states follows from the character formula \cite[\S5]{Gepner88}. On $\mathcal H_R$, the $G_0^\pm$ anticommute with $(-1)^F$. Hence $G_0^\pm$ pair the states with $\Delta>\frac c{24}$ into doublets of opposite fermion parity, which cancel in $\mathrm{Tr}_{\mathcal H_R}(-1)^F$ \cite{Witten82}. The index is therefore a signed count of the ground states. For the Landau--Ginzburg model $W=x^h$, whose infrared fixed point is this minimal model, it equals $\pm\dim\C[x]/(x^{h-1})=\pm(h-1)$ \cite{Vafa89,LVW89}.
\end{proof}

\begin{remark}[Spectral flow]
Spectral flow by half a unit (the automorphism of the $\mathcal N=2$ algebra that interpolates between the Ramond and Neveu--Schwarz sectors), which sends $\Delta\mapsto\Delta-\frac Q2+\frac c{24}$, $Q\mapsto Q-\frac c6$, maps the Ramond sector to the Neveu--Schwarz sector. Since $\frac c6=\frac12-\frac1h$, it maps $\rho(a)$ to a state of charge $-\frac{a-1}h$ and weight $\frac{a-1}{2h}=\frac{|Q|}2$. The opposite flow $Q\mapsto Q+\frac c6$ gives charge $\frac{h-a-1}h$, i.e.\ the chiral primary $x^{h-a-1}$. Throughout this paper, the label $a$ of $\rho(a)$ is attached to the chiral primary $x^{a-1}$ of charge $\frac{a-1}h$ after composition with the charge conjugation $a\mapsto h-a$. We will later see that the Hodge degree $\qd$ is computed from $a$ {(Definition~\ref{def:gepner-labels}).} In the Landau--Ginzburg model $W=x^h$ the variable $x$ has charge $\frac1h$, the chiral ring is $\C[x]/(x^{h-1})$ with basis $1,x,\dots,x^{h-2}$, and $c=3(1-\frac2h)$ \cite{VafaWarner89,Martinec89}.
\end{remark}

\begin{example}
\leavevmode
\begin{table}[H]
\centering
\renewcommand{\arraystretch}{1.3}
\begin{tabular}{|c|c|c|c|c|}
\hline
$k$ & $c$ & $Q_{\rho(a)}$, $a=1,\dots,h-1$ & Chiral ring & Charges\\
\hline
$1$ & $1$ & $\frac16,\ -\frac16$ & $1,\ x$ & $(0,\frac13)$\\ \hline
$2$ & $\frac32$ & $\frac14,\ 0,\ -\frac14$ & $1,\ x,\ x^2$ & $(0,\frac14,\frac12)$\\\hline
$3$ & $\frac95$ & $\frac3{10},\ \frac1{10},\ -\frac1{10},\ -\frac3{10}$ & $1,\ x,\ x^2,\ x^3$ & $(0,\frac15,\frac25,\frac35)$\\
\hline
\end{tabular}
\caption{Ramond charges and chiral rings for $k=1,2,3$. Ramond charges are symmetric about $0$. The chiral charges lie in $[0,\frac c3]$, and the maximum $\frac{h-2}h=\frac c3$ is attained by $x^{h-2}$.}
\label{tab:ramond-chiral}
\end{table}
\end{example}

\subsection{Supercharacters}

\begin{any}
Our aim is to build a Galois stable object out of conformal field theoretic data. A first guess would be to use the ordinary Ramond characters, but these are not quite the right objects, because their Galois conjugates can leave the ground states (Remark~\ref{rmk:bosonic}). We therefore use supercharacters instead, that is, Ramond characters with a $(-1)^F$ insertion. As we shall see, the $S$-matrix $\St$ of the supercharacters is better behaved, since its Galois conjugation maps ground states to ground states (Lemma~\ref{lem:Rstable}).
\end{any}

\begin{definition}[Ramond labels]\label{def:labels}
Let $k\ge0$ and $h=k+2$.
\begin{enumerate}[label=\textup{(\roman*)}]
\item The set of \emph{Ramond labels} of the minimal model of level $k$ is
\begin{equation}
\cL_k=\{(l,\mu):\ 0\le l\le k,\ \mu\in\Z/2h\Z,\ l+\mu\ \text{odd}\}.
\end{equation}
A label $(l,\mu)\in\cL_k$ represents the two Ramond primaries $(l,\mu,\pm1)$.
\item The \emph{field identification} on $\cL_k$ is $\iota(l,\mu)=(k-l,\mu+h)$.
\item The \emph{supercharacter} of $(l,\mu)\in\cL_k$ is $\tilde\chi_{l,\mu}=\chi_{l,\mu,1}-\chi_{l,\mu,-1}$, {where $\chi_{l,\mu,s}$ is the character of the primary $(l,\mu,s)$,} the Ramond character with $(-1)^F$ inserted.
\item The \emph{supercharacter $S$-matrix} is the matrix $\St$ indexed by $\cL_k\times\cL_k$ with entries
\begin{equation}
\St_{(l,\mu),(l',\mu')}=\frac2h\sin\frac{\pi(l+1)(l'+1)}h\,e^{\pi i\mu\mu'/h}.
\end{equation}
\end{enumerate}
Since field identification shifts $s$ by $2$, it exchanges $s=1$ and $s=-1$, hence $\tilde\chi_{\iota x}=-\tilde\chi_x$.
\end{definition}

\begin{remark}
The $\mathcal N=2$ characters $\chi(\tau,z)=\mathrm{Tr}\,q^{L_0-c/24}y^{J_0}$, {where $q=e^{2\pi i\tau}$, $y=e^{2\pi iz}$, $z\in\C$, and $J_0$ is the zero mode of the $U(1)$ current,} satisfy $\chi_x(-1/\tau,z/\tau)=e^{\pi icz^2/(3\tau)}\sum_yS_{xy}\chi_y(\tau,z)$. At $z=0$, the Ramond supertrace $\tilde\chi_x$ is the Witten index, and hence is constant. So the supercharacters are not linearly independent as functions of $\tau$.
\end{remark}

\begin{lemma}\label{lem:St-basic}
\textup{(i)} $\St$ is symmetric. \textup{(ii)} $\St_{\iota x,y}=-\St_{x,y}$, and $\iota$ has no fixed point. \textup{(iii)} $\St_{x,y}\in\Q(\zeta_{4h})$.
\end{lemma}

\begin{proof}
(i) is clear from Definition~\ref{def:labels}(iv). (ii) Set $A=l+1$ and $C=l'+1$. Then $(k-l)+1=h-A$, and
\begin{equation}
\sin\frac{\pi(h-A)C}{h}=-(-1)^C\sin\frac{\pi AC}h, \ \   e^{\pi i(\mu+h)\mu'/h}=(-1)^{\mu'}e^{\pi i\mu\mu'/h}.
\end{equation}
The total sign is $-(-1)^{l'+1+\mu'}=-1$, since $l'+\mu'$ is odd. A fixed point of $\iota$ would satisfy $\mu=\mu+h$ in $\Z/2h\Z$. (iii) Let $\zeta=\zeta_{4h}$. Then $\zeta^h=i$, $e^{\pi iN/h}=\zeta^{2N}$ and $\sin(\pi N/h)=(\zeta^{2N}-\zeta^{-2N})/(2\zeta^h)$.
\end{proof}

\begin{proposition}\label{prop:coset}
Let $\cL_k^+\subset\cL_k$ contain one element of each $\iota$-orbit. Then $\tilde\chi_x(-1/\tau)=-i\sum_{y\in\cL_k^+}\St_{x,y}\tilde\chi_y(\tau)$.
\end{proposition}

\begin{proof}
The $S$-matrices of $SU(2)_k$, $U(1)_2$, $U(1)_h$ are $\sqrt{2/h}\,\sin\frac{\pi(l+1)(l'+1)}h$, $\frac12e^{-\pi iss'/2}$ and $\frac1{\sqrt{2h}}e^{-\pi i\mu\mu'/h}$. With the characters of the coset indexed by all triples $(l,\mu,s)$, each occurring twice, $\chi_x(-1/\tau)=\sum_yS^G_{xy}\overline{S^H_{xy}}\,\chi_y(\tau)$ \cite[\S18.2.4]{DMS97}, i.e.
\begin{equation}
\chi_{l,\mu,s}(-1/\tau)=\frac1{2h}\sum_{l',\mu',s'}\sin\frac{\pi(l+1)(l'+1)}h\,e^{\pi i\mu\mu'/h}\,e^{-\pi iss'/2}\,\chi_{l',\mu',s'}(\tau).
\end{equation}
Hence the coefficient of $\chi_{l',\mu',s'}$ in $\tilde\chi_{l,\mu}(-1/\tau)=\chi_{l,\mu,1}(-1/\tau)-\chi_{l,\mu,-1}(-1/\tau)$ is
\begin{equation}
\frac1{2h}\sin\frac{\pi(l+1)(l'+1)}h\, e^{\pi i\mu\mu'/h}\big(e^{-\pi is'/2}-e^{\pi is'/2}\big)
=-\frac ih\sin\frac{\pi(l+1)(l'+1)}h\, e^{\pi i\mu\mu'/h}\sin\frac{\pi s'}2 .
\end{equation}
It vanishes for $s'\in\{0,2\}$ and is $\mp\frac i2\St_{x,(l',\mu')}$ for $s'=\pm1$. Hence $\tilde\chi_x(-1/\tau)=-\frac i2\sum_{y\in\cL_k}\St_{x,y}\tilde\chi_y$. By Lemma~\ref{lem:St-basic}(ii) and Definition~\ref{def:labels}, $\St_{x,\iota y}\tilde\chi_{\iota y}=\St_{x,y}\tilde\chi_y$, so the sum over $\cL_k$ is twice the sum over $\cL_k^+$.
\end{proof}

\begin{remark}
The constant phase $-i$ plays no role. The opposite sign convention $e^{+2\pi i\mu\mu'/2h}$ for $U(1)_h$ replaces $\St$ by $\overline{\St}$, the image of $\St$ under a Galois automorphism, so it is irrelevant for us.
\end{remark}

\begin{proposition}\label{prop:unitary}
$(\St_{x,y})_{x,y\in\cL_k^+}$ is unitary.
\end{proposition}

\begin{proof}
The modular $S$-matrices of minimal models, in the basis of primaries up to field identification, are unitary \cite{Gepner88,DMS97}. For $x\in\cL_k^+$ the vectors $u_x=(\chi_{x,1}-\chi_{x,-1})/\sqrt2$ are orthonormal in this basis, because $(x,1)$ and $(x,-1)$ lie in different orbits of the field identification. By Proposition~\ref{prop:coset} the $S$-matrix preserves the span of the $u_x$ and acts on it by $-i\St$. The restriction of a unitary operator to an invariant finite-dimensional subspace is unitary.
\end{proof}

\subsection{Galois action on supercharacters}
\begin{any}
Let us state the upshot of this subsection first. On ground states the Galois action of Proposition~\ref{prop:galois-general} is $a\mapsto ta\bmod h$ (Lemma~\ref{lem:Rstable}), which is exactly how $\Gal(\Q(\zeta_h)/\Q)$ permutes the characters of $\mu_h$. By Lemma~\ref{lem:St-basic}(iii) the Galois action on $\St$ factors through $(\Z/4h\Z)^\times$, with $t$ acting by $\sigma_t(\zeta_{4h})=\zeta_{4h}^t$.
\end{any}

\begin{lemma}\label{lem:galois-St}
Let $t\in(\Z/4h\Z)^\times$ and $y=(l',\mu')\in\cL_k$. Let $n\in\Z$, $-h<n<h$, with $n\equiv t(l'+1)\pmod{2h}$. Then $n\ne0$,
$\vs_t(y)=(|n|-1,t\mu')\in\cL_k$, and with $\eps_t(y)=\sgn(n)\,i^{t-1}\in\{\pm1\}$,
\begin{equation}
\sigma_t(\St_{x,y})=\eps_t(y)\St_{x,\vs_t(y)}=\eps_t(x)\St_{\vs_t(x),y} \ \   (x\in\cL_k).
\end{equation}
\end{lemma}

\begin{proof}
Since $t$ is prime to $h$ and $1\le l'+1\le h-1$, $t(l'+1)\not\equiv0\pmod h$. Hence $n\ne0$ and $0\le|n|-1\le k$. Since $t$ is odd, $|n|\equiv l'+1$ and $t\mu'\equiv\mu'\pmod2$, so $(|n|-1)+t\mu'$ is odd and $\vs_t(y)\in\cL_k$.

Let $\zeta=\zeta_{4h}$, $x=(l,\mu)$ and $A=l+1$. By the proof of Lemma~\ref{lem:St-basic}(iii),
\begin{equation}
\St_{x,y}=\frac{1}{h\,\zeta^{h}}\,\zeta^{2\mu\mu'}\big(\zeta^{2A(l'+1)}-\zeta^{-2A(l'+1)}\big).
\end{equation}
$\sigma_t$ is an automorphism that maps $\zeta^h$ to $i^t$, $\zeta^{2\mu\mu'}$ to $\zeta^{2\mu(t\mu')}$, and $\zeta^{\pm2A(l'+1)}$ to $\zeta^{\pm2An}$, since $\zeta^{2Aj}$ depends only on $j\bmod 2h$. Moreover $\zeta^{2An}-\zeta^{-2An}=\sgn(n)\big(\zeta^{2A|n|}-\zeta^{-2A|n|}\big)$. Hence $\sigma_t(\St_{x,y})=i^{1-t}\,\sgn(n)\,\St_{x,\vs_t(y)}$, and $i^{1-t}=i^{t-1}=\pm1$ since $t$ is odd. The second equality follows from the symmetry of $\St$.
\end{proof}

\begin{lemma}\label{lem:Rstable}
For $1\le a\le h-1$ let $\rho(a)=(a-1,a)\in\cL_k$ and $\cR_k=\{\rho(a)\}$. For $t\in(\Z/4h\Z)^\times$ let $a_t\in\{1,\dots,h-1\}$ with $a_t\equiv ta\pmod h$. Then
$\vs_t(\rho(a))\in\{\rho(a_t),\iota\rho(a_t)\}$, and $\cR_k\cap\iota\cR_k=\varnothing$.
\end{lemma}

\begin{proof}
Let $n\equiv ta\pmod{2h}$, $-h<n<h$, so that $\vs_t(\rho(a))=(|n|-1,n)$. If $n>0$, this is $\rho(n)$ and $n\equiv ta\pmod h$. If $n<0$, then $\iota(|n|-1,-|n|)=(h-|n|-1,h-|n|)=\rho(h-|n|)$ and $h-|n|\equiv n\equiv ta\pmod h$. Finally, $\iota\rho(a)=(h-a-1,a+h)$ equals some $\rho(b)$ only if $a+h\equiv h-a\pmod{2h}$, i.e.\ $h\mid a$.
\end{proof}

\begin{remark}\label{rmk:bosonic}
For the ordinary Ramond characters, $\sigma_t$ sends the label $(l,\mu,s)$ to $(|n|-1,t\mu,ts)$, where $n\equiv t(l+1)$ is as in Lemma~\ref{lem:galois-St}, and the set of ground states is not preserved.

To see this in an example, take $k=3$ and $t=3$. Then the ground state $\rho(1)=(0,1,1)$ is sent to $(2,3,3)$, which differs from $\rho(3)=(2,3,1)$ by $s\mapsto s+2$. Thus $(2,3,3)$ lies in the $(-1)^F$ odd part of the Ramond module of $\rho(3)$, whose lowest states $G^\pm_{-1}\rho(3)$ have weight $\frac c{24}+1=\frac{43}{40}$. For supercharacters the image of $\rho(1)$ is $(2,3)=\rho(3)$, since $\tilde\chi_{2,3}=-\tilde\chi_{1,8}$ with $(1,8)=\iota\rho(3)$, which is a ground state. The signs $\eps_t$ are needed here since they enter the descent operators in Subsection~\ref{sec:descent} and ensure their integrality.
\end{remark}

\nomenclature[B04a]{$G^\pm_n$}{Modes of $\mathcal N=2$ algebra\nomdef{Rem.~\ref{rmk:bosonic}}}

\subsection{Examples}
Before we move on, it is useful to see all of this in the two simplest cases. We take the levels one and two, which are the factors of the elliptic models $(1,1,1)$ and $(2,2,0)$. These two models will serve as our running examples throughout the paper.

\subsubsection{Minimal model at level one}\label{sec:ex-k1}
Let $k=1$, $h=3$. Then $\cL_1=\{(0,1),(0,3),(0,5),(1,0),(1,2),(1,4)\}$, and $\iota$ pairs $(0,1)\leftrightarrow(1,4)$, $(0,3)\leftrightarrow(1,0)$, $(0,5)\leftrightarrow(1,2)$. For $\cL_1^+=\{(0,1),(0,3),(0,5)\}$ one has $\St_{(0,\mu),(0,\mu')}=\frac1{\sqrt3}e^{\pi i\mu\mu'/3}$, i.e.
\begin{equation}
\sqrt3\,\St=\begin{pmatrix} e^{\pi i/3}&-1&e^{-\pi i/3}\\ -1&-1&-1\\ e^{-\pi i/3}&-1&e^{\pi i/3}\end{pmatrix},
\end{equation}
with orthonormal rows. The ground states are $\rho(1)=(0,1)$ and $\rho(2)=(1,2)=\iota(0,5)$, i.e.\ up to sign the columns $(0,1)$ and $(0,5)$. The Galois group is $(\Z/12\Z)^\times=\{1,5,7,11\}$, with $i^{t-1}=1,1,-1,-1$, and Lemma~\ref{lem:galois-St} gives
\begin{equation}\label{eq:k1-galois}
\begin{array}{|c|c|c|c|}
\hline
t & (0,1) & (0,3) & (0,5)\\\hline
5 & -(0,5) & -(0,3) & -(0,1)\\
7 & -(0,1) & -(0,3) & -(0,5)\\
11& +(0,5) & +(0,3) & +(0,1) \\ \hline
\end{array}
\end{equation}
For instance, for $t=5$ and $y=(0,1)$, $5\equiv-1\pmod 6$ gives $n=-1$, so $\vs_5(0,1)=(0,5)$ and $\eps_5(0,1)=-1$. From direct computation, we see that $\sigma_5$ maps $\sqrt3=\zeta_{12}+\zeta_{12}^{11}$ to $-\sqrt3$ and $e^{\pi i/3}=\zeta_{12}^2$ to $e^{-\pi i/3}$, so $\sigma_5(\St_{(0,1),(0,1)})=-\frac1{\sqrt3}e^{-\pi i/3}=-\St_{(0,1),(0,5)}$. On ground states, $t=5,11$ exchange $a=1$ and $a=2$, and $t=7$ fixes them, in accordance with Lemma~\ref{lem:Rstable}.

\subsubsection{Minimal model at level two}\label{sec:ex-k2}
Let $k=2$, $h=4$ and $\zeta=\zeta_8$. Then $\iota(l,\mu)=(2-l,\mu+4)$, and
\begin{equation}
\cL_2^+=\{(0,1),(0,3),(0,5),(0,7),(1,0),(1,2)\}
\end{equation}
is a set of representatives, since $\iota$ maps $(0,\mu)$ to $(2,\mu+4)$ and $(1,\mu)$ to $(1,\mu+4)$. The entries of $\St$ are
\begin{equation}
\St_{(0,\mu),(0,\mu')}=\tfrac{\sqrt2}4\zeta^{\mu\mu'}, \ \   \St_{(0,\mu),(1,\mu')}=\tfrac12\zeta^{\mu\mu'}, \ \   \St_{(1,\mu),(1,\mu')}=0 .
\end{equation}
\emph{Unitarity.} The row of $(0,1)$ has squared norm $4\cdot\frac18+2\cdot\frac14=1$, and the row of $(1,0)$ has squared norm $4\cdot\frac14=1$. The rows of $(0,1)$ and $(0,3)$ have inner product $\frac18\sum_{\mu'\text{ odd}}\zeta^{-2\mu'}+\frac14(1+\zeta^{-4})=0$, and the remaining rows are treated in the same way.

\emph{Galois action.} Since $\sqrt2\,\zeta=1+i$, all entries of $\St$ lie in $\Q(i)$. Hence $\sigma_t$, $t\in(\Z/16\Z)^\times$, acts through $t\bmod4$. This action is trivial for $t\equiv1\pmod4$, and is complex conjugation for $t\equiv3\pmod4$. In the latter case
\begin{equation}
\overline{\St_{x,(0,\mu')}}=\St_{x,(0,-\mu')}, \ \   \overline{\St_{x,(1,0)}}=\St_{x,(1,0)}, \ \   \overline{\St_{x,(1,2)}}=\St_{x,\iota(1,2)}=-\St_{x,(1,2)}.
\end{equation}
So $\vs_3$ maps $(0,\mu')\mapsto(0,-\mu')$ and fixes $(1,0)$ and $(1,2)$, with signs $+,+,-$. On ground states, $\rho(1)\mapsto(0,7)=\iota\rho(3)$, $\rho(2)\mapsto-\rho(2)$ and $\rho(3)=\iota(0,7)\mapsto\iota\rho(1)$, i.e.\ $a\mapsto3a\bmod4$ up to $\iota$, as in Lemma~\ref{lem:Rstable}.

\subsection{Gepner models}
\label{sec:gepner}
\begin{any}[Gepner models]\label{any:gepner}
A \emph{Gepner model} is given by its vector of levels $\bk=(k_1,\dots,k_r)$, with $r\ge3$ and integers $k_i\ge0$. We set $h_i=k_i+2$, $m=\mathrm{lcm}(h_1,\dots,h_r)$, $N=\mathrm{lcm}(4h_1,\dots,4h_r)$, $w_i=m/h_i$ and $d=r-2$, and we assume
\begin{equation}\label{eq:CY}
\sum_{i=1}^r\frac1{h_i}=1 ,
\end{equation}
except for the model $1^9$ of Subsection~\ref{sec:19}. We write $(3^5)$ for $(3,3,3,3,3)$. The condition \eqref{eq:CY} is the \emph{Calabi--Yau condition} on Gepner models.
\end{any}

\begin{any}[Calabi--Yau condition]
Let us see where the condition \eqref{eq:CY} comes from. The $\mathcal N=2$ minimal model of level $k$ {has central charge $3k/(k+2)=3(1-2/h)$} (Subsection~\ref{sec:minimal}). The tensor
product of minimal models of levels $k_1,\dots,k_r$ therefore has central charge $3\sum_i(1-2/h_i)=3(r-2\sum_i1/h_i)$. The constraint in \eqref{eq:CY} implies that the
central charge is $3d$ with $d=r-2$. Geometrically, \eqref{eq:CY} is needed to ensure $\sum_iw_i=m$, which is the condition for the hypersurface of degree $m$ in the
weighted projective space $\PP(w_1,\dots,w_r)$ to have trivial canonical class \cite{Dolgachev82,IanoFletcher00}.\footnote{We will fix the model over $\Q$ such that the hypersurfaces in weighted projective space are \emph{diagonal hypersurfaces} i.e.  $\sum_ic_ix_i^{h_i}=0$. We take all $c_i=1$ (Subsection~\ref{sec:arith-input}).} We allow factors with $k_i=0$ since they are legitimate theories despite their triviality. Having a $k_i=0$ does not change the central charge, but it changes $r$, $m$ and the weights,
as in the K3 model $(4,4,4,0)$.
\end{any}

\begin{any}[Constructing Gepner models]
    The Gepner model $\bk$ \cite{Gepner87,Gepner88} is obtained from the tensor product of the minimal models of levels $k_1,\dots,k_r$ in two steps. First, one keeps the states in which all factors are in the same sector, Neveu--Schwarz or Ramond, so that the product is a single $\mathcal N=2$ theory. Second, one keeps the states of integral total $U(1)$ charge and adds the sectors obtained from them by spectral flow. This is the orbifold by the cyclic group of order $m$ generated by $e^{2\pi iJ_0}$, where $J_0$ is the total $U(1)$ charge \cite{GreenePlesser90,Vafa89}. For recent approaches to constructing this from pure orbifold approaches, see \cite{Nishikawa:2026wsr}.
\end{any}

\begin{remark}
{A tensor product of Ramond ground states $\rho(a_i)$ corresponds under spectral flow to the chiral primary $\prod_ix_i^{a_i-1}$, of
total $U(1)$ charge $\sum_i(a_i-1)/h_i=\qd(\ba)$. The Gepner projection keeps it only if this charge is an integer. Under
\eqref{eq:CY} this is the condition $\sum_ia_i/h_i\in\Z$. Equivalently, in the Landau--Ginzburg orbifold, $\prod_ix_i^{a_i-1}$ is invariant under the
generator $x_i\mapsto e^{2\pi i/h_i}x_i$ of the orbifold group only if $\sum_i(a_i-1)/h_i\in\Z$ \cite{Gepner88,GVW89,Vafa89}.}
\end{remark}

\begin{any}
Let us recall how the Gepner model is related to geometry. The Gepner model $\bk$ is the infrared limit of the Landau--Ginzburg orbifold with superpotential $W=\sum_ix_i^{h_i}$ and orbifold group $\Z/m\Z$ \cite{Martinec89,VafaWarner89,GVW89,Vafa89}. In the gauged linear sigma model of \cite{Witten93} this orbifold and the sigma model with target $X$ are two phases of the same theory, and the Gepner model is the theory at the Landau--Ginzburg point, the \emph{Gepner point}, of the K\"ahler moduli space of $X$. This is the sense in which $X$ \emph{corresponds} to $\bk$. The continuation of D-branes from the Gepner point to the large volume phase was studied in \cite{BDLR00,GJS01,GJ01}. When the model has to be specified we write $X_\bk$. For example $X_{(6,6,2,2,2)}$ is the octic $\PP(1,1,2,2,2)[8]$. This notation is convenient in the present context, since the word ``octic'' is ambiguous. There are two other Calabi--Yau octics $\PP(1,1,1,1,4)[8]$ and $\PP(1,1,1,2,3)[8]$ in the Kreuzer--Skarke list \cite{KreuzerSkarke92b,KreuzerSkarke92}, and these belong to the model $(6,6,6,6,0)$ and to no model of Fermat type, respectively.
\end{any}

For later reference, we collect the basic data of the Gepner models of Table~\ref{tab:models}.
\begin{center}\small
\begin{tabular}{|l|l|c|c|l|c|c|c|}
\hline
$\bk$ & $h$ & $m$ & $N$ & $w$ & $r$ & $d$ & $\sum1/h_i$\\
\hline
$(1,1,1)$ & $(3,3,3)$ & $3$ & $12$ & $(1,1,1)$ & $3$ & $1$ & $\frac13+\frac13+\frac13=1$\\
$(2,2,0)$ & $(4,4,2)$ & $4$ & $16$ & $(1,1,2)$ & $3$ & $1$ & $\frac14+\frac14+\frac12=1$\\
$(3^5)$ & $(5^5)$ & $5$ & $20$ & $(1^5)$ & $5$ & $3$ & $5\cdot\frac15=1$\\
$(6,6,2,2,2)$ & $(8,8,4,4,4)$ & $8$ & $32$ & $(1,1,2,2,2)$ & $5$ & $3$ & $\frac18+\frac18+\frac34=1$\\
$(4,4,4,0)$ & $(6,6,6,2)$ & $6$ & $24$ & $(1,1,1,3)$ & $4$ & $2$ & $\frac36+\frac12=1$\\
$(1^9)$ & $(3^9)$ & $3$ & $12$ & $(1^9)$ & $9$ & $7$ & $9\cdot\frac13=3$\\
\hline
\end{tabular}
\end{center}

\section{D-brane charges, Cardy pairing and Galois descent}\label{sec:cardy}
\setcounter{secnumdepth}{4}
We now come to the first main object of this paper. In this section we construct, purely from the modular data, a lattice $V_\Z$ that plays the role of $H^d(X,\Z)$. We then equip it with an integral pairing \textit{on} it, the analogue of the intersection form, and with automorphisms $\Phi_t$ \textit{of} it, the analogue of the Galois action.

\subsection{Lattice of Cardy charges}\label{sec:lattice}

\begin{any}
At first sight it is not clear that the modular data contain any integral structure at all, since the entries of $\St$ are irrational. Nevertheless, the $\Z$-span of its rows turns out to be a lattice of full rank, and its $\Q$-span then gives us a rational structure on the space of ground states.
\end{any}

\subsubsection{For minimal models}\label{sec:lattice-min}

\begin{definition}[Projected Cardy vector]
    Let $V^{(k)}_\C=\C^{h-1}$ with basis $e_1,\dots,e_{h-1}$. {The vector $e_a$ stands for the ground state $\rho(a)$.} For a boundary label $A\in\cL_k$ the
\emph{projected Cardy vector} is
\(
v_A=\sum_{a=1}^{h-1}\St_{A,\rho(a)}\,e_a .
\)

\end{definition}

\begin{remark}\label{rmk:rescale}
The physical projected boundary state is $\sum_a\St_{A,\rho(a)}S_{0,\rho(a)}^{-1/2}|\rho(a)\rangle\!\rangle$ up to a constant. The map
$e_a\mapsto S_{0,\rho(a)}^{-1/2}|\rho(a)\rangle\!\rangle$ is a linear isomorphism preserving every line.
\end{remark}

\begin{lemma}\label{lem:cheb}
For $\phi\notin\pi\Z$ and $L\ge0$, $\dfrac{\sin((L+1)\phi)}{\sin\phi}=\sum_{j=0}^{L}e^{i(L-2j)\phi}$.
\end{lemma}

\begin{proof}
    This is a standard representation of Chebyshev polynomials of the second kind. We do not prove it here.
\end{proof}

{\begin{definition}[Wedge labels, vectors and branes]\label{def:wedge}
The labels $(0,2M+1)\in\cL_k$, $M\in\Z/h\Z$, are the \emph{wedge labels}, and $w_M=v_{(0,2M+1)}$ are the \emph{wedge vectors}. A tensor product of
wedge labels is a \emph{wedge brane} of a Gepner model.
\end{definition}}

\begin{example}[Govindarajan--Jayaraman, Hori--Iqbal--Vafa]
In the Landau--Ginzburg description, the brane with label
$(0,2M+1)$ corresponds to the Lefschetz thimble $\gamma_M=R_{M+1}-R_M$, the boundary of the wedge between two consecutive rays $R_M$, $R_{M+1}$ on
which $x^h$ is real and positive \cite{GJS00,GJ00,HIV00} (Section~\ref{sec:dwork} and Proposition~\ref{prop:arch}).
\end{example}

\begin{proposition}\label{prop:LGlattice}
{Let $w_M=v_{(0,2M+1)}$ for $M\in\Z/h\Z$. Then}
\begin{enumerate}[label=\textup{(\roman*)}]
\item $v_{(L,\mu)}=\sum_{j=0}^Lv_{(0,\mu-L+2j)}$.
\item $\sum_{M\in\Z/h\Z}w_M=0$.
\item $w_0,\dots,w_{h-2}$ are linearly independent.
\end{enumerate}
Hence $V^{(k)}_\Z:=\sum_A\Z v_A=\bigoplus_{M=0}^{h-2}\Z w_M$, and $V^{(k)}_\Z\otimes\Q$ is a $\Q$-structure on $V^{(k)}_\C$.
\end{proposition}

\begin{proof}
\begin{enumerate}[label=\textup{(\roman*)}]
\item The $a$-th coordinate of $v_{(L,\mu)}$ is $\frac2h\sin\frac{\pi(L+1)a}he^{\pi i\mu a/h}$. By Lemma~\ref{lem:cheb} with $\phi=\pi a/h$ this is
$\frac2h\sin\frac{\pi a}h\sum_{j=0}^Le^{\pi i(\mu+L-2j)a/h}$. Replacing $j$ by $L-j$, this is $\sum_{j}\frac2h\sin\frac{\pi a}he^{\pi i(\mu-L+2j)a/h}$, which is
the $a$-th coordinate of $\sum_jv_{(0,\mu-L+2j)}$. (The labels $(0,\mu-L+2j)$ lie in $\cL_k$ because $\mu-L$ is odd.)
\item The $a$-th coordinate of $w_M$ is $c_a\zeta_h^{aM}$ with $c_a=\frac2h\sin\frac{\pi a}he^{\pi ia/h}$. {The claim follows from $\sum_{M=0}^{h-1}\zeta_h^{aM}=0$ for $1\le a\le h-1$.}
\item Since $c_a\ne0$, it suffices that the $(h-1)\times(h-1)$ matrix $(\zeta_h^{aM})_{1\le a\le h-1,\,0\le M\le h-2}$ is invertible. The full
Vandermonde matrix $(\zeta_h^{aM})_{0\le a,M\le h-1}$ is invertible, so its $h-1$ rows with $a\ge1$ are independent and span a space of dimension
$h-1$. By (ii) the last column is minus the sum of the others in these rows, so deleting it does not lower the rank.
\end{enumerate}
Combining (i) and (ii), every $v_A$ is an integral combination of $w_0,\dots,w_{h-2}$, and (iii) shows that these form a basis of $V^{(k)}_\C$ over
$\C$, hence a $\Z$-basis of $V^{(k)}_\Z$ whose $\Q$-span is a $\Q$-structure.
\end{proof}

\begin{example}[$k=1$]\label{ex:k1-lattice}
With $h=3$, $e_1\leftrightarrow\rho(1)$, $e_2\leftrightarrow\rho(2)$, and $c_a=\frac23\sin\frac{\pi a}3e^{\pi ia/3}$: $c_1=\frac1{\sqrt3}e^{\pi i/3}$,
$c_2=\frac1{\sqrt3}e^{2\pi i/3}$. So $w_M=\frac1{\sqrt3}\big(e^{\pi i/3}\omega^Me_1+e^{2\pi i/3}\omega^{2M}e_2\big)$, $\omega=\zeta_3$, and
$w_0+w_1+w_2=0$. The lattice $V^{(1)}_\Z=\Z w_0\oplus\Z w_1$ is isomorphic to $\Z[\omega]$ with the shift $M\mapsto M+1$ acting as multiplication
by $\omega$ (on the first coordinate). This is the charge lattice of the Landau--Ginzburg model $W=x^3$.
\end{example}
\begin{example}[$k=2$]\label{ex:k2-lattice}
Here, $h=4$ and the ground states are $\rho(1)=(0,1)$, $\rho(2)=(1,2)$, $\rho(3)=(2,3)$. The coefficients $c_a=\frac24\sin\frac{\pi a}4e^{\pi ia/4}$ are
\begin{equation}
c_1=\tfrac12\cdot\tfrac{\sqrt2}2\cdot\tfrac{1+i}{\sqrt2}=\tfrac{1+i}4,\  c_2=\tfrac12\cdot1\cdot i=\tfrac i2,\ c_3=\tfrac12\cdot\tfrac{\sqrt2}2\cdot\tfrac{-1+i}{\sqrt2}=\tfrac{-1+i}4,
\end{equation}
so all entries lie in $\Q(i)$. The shift $M\mapsto M+1$ multiplies the $a$-th coordinate by $i^a$, i.e.,  by $(i,-1,-i)$. Hence
\begin{equation}
w_0=(c_1,\,c_2,\,c_3),\  w_1=(c_1i,\,-c_2,\,-c_3i),\  w_2=(-c_1,\,c_2,\,-c_3),\  w_3=(-c_1i,\,-c_2,\,c_3i),
\end{equation}
and $w_0+w_1+w_2+w_3=(c_1(1+i-1-i),\,c_2(1-1+1-1),\,c_3(1-i-1+i))=0$, as Proposition~\ref{prop:LGlattice}(ii) asserts. The $3\times3$ matrix of the factors $(i^{aM})_{a=1,2,3;\,M=0,1,2}$ is the Vandermonde matrix of $i,-1,-i$, with determinant
$(-1-i)(-i-i)(-i+1)\ne0$. So $V^{(2)}_\Z\cong\Z[x]/(1+x+x^2+x^3)$, which is the shift acting by $x$. {Over $\Q$ this is $\Q(i)\oplus\Q$.}

\end{example}

\subsubsection{For Gepner models}
\begin{any}[Gepner lattices]
For a Gepner model we proceed in the same spirit. We define the Gepner lattice as the image of the tensor product of the thimble lattices under the orbifold projection, so that only the ground states with $\sum_ia_i/h_i\in\Z$ survive. As we shall see in Section~\ref{sec:fermat}, the surviving ground states label the eigenlines of $H^d_{\mathrm{prim}}(X)$.
\end{any}

\begin{definition}[Gepner ground state labels]\label{def:gepner-labels}
The \emph{Gepner ground state labels} are {the tuples of integers $\ba=(a_1,\dots,a_r)$ in} $\cR(\bk)=\{\ba:1\le a_i\le h_i-1,\ \sum_ia_i/h_i\in\Z\}$. Their degree is
{$\qd(\ba)=\sum_ia_i/h_i-\sum_i1/h_i$, which equals $\sum_ia_i/h_i-1$ under \eqref{eq:CY}.}
\end{definition}

\begin{definition}[Galois orbits of labels]\label{def:orbits}
For an integer $t$ prime to $m$ and $\ba\in\cR(\bk)$ let $t\ba=(ta_1\bmod h_1,\dots,ta_r\bmod h_r)$, with residues in $\{0,\dots,h_i-1\}$. The orbits of the resulting action of $(\Z/m\Z)^\times$ on $\cR(\bk)$ are the \emph{Galois orbits} $O\subset\cR(\bk)$. For an orbit $O$ and $\ba\in O$ we set $m_O=m/\gcd(m,w_1a_1,\dots,w_ra_r)$.
\end{definition}

\begin{any}
    The tuples $t\ba$ are elements of $\cR(\bk)$. Since $t$ is prime to $h_i$, we have $h_i\nmid ta_i$. If $ta_i=a'_i+c_ih_i$, multiplying by $w_i$ gives $w(t\ba)\equiv t\,w\ba\pmod m$, where $w\ba=(w_1a_1,\dots,w_ra_r)$, and hence $\sum_iw_ia'_i\equiv0\pmod m$. The tuple $t\ba$ depends only on $t$ modulo $m$, and $(st)\ba=s(t\ba)$. By the same congruence $m_O$ does not depend on the choice of $\ba\in O$, and by Lemma~\ref{lem:denominator}(ii) the stabilizer of $\ba$ consists of the $t$ with $t\equiv1\pmod{m_O}$. For a prime $p\nmid m$ the map $\ba\mapsto p\ba$ is a permutation of $\cR(\bk)$. We also identify $(\Z/m\Z)^\times$ with $\Gal(\Q(\zeta_m)/\Q)$ by $t\mapsto\sigma_t$, and an element of $(\Z/N\Z)^\times$ acts through its image in $(\Z/m\Z)^\times$.

\end{any}
\begin{definition}\label{def:gepner-lattice}
Let $\St^{(i)}$ be the matrix $\St$ of Definition~\ref{def:labels} for the level $k_i$.
\begin{enumerate}[label=\textup{(\roman*)}]
\item The \emph{ground state space} is $V_\C=\C^{\cR(\bk)}$. Its basis vector $e_\ba$ stands for the Ramond ground state with label $\ba$, which is
the tensor product of the minimal model ground states $\rho(a_i)$. In the notation of the previous subsection,
$e_\ba=e_{a_1}\otimes\dots\otimes e_{a_r}\in\bigotimes_iV^{(k_i)}_\C$.
\item A \emph{boundary label} is an element $A=(A_1,\dots,A_r)$ of $\cA=\prod_i\cL^+_{k_i}$. Here $\cL^+_{k_i}\subset\cL_{k_i}$ contains one element
of each orbit of the field identification $\iota$ (Proposition~\ref{prop:coset}).
\item For $A\in\cA$ and $\ba\in\cR(\bk)$ we set
\begin{equation}
S_{A,\ba}=\prod_{i=1}^r\St^{(i)}_{A_i,\rho(a_i)} .
\end{equation}
\item The \emph{projected Cardy vector}, or \emph{Cardy charge}, of $A$ is
\begin{equation}
b_A=\sum_{\ba\in\cR(\bk)}S_{A,\ba}\,e_\ba\in V_\C .
\end{equation}
\item The \emph{lattice of Cardy charges} is the subgroup $V_\Z=\sum_{A\in\cA}\Z\,b_A$ of $V_\C$ generated by all $b_A$. We set
$V_\Q=V_\Z\otimes\Q$, where $V_\Q$ is the $\Q$-span of the Cardy charges. 
\end{enumerate}
\end{definition}

\begin{any}[$V_\Q\otimes_\Q\C\to V_\C$ is an isomorphism]
The vector $b_A$ is the part of the Cardy boundary state of $A$ that lies on the Ramond ground states, with the normalization as in Remark~\ref{rmk:rescale}. It is the analogue for Gepner models of the vector $v_A$ of the previous subsection. Replacing $A_i$ by $\iota A_i$
changes $b_A$ only by a sign (Lemma~\ref{lem:St-basic}), so $V_\Z$ does not depend on the choice of the sets $\cL^+_{k_i}$. The group $V_\Z$ is
finitely generated and torsion free, hence free. Since $\Q$ is flat over $\Z$, the map $V_\Q\to V_\C$ is injective, and we identify $V_\Q$ with
the $\Q$-span of the vectors $b_A$ in $V_\C$. Proposition~\ref{prop:VQ} shows that this $\Q$-span is a $\Q$-structure on $V_\C$, that is, the
natural map $V_\Q\otimes_\Q\C\to V_\C$ is an isomorphism.
\end{any}

\begin{any}
    The vectors $b_A$ are the charges of the tensor product branes of \cite{RecknagelSchomerus98}, with the projections of the Gepner construction treated in \cite{GJS00,FSW00}. We should point out that, in general, the tensor product branes of a Gepner model do not generate the lattice of all RR charges. Branes at fixed points of simple currents carry further charges \cite{BrunnerSchomerus00,FKLLSW01}, and for B-type branes in Gepner models of Fermat type, permutation branes and generalized permutation branes are needed to generate the full lattice \cite{Recknagel03,BrunnerGaberdiel05,CFG06}. For the construction presented in this paper, the sub-lattice construction of Recknagel--Schomerus \cite{RecknagelSchomerus98} suffices.
\end{any}

\begin{proposition}\label{prop:VQ}
For each $i$ let $U^{(i)}$ be the diagonal operator $e_a\mapsto\zeta_{h_i}^ae_a$ on $V^{(k_i)}_\C$ which maps $v_{(l,\mu)}$ to $v_{(l,\mu+2)}$, in particular
$w_M$ to $w_{M+1}$, so it preserves $V^{(k_i)}_\Z$. Let $J=U^{(1)}\otimes\cdots\otimes U^{(r)}$, acting on $\bigotimes_iV^{(k_i)}_\C$.
\begin{enumerate}[label=\textup{(\roman*)}]
\item $J$ acts on $e_{a_1}\otimes\cdots\otimes e_{a_r}$ by $\exp(2\pi i\sum_ia_i/h_i)$. In particular $J^m=1$.
\item The fixed space of $J$ is $V_\C$, where we identify $e_\ba$ with $e_{a_1}\otimes\cdots\otimes e_{a_r}$.
\item Let $\pi_J$ be the projection onto the fixed space of $J$,
\begin{equation}
\pi_J=\frac1m\sum_{s=0}^{m-1}J^s .
\end{equation}
Then $V_\Z=\pi_J\big(\bigotimes_iV^{(k_i)}_\Z\big)$ and $V_\Q=\pi_J\big(\bigotimes_iV^{(k_i)}_\Q\big)$.
\end{enumerate}
In particular $V_\Q$ is a $\Q$-structure on $V_\C$.
\end{proposition}

\begin{proof}
In each factor, the shift is the diagonal operator $e_a\mapsto\zeta_h^ae_a$. On
the tensor product $J$ is diagonal with eigenvalue $\prod_i\zeta_{h_i}^{a_i}=e^{2\pi i\sum a_i/h_i}$ on $e_{a_1}\otimes\cdots\otimes e_{a_r}$, which equals $1$ exactly
for $\ba\in\cR(\bk)$. The operator $\pi_J$ is the projection onto the fixed space along the other eigenspaces, and it is defined over $\Q$ since $J$
is defined so. Finally $\pi_J(v_{A_1}\otimes\cdots\otimes v_{A_r})=\sum_{\ba\in\cR(\bk)}\prod_i\St_{A_i,\rho(a_i)}e_\ba=b_A$, so $V_\Z=\pi_J(\bigotimes V^{(k_i)}_\Z)$ and
$V_\Q=\pi_J(\bigotimes V^{(k_i)}_\Q)$.
\end{proof}

\begin{proposition}[Comparison with {\cite[\S3.3]{JKS25}}]\label{prop:JKS-compare}
Identify $V_\C$ with the space of Ramond ground states by $e_\ba\mapsto|\ba\rangle$. Assume that the Gepner extension is by a group $\mathcal J$ of simple currents without fixed points,\footnote{A \emph{simple current} is a primary $J$ such that $J\times a$ is a single primary for every primary $a$. A fixed point is a primary with $J\times a=a$.} and that for each $\ba\in\cR(\bk)$ the extended Ishibashi state of the orbit of $\ba$ has no Ramond ground state other than $\ba$ among its components. Let $\mathcal A^{\mathrm{JKS}}$ be the set of tensor product labels whose $\mathcal J$-orbits label the Cardy states of \cite[\S3.3]{JKS25}, and let $V^{\mathrm{JKS}}_\Q$ be the $\Q$-span of the projections of these Cardy states to the Ramond ground states. Then there is a diagonal operator $De_\ba=\lambda_\ba e_\ba$, $\lambda_\ba\ne0$, with
\begin{equation}
D\Big(\sum_{A\in\mathcal A^{\mathrm{JKS}}}\Q\,b_A\Big)=V^{\mathrm{JKS}}_\Q .
\end{equation}
If $V^{\mathrm{JKS}}_\Q$ is a $\Q$-structure on $V_\C$, then $D(V_\Q)=V^{\mathrm{JKS}}_\Q$, and $D$ is an isomorphism of rational Hodge structures.
\end{proposition}

\begin{proof}
Since $\mathcal J$ has no fixed points, the extended $S$-matrix on orbits is $|\mathcal J|$ times $S$ on representatives \cite{FSS96,FSW00}. For Ishibashi states, $|\ba\rangle\!\rangle$ projects to $\kappa_\ba|\ba\rangle$ with $\kappa_\ba\ne0$. Hence the Cardy state of the orbit of $A$ projects to $\sum_\ba\lambda_\ba S_{A\ba}|\ba\rangle=D(b_A)$, where $\lambda_\ba=\nu|\mathcal J|\,S_{0\ba}^{-1/2}\kappa_\ba$ and $\nu\ne0$ is the normalization of Ishibashi states (cf.\ Remark~\ref{rmk:rescale}). If $V^{\mathrm{JKS}}_\Q$ is a $\Q$-structure, then so is $D^{-1}(V^{\mathrm{JKS}}_\Q)\subset V_\Q$. Both have dimension $|\cR(\bk)|$, so they are equal. Finally, $D$ preserves each line $\C e_\ba$, and hence the grading by $\qd$.
\end{proof}

{
\subsubsection{Algebra of shifts on branes}\label{sec:shift-sub}

\begin{any}
The lattice $V_\Z$ is more than a $\Q$-form, as we now explain. If we shift one factor of a boundary label, we get an integral operation on $V_\Z$, and the ring generated by these shifts is commutative. We will see that $V_\Z$ is in fact free of rank one over this ring, and this will be useful later, when we describe Frobenius on $V_\Z$.
\end{any}

\begin{definition}[Algebra of shifts on branes]\label{def:shift}
For $1\le i\le r$ let $U_i$ be the diagonal operator on $V_\C$ with $U_ie_\ba=\zeta_{h_i}^{a_i}e_\ba$. The \emph{brane shift algebra} is the commutative
subring $\cS\subset\mathrm{End}(V_\C)$ generated by $U_1,\dots,U_r$.
\end{definition}

\begin{any}
The operator $U_i$ shifts the $i$-th entry of every boundary label,
$(l_i,\mu_i)\mapsto(l_i,\mu_i+2)$. {To describe $\cS\otimes\Q$, fix an element $\ba_O$ in each Galois orbit $O$, with $m_O$ as in Definition~\ref{def:orbits}. By Lemma~\ref{lem:denominator} below, $\Q(\zeta_{m_O})$ is the field $K_O$ fixed by the stabilizer of a line of $O$.}
\end{any}

\begin{proposition}\label{prop:shift-algebra}
\begin{enumerate}[label=\textup{(\roman*)}]
\item Each $U_i$ maps every $b_A$ to $\pm b_{A'}$ for a boundary label $A'$. In particular $U_i$ preserves $V_\Z$, and $\cS$ is a subring of $\mathrm{End}(V_\Z)$.
For a wedge brane, $U_i$ replaces $M_i$ by $M_i+1$.
\item Let $b_{\mathrm{ref}}=b_A$ for the wedge brane $A=((0,1),\dots,(0,1))$. Then $V_\Z=\cS\,b_{\mathrm{ref}}$, and $s\mapsto sb_{\mathrm{ref}}$ is an isomorphism of
$\cS$-modules $\cS\to V_\Z$. So $V_\Z$ is a free $\cS$-module of rank one.
\item $\cS\otimes\Q\cong\prod_O\Q(\zeta_{m_O})$, where the product is taken over the Galois orbits $O\subset\cR(\bk)$. The factor of $O$ is the image of $\cS\otimes\Q$ in the
endomorphisms of the span of the lines of $O$. It is identified with $\Q(\zeta_{m_O})$ by $U_i\mapsto\zeta_{h_i}^{a_{O,i}}$, and $U_i$ acts on the line of $t\ba_O$
by $\sigma_t(\zeta_{h_i}^{a_{O,i}})$.

\item For each orbit $O$ the projection $P_O$ to the span of the lines of $O$ is defined over $\Q$, and $P_O(V_\Z)=\Z[\zeta_{m_O}]\cdot P_O(b_{\mathrm{ref}})$ is a free
$\Z[\zeta_{m_O}]$-module of rank one, where $x\in\Z[\zeta_{m_O}]$ acts on the line of $t\ba_O$ by $\sigma_t(x)$.
\end{enumerate}
\end{proposition}

\begin{proof}
\begin{enumerate}[label=\textup{(\roman*)}]
\item By Definition~\ref{def:labels}, replacing $\mu_i$ by $\mu_i+2$ multiplies $\St_{A_i,\rho(a_i)}$ by $e^{2\pi ia_i/h_i}=\zeta_{h_i}^{a_i}$. So $U_ib_A=b_{A'}$ with
$A'_i=(l_i,\mu_i+2)$. If $A'_i\notin\cL^+_{k_i}$ we replace it by $\iota A'_i$, at the cost of a sign (Lemma~\ref{lem:St-basic}(ii)). For a wedge label
$(0,2M_i+1)$ the new label is $(0,2(M_i+1)+1)$.
\item By Propositions~\ref{prop:LGlattice}(i) and~\ref{prop:VQ}, $V_\Z$ is spanned by the wedge branes, and the wedge brane with indices $(M_i)$ is
$U_1^{M_1}\cdots U_r^{M_r}b_{\mathrm{ref}}$. So $V_\Z=\cS b_{\mathrm{ref}}$. If $s\in\cS$ and $sb_{\mathrm{ref}}=0$, then $s(ub_{\mathrm{ref}})=u(sb_{\mathrm{ref}})=0$ for all $u\in\cS$, as $\cS$ is
commutative, so $s=0$.
\item The ring $\cS\otimes\Q$ is the image of the group ring $\Q[G]$, $G=\prod_i\Z/h_i\Z$, acting on $V_\C$ through the characters $\ba\in\cR(\bk)$ of $G$. The set
$\cR(\bk)$ is stable under $\ba\mapsto t\ba$, so it is a union of Galois orbits of characters. The group ring $\Q[G]$ is the product, over the Galois orbits of
characters, of the fields generated by their values, and the image is the product over the orbits contained in $\cR(\bk)$. The values of $\ba_O$ are the products of powers of the numbers $\zeta_{h_i}^{a_{O,i}}=\zeta_m^{w_ia_{O,i}}$. Since
$\gcd(m,w_1a_{O,1},\dots,w_ra_{O,r})=m/m_O$, they generate $\mu_{m_O}$.
\item By (iii), $\cS\otimes\Q\cong\prod_O\Q(\zeta_{m_O})$. Let $e_O\in\cS\otimes\Q$ be the idempotent that is $1$ in the factor of $O$ and $0$ in the other factors. The factor of $O$ is the image of $\cS\otimes\Q$ on the span of the lines of $O$, so $e_O$ acts as the identity on this span and as $0$ on the lines of the other orbits. Hence $e_O$ acts as $P_O$, and $P_O$ is defined over $\Q$ because $\cS\otimes\Q$ preserves $V_\Q$. The image of $\cS$ on the span of the lines of $O$ is the ring generated by the numbers $\zeta_{h_i}^{a_{O,i}}$, which is $\Z[\zeta_{m_O}]$ by the proof of (iii), and $x$ acts on the line of $t\ba_O$ by $\sigma_t(x)$. By (ii), $P_O(V_\Z)=P_O(\cS b_{\mathrm{ref}})=\Z[\zeta_{m_O}]P_O(b_{\mathrm{ref}})$. The vector $b_{\mathrm{ref}}$ has the coordinate $\prod_i\frac2{h_i}\sin\frac{\pi a_i}{h_i}e^{\pi ia_i/h_i}\ne0$ on every line, so $x\mapsto xP_O(b_{\mathrm{ref}})$ is injective.
\end{enumerate}
\end{proof}

\begin{example}\label{ex:shift}
For $(1,1,1)$ there is one orbit, with $m_O=3$, and $\cS\cong\Z[\omega]$, each $U_i$ acting as $\omega$. This is the identification $V_\Z\cong\Z[\omega]$,
$b_s\mapsto\omega^s$, of Subsection~\ref{sec:ex-111}. For the quintic all $51$ orbits have $m_O=5$, so $\cS\otimes\Q\cong\Q(\zeta_5)^{51}$, of dimension $204$. For the K3
model $(4,4,4,0)$ the orbit of $(3,3,3,3)$, whose Fermat character is $(3,3,3,3)$ with $m=6$, has $m_O=2$, and the other ten orbits have $m_O=6$. So
$\cS\otimes\Q\cong\Q\times\Q(\omega)^{10}$, of dimension $21$.
\end{example}
}

\subsubsection{Examples}
Let us now return to our two running examples. In the elliptic models the shift algebra is $\Z[\omega]$ or $\Z[i]$, so the lattice turns out to be the period lattice of the CM elliptic curve with $j=0$ or $j=1728$. The boundary states of the Gepner models $(1,1,1)$ and $2^2$ were constructed in \cite{GJS00}, where the $S$-matrix is resolved before Cardy's construction is applied. Up to the trivial factor, $2^2$ is the model $(2,2,0)$.
\paragraph{Gepner model \texorpdfstring{$(1,1,1)$}{(1,1,1)}}\label{sec:ex-111}
Here $h_i=3$, $m=3$, $\sum1/h_i=1$, and $\cR(\bk)=\{(1,1,1),(2,2,2)\}$ (this comes from the condition that $a_i\in\{1,2\}$, $\sum a_i\equiv0\pmod 3$).
Their degrees are $\qd=0$ and $\qd=1$. For tensor products of wedge branes $A=((0,2M_1+1),(0,2M_2+1),(0,2M_3+1))$, Example~\ref{ex:k1-lattice} gives
\begin{equation}
S_{A,(1,1,1)}=3^{-3/2}e^{\pi i}\,\omega^{M_1+M_2+M_3}=-3^{-3/2}\omega^{s},\ \  S_{A,(2,2,2)}=3^{-3/2}e^{2\pi i}\omega^{2s}=3^{-3/2}\omega^{2s},
\end{equation}
with $s=M_1+M_2+M_3\bmod3$. So $b_A$ depends only on $s$ as
\begin{equation}
b_s=3^{-3/2}\big(-\omega^{s}e_{(1,1,1)}+\omega^{2s}e_{(2,2,2)}\big),\ \  b_0+b_1+b_2=0,
\end{equation}
and $V_\Z=\Z b_0\oplus\Z b_1$ has rank two. In conformal field theory this is the charge lattice of the torus at $\tau=\rho=\omega$. {Here $\tau$ is the complex structure modulus and $\rho$ the complexified K\"ahler modulus of the torus.} The Gepner model
$(1,1,1)$ is the $\mathcal N=2$ sigma model on the elliptic curve with $j=0$. B-type branes on the cubic curve and their RR charges were studied with matrix factorizations in \cite{BHLW06,GJLW07}.

\paragraph{Gepner model \texorpdfstring{$(2,2,0)$}{(2,2,0)}}\label{sec:ex-220}
Here $(h_1,h_2,h_3)=(4,4,2)$, $m=4$, $\sum1/h_i=1$. For the factor $k_3=0$ we have $h=2$, we have a single ground state $\rho(1)=(0,1)$, and we have
$\St_{(0,2M+1),(0,1)}=i(-1)^M$. So the one-dimensional lattice $V^{(0)}_\Z$ is spanned by $w_0=i\,e_1$, with
$w_1=-w_0$. {The labels are $\ba=(a_1,a_2,1)$ with} $a_1,a_2\in\{1,2,3\}$ and $\frac{a_1+a_2}4+\frac12\in\Z$, i.e.\ $a_1+a_2\equiv2\pmod4$. The solutions to these congruences are
$(1,1,1)$ and $(3,3,1)$, with corresponding degrees $\qd=\frac14+\frac14+\frac12-1=0$ and
$\qd=\frac34+\frac34+\frac12-1=1$. In the Fermat setting (weights $w=(1,1,2)$, $m=4$) these are $w\ba=(1,1,2)$ and $(3,3,2)$, the characters of
$H^1$ of the genus-one curve $x_1^4+x_2^4+x_3^2=0$.
{We now construct the Cardy lattice.} For $A=((0,2M_1+1),(0,2M_2+1),(0,2M_3+1))$, using Example~\ref{ex:k2-lattice},
\begin{equation}
S_{A,(1,1,1)}=c_1^2\,i^{M_1+M_2}\cdot i(-1)^{M_3}=\tfrac{(1+i)^2}{16}\,i\;i^{M_1+M_2+2M_3}=\tfrac{2i\cdot i}{16}i^{s}=-\tfrac18i^{s},
\end{equation}
\begin{equation}
S_{A,(3,3,1)}=c_3^2(-i)^{M_1+M_2}\cdot i(-1)^{M_3}=\tfrac{(-1+i)^2}{16}\,i\;i^{-(M_1+M_2+2M_3)}=\tfrac{-2i\cdot i}{16}i^{-s}=\tfrac18i^{-s},
\end{equation}
with $s=M_1+M_2+2M_3\bmod4$ (we used $(-1)^{M_3}=i^{2M_3}=i^{-2M_3}$). Hence
\begin{equation}
b_s=\tfrac18\big(-i^{s}e_{(1,1,1)}+i^{-s}e_{(3,3,1)}\big),\ \ b_{s+2}=-b_s,
\end{equation}
and $V_\Z=\Z b_0\oplus\Z b_1$. Multiplication by the shift $s\mapsto s+1$ squares to $-1$, {so $V_\Z\cong\Z[i]$, the period lattice of the square torus.} \\
{The curve $X:x_1^4+x_2^4+x_3^2=0$ in $\PP(1,1,2)$ has complex period ratio $i$. Over $\Q$ it is a curve of genus one
without rational points. It has no real points, since on each chart the left side is a sum of squares one of which equals $1$. So it is
not an elliptic curve over $\Q$. Its Jacobian is the elliptic curve
$E_X:y^2=x^3-4x$, with $j=1728$. Since $H^1$ of a curve of genus one and $H^1$ of its
Jacobian are isomorphic as Galois representations, all statements about $H^1(X)$ below hold for $E_X$.}

\subsection{Cardy pairing}\label{sec:pairing}
A lattice that is supposed to play the role of $H^d(X,\Z)$ should come with an intersection form, and indeed the lattices $V^{(k)}_\Z$ and $V_\Z$ carry a natural integral bilinear form. In this section we define this pairing, compute it on wedge branes, and show that for the quintic and for the K3 model it reproduces, as an abstract lattice, the middle cohomology of the corresponding variety. This section is independent of the rest of the paper and can be skipped on a first reading.

\subsubsection{For minimal models}
\begin{definition}[Integral pairing]\label{def:pairing}
For $v=\sum v_ae_a$, $w=\sum w_ae_a$ in $V^{(k)}_\C$ set $\chi(v,w)=i\sum_{a=1}^{h-1}v_a\overline{w_a}/c_a$, where $c_a=\St_{(0,1),\rho(a)}=\frac2h\sin\frac{\pi a}he^{\pi ia/h}$.
\end{definition}

\begin{remark}
The above form is sesquilinear over $\C$. Its restriction to the $\Q$-subspace $V^{(k)}_\Q$ is $\Q$-bilinear, and the following proposition shows that it
takes integer values on $V^{(k)}_\Z$.
\end{remark}

\begin{proposition}\label{prop:pairing-wedge}
Let \begin{equation}
f_h(n)
=
\begin{cases}
1, & \text{if } n \equiv 0 \pmod h,\\
-1, & \text{if } n \equiv 1 \pmod h,\\
0, & \text{otherwise},
\end{cases}
\ \  n\in\mathbb Z/h\mathbb Z.
\end{equation} Then $\chi(w_M,w_{M'})=f_h(M-M')$. In the basis $w_0,\dots,w_{h-2}$ the
Gram matrix is lower unitriangular with $-1$ on the subdiagonal. Its determinant is $1$, and $\chi+\chi^T$ is the Cartan matrix of $A_{h-1}$.
\end{proposition}

\begin{proof}
Recall that $w_M=\sum_ac_a\zeta_h^{aM}e_a$ (Proposition~\ref{prop:LGlattice}). Now set $n=M-M'\in\Z/h\Z$. Then
\begin{equation}
\chi(w_M,w_{M'})=i\sum_{a=1}^{h-1}\frac{c_a\zeta_h^{aM}\,\overline{c_a}\,\zeta_h^{-aM'}}{c_a}=\sum_{a=1}^{h-1}i\,\overline{c_a}\,\zeta_h^{an}.
\end{equation}
We have $i\overline{c_a}=\frac1h(1-\zeta_h^{-a})$.
This expression vanishes at $a=0$, so we may sum over all $a\in\Z/h\Z$. For $j\in\Z/h\Z$ we have
\begin{equation}
\sum_{a=0}^{h-1}\zeta_h^{aj}=\begin{cases}h&\text{if }j=0,\\0&\text{if }j\ne0.\end{cases}
\end{equation}
Applying this with $j=n$ and $j=n-1$ gives
\begin{equation}
\chi(w_M,w_{M'})=\frac1h\sum_{a=0}^{h-1}\big(\zeta_h^{an}-\zeta_h^{a(n-1)}\big)=\begin{cases}1&\text{if }n=0,\\-1&\text{if }n=1,\\0&\text{otherwise.}\end{cases}
\end{equation}
Since $h\ge2$, the cases $n=0$ and $n=1$ are distinct. For $0\le M,M'\le h-2$ we have $|M-M'|\le h-2$. So $n=0$ only for $M=M'$, and $n=1$ only
for $M=M'+1$. This gives the matrix. Its symmetrization has $2$ on the diagonal and $-1$ in the positions with $|M-M'|=1$.
\end{proof}

\begin{remark}
In the Landau--Ginzburg model $W=x^h$ the wedge branes are the Lefschetz thimbles over the rays $R_M$ (more precisely, the
differences $\gamma_M=R_{M+1}-R_M$ of Section~\ref{sec:dwork}), and their intersection numbers form the $A_{h-1}$ quiver \cite{GJ00,HIV00}. Proposition~\ref{prop:pairing-wedge} recovers this from the modular $S$-matrix alone. For $k=1$ the Gram matrix in the basis $(w_0,w_1)$ is
$\begin{pmatrix}1&0\\-1&1\end{pmatrix}$, and $\chi+\chi^T=\begin{pmatrix}2&-1\\-1&2\end{pmatrix}$.
\end{remark}

\subsubsection{For Gepner models}

To pass to a Gepner model, we tensor the pairings of the individual minimal model factors, as the Thom--Sebastiani theorem \cite{SebastianiThom71} suggests, and we average over the orbifold group.

\begin{definition}[Cardy pairing]\label{def:pairing-gepner}
For $1\le i\le r$ and $1\le a\le h_i-1$ let $c^{(i)}_a=\St^{(i)}_{(0,1),\rho(a)}=\frac2{h_i}\sin\frac{\pi a}{h_i}\,e^{\pi ia/h_i}$. These are the numbers
$c_a$ of the previous subsection for the level $k_i$, and they are all nonzero. For $v=\sum_\ba v_\ba e_\ba$ and $w=\sum_\ba w_\ba e_\ba$ in $V_\C$
the \emph{Cardy pairing} is
\begin{equation}
\chi_G(v,w)=m\,i^r\sum_{\ba\in\cR(\bk)}\frac{v_\ba\,\overline{w_\ba}}{c^{(1)}_{a_1}\cdots c^{(r)}_{a_r}} .
\end{equation}
\end{definition}

\begin{remark}
   The form $\chi_G$ is sesquilinear. In each factor $\chi(e_a,e_b)=i\,\delta_{ab}/c_a$ by Definition~\ref{def:pairing}. So $\chi_G$ is $m$ times the
restriction of the tensor product form $\chi^{(1)}\otimes\cdots\otimes\chi^{(r)}$ to $V_\C\subset\bigotimes_iV^{(k_i)}_\C$ (Proposition~\ref{prop:VQ}). The factor $m$ makes the values of the Cardy pairing on wedge branes integral (Proposition~\ref{prop:pairing-gepner}).
\end{remark}

\begin{proposition}\label{prop:pairing-gepner}
Let $f_h$ be as in Proposition~\ref{prop:pairing-wedge}.
\begin{enumerate}[label=\textup{(\roman*)}]
\item For wedge branes $A=((0,2M_i+1))_i$ and $B=((0,2M'_i+1))_i$,
\begin{equation}
\chi_G(b_A,b_B)=\sum_{s\in\Z/m\Z}\ \prod_{i=1}^rf_{h_i}(M_i-M'_i+s).
\end{equation}
\item The form $\chi_G$ takes integer values on $V_\Z$.
\item For $v,w\in V_\C$ we have $\chi_G(w,v)=(-1)^d\,\overline{\chi_G(v,w)}$, where $d=r-2$. In particular $\chi_G(w,v)=(-1)^d\chi_G(v,w)$ for
$v,w\in V_\Q$.
\end{enumerate}
\end{proposition}

\begin{proof}
(i) Let $n_i=M_i-M'_i$. The coordinates of $b_A$ are $S_{A,\ba}=\prod_ic^{(i)}_{a_i}\zeta_{h_i}^{a_iM_i}$, and similarly for $b_B$. Hence
\begin{equation}
\chi_G(b_A,b_B)=m\sum_{\ba\in\cR(\bk)}\ \prod_{i=1}^ri\,\overline{c^{(i)}_{a_i}}\,\zeta_{h_i}^{a_in_i}.
\end{equation}
Let $P=\prod_i\{1,\dots,h_i-1\}$. For $\ba\in P$ the number $x=\sum_ia_i/h_i$ lies in $\frac1m\Z$, and
\begin{equation}
\frac1m\sum_{s\in\Z/m\Z}e^{2\pi isx}=\begin{cases}1&\text{if }x\in\Z,\\0&\text{otherwise.}\end{cases}
\end{equation}
So the sum over $\cR(\bk)$ equals $\frac1m\sum_s$ of the sum over $P$ with the extra factor
$e^{2\pi isx}=\prod_i\zeta_{h_i}^{a_is}$. Therefore
\begin{equation}
\chi_G(b_A,b_B)=\sum_{s\in\Z/m\Z}\ \prod_{i=1}^r\Big(\sum_{a=1}^{h_i-1}i\,\overline{c^{(i)}_a}\,\zeta_{h_i}^{a(n_i+s)}\Big)=\sum_{s\in\Z/m\Z}\ \prod_{i=1}^rf_{h_i}(n_i+s).
\end{equation}
The inner sums were already computed in the proof of Proposition~\ref{prop:pairing-wedge}.

(ii) The wedge branes span $V_\Z$ (Propositions~\ref{prop:LGlattice}(i) and~\ref{prop:VQ}). So (ii) follows from (i).

(iii) In each factor $\overline{c_a}/c_a=e^{-2\pi ia/h}$. For $\ba\in\cR(\bk)$ we have $\sum_ia_i/h_i\in\Z$, so $\prod_i\overline{c^{(i)}_{a_i}}=\prod_ic^{(i)}_{a_i}$. Hence
\begin{equation}
\overline{\chi_G(v,w)}=m\,(-i)^r\sum_{\ba\in\cR(\bk)}\frac{w_\ba\,\overline{v_\ba}}{\prod_ic^{(i)}_{a_i}}=(-1)^r\chi_G(w,v),
\end{equation}
and $(-1)^r=(-1)^d$. On $V_\Q$ the form is $\Q$-bilinear, and by (ii) its values are rational.
\end{proof}

\begin{remark}
    The proof does not use the Calabi--Yau condition \eqref{eq:CY}. In general $d=r-2$ is the dimension of the Fermat hypersurface $F$. It differs from $\hat c=c/3=r-2\sum_i1/h_i$
unless \eqref{eq:CY} holds. This matters for the model $1^9$ as in Subsection~\ref{sec:19} which does not satisfy \eqref{eq:CY}. For odd $d$ the form $\chi_G$ is alternating on $V_\Q$, but
not on $V_\C$, since $\chi_G(e_\ba,e_\ba)\ne0$.
\end{remark}

\begin{example}
Consider the following two examples.
\begin{enumerate}
    \item For $(1,1,1)$, $b_{(M_i)}=b_s$ with $s=\sum M_i$, so we may take $M=(0,0,0)$ for $b_0$ and $M'=(1,0,0)$ for $b_1$. Then $n=(-1,0,0)$ and the three
values $s=0,1,2$ give $n+s=(2,0,0)$, $(0,1,1)$, $(1,2,2)$, with products $0\cdot1\cdot1$, $1\cdot(-1)\cdot(-1)$, $(-1)\cdot0\cdot0$. So $\chi_G(b_0,b_1)=1$, and
by antisymmetry ($d=1$) the Gram matrix in the basis $(b_0,b_1)$ is $\begin{pmatrix}0&1\\-1&0\end{pmatrix}$. {This is the intersection form on $H_1$ of a torus.}
\item  The
same matrix arises for $(2,2,0)$ in the basis $(b_0,b_1)$ of Subsection~\ref{sec:ex-220}. \\ For $n=(-1,0,0)$ and $s\in\Z/4\Z$ only $s=1$ contributes,
with $f_4(0)f_4(1)f_2(1)=1\cdot(-1)\cdot(-1)=1$.
\end{enumerate}

\end{example}

\subsubsection{Fermat quintic and K3 models}

\begin{lemma}\label{lem:snf}
Let $L$ be a free $\Z$-module of rank $\varrho$ with a bilinear form $\langle\ ,\ \rangle$, let $Q$ be its Gram matrix in a basis of $L$, and let $x_1,\dots,x_n$ generate $L$, with Gram matrix $G=(\langle x_i,x_j\rangle)$.
\begin{enumerate}[label=\textup{(\roman*)}]
\item There exists $U\in\GL_n(\Z)$ with $U^TGU=\mathrm{diag}(Q,0)$. In particular $G$ and $Q$ have the same nonzero invariant factors.
\item If $Q$ is nondegenerate, $|\det Q|$ is the product of these invariant factors.
\item If the form is symmetric, $G$ and $Q$ have the same numbers of positive and of negative eigenvalues, and $G$ has $n-\varrho$ more zero eigenvalues than $Q$.
\end{enumerate}
\end{lemma}

\begin{proof}
Let $f\colon\Z^n\to L$ be the surjection $e_i\mapsto x_i$. Since $L$ is free, $f$ has a section $s$, and $\Z^n=s(L)\oplus\ker f$. Let $U\in\GL_n(\Z)$ be the matrix whose columns are $s$ applied to the chosen basis of $L$, followed by a basis of $\ker f$. The form $(u,v)\mapsto\langle f(u),f(v)\rangle$ has Gram matrix $G$ in the standard basis and $\mathrm{diag}(Q,0)$ in the basis given by the columns of $U$, so $U^TGU=\mathrm{diag}(Q,0)$. Since invariant factors are unchanged under multiplication by unimodular matrices, this proves (i). If $\det Q\ne0$, all invariant factors of $Q$ are nonzero and their product is $|\det Q|$, which proves (ii). For (iii), $U^TGU=\mathrm{diag}(Q,0)$ is a congruence over $\R$, so by Sylvester's law of inertia $G$ and $\mathrm{diag}(Q,0)$ have the same signature.
\end{proof}

\begin{theorem}\label{thm:lattices}
\begin{enumerate}[label=\textup{(\roman*)}]
\item For the quintic $\bk=(3^5)$, $(V_\Z,\chi_G)$ is a unimodular alternating lattice of rank $204$.
\item For $\bk=(4,4,4,0)$, $(V_\Z,\chi_G)$ is an even symmetric lattice of rank $21$, signature $(19,2)$ and discriminant group $\Z/2\Z$.
\item For $\bk=(1^9)$, $(V_\Z,\chi_G)$ is a unimodular alternating lattice of rank $170$.
\end{enumerate}
\end{theorem}

\begin{proof}
By Propositions~\ref{prop:LGlattice} and~\ref{prop:VQ}, the wedge branes $b_M$ with $M_i\in\{0,\dots,h_i-2\}$ for all $i$ generate $V_\Z$. There are
$1024$, $125$ and $512$ of them in the three cases, respectively. By Proposition~\ref{prop:pairing-gepner} their Gram matrix is the integer matrix\footnote{{The matrix $G$ and its Smith normal form can be computed with any computer algebra system.}}
\begin{equation}
G[M,M']=\sum_{s\in\Z/m\Z}\ \prod_{i=1}^rf_{h_i}(M_i-M'_i+s).
\end{equation}

\begin{enumerate}[label=\textup{(\roman*)}]
\item $G$ is antisymmetric of rank $204$, and its nonzero invariant factors are all $1$.
\item $G$ is symmetric with all diagonal entries equal to $2$. It has rank $21$, nonzero invariant factors $1^{20},2$, and $19$ positive and $2$
negative eigenvalues.
\item $G$ is antisymmetric of rank $170$, and its nonzero invariant factors are all $1$.
\end{enumerate}
In each case the rank of $G$ equals $|\cR(\bk)|$, which is the rank of $V_\Z$. So $\chi_G$ is nondegenerate, and by Lemma~\ref{lem:snf} the
invariant factors and the inertia of $G$ are those of $(V_\Z,\chi_G)$. An antisymmetric integral form is alternating, since $2\chi_G(v,v)=0$. A
symmetric integral form that is even on a set of generators is even, since $\chi_G(x+y,x+y)=\chi_G(x,x)+\chi_G(y,y)+2\chi_G(x,y)$.
\end{proof}

\begin{corollary}\label{cor:lattice-iso}
We have the following isometries of lattices.
\begin{enumerate}[label=\textup{(\roman*)}]
\item $(V_\Z,\chi_G)$ for the quintic is isometric to $H^3(F,\Z)$ with the cup product, $F$ the quintic threefold.
\item $(V_\Z,-\chi_G)$ for $(4,4,4,0)$ is isometric to the primitive lattice $H^2_{\mathrm{prim}}(X,\Z)$ of a K3 surface with a polarization of
degree $2$, e.g.\ $X:\,x_1^6+x_2^6+x_3^6+x_4^2=0$ in $\PP(1,1,1,3)$.
\item $(V_\Z,\chi_G)$ for $(1^9)$ is isometric to $H^7(Y,\Z)$ of the cubic sevenfold $Y:\sum_{i=1}^9y_i^3=0$.
\end{enumerate}
\end{corollary}

\begin{proof}
\begin{enumerate}
\item[\textup{(i)}] Both sides are unimodular alternating lattices of the same rank ($204=b_3(F)$, resp.\ $170=b_7(Y)=\frac{2^9-2}3$, Poincar\'e duality),
and such a lattice has a symplectic basis. The same also applies to (iii).
\item[\textup{(ii)}] $H^2(X,\Z)$ is the K3 lattice $U^3\oplus E_8(-1)^2$ and the class ${H}$ of the polarization has ${H}^2=2$. Its orthogonal
complement is $U^2\oplus E_8(-1)^2\oplus\langle-2\rangle$, of signature $(2,19)$ and discriminant group $\Z/2\Z$. The lattice $(V_\Z,-\chi_G)$ has the same
rank, signature, parity and discriminant group.\footnote{The sign is also expected because for sheaves on a K3 surface the Euler pairing is $-1$ times the Mukai pairing.} {A quadratic form on $\Z/2\Z$ is $q(x)=\frac12$ or $q(x)=-\frac12$ modulo $2$ on the generator $x$. By Milgram's formula {\cite[\S1.3]{Nikulin80}},
these two cases correspond to $s_+-s_-\equiv1$ and $s_+-s_-\equiv-1\pmod 8$. Both lattices have $s_+-s_-=-17\equiv-1\pmod 8$, so their discriminant forms agree.} An even indefinite
lattice of rank $\ge2+\ell(A)$, where $\ell(A)$ is the minimal number of generators of the discriminant group $A$, is determined up to isometry by its signature and
discriminant form \cite[Cor.~1.13.3]{Nikulin80}.
\end{enumerate}
\end{proof}

We should be careful not to read too much into this result. These are isometries of \emph{abstract} lattices, and we do not know whether they respect the Hodge grading, the eigenlines, the Galois representation of Theorem~\ref{thm:etale} or geometric brane classes.

\subsection{Galois descent}\label{sec:descent}

\subsubsection{Galois action on Gepner labels}

\begin{lemma}\label{lem:gepner-galois}
$\sigma_t(S_{A,\ba})=\eps_t(\ba)S_{A,t\ba}=\eps_t(A)S_{\vs_t(A),\ba}$, where $t\ba\in\cR(\bk)$ is as in Definition~\ref{def:orbits}, $\eps_t(A)=\prod_i\eps^+_t(A_i)$ and
$\eps_t(\ba)$ is the product of the factor signs.
\end{lemma}

\begin{proof}
  For $N=\mathrm{lcm}(4h_i)$ and $t\in(\Z/N\Z)^\times$, $\sigma_t$ acts on each factor through $t\bmod 4h_i$. On a boundary label $A_i\in\cL^+_{k_i}$,
Lemma~\ref{lem:galois-St} produces $\vs_t(A_i)\in\cL_{k_i}$. If it is not in $\cL^+_{k_i}$ we replace it by $\iota\vs_t(A_i)$ and flip the sign
(Lemma~\ref{lem:St-basic}(ii)). {Denote the resulting label and sign by $\vs_t^+(A_i)$ and $\eps_t^+(A_i)$.} On ground states, Lemma~\ref{lem:Rstable} gives
$\vs_t(\rho(a_i))=\pm\rho(ta_i\bmod h_i)$. Multiplying over $i$ we get the lemma.
\end{proof}

\subsubsection{Galois descent theorem}

\begin{theorem}[Galois descent]\label{thm:descent}
Let $F/\Q$ be a finite abelian extension, and let $S=(S_{A,x})$ be a matrix with entries in $F$, with rows indexed by a finite set $\cA$ and columns
by a finite set $\cR$. For $A\in\cA$ let $b_A=\sum_xS_{A,x}e_x\in F^\cR$ be its row. Let $V_\Z=\sum_A\Z b_A$ and $V_\Q=\sum_A\Q b_A$. For
$\sigma\in\Gal(F/\Q)$ and $v\in F^\cR$ we write $\sigma(v)$ for the vector obtained by applying $\sigma$ to the coordinates of $v$. We assume the
following.
\begin{enumerate}[label=\textup{(H\arabic*)}]
\item \emph{(columns)} For each $\sigma$ there are a permutation $\vs_\sigma$ of $\cR$ and signs $\eps_\sigma(x)\in\{\pm1\}$ with
$\sigma(S_{A,x})=\eps_\sigma(x)S_{A,\vs_\sigma x}$ for all $A$ and $x$.
\item \emph{(rank)} $V_\Q$ is a $\Q$-structure on $\C^\cR$.
\item \emph{(rows)} For each $\sigma$ and $A$ we have $\sigma(b_A)=\pm b_{A'}$ for some $A'\in\cA$.
\end{enumerate}
Let $\Phi_\sigma$ be the linear map of $\C^\cR$ with $\Phi_\sigma(e_y)=\eps_\sigma(\vs_\sigma^{-1}y)\,e_{\vs_\sigma^{-1}y}$. It maps the line $\C e_y$ to the
line $\C e_{\vs_\sigma^{-1}y}$. Moreover the following hold.
\begin{enumerate}[label=\textup{(\arabic*)}]
\item $\Phi_\sigma(b_A)=\sigma(b_A)$ for every $A$. In particular $\Phi_\sigma(b_A)=\pm b_{A'}$ with $A'$ as in \textup{(H3)}.
\item $\vs_\sigma$ and $\eps_\sigma$ are determined by $\sigma$, and $\vs_{\sigma\tau}=\vs_\sigma\vs_\tau$ and $\eps_{\sigma\tau}(x)=\eps_\tau(x)\,\eps_\sigma(\vs_\tau x)$.
\item $\Phi_\sigma$ preserves $V_\Z$ and $V_\Q$, and $\Phi_\sigma\Phi_\tau=\Phi_{\sigma\tau}$.
\end{enumerate}
\end{theorem}

\begin{proof}
By \textup{(H3)}, $\sigma(b_A)=\pm b_{A'}$ for every $A$, so $v\mapsto\sigma(v)$ maps $V_\Z$ into $V_\Z$ and $V_\Q$ into $V_\Q$, and it is $\Q$-linear on $V_\Q$. The same holds for $\sigma^{-1}$, so $v\mapsto\sigma(v)$ restricts to automorphisms of $V_\Z$ and of $V_\Q$. By \textup{(H2)}, a $\Q$-linear endomorphism of $V_\Q$ has a unique $\C$-linear extension to $\C^\cR$. Substituting $y=\vs_\sigma x$ and using \textup{(H1)},
\begin{equation}
\Phi_\sigma(b_A)=\sum_xS_{A,\vs_\sigma x}\,\eps_\sigma(x)\,e_x=\sum_x\sigma(S_{A,x})\,e_x=\sigma(b_A),
\end{equation}
so $\Phi_\sigma$ is the $\C$-linear extension of $v\mapsto\sigma(v)$ on $V_\Q$. This proves (1), and it shows that $\Phi_\sigma$ preserves $V_\Z$ and $V_\Q$. On $V_\Q$ we have $\sigma(\tau(v))=(\sigma\tau)(v)$, so the uniqueness of the extension gives $\Phi_\sigma\Phi_\tau=\Phi_{\sigma\tau}$, which completes (3). For (2), the columns of $S$ are linearly independent by \textup{(H2)}, so no two of them are proportional, and \textup{(H1)} determines $\vs_\sigma x$ and $\eps_\sigma(x)$. Applying \textup{(H1)} for $\tau$ and then for $\sigma$ gives $\sigma(\tau(S_{A,x}))=\eps_\tau(x)\,\eps_\sigma(\vs_\tau x)\,S_{A,\vs_\sigma\vs_\tau x}$, and comparing with \textup{(H1)} for $\sigma\tau$ gives the two identities.
\end{proof}

\begin{remark}
{Distinct boundary labels may give the same vector $b_A$. For example in the $(1,1,1)$ model, $b_A$ depends only on $\sum_iM_i\bmod3$. This means that there can be several choices for the label $A'$ in \textup{(H3)}. A given choice need not be multiplicative in $\sigma$, and the map $A\mapsto A'$ need not be a permutation of $\cA$.}
\end{remark}

\begin{remark}[Meaning of descent by $\Phi$]\label{rmk:descent-datum}
It is worth pausing to see what $\Phi$ really encodes. Let $V_F=V_\Q\otimes_\Q F$ and let $1\otimes\sigma$ be the $\sigma$-semilinear automorphism of $V_F$ fixing $V_\Q$. Let $\sigma_e$ be the $\sigma$-semilinear map
that applies $\sigma$ to the coordinates in the basis $(e_x)$. Then
\begin{equation}
(1\otimes\sigma)\Big(\sum_xc_xe_x\Big)=\sum_x\sigma(c_x)\,\eps_\sigma(x)\,e_{\vs_\sigma x},\ \ \text{or equivalently}\ \ \Phi_\sigma\circ(1\otimes\sigma)=\sigma_e .
\end{equation}
{Let $T$ be the map $\sum_xc_xe_x\mapsto\sum_x\sigma(c_x)\eps_\sigma(x)e_{\vs_\sigma x}$.} It is $\sigma$-semilinear, and (by \textup{(H1)} in Theorem~\ref{thm:descent})
$T(b_A)=\sum_x\sigma(S_{A,x})\eps_\sigma(x)e_{\vs_\sigma x}=\sum_x\eps_\sigma(x)^2S_{A,\vs_\sigma x}e_{\vs_\sigma x}=b_A$. A $\sigma$-semilinear map fixing the $\Q$-structure $V_\Q$ is unique, so
$T=1\otimes\sigma$. Finally $\Phi_\sigma(T(ce_x))=\sigma(c)\eps_\sigma(x)\Phi_\sigma(e_{\vs_\sigma x})=\sigma(c)\eps_\sigma(x)^2e_x=\sigma(c)e_x$. So $1\otimes\sigma$ sends the $F$-rational line $Fe_x$ to $Fe_{\vs_\sigma x}$, and we need the $\Q$-linear operator $\Phi_\sigma$ to make the decomposition into $F$-rational lines compatible with the $\Q$-structure. In other words, the object that descends to $\Q$ is a \emph{labelled decomposition} of a $\Q$-vector space, and not yet a Galois representation. To get an action of $G_\Q$ of arithmetic origin we still need the Hecke characters of Section~\ref{sec:fermat}.
\end{remark}

\begin{corollary}[Descent operators]\label{cor:phi-gepner}
Let $F=\Q(\zeta_N)$, and let $S=(S_{A,\ba})_{A\in\cA,\,\ba\in\cR(\bk)}$, $b_A$, $V_\Z$ and $V_\Q$ be as in Definition~\ref{def:gepner-lattice}. For $t\in(\Z/N\Z)^\times$ the hypotheses of Theorem~\ref{thm:descent} hold for $\sigma=\sigma_t$, with $\vs_{\sigma_t}(\ba)=t\ba$, $\eps_{\sigma_t}(\ba)=\eps_t(\ba)$, and $A'=\vs_t(A)$ in \textup{(H3)}. The \emph{descent operator} $\Phi_t=\Phi_{\sigma_t}$ satisfies
\begin{equation}
\Phi_te_\ba=\eps_t(t^{-1}\ba)\,e_{t^{-1}\ba},\ \  \Phi_t(b_A)=\eps_t(A)\,b_{\vs_t(A)},
\end{equation}
and $t\mapsto\Phi_t$ is a representation of $(\Z/N\Z)^\times$ by automorphisms of $V_\Z$.
\end{corollary}

\begin{proof}
The entries of $\St^{(i)}$ lie in $\Q(\zeta_{4h_i})\subset F$ (Lemma~\ref{lem:St-basic}(iii)), so $S$ has entries in $F$, and $t\mapsto\sigma_t$ identifies $(\Z/N\Z)^\times$ with $\Gal(F/\Q)$. The first equality of Lemma~\ref{lem:gepner-galois} is \textup{(H1)}. The second gives $\sigma_t(b_A)=\eps_t(A)\,b_{\vs_t(A)}$, which is \textup{(H3)}. \textup{(H2)} comes from Proposition~\ref{prop:VQ}. The formula for $\Phi_te_\ba$ is the definition of $\Phi_\sigma$, and $\Phi_t(b_A)=\sigma_t(b_A)$ by Theorem~\ref{thm:descent}(1). By Theorem~\ref{thm:descent}(3), $\Phi_s\Phi_t=\Phi_{st}$ and $\Phi_t$ preserves $V_\Z$. Since $\Phi_1=1$, $\Phi_t$ is an automorphism of $V_\Z$ with inverse $\Phi_{t^{-1}}$.
\end{proof}

\begin{proposition}\label{prop:phi-shift}
For $t\in(\Z/N\Z)^\times$ and $1\le i\le r$, $\Phi_tU_i\Phi_t^{-1}=U_i^{\,t}$. Hence $\Phi_t(sv)=\sigma_t(s)\Phi_t(v)$ for $s\in\cS$ and $v\in V_\Z$, where $\sigma_t$ is the ring
automorphism of $\cS$ with $U_i\mapsto U_i^{\,t}$. On $\cS\otimes\Q\cong\prod_O\Q(\zeta_{m_O})$ it acts as the Galois automorphism $\sigma_t$ on each factor.
\end{proposition}

\begin{proof}
By Lemma~\ref{lem:gepner-galois} and Theorem~\ref{thm:descent}, $\Phi_t$ maps $e_\ba$ to $\pm e_{t^{-1}\ba}$. Let $\mathbf b=t^{-1}\ba$. The operator $\Phi_tU_i\Phi_t^{-1}$ acts on $e_{\mathbf b}$ by
the eigenvalue $\zeta_{h_i}^{a_i}$ of $U_i$ on $e_\ba$, with the signs canceling. The operator $U_i^{\,t}$ acts on $e_{\mathbf b}$ by $\zeta_{h_i}^{tb_i}=\zeta_{h_i}^{a_i}$. Since both are diagonal, they agree. The ring $\cS$ is generated by $U_i$, so conjugation by $\Phi_t$ is the automorphism $U_i\mapsto U_i^{\,t}$, and on (the factor of) an orbit it maps $\sigma_s(\zeta_{h_i}^{a_{O,i}})$ to $\sigma_s(\zeta_{h_i}^{ta_{O,i}})$.

\end{proof}
\begin{any}
To recap, the lattice $V_\Z$ is free of rank one over $\cS$, which is an order in a product of cyclotomic fields, and the Galois symmetry of the $S$-matrix acts on $V_\Z$ by integral automorphisms which are semilinear over $\cS$.
\footnote{For the mirror block of the quintic this is the formula $\Phi_3(x)=u\,\sigma_3(x)$ of Proposition~\ref{prop:quintic-phi}, with
the unit $u$ recording the image of the generator.}
\end{any}

\subsubsection{Examples}
We now work out the descent operators in our running examples, and in the factor of level $3$ of the quintic. We should be aware of the fact that $\Phi_t$ need not permute the wedge basis, although it always preserves the lattice $V_\Z$.
\paragraph{Model \texorpdfstring{$(1,1,1)$}{(1,1,1)}}\label{sec:ex-111-phi}
We use $b_s=3^{-3/2}(-\omega^se_{(1,1,1)}+\omega^{2s}e_{(2,2,2)})$ from Subsection~\ref{sec:ex-111} {and the table~\eqref{eq:k1-galois} of Galois images in Subsection~\ref{sec:ex-k1}}. Writing
{$(0,2M+1)$ for $M=0,1,2$, the element $t=5$ sends $M$ to $-M-1$ with sign $-1$, $t=7$ fixes $M$ with sign $-1$, and $t=11$ sends $M$ to $-M-1$ with sign $+1$.} On a tensor product, $s=\sum M_i\mapsto\sum(-M_i-1)=-s-3\equiv-s$, and the sign is the cube of the factor sign.
Hence
\begin{equation}
\Phi_5b_s=-b_{-s},\ \ \Phi_7b_s=-b_s,\ \ \Phi_{11}b_s=b_{-s}.
\end{equation}
In the $\Z$-basis $(b_0,b_1)$, using $b_2=-b_0-b_1$,
\begin{equation}
\Phi_{11}=\begin{pmatrix}1&-1\\0&-1\end{pmatrix},\ \ \Phi_5=-\Phi_{11},\ \ \Phi_7=-I .
\end{equation}
These are integral, satisfy $\Phi_{11}^2=I$, $\Phi_5\Phi_7=\Phi_{35}=\Phi_{11}$, and form a representation of $(\Z/12\Z)^\times\cong(\Z/2\Z)^2$. {On lines, $\Phi_{11}(b_s)=b_{-s}$ means} $\Phi_{11}e_{(1,1,1)}=-e_{(2,2,2)}$ and $\Phi_{11}e_{(2,2,2)}=-e_{(1,1,1)}$ (compare coefficients of $\omega^{\pm s}$). So $t=11\equiv2\pmod
3$ exchanges the two lines, as Theorem~\ref{thm:descent} predicts ($t^{-1}\ba=2\ba$), and $t=7\equiv1 \bmod{3}$ preserves them.

\paragraph{\texorpdfstring{$k=2$}{k=2} and the model \texorpdfstring{$(2,2,0)$}{(2,2,0)}}\label{sec:ex-220-phi}
For $k=2$ the entries $c_ai^{aM}$ of the block of wedges with ground states lie in $\Q(i)$ (Example~\ref{ex:k2-lattice}), so only the image of $t$ in
$(\Z/4\Z)^\times$ matters for this block. The case of $t\equiv1\pmod4$ is trivial. For $t\equiv3\pmod4$, $\sigma_t$ is complex conjugation on
$\Q(i)$. For odd $\mu$
\begin{equation}
\overline{\St_{(0,\mu),\rho(a)}}=\tfrac12\sin\tfrac{\pi a}4\,e^{-\pi i\mu a/4}=\St_{(0,-\mu),\rho(a)},
\end{equation}
which gives
\begin{equation}
\sigma_t\big(\St_{(0,2M+1),\rho(a)}\big)=\St_{(0,-2M-1),\rho(a)}=-\St_{(0,2M+1),\rho(4-a)} .
\end{equation}
The first equality says $\vs_t(0,2M+1)=(0,2(-M-1)+1)$ with sign $+1$ (the wedge $M$ goes to the wedge $-M-1$). The second says
$\vs_t\rho(a)=\rho(4-a)=\rho(ta\bmod4)$ with sign $-1$, as in Lemma~\ref{lem:Rstable}.
Consequently,
\begin{equation}
\Phi_t(w_M)=w_{-M-1},\ \ \Phi_t(e_a)=-e_{4-a}\ \ (t\equiv3\bmod4).
\end{equation}
In the $\Z$-basis $(w_0,w_1,w_2)$, by using $w_3=-w_0-w_1-w_2$, we have $\Phi_tw_0=w_3=-w_0-w_1-w_2$, $\Phi_tw_1=w_2$,
$\Phi_tw_2=w_1$, i.e.,
\begin{equation}
\Phi_t=\begin{pmatrix}-1&0&0\\-1&0&1\\-1&1&0\end{pmatrix}.
\end{equation}
It is integral, and $\Phi_t^2=I$. $\Phi_t^2w_0=\Phi_t(-w_0-w_1-w_2)=(w_0+w_1+w_2)-w_2-w_1=w_0$.

For the factor $k=0$, $\St_{(0,2M+1),(0,1)}=i(-1)^M$ and $\sigma_t(i)=-i=i(-1)^{1}$. So $\vs_t(M)=-M-1$ (mod $2$) with sign $+1$, and on the
ground state, $\Phi_te_1=-e_1$.

{For $(2,2,0)$ the permutation $\vs_t$ maps} $(M_1,M_2,M_3)$ to $(-M_1-1,-M_2-1,-M_3-1)$ with sign $+1$, hence $s=M_1+M_2+2M_3\mapsto-s-4\equiv-s$, and
\begin{equation}
\Phi_tb_s=b_{-s}\quad(t\equiv3\bmod4),\ \ \Phi_t=1\quad(t\equiv1\bmod4).
\end{equation}
{In the basis $(b_0,b_1)$ this gives $\Phi_t=\mathrm{diag}(1,-1)$, since $b_{-1}=b_3=-b_1$.} On lines, comparing the coefficients of $i^{\pm s}$ in
$\Phi_tb_s=\frac18(-i^{-s}e_{(1,1,1)}+i^{s}e_{(3,3,1)})$ with $\frac18(-i^s\Phi_te_{(1,1,1)}+i^{-s}\Phi_te_{(3,3,1)})$ gives
\begin{equation}
\Phi_te_{(1,1,1)}=-e_{(3,3,1)},\ \ \Phi_te_{(3,3,1)}=-e_{(1,1,1)},
\end{equation}
which is also the product of the factor rules: $(-e_3)\otimes(-e_3)\otimes(-e_1)$. So complex conjugation exchanges the two lines.\footnote{As we will see, the
stabilizer field of each line is $\Q(i)$, and the $\ell$-adic representation on this block is induced from a character of $G_{\Q(i)}$
(Proposition~\ref{prop:shapiro}). Its Frobenius traces vanish at $p\equiv3\pmod4$, which is visible in the second row of Table~\ref{tab:forms}.}

\paragraph{\texorpdfstring{$k=3$}{k=3}}\label{sec:ex-k3-galois}

{Here $h=5$, $N=4h=20$ and $(\Z/20\Z)^\times=\{1,3,7,9,11,13,17,19\}$.} For a wedge label $(0,\mu)$ Lemma~\ref{lem:galois-St} gives $n\equiv t\pmod{10}$
with $-5<n<5$, $\vs_t(0,\mu)=(|n|-1,t\mu)$, $\eps_t=\sgn(n)\,i^{t-1}$. This is summarized in the following table.
\begin{equation}
\begin{array}{|c|c|c|c|l|}
\hline
t & n & \vs_t(0,\mu) & \eps_t & \text{ground states }\rho(a)\mapsto\\\hline
1 & 1 & (0,\mu) & + & \rho(a)\\
3 & 3 & (2,3\mu) & - & -\rho(3),\ \iota\rho(1),\ \iota\rho(4),\ -\rho(2)\\
7 & -3 & (2,7\mu) & + & \iota\rho(2),\ -\rho(4),\ -\rho(1),\ \iota\rho(3)\\
9 & -1 & (0,9\mu) & - & -\iota\rho(4),\ -\iota\rho(3),\ -\iota\rho(2),\ -\iota\rho(1)\\
11 & 1 & (0,\mu) & - & -\rho(a)\\
13 & 3 & (2,3\mu) & + & \rho(3),\ -\iota\rho(1),\ -\iota\rho(4),\ \rho(2)\\
17 & -3 & (2,7\mu) & - & -\iota\rho(2),\ \rho(4),\ \rho(1),\ -\iota\rho(3)\\
19 & -1 & (0,9\mu) & + & \iota\rho(4),\ \iota\rho(3),\ \iota\rho(2),\ \iota\rho(1) \\ \hline
\end{array}
\end{equation}
Here $\mu$ is read modulo $10$, and $\iota(l,\mu)=(3-l,\mu+5)$. {We make two comments on this table:}

(a) For $t\equiv\pm3\pmod{10}$ the image of a wedge brane is an $L=2$ brane. By Proposition~\ref{prop:LGlattice}(i) it is still in $V^{(3)}_\Z$:
$v_{(2,\nu)}=w_{M-1}+w_M+w_{M+1}$ for $\nu=2M+1$. So $\Phi_3$ is integral although it does not permute the wedge basis.

(b) On ground states $t$ acts through $t\bmod5$, as Lemma~\ref{lem:Rstable} predicts. For example $t=3$ sends $(1,2,3,4)$ to $(3,1,4,2)$.

For the quintic the same holds in each factor. So every orbit in $\cR(3^5)$ has four elements, and the operators $\Phi_t$ give an action of $(\Z/20\Z)^\times$ on the lattice of rank $204$.

\subsubsection{Galois descent and pairing}

\begin{proposition}\label{prop:phi-pairing}
Let $t\in(\Z/N\Z)^\times$ {and let $\Phi_t$ be the descent operator of Corollary~\ref{cor:phi-gepner}}. If $t\equiv1\pmod m$ then $\chi_G(\Phi_tv,\Phi_tw)=\chi_G(v,w)$. If $t\equiv-1\pmod m$ then $\chi_G(\Phi_tv,\Phi_tw)=(-1)^d\chi_G(v,w)$.
\end{proposition}

\begin{proof}
By Lemma~\ref{lem:Rstable} and Theorem~\ref{thm:descent}, $\Phi_te_\ba=\pm e_{t^{-1}\ba}$. If $t\equiv1$, each $e_\ba$ is mapped to $\pm e_\ba$ and the signs square to $1$
in $\chi_G$. If $t\equiv-1$, $(\Phi_tv)_{-\ba}=\pm v_\ba$, so
\begin{equation}
\chi_G(\Phi_tv,\Phi_tw)=m\,i^r\sum_\ba v_\ba\overline{w_\ba}\Big/\prod_ic^{(i)}_{h_i-a_i}.
\end{equation}
Now $c_{h-a}=\frac2h\sin\frac{\pi a}h\,e^{\pi i}e^{-\pi ia/h}=-\overline{c_a}$, and $\prod_ic^{(i)}_{a_i}/\overline{c^{(i)}_{a_i}}=\prod_ie^{2\pi ia_i/h_i}=1$ for $\ba\in\cR(\bk)$. So the
denominator is $(-1)^r\prod_ic^{(i)}_{a_i}$, and $(-1)^r=(-1)^d$.
\end{proof}

\begin{remark}
For $t\equiv-1\pmod N$, $\Phi_t$ is the descent operator of complex conjugation, and Proposition~\ref{prop:phi-pairing} is the Betti statement
that complex conjugation on $X(\C)$, a real $2d$-manifold, multiplies the intersection form by $(-1)^d$. For $t\not\equiv\pm1\pmod m$ the
statement fails. For the quintic and $t=3$, for instance, there are wedge branes $A,B$ with $\chi_G(b_A,b_B)=0\ne\chi_G(\Phi_3b_A,\Phi_3b_B)$. The reason for this failure is worth understanding. Recall that the denominators $c_\ba$ in $\chi_G$ come from the reference brane $(0,1)^{\otimes r}$. The automorphism $\sigma_t$ moves this brane to $\vs_t((0,1))^{\otimes r}$, which is not a wedge brane if $t\not\equiv\pm1$. For example, $\vs_3(0,1)=(2,3)$ when $h=5$ and $t=3$ (see Subsection~\ref{sec:ex-k3-galois}). So Galois covariance relates the pairing with reference brane $W$ to the one with reference brane $\vs_tW$, and these two pairings are different.
\end{remark}

\begin{any}[Open question]
We do not know whether some rescaling of $\chi_G$ on each line is a polarization for the representation $\rho^{\mathcal G}_\ell$ of Theorem~\ref{thm:etale}.
\end{any}

\setcounter{secnumdepth}{3}

\section{Fermat varieties, Weil's theorem and Frobenius}\label{sec:fermat}
In Section~\ref{sec:cardy} we constructed a lattice $V_\Z$ whose complexification splits into lines $\C e_\ba$, which the descent operators $\Phi_t$ permute as $\ba\mapsto t^{-1}\ba$ up to sign. On the geometric side, the primitive middle cohomology of the Fermat variety splits in exactly the same way into eigenlines of $\mu_m^r$. By Weil \cite{Weil49}, geometric Frobenius at $p\nmid m$ maps the line of $\ba$ to the line of $p\ba$, and on a line that it fixes it acts by a Jacobi sum. In this section we recall this, identify the eigenlines with the Ramond ground states, and compare the permutation of the lines by Frobenius with that of $\Phi_p^{-1}$. We should also be clear about what the conformal field theory does not give us. The Jacobi sums cannot be obtained from the Cardy construction, and we have to add them by hand as arithmetic input.

\begin{any}
  Let $F:\sum_{i=1}^ry_i^m=0$ in $\PP^{r-1}$, $d=r-2$, and for {a power $q$ of a prime $p\nmid m$ and} $\mathbf c\in(\F_q^\times)^r$ let $F_{\mathbf c}:\sum c_iy_i^m=0$. Let
$\mathfrak A=\{\ba\in\{1,\dots,m-1\}^r:\sum a_i\equiv0\pmod m\}$. This can be identified with a set of characters of $\mu_m^r$ via $\ba(\zeta)=\prod_i\zeta_i^{a_i}$. More generally a tuple $\mathbf A$ of integers modulo $m$ defines the character $\zeta\mapsto\prod_i\zeta_i^{A_i}$ of $\mu_m^r$, and every character arises from exactly one such tuple. We call these tuples \emph{Fermat characters}, to distinguish them from the boundary labels $A$ of Definition~\ref{def:gepner-lattice}.
\end{any}

\begin{notation}[Residues and Teichm\"uller representatives]\label{not:residue}
Fix an algebraic closure $\Qb$ and a prime $\mathfrak P$ of $\Qb$ above $p\nmid m$, and identify $\overline\F_p$ with the residue field of $\mathfrak P$. Reduction modulo
$\mathfrak P$ is an isomorphism from the group of roots of unity of order prime to $p$ in $\Qb$ onto $\overline\F_p^\times$. For $x\in\overline\F_p^\times$ we let $\widetilde x\in\Qb$ be the root of unity of order prime to $p$ that reduces to $x$ modulo $\mathfrak P$ (the Teichm\"uller representative of $x$). For $q=p^f$,
$c\in\Q$ with $(q-1)c\in\Z$, and $x\in\F_q^\times$ let $\chi_{q,c}(x)=\widetilde{x^{(q-1)c}}$. For $c=b/m$ this is the $b$-th power of the $m$-th power residue
character at the prime $\mathfrak P\cap\Q(\zeta_m)$. For $\ba\in\mathfrak A$ with $(q-1)a_i/m\in\Z$ for all $i$ let $j_q(\ba)=q^{-1}\prod_ig(\chi_{q,a_i/m})$.
\end{notation}

\begin{any}
 Note that $j_q(\ba)\in \Q(\zeta_m)$  does not depend on the choice of $\zeta_p$ in $\mathbf e_q$. Replacing $\mathbf e_q(x)$ by $\mathbf e_q(cx)$ multiplies
$\prod_ig(\chi_{q,a_i/m})$ by $\prod_i\chi_{q,a_i/m}(c)^{-1}=\chi_{q,\sum_ia_i/m}(c)^{-1}=1$ (Lemma~\ref{lem:gauss}).
\end{any}

\begin{theorem}[Weil {{\cite{Weil49}}}]\label{thm:weil}
$\#F_{\mathbf c}(\F_q)=\#\PP^d(\F_q)+\sum_{\ba}\prod_i\chi_{q,a_i/m}(c_i)^{-1}\,j_q(\ba)$, the sum over $\ba\in\mathfrak A$ with $(q-1)\ba/m\in\Z^r$.
\end{theorem}

\begin{proof}
This is a classical result of \cite{Weil49}. See also \cite[Chap.~8, \S7 and Chap.~11, \S3]{IrelandRosen90}.
\end{proof}

\begin{example}[Fermat cubic over $\F_7$]
Let us apply Weil's formula in a simple case. Consider $x^3+y^3+z^3=0$ over $\F_7$. The cubes are $0$ (from $0$), $1$ (from $1,2,4$) and $6$ (from $3,5,6$). The solutions of $u+v+w=0$ in
$\{0,1,6\}^3$ are $(0,0,0)$ and the $6$ permutations of $(0,1,6)$, so $N_{\mathrm{aff}}=1+6\cdot1\cdot3\cdot3=55$ {(the number of affine solutions)} and the number of projective solutions is $\#F(\F_7)=54/6=9$. {Weil's formula gives the same number, $\#\PP^1(\F_7)+j_7(1,1,1)+j_7(2,2,2)=8+(-1-3\omega)+(-1-3\omega^2)=8+(-2+3)=9$.}
\end{example}

\subsection{Weighted models}\label{sec:weighted}

\begin{any}
So far all exponents were equal. When the levels of the Gepner model are unequal, the variety of the Gepner model is a hypersurface in weighted projective space. Fortunately, this case reduces to the Fermat case. The weighted hypersurface is the quotient of a Fermat hypersurface by a finite group of phase rotations, and its primitive cohomology is the invariant part of that of the Fermat hypersurface.
\end{any}

\begin{any}
    With $m$ and $w_i$ as in \ref{any:gepner}, let
\begin{equation}
X:\ \sum_{i=1}^rx_i^{h_i}=0\ \subset\ \PP(w_1,\dots,w_r),\ \ \pi:F\to X,\quad x_i=y_i^{w_i},
\end{equation}
where $F:\sum y_i^m=0\subset\PP^{r-1}$. The map $\pi$ is the quotient by $G_w=\prod_i\mu_{w_i}\subset\mu_m^r$ (acting coordinatewise), modulo the diagonal.
\end{any}

\begin{proposition}\label{prop:weighted-lines}
\begin{enumerate}[label=\textup{(\roman*)}]
\item $H^d_{\mathrm{prim}}(X,\Q)=H^d_{\mathrm{prim}}(F,\Q)^{G_w}$.
\item For $\ba\in\mathfrak A$, the eigenline $V_\ba$ of the character $\ba$ of $\mu_m^r$ is $G_w$-invariant if and only if $\ba=w\bb:=(w_ib_i)_i$ for some $\bb\in\cR(\bk)$.
\end{enumerate}
Hence the lines in $H^d_{\mathrm{prim}}(X)$ are labelled by the Gepner labels $\bb\in\cR(\bk)$, and the line of $\bb$ has Jacobi sum $j_q(w\bb)$.
\end{proposition}

\begin{proof}
\begin{enumerate}[label=\textup{(\roman*)}]
\item Let $\pi\colon F\to X=F/G_w$ be the quotient map. Since $\pi_*\pi^*=|G_w|$ and $\pi^*\pi_*=\sum_{g\in G_w}g^*$, the map $\pi^*$ is an isomorphism of $H^*(X,\Q)$ onto $H^*(F,\Q)^{G_w}$.\footnote{The same argument applies to $\ell$-adic cohomology.} Since $X$ has only quotient singularities, it is a rational homology manifold, so Poincar\'e duality and the Lefschetz trace formula hold for $X$.\footnote{Over finite fields, we should replace the Lefschetz trace formula by the Grothendieck--Lefschetz trace formula.}
\item The group $G_w$ is the product of the subgroups $\mu_{w_i}$ of the $i$-th factor of $\mu_m^r$. The line $V_\ba$ is $G_w$-invariant if and only if $\ba$ is trivial on every $\mu_{w_i}$, that is, if and only if $w_i\mid a_i$ for all $i$. Let $a_i=w_ib_i$. Since $m=w_ih_i$, the condition $1\le a_i\le m-1$ becomes $1\le b_i\le h_i-1$, and $\sum_ia_i\equiv0\pmod m$ becomes $\sum_ib_i/h_i\in\Z$. These are exactly the conditions defining $\cR(\bk)$.
\end{enumerate}
\end{proof}

\begin{example}
\begin{enumerate}
    \item Let $\bk=(4,4,4,0)$, so that $(h_1,\dots,h_4)=(6,6,6,2)$, $m=6$ and $w=(1,1,1,3)$. Every $\bb\in\cR(\bk)$ has $b_4=1$, so $w\bb=(b_1,b_2,b_3,3)$. Thus the lines of the K3 surface in Subsection~\ref{sec:k3} are the Fermat characters with last entry $3$.
\item Let $\bk=(2,2,0)$, so that $(h_1,h_2,h_3)=(4,4,2)$, $m=4$ and $w=(1,1,2)$. Then $\cR(\bk)=\{(1,1,1),(3,3,1)\}$, and the corresponding Fermat characters are $(1,1,2)$ and $(3,3,2)$.
\end{enumerate}
\end{example}

\begin{corollary}\label{cor:weighted-count}
For $q\equiv1\pmod m$,
\begin{equation}
\#X(\F_q)=\#\PP^d(\F_q)+\sum_{\bb\in\cR(\bk)}j_q(w\bb).
\end{equation}
\end{corollary}

\begin{proof}
By Proposition~\ref{prop:weighted-lines}(i), $X$ satisfies the Grothendieck--Lefschetz trace formula. Its cohomology outside degree $d$, together with the non-primitive part in degree $d$, is that of $\PP^d$, and contributes $\#\PP^d(\F_q)$. By Proposition~\ref{prop:weighted-lines}(ii) and Theorem~\ref{thm:lines}, Frobenius acts on $H^d_{\mathrm{prim}}(X)$ with eigenvalues $(-1)^dj_q(w\bb)$, $\bb\in\cR(\bk)$. In the trace formula these enter with the sign $(-1)^d$.
\end{proof}

\begin{lemma}\label{lem:affine-count}
Suppose that every nonzero solution of $\sum_ix_i^{h_i}=0$ has a nonzero coordinate of weight $1$. Then $\#X(\F_q)=(N_{\mathrm{aff}}-1)/(q-1)$, where $N_{\mathrm{aff}}$ is the number of solutions in $\F_q^r$.
\end{lemma}

\begin{proof}
Let $\lambda\in\mathbb G_m$ act by $x_i\mapsto\lambda^{w_i}x_i$. It acts freely on the nonzero solutions, and $X$ is the quotient. So an $\F_q$-point of $X$ is a $\mathbb G_m$-torsor over $\F_q$. By Hilbert's Theorem~90 it has an $\F_q$-point, and its $\F_q$-points form one free $\F_q^\times$-orbit, which has $q-1$ elements.
\end{proof}

\begin{example}
Let $\bk=(2,2,0)$, so that $X\colon x_1^4+x_2^4+x_3^2=0$ in $\PP(1,1,2)$ is a curve of genus $1$, and $d=1$. Lemma~\ref{lem:affine-count} holds, since $x_1=x_2=0$ forces $x_3=0$. Take $q=5$. In $\F_5$ the fourth powers are $0$ and $1$, the latter attained four times, and $-2=3$ is not a square. Counting by the values of $(x_1^4,x_2^4)$:
\begin{equation}
\begin{array}{c|c|c|c|c}
(x_1^4,x_2^4)&(0,0)&(1,0)&(0,1)&(1,1)\\\hline
\#\text{solutions}&1&4\cdot2&4\cdot2&0
\end{array}
\end{equation}
so $N_{\mathrm{aff}}=17$ and $\#X(\F_5)=16/4=4$. On the other hand, $j_5(1,1,2)=-1-2i$ and $j_5(3,3,2)=-1+2i$, and Corollary~\ref{cor:weighted-count} gives $\#X(\F_5)=6+(-1-2i)+(-1+2i)=4$.
\end{example}

\subsection{Frobenius on eigenlines}\label{sec:eigen-sub}

\begin{any}
We will not need much from $\ell$-adic cohomology, and the reader who is less familiar with it can take the following three statements as gospel. The first is the Grothendieck--Lefschetz trace formula {\cite{Deligne77,Milne80}}. The second is the decomposition
$H^d_{\mathrm{prim}}(F)\otimes\Qlb=\bigoplus_{\ba\in\mathfrak A}V_\ba$ into one-dimensional eigenspaces of $\mu_m^r$ (pull-back action), with $V_\ba$ of Hodge type
$(d-\qd,\qd)$, $\qd=|\ba|-1$ \cite{Weil49,DMOS82,ShiodaKatsura79}. The third is that $H^k(F)$ for $k\ne d$ is spanned by powers of the hyperplane class $H$ (and vanishes
for odd $k\ne d$). For even $d$, moreover, $H^d(F)=H^d_{\mathrm{prim}}(F)\oplus\Qlb H^{d/2}$.
\end{any}

\begin{any}[Frobenius conventions]
   Let $F_q$ denote the coordinatewise $q$-power endomorphism of $F_{\overline\F_p}$ (the relative Frobenius over $\F_q$). Its
pull-back $F_q^*$ on $H^*_\et(F_{\overline\F_p},\Qlb)$ equals the action of the \emph{geometric} Frobenius element $\Frob_q^{\mathrm{geom}}\in\Gal(\overline\F_p/\F_q)$, the inverse
of $x\mapsto x^q$.
\end{any}

\begin{theorem}\label{thm:lines}
If $q\ba=\ba$ then $F_q$ preserves $V_\ba$ and acts on it by $(-1)^dj_q(\ba)$.
\end{theorem}

\begin{proof}
{For $g\in\mu_m^r$ we have $F_q\circ g=g^q\circ F_q$, so $F_q^*$ maps $V_\ba$ to $V_{q\ba}$. The eigenvalue computation goes back to Weil \cite{Weil49,Weil52}, see also \cite[I, \S7]{DMOS82}. If $u_i^m=c_i$, the map $\mathbf y'\mapsto(u_iy'_i)$ identifies $F_{\mathbf c}(\F_q)$ with the set of fixed points of $\gamma^{-1}F_q$ on $F$, where $\gamma_i=u_i^{q-1}\in\mu_m$ and $\mathbf b(\gamma)=\prod_i\chi_{q,b_i/m}(c_i)$. By the Lefschetz trace formula, $\#F_{\mathbf c}(\F_q)-\#\PP^d(\F_q)$ is $(-1)^d$ times the sum, over the lines $V_{\mathbf b}$ with $q\mathbf b=\mathbf b$, of $\mathbf b(\gamma)^{-1}$ times the eigenvalue of $F_q$ on $V_{\mathbf b}$. Theorem~\ref{thm:weil} for all $\mathbf c$ and the linear independence of the characters $\mathbf c\mapsto\prod_i\chi_{q,b_i/m}(c_i)^{-1}$ of $(\F_q^\times)^r$ give the eigenvalue $(-1)^dj_q(\mathbf b)$.}
\end{proof}

\begin{example}[$(1,1,1)$ at $p=7$ and $p=5$]\label{ex:111-p7-p5}
Let $F\colon y_1^3+y_2^3+y_3^3=0$ in $\PP^2$ be the Fermat cubic. Then $m=3$, $r=3$ and $d=1$, and $F$ is a curve of genus $1$. The group $\mu_3^3$ acts by $y_i\mapsto\zeta_iy_i$, and
\begin{equation}
\mathfrak A=\{(1,1,1),(2,2,2)\},\ \ H^1(F)=V_{(1,1,1)}\oplus V_{(2,2,2)},
\end{equation}
where $\mu_3^3$ acts on $V_{(1,1,1)}$ by $\zeta\mapsto\zeta_1\zeta_2\zeta_3$ and on $V_{(2,2,2)}$ by $\zeta\mapsto(\zeta_1\zeta_2\zeta_3)^2$. Write $\omega=e^{2\pi i/3}$.
\begin{enumerate}[label=\textup{(\alph*)}]
\item \emph{$p=7$.} Since $7\equiv1\pmod3$, both lines are fixed by $F_7$. Let $\chi$ be as in Example~\ref{ex:p7}, so $\chi(3)=\omega$. {This is the cubic residue character modulo $(1+3\omega)=(-2-3\omega^2)$.} Then $F_7$ acts on the two lines by
\begin{equation}
-j_7(1,1,1)=1+3\omega,\ \ -j_7(2,2,2)=1+3\omega^2.
\end{equation}
The residue character modulo $(-2-3\omega)$, which we use in Section~\ref{sec:forms}, swaps the two values. In both cases $a_7=-1$ and $\#F(\F_7)=7+1-a_7=9$.

This agrees with a direct count. The cubes in $\F_7$ are $0,\pm1$. So a point of $F(\F_7)$ has exactly one coordinate equal to $0$, and the other two have ratio a cube root of $-1$. There are $3$ choices of the zero coordinate and $3$ cube roots of $-1$ in $\F_7$, which gives $9$ points.
\item \emph{$p=5$.} Since $5\equiv2\pmod3$, we have $5\ba=2\ba$, so $F_5$ exchanges the two lines. Hence its trace is $0$ and $\#F(\F_5)=6$.

By direct computation, $y\mapsto y^3$ is a bijection of $\F_5$, so $F(\F_5)$ is in bijection with the line $u_1+u_2+u_3=0$ in $\PP^2(\F_5)$, which has $6$ points.
\item \emph{$q=25$.} Both lines are fixed by $F_{25}=F_5^2$. Let $\chi$ be a cubic character of $\F_{25}^\times$. Since $3\nmid4$, $\chi$ is trivial on $\F_5^\times$, so by Lemma~\ref{lem:relative}, $g(\chi)=5\chi(y_0)$ with $y_0^4=-1$. The order of $\chi(y_0)$ divides $\gcd(3,8)=1$, so $g(\chi)=5$ and $j_{25}(1,1,1)=5^3/25=5$. Thus $F_{25}$ acts by $-5$ on each line. Hence $\det F_5=5$, and the Euler factor at $5$ is $\det(1-F_5T)=1+5T^2$.
\end{enumerate}
\end{example}
\subsection{Galois action on lines}

\begin{any}
We now return to Gepner models. From now on $\bk$ is a Gepner model, $w_i=m/h_i$, and $X=F/G_w$ is the weighted hypersurface of Subsection~\ref{sec:weighted}. Here $X$ denotes the
\emph{coarse} quotient, which may be singular (Subsection~\ref{sec:fixed}), and $H^d_{\mathrm{prim}}(X)$ means $H^d_{\mathrm{prim}}(F)^{G_w}$. By
Proposition~\ref{prop:weighted-lines} $H^d_\et(X_{\Qb},\Qlb)_{\mathrm{prim}}=\bigoplus_{\ba\in\cR(\bk)}V_{w\ba}$. In case $X$ is singular, we may resolve the singularities via a crepant resolution $\widetilde X$ {(a resolution that does not change the canonical class)}. Note that $\widetilde X$ can have additional
 cohomology, not indexed by $\cR(\bk)$.
\end{any}

\begin{lemma}\label{lem:galois-lines}
For $g\in G_\Q$ and $\ba\in\mathfrak A$, $g(V_\ba)=V_{\chi_{\mathrm{cyc}}(g)^{-1}\ba}$, where $\chi_{\mathrm{cyc}}:G_\Q\to(\Z/m\Z)^\times$ is the mod-$m$ cyclotomic character and
$G_\Q$ acts on $H^d_\et(F_{\Qb},\Qlb)$ by transport of structure. In particular $\Frob_p^{\mathrm{geom}}(V_\ba)=V_{p\ba}$, in agreement with the proof of
Theorem~\ref{thm:lines}.
\end{lemma}

\begin{proof}
The automorphisms $\gamma\in\mu_m^r(\Qb)$ of $F_{\Qb}$ satisfy $g\circ \gamma^*\circ g^{-1}=(g(\gamma))^*$, where $g(\gamma)=\gamma^{\chi_{\mathrm{cyc}}(g)}$ is the Galois conjugate automorphism. For
$v\in V_\ba$ this gives $\gamma^*(gv)=g\big((g^{-1}(\gamma))^*v\big)=g\big(\ba(\gamma^{\chi_{\mathrm{cyc}}(g)^{-1}})\,v\big)=\ba(\gamma)^{\chi_{\mathrm{cyc}}(g)^{-1}}\,gv$, i.e.\ $gv\in V_{\chi_{\mathrm{cyc}}(g)^{-1}\ba}$.
\end{proof}

\begin{any}
We can now compare the two permutations of lines. For $g\in G_\Q$ let $\Phi_g:=\Phi_{\chi_{N}(g)}$, where $\chi_N:G_\Q\to(\Z/N\Z)^\times$ is the mod-$N$ cyclotomic character and $\Phi_t$ the descent operator of
Theorem~\ref{thm:descent} for the Gepner model. By Lemmas~\ref{lem:gepner-galois} and~\ref{lem:Rstable}, $\Phi_g$ maps the line $\Qlb e_\ba$ to the line
$\Qlb e_{t^{-1}\ba}$ with $t=\chi_{\mathrm{cyc}}(g)$, as $g$ moves $V_{w\ba}$ by Lemma~\ref{lem:galois-lines}. The map $g\mapsto\Phi_g$ is a homomorphism by
Theorem~\ref{thm:descent}(3). It factors through $\Gal(\Q(\zeta_N)/\Q)$ with $4\mid N$, so it is ramified at $2$ even when $m$ is odd. This ramification disappears in the representations that we construct below, which are unramified at $2$ when $2\nmid m$.\footnote{For Euler factors at primes $p\mid N$ with
$p\nmid m$, we compute them from the permutation $\ba\mapsto p\ba$ of labels, not from the descent.}
\end{any}

\subsection{Representations with prescribed line permutations}\label{sec:shapiro-sub}

\begin{any}
  The descent operators tell us how the lines must be permuted, but not how Galois acts on each line. In this subsection we classify all representations that permute the lines in the prescribed way. Let $T\subset\GL(V_\Q\otimes\Qlb)$ be the algebraic subgroup of operators that are diagonal in the basis $(e_\ba)_{\ba\in\cR(\bk)}$. Thus
$T(\Qlb)$ consists of the operators $\mathrm{diag}(c_\ba)$ with all $c_\ba\in\Qlb^\times$, and is the subgroup preserving every line $\Qlb e_\ba$, and
$T\cong\mathbb G_m^{\cR(\bk)}$ is a torus.
 {For each $(\Z/m\Z)^\times$-orbit $O\subset\cR(\bk)$ fix a base point $\ba_O\in O$.} Let $H_O\subset(\Z/m\Z)^\times$ be its stabilizer and $K_O\subset\Q(\zeta_m)$ the fixed field of $H_O$. Thus $g\in G_\Q$ fixes the line of $\ba_O$ if and
only if $g\in G_{K_O}$.
\end{any}

\begin{proposition}\label{prop:shapiro}
\begin{enumerate}[label=\textup{(\roman*)}]
\item Let $\rho:G_\Q\to\GL(V_\Q\otimes\Qlb)$ be a continuous representation with $\rho(g)\Phi_g^{-1}\in T(\Qlb)$ for all $g$. Then for each orbit $O$ the group
$G_{K_O}$ preserves the line $\Qlb e_{\ba_O}$ and acts on it by a continuous character $\psi_O(\rho):G_{K_O}\to\Qlb^\times$.
\item The map $\rho\mapsto(\psi_O(\rho))_O$ induces a bijection between such representations modulo conjugation by $T(\Qlb)$ and tuples $(\psi_O)_O$ of
continuous characters $\psi_O:G_{K_O}\to\Qlb^\times$.
\item The representation with invariants $(\psi_O)_O$ is isomorphic to $\bigoplus_O\Ind_{G_{K_O}}^{G_\Q}\psi_O$.
\end{enumerate}
\end{proposition}

\begin{proof}
The spaces $V_O$ spanned by the lines of an orbit $O$ are stable under every $\Phi_g$ and every $\rho(g)$ as in the statement, so it suffices to prove the statements for one orbit. Let us denote $G=G_\Q$, $H=G_{K_O}$ and $L=\Qlb e_{\ba_O}$. The element $g\in G$ moves the line of $\ba$ to the line of $\chi_{\mathrm{cyc}}(g)^{-1}\ba$, and $H$ is the stabilizer of $L$.
\begin{enumerate}
\item[\textup{(i)}] For $g\in H$ the operator $\Phi_g$ preserves $L$, and so does $\rho(g)=c(g)\Phi_g$. The action on $L$ is a continuous character $\psi_O(\rho)$ because $\rho$ is continuous.
\item[\textup{(iii)}] The map $\Ind_H^GL\to V_O$, $[g]\otimes v\mapsto\rho(g)v$, is well defined and $G$-equivariant. It maps the summand of the coset $gH$ onto $\rho(g)L$, which is the line of $\chi_{\mathrm{cyc}}(g)^{-1}\ba_O$. Since distinct cosets give distinct lines, and all $|O|$ lines arise, the map is an isomorphism.
\item[\textup{(ii)}] Given a continuous character $\psi$ of $H$, choose coset representatives $g_1=1,\dots,g_n$ of $G/H$ and identify the summand $[g_j]\otimes\psi$ of $\Ind_H^G\psi$ with the line of $\chi_{\mathrm{cyc}}(g_j)^{-1}\ba_O$. The transported action $\rho$ moves the lines as $\Phi$ does, so $\rho(g)\Phi_g^{-1}$ preserves every line and lies in $T(\Qlb)$, and $\psi_O(\rho)=\psi$. Conversely, let $\rho$ and $\rho'$ satisfy the statements of (i) with $\psi_O(\rho)=\psi_O(\rho')$. Composing the isomorphism of (iii) for $\rho'$ with the inverse of the one for $\rho$ gives a $G$-isomorphism $\Lambda:V_O\to V_O$ with $\Lambda(\rho(g)v)=\rho'(g)v$ for $v\in L$. It is well defined because the two characters on $L$ agree, and it carries the line $\rho(g)L$ to $\rho'(g)L$, which is the same line. So $\Lambda\in T(\Qlb)$. Finally, conjugation by an element of $T(\Qlb)$ does not change the character on the line $L$.
\end{enumerate}
\end{proof}
\begin{remark}\label{rmk:cocycle}
Let $\rho(g)=c(g)\Phi_g$ with $c(g)\in T(\Qlb)$, and let $G_\Q$ act on $T(\Qlb)$ by conjugation by $\Phi_g$.
\begin{enumerate}[label=\textup{(\alph*)}]
\item Since $\Phi_{gh}=\Phi_g\Phi_h$, the relation $\rho(gh)=\rho(g)\rho(h)$ says that $c$ is a continuous $1$-cocycle of $G_\Q$ with values in $T(\Qlb)$.
\item Conjugating $\rho$ by an element of $T(\Qlb)$ changes $c$ by a coboundary.
\item With this action, $T(\Qlb)$ is the permutation module $\prod_O\Ind_{G_{K_O}}^{G_\Q}\Qlb^\times$. Proposition~\ref{prop:shapiro}(ii) is then essentially a form of Shapiro's lemma \cite[Prop.~1.6.4]{NSW08}.
\end{enumerate}
\end{remark}

\begin{remark}\label{rmk:role-phi}
In the basis $(e_\ba)$, the operator $\Phi_g$ of Proposition~\ref{prop:shapiro} is a signed permutation matrix that moves the lines as $g$ does. We call such a $\Phi$ a \emph{monomial lift} of the permutation action. Any other operator that moves the lines in the same way as $\Phi_g$ can be written as $c\,\Phi_g$ with a diagonal $c\in T(\Qlb)$. Once we fix $\Phi$, the representations that move the lines as $\Phi$ does can therefore be described by tuples of characters $(\psi_O)$. If we had started with another monomial lift of the same permutation, the bijection in Proposition~\ref{prop:shapiro}(ii) would change by a twist, but we would find the same set of isomorphism classes in Proposition~\ref{prop:shapiro}(iii).

\end{remark}
\subsection{Models over \texorpdfstring{$\mathbb Q$}{Q} and Kummer twists}\label{sec:arith-input}
\begin{any}
Before we can speak of Frobenius we have to address a basic problem. The conformal field theory only sees $X_\C$, but a complex variety has many models over $\Q$, which differ by Kummer twists and have different Frobenius eigenvalues.
\end{any}

\begin{any}
    The conformal field theory determines the complex variety $X_\C$ up to isomorphism through its Landau--Ginzburg and gauged linear sigma model descriptions (Subsection~\ref{sec:gepner} and \cite{GVW89,Witten93}). By \cite{JKS25} it also determines a rational Hodge structure of CM type on the Ramond ground states (compare Proposition~\ref{prop:JKS-compare}). It does not fix a model of $X$ over $\Q$. For example, $E:x^3+y^3+z^3=0$ and its twist $E':x^3+y^3+3z^3=0$  become isomorphic over $\Q(\sqrt[3]3)$, hence over $\C$,
but $\#E(\F_7)=9$ and $\#E'(\F_7)=3$. Their Frobenius traces at $7$ are $-1$ and $5$. In general the diagonal models $\sum_ic_ix_i^{h_i}=0$, $c_i\in\Q^\times$, are
isomorphic over $\Qb$ and their Galois representations differ by finite-order (Kummer) characters on each line. (cf. \cite[\S5]{Watkins18}).
\end{any}

\begin{any}
We therefore have to make a choice, and we make the simplest one. From now on we work with the diagonal model $X\colon\sum_ix_i^{h_i}=0$ over $\Q$, with all coefficients equal to $1$, and we regard this choice of model as part of our construction. A diagonal model $\sum_ic_ix_i^{h_i}=0$ with $c_i\in\Q^\times$ defines a class in $H^1(G_\Q,\prod_i\mu_{h_i})$, which we interpret in Subsection~\ref{sec:defect-sub} as a Galois background for the symmetry group of the Landau--Ginzburg model. The model with all $c_i=1$ corresponds to the trivial class.
\end{any}

\subsection{Jacobi sum Hecke characters (apr\`es Weil)}

\begin{fact}[Weil {\cite{Weil52}}; see also {\cite{Watkins18}}]\label{fact:weil-hecke}
Let $\ba\in\mathfrak A$ and $K=\Q(\zeta_m)$. For a prime $\fp\nmid m$ of $K$ let $\chi_\fp$ be the $m$-th power residue character modulo $\fp$ {(with $N\fp=\#\cO_K/\fp$ the absolute norm)}
($\chi_\fp(x)\equiv x^{(N\fp-1)/m}\bmod\fp$), and let
\begin{equation}
\mathcal J_\ba(\fp)=(-1)^d\,(N\fp)^{-1}\prod_{i=1}^rg\big(\chi_\fp^{a_i}\big)=(-1)^dj_{N\fp}(\ba),
\end{equation}
with Gauss sums constructed over the residue field of $\fp$. Then $\fp\mapsto\mathcal J_\ba(\fp)$ extends multiplicatively to an algebraic Hecke
character of $K$ with values in $K$ and conductor dividing $(m^2)$. Here an \emph{algebraic Hecke character} of $K$ of conductor dividing an ideal $\ff$ is a homomorphism $\psi$ from the group of fractional ideals prime to $\ff$ to $\Qb^\times$ such that $\psi((\alpha))=\prod_{\tau}\tau(\alpha)^{n_\tau}$ for all $\alpha\equiv1\bmod^\times\ff$, the product over the embeddings $\tau:K\to\Qb$. The integers $(n_\tau)$ form its \emph{infinity type} which is determined by Stickelberger's theorem {\cite{Stickelberger1890}}. Stickelberger's theorem states that $\mathcal J_\ba(\fp)$
generates the ideal
\begin{equation}
\prod_{s\in(\Z/m\Z)^\times}\sigma_s^{-1}(\fp)^{\,d-\qd(s\ba)},\ \  \qd(\ba)=|\ba|-1 .
\end{equation}
\end{fact}

\begin{remark}
The sign $(-1)^d$ comes from compatibility with the  Davenport--Hasse relation. If $\chi'=\chi\circ N_{\F_{q^s}/\F_q}$ then Theorem~\ref{thm:dh} gives
$(-1)^dj_{q^s}(\ba)=\big((-1)^dj_q(\ba)\big)^s$, using $d\equiv r\pmod2$.
\end{remark}

\begin{any}
Let $\psi$ be an algebraic Hecke character of a number field $K$ with values in a number field $E$, and let $\mathfrak f$ be its conductor. Let $\lambda$ be a place of $E$ above $\ell$, and let $E_\lambda$ be the completion of $E$ at $\lambda$. The $\lambda$-adic realization of $\psi$ is a continuous character
\begin{equation}
\psi_\lambda\colon G_K\to E_\lambda^\times .
\end{equation}
It is unramified outside $\ell\mathfrak f$, and for every prime $\fp\nmid\ell\mathfrak f$ of $K$ it satisfies $\psi_\lambda(\Frob^{\mathrm{geom}}_\fp)=\psi(\fp)$ \cite[Chap.~II]{Serre68}. We always use this geometric normalization.
\end{any}

\subsection{\'Etale constructions from Gepner data}

We now have all the ingredients, and we can assemble them. For an orbit $O$ choose the base point $\ba_O$ and note that, for every prime $\fq\nmid m$ of $K_O$, $N\fq\cdot w\ba_O=w\ba_O$, so $j_{N\fq}(w\ba_O)$ is well defined.

\begin{lemma}\label{lem:denominator}
Let $\mathbf A=(A_1,\dots,A_r)\in\mathfrak A$ be a Fermat character modulo $m$. Let $g=\gcd(m,A_1,\dots,A_r)$, $m_0=m/g$ and $B_i=A_i/g$. Then the following hold.
\begin{enumerate}[label=\textup{(\roman*)}]
\item $\mathbf B=(B_1,\dots,B_r)$ is a Fermat character modulo $m_0$, that is, $1\le B_i\le m_0-1$ and $\sum_iB_i\equiv0\pmod{m_0}$.
\item The stabilizer $H_{\mathbf A}=\{t\in(\Z/m\Z)^\times: tA_i\equiv A_i\ (\mathrm{mod}\ m)\text{ for all }i\}$ is the kernel of the reduction map
$(\Z/m\Z)^\times\to(\Z/m_0\Z)^\times$. Hence its fixed field is $K_{\mathbf A}=\Q(\zeta_{m_0})\subset\Q(\zeta_m)$.
\item For every $q$ with $q\equiv1\pmod{m_0}$, $j_q(\mathbf A;m)=j_q(\mathbf B;m_0)$, where the second Jacobi sum is formed as in Notation~\ref{not:residue} with $m_0$ in
place of $m$.
\end{enumerate}
\end{lemma}

\begin{proof}
\begin{enumerate}[label=\textup{(\roman*)}]
\item $1\le A_i\le m-1$ gives $1\le B_i<m_0$, and $m\mid\sum_iA_i$ gives $m_0\mid\sum_iB_i$.
\item The congruence $tA_i\equiv A_i\pmod m$ says $m_0\mid(t-1)B_i$. Since
$\gcd(m_0,B_1,\dots,B_r)=\gcd(m,A_1,\dots,A_r)/g=1$, B\'ezout's identity shows that $m_0\mid(t-1)B_i$ for all $i$ is equivalent to $m_0\mid t-1$. The kernel of
$(\Z/m\Z)^\times\to(\Z/m_0\Z)^\times$ is $\Gal(\Q(\zeta_m)/\Q(\zeta_{m_0}))$, so its fixed field is $\Q(\zeta_{m_0})$.
\item The characters entering both Jacobi sums are
$\chi_{q,c}$ with $c=A_i/m=B_i/m_0$, and $\chi_{q,c}$ depends only on $c \in \Q$ (Notation~\ref{not:residue}). The condition $(q-1)c\in\Z$ for all $i$ is
$q\equiv1\pmod{m_0}$ by the argument of (ii).
\end{enumerate}
\end{proof}

\begin{remark}
\label{rem:reducedmodulus}
   The above lemma concerns the stabilizer of an \emph{ordered} tuple (coordinate-wise). For a Gepner orbit $O$ with
base point $\ba_O$ we apply it to $\mathbf A=w\ba_O$, and denote $m_O$ as the reduced modulus and $\mathbf B_O$ as the reduced tuple. Then
$K_O=\Q(\zeta_{m_O})$.
\end{remark}

\begin{definition}[\'Etale realization from Gepner data]\label{def:construction}
For each orbit $O$ let $\psi_O:G_{K_O}\to\Qlb^\times$ be the $\ell$-adic realization of Weil's Hecke character\footnote{{From now on we simply call these Weil Hecke characters.}} $\mathcal J_{\mathbf B_O}$ of
$K_O=\Q(\zeta_{m_O})$ (Fact~\ref{fact:weil-hecke} applied with modulus $m_O$ and tuple $\mathbf B_O$). By Lemma~\ref{lem:denominator}(iii),
$\psi_O(\Frob^{\mathrm{geom}}_\fq)=(-1)^dj_{N\fq}(w\ba_O)$ for every prime $\fq\nmid m\ell$ of $K_O$, and by the Chebotarev density theorem {\cite{Tschebotareff26}} $\psi_O$ is the unique continuous character with this property. When $H_O=\{1\}$ we have $m_O=m$ and $\psi_O=(\mathcal J_{w\ba_O})_\lambda$.
The \emph{\'etale realization} is the representation $\bigoplus_O\Ind_{G_{K_O}}^{G_\Q}\psi_O$ of $G_\Q$. By Proposition~\ref{prop:shapiro} it is realized on $V_\Q\otimes\Qlb$ by a representation $\rho^{\mathcal G}_\ell$ with $\rho^{\mathcal G}_\ell(g)\Phi_g^{-1}\in T(\Qlb)$ for all $g$ and with stabilizer characters $\psi_O$, unique up to conjugation by $T(\Qlb)$.
\end{definition}

\begin{remark}
Over $\Q(\zeta_m)$, $\psi_O$ restricts to $(\mathcal J_{w\ba_O})_\lambda$ on Frobenius elements, by the Davenport--Hasse
relation. For example, for the K3 line $(3,3,3,3)$ with $m=6$, the reduced tuple is $(1,1,1,1)$ with $m_O=2$, so $K_O=\Q$. For odd $q$, $j_q(1,1,1,1;2)=g(\eta)^4/q=q$, so $\psi_O$ is the character of
$\Qlb(-1)$, that is $\chi_{\mathrm{cyc}}^{-1}$, on which $\Frob^{\mathrm{geom}}_p$ acts by $p$. For $X_{(6,6,2,2,2)}$, the labels with all entries even reduce to modulus $4$ and have
$K_O=\Q(i)$, and the others have $K_O=\Q(\zeta_8)$ (Proposition~\ref{prop:fields}).
\end{remark}

\begin{example}[\'Etale realization for the model $(1,1,1)$]\label{ex:construction-111}
It is instructive to unwind Definition~\ref{def:construction} in our first running example. Let $\bk=(1,1,1)$, so that $h_i=3$, $m=3$, $w=(1,1,1)$ and $d=1$. Then
\begin{equation}
\cR(\bk)=\{(1,1,1),(2,2,2)\},
\end{equation}
and multiplication by $t=2\in(\Z/3\Z)^\times$ exchanges the two labels. So there is one orbit $O=\cR(\bk)$, and we take $\ba_O=(1,1,1)$.
Since $\gcd(3,1,1,1)=1$, Lemma~\ref{lem:denominator} gives $m_O=3$, $\mathbf B_O=(1,1,1)$ and $H_O=\{1\}$, and the stabilizer field is $K_O=\Q(\omega)$ with $\omega=e^{2\pi i/3}$. The character $\psi_O=(\mathcal J_{(1,1,1)})_\lambda$ of $G_{\Q(\omega)}$ satisfies $\psi_O(\Frob^{\mathrm{geom}}_\fq)=-j_{N\fq}(1,1,1)$ for $\fq\nmid3\ell$. If we take $\chi$ as in Example~\ref{ex:p7} and the prime $\fq=(1+3\omega)$ above $7$, we find $\psi_O(\Frob^{\mathrm{geom}}_{\fq})=1+3\omega$.

The \'etale realization is then the $2$-dimensional representation $\Ind_{G_{\Q(\omega)}}^{G_\Q}\psi_O$, which $\rho^{\mathcal G}_\ell$ realizes on $V_\Q\otimes\Qlb$. The operator $\Phi_t$ for $t=2$ exchanges $e_{(1,1,1)}$ and $e_{(2,2,2)}$ up to sign. Hence the matrix of $\rho^{\mathcal G}_\ell(g)$ is diagonal if $g\in G_{\Q(\omega)}$ and antidiagonal if not.

Let us also compute some Frobenius traces. A prime $p\equiv1\pmod3$ splits in $\Q(\omega)$, so $\mathrm{tr}\,\rho^{\mathcal G}_\ell(\Frob^{\mathrm{geom}}_p)=\psi_O(\Frob_\fq)+\psi_O(\Frob_{\bar\fq})$. For $p=7$ we get $(1+3\omega)+(1+3\omega^2)=-1$. A prime $p\equiv2\pmod3$ is inert and the trace is $0$. In this case both lines are fixed over $\F_{p^2}$, and for $p=5$ we obtain the characteristic polynomial $1+5T^2$ (Example~\ref{ex:111-p7-p5}).

Thus $\rho^{\mathcal G}_\ell$ has the same Frobenius traces as $H^1_{\mathrm{et}}$ of the Fermat cubic, the elliptic curve with complex multiplication by $\Z[\omega]$ and conductor $27$.\footnote{This is the curve \url{https://www.lmfdb.org/EllipticCurve/Q/27/a/3}.}
\end{example}

\subsection{Comparison with \'etale cohomology}
We now come to the main comparison. Since we already know that the representation is determined by its orbit characters, the comparison with \'etale cohomology reduces to a single check, namely that $G_{K_O}$ acts on the lines of $H^d_\et$ by Weil's characters.

\begin{proposition}\label{prop:psi}
Let $O$ be an orbit with base point $\ba_O$, and let $V_{w\ba_O}\subset H^d_\et(X_{\Qb},\Qlb)$ be the corresponding line.
\begin{enumerate}[label=\textup{(\roman*)}]
\item $G_{K_O}$ preserves $V_{w\ba_O}$ and acts on it by a continuous character $\psi^{\mathrm{geo}}_O\colon G_{K_O}\to\Qlb^\times$.
\item $\psi^{\mathrm{geo}}_O$ is unramified outside $m\ell$.
\item For every prime $\fq\nmid m\ell$ of $K_O$,
\begin{equation}
\psi^{\mathrm{geo}}_O(\Frob^{\mathrm{geom}}_\fq)=(-1)^d\,j_{N\fq}(w\ba_O),
\end{equation}
where $j_{N\fq}$ is computed as in Notation~\ref{not:residue} with a prime $\mathfrak P$ above $\fq$.
\item {$\psi^{\mathrm{geo}}_O=\psi_O$, the character of Definition~\ref{def:construction}.}
\end{enumerate}
\end{proposition}

\begin{proof}
\begin{enumerate}[label=\textup{(\roman*)}]
\item By Lemma~\ref{lem:galois-lines}, $g\in G_\Q$ maps $V_{w\ba_O}$ to $V_{\chi_{\mathrm{cyc}}(g)^{-1}w\ba_O}$. This is $V_{w\ba_O}$ if and only if $g\in G_{K_O}$.
\item By Proposition~\ref{prop:weighted-lines}, $H^d(X)=H^d(F)^{G_w}$ is a direct summand of $H^d(F)$. The Fermat hypersurface $F$ is smooth and has good reduction at every $p\nmid m$, so $H^d(F)$ is unramified outside $m\ell$ by smooth and proper base change. {This argument works even when $X$ is singular.}
\item Let $f$ be the residue degree of $\fq$ over $p$, so $N\fq=p^f$. Then $\Frob^{\mathrm{geom}}_\fq$ acts on $H^d(F_{\Qb})$ as $F_{p^f}^*$ on the reduction modulo $\mathfrak P$. Since $p^f\equiv1\pmod{m_O}$, we have $p^f\cdot w\ba_O=w\ba_O$, and Theorem~\ref{thm:lines} with $q=p^f$ gives the value.
\item Both characters are unramified outside a finite set $S$ of primes of $K_O$, so both factor through the Galois group $G_{K_O,S}$ of the maximal extension of $K_O$ unramified outside $S$. By the Chebotarev density theorem \cite{Tschebotareff26}, the Frobenius elements at primes not in $S$ are dense in $G_{K_O,S}$ \cite[Chap.~I, \S2.2, Cor.~2(a)]{Serre68}. By (iii) and Definition~\ref{def:construction} the two characters agree on these elements, so they coincide.
\end{enumerate}
\end{proof}

\begin{theorem}\label{thm:etale}
Assume $\sum_i1/h_i=1$.
\begin{enumerate}[label=\textup{(\roman*)}]
\item There is an isomorphism of $G_\Q$-representations $\rho^{\mathcal G}_\ell\cong H^d_\et(X_{\Qb},\Qlb)_{\mathrm{prim}}$ that carries $\Qlb e_\ba$ to $V_{w\ba}$ for every $\ba\in\cR(\bk)$.
\item For every prime $p\nmid m\ell$,
\begin{equation}
\det\big(1-\rho^{\mathcal G}_\ell(\Frob^{\mathrm{geom}}_p)T\big)=\prod_C\big(1-(-1)^dj_{p^{f_C}}(w\ba_C)\,T^{f_C}\big),
\end{equation}
where $C$ runs over the orbits of multiplication by $p$ on $\cR(\bk)$, $\ba_C\in C$, and $f_C=|C|$.
\end{enumerate}
\end{theorem}

\begin{proof}
Choose a $\Qlb$-linear isomorphism $\beta$ from $H^d_\et(X_{\Qb},\Qlb)_{\mathrm{prim}}$ to $V_\Q\otimes\Qlb$ with $\beta(V_{w\ba})=\Qlb e_\ba$ for all $\ba$, and let $\rho'(g)=\beta\circ g\circ\beta^{-1}$. By Lemma~\ref{lem:galois-lines}, $\rho'(g)$ moves the lines as $\Phi_g$ does, so $\rho'(g)\Phi_g^{-1}\in T(\Qlb)$. For each orbit $O$ the group $G_{K_O}$ acts on $V_{w\ba_O}$ by $\psi^{\mathrm{geo}}_O$, which equals $\psi_O$ by Proposition~\ref{prop:psi}. By Proposition~\ref{prop:shapiro}(ii), $\rho'$ and $\rho^{\mathcal G}_\ell$ are therefore conjugate by an element of $T(\Qlb)$, which preserves every line. This proves (i).

For (ii), let $C$ be an orbit of multiplication by $p$ and $f=f_C$. The restriction $M$ of $\rho'(\Frob^{\mathrm{geom}}_p)$ to the span of the lines of $C$ permutes these $f$ lines cyclically, and $M^f$ acts on $V_{w\ba_C}$ by $F_{p^f}^*$, that is, by $\lambda=(-1)^dj_{p^f}(w\ba_C)$ (Theorem~\ref{thm:lines}). In the basis $v,Mv,\dots,M^{f-1}v$ with $0\ne v\in V_{w\ba_C}$, the matrix of $M$ is the companion matrix of $X^f-\lambda$, so $\det(1-TM)=1-\lambda T^f$.
\end{proof}

\begin{remark}[Conformal field theoretic input]\label{rmk:what-cft}
It may help to state clearly what comes from conformal field theory. From the modular data of the CFT we get the lattice $V_\Z$ and its lines, the permutation of the lines by $\Phi$, the fields $K_O$ and the Hodge types $\qd(\ba)$. The model of $X$ over $\Q$ (Subsection~\ref{sec:arith-input}) and the Hecke characters, on the other hand, have to be supplied by hand from arithmetic. Theorem~\ref{thm:etale} compares $\Qlb$-representations only up to isomorphism, so it does not single out a $G_\Q$-stable $\Z_\ell$-lattice compatible with $V_\Z$.
\end{remark}

\begin{example}
{For $(1,1,1)$ {and $\rho=\rho^{\mathcal G}_\ell$,} we find $\det(1-\rho(\Frob_7)T)=(1-(1+3\omega)T)(1-(1+3\omega^2)T)=1+T+7T^2$ and $\det(1-\rho(\Frob_5)T)=1+5T^2$.} These are precisely the Euler factors of the
elliptic curve $x^3+y^3+z^3=0$ at $7$ and $5$.
\end{example}

\subsection{Example of Frobenius on the Cardy lattice of \texorpdfstring{$(1,1,1)$}{(1,1,1)}}\label{sec:frob-cardy}

It is natural to ask what Frobenius looks like on the branes themselves. In this subsection we answer this for the cubic. We write $\rho(\Frob_p)$ as a matrix {(with $\rho=\rho^{\mathcal G}_\ell$ of Definition~\ref{def:construction})} in the basis $(b_0,b_1)$ of the Cardy lattice of Subsection~\ref{sec:ex-111}. Let us fix embeddings of
$\Qb$ into $\C$ and into $\Qlb$. Then the lines $e_{(1,1,1)}$, $e_{(2,2,2)}$ are defined over $\Q(\omega)$ in both pictures, and
$b_s=3^{-3/2}(-\omega^se_{(1,1,1)}+\bar\omega^{s}e_{(2,2,2)})$.

\begin{proposition}\label{prop:frob-matrix}
Let $p\equiv1\pmod3$ and let $\alpha=x+y\omega\in\Z[\omega]$ be the eigenvalue of $\rho(\Frob_p)$ on $e_{(1,1,1)}$ (so $\bar\alpha$ is the eigenvalue on $e_{(2,2,2)}$). Then
$\rho(\Frob_p)b_s=xb_s+yb_{s+1}$, and in the basis $(b_0,b_1)$
\begin{equation}
\rho(\Frob_p)=\begin{pmatrix}x&-y\\y&x-y\end{pmatrix}\in M_2(\Z),\ \ \tr=2x-y=a_p,\quad\det=x^2-xy+y^2=p .
\end{equation}
\end{proposition}

\begin{proof}
By comparing coefficients, we see that $\rho(\Frob_p)b_s=3^{-3/2}(-\alpha\omega^se_{(1,1,1)}+\bar\alpha\bar\omega^se_{(2,2,2)})$, and
$-\alpha\omega^s=-x\omega^s-y\omega^{s+1}$, $\bar\alpha\bar\omega^s=x\bar\omega^s+y\bar\omega^{s+1}$, which are the coefficients of $xb_s+yb_{s+1}$. With $b_2=-b_0-b_1$ we get
$b_0\mapsto xb_0+yb_1$ and $b_1\mapsto xb_1+yb_2=-yb_0+(x-y)b_1$.
\end{proof}

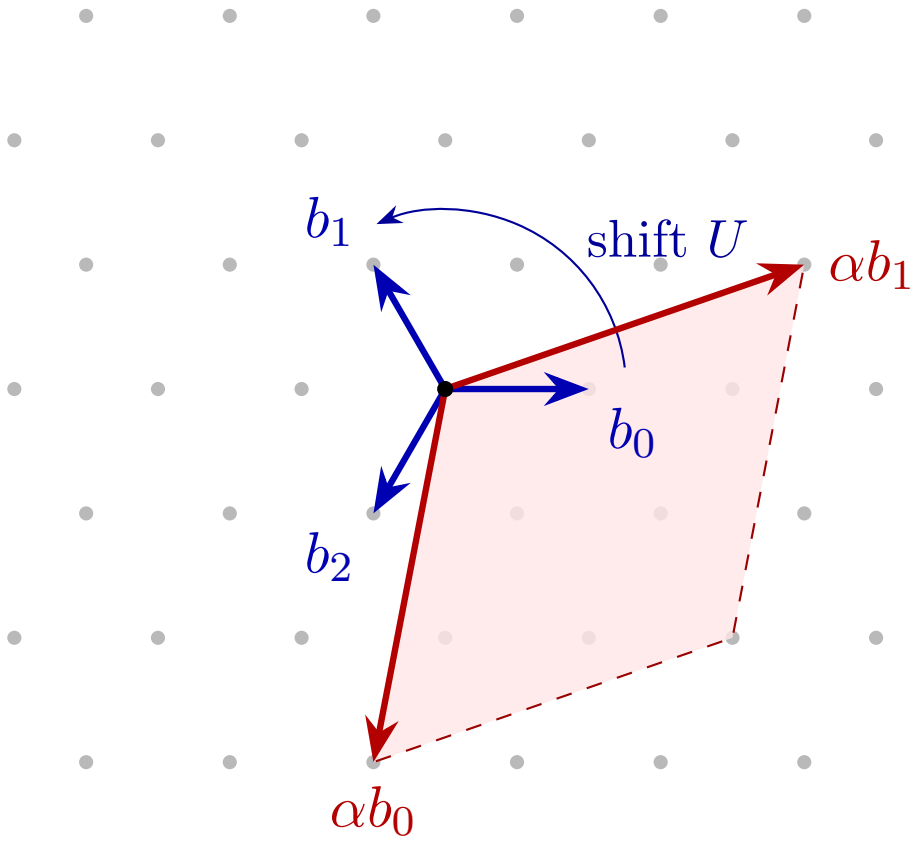
\begin{figure}[htbp]
\centering

\begin{tikzpicture}[>=Stealth,scale=0.95]
\def\s{0.8660254}
\foreach \a in {-4,...,4}{\foreach \b in {-4,...,4}{
  \pgfmathsetmacro{\x}{\a-0.5*\b}\pgfmathsetmacro{\y}{\b*\s}
  \pgfmathparse{(abs(\x)<=3.4 && abs(\y)<=3.0) ? 1 : 0}
  \ifnum\pgfmathresult=1 \fill[gray!55] (\x,\y) circle (1.4pt);\fi
}}
\fill[red!10,opacity=0.8] (0,0) -- (-0.5,-3*\s) -- (2,-2*\s) -- (2.5,\s) -- cycle;
\draw[red!60!black,dashed] (0,0) -- (-0.5,-3*\s) -- (2,-2*\s) -- (2.5,\s) -- cycle;
\draw[->,very thick,blue!70!black] (0,0) -- (1,0) node[below right=-1pt,font=\small] {$b_0$};
\draw[->,very thick,blue!70!black] (0,0) -- (-0.5,\s) node[above left=-1pt,font=\small] {$b_1$};
\draw[->,very thick,blue!70!black] (0,0) -- (-0.5,-\s) node[below left=-1pt,font=\small] {$b_2$};
\draw[->,blue!60!black] (1.25,0.15) arc (7:113:1.25);
\node[blue!60!black,font=\footnotesize] at (1.55,1.05) {shift $U$};
\draw[->,very thick,red!70!black] (0,0) -- (-0.5,-3*\s) node[below,font=\small] {$\alpha b_0$};
\draw[->,very thick,red!70!black] (0,0) -- (2.5,\s) node[right,font=\small] {$\alpha b_1$};
\fill (0,0) circle (1.6pt);
\end{tikzpicture}

\caption{The lattice of Cardy charges of the model $(1,1,1)$. The wedge branes $b_0,b_1,b_2$ (blue) satisfy $b_0+b_1+b_2=0$, and the shift of a brane is rotation by $120^\circ$. Frobenius at $p=7$ is multiplication by the Jacobi sum $\alpha=-2-3\omega$, a rotation combined with scaling by $\sqrt7$. The images of $b_0$ and $b_1$ (red) span a sublattice of index $7$. In the basis $(b_0,b_1)$ this is the integer matrix of Proposition~\ref{prop:frob-matrix}.}\label{fig:lattice}

\end{figure}

Let us consider $p=7$ and $\alpha=-2-3\omega$ in which case the matrix is $\begin{pmatrix}-2&3\\-3&1\end{pmatrix}$, and has trace $-1$ and determinant $7$. Its
characteristic polynomial gives back the Euler factor $1+T+7T^2$. So at a split prime, Frobenius acts on the lattice of Cardy charges
as multiplication by the Jacobi sum in $\Z[\omega]\cong V_\Z$, for the ring structure on $V_\Z$ in which the shift $b_s\mapsto b_{s+1}$ is
multiplication by $\omega$.Figure~\ref{fig:lattice} shows this action.

At inert primes the situation is more subtle. At $p=5$, for example, $\rho(\Frob_5)$ exchanges the two lines and its square is $-5$ (Euler factor $1+5T^2$). An
operator exchanging the lines is semilinear for the $\Q(\omega)$-structure, $v\mapsto\beta\bar v$, and the square of such an operator is
multiplication by $\beta\bar\beta$. On $V_\Q\cong\Q(\omega)$ this is a norm, hence positive, so it cannot equal $-5$. Over $\Q_\ell$ with $\ell\equiv1\pmod3$, however, $\Q(\omega)\otimes_\Q\Q_\ell\cong\Q_\ell\times\Q_\ell$ and ``$\beta\bar\beta$'' can be $-5$. So $\rho(\Frob_5)$ does not preserve the
rational Cardy form $V_\Q$ together with its $\Q(\omega)$-action and the identification of its eigenlines. The obstruction is that $-5$ is not a norm. (The characteristic polynomial $T^2+5$ itself is no obstruction, since $\begin{pmatrix}0&-5\\1&0\end{pmatrix}$ is a rational matrix with this polynomial.) So in the cubic model Frobenius preserves $V_\Q$ with these structures only at split primes. This can be different in other models, see Remark~\ref{rmk:k3-no-obstruction}.

\subsection{Frobenius at split primes}\label{sec:split-sub}

\begin{any}
In Subsection~\ref{sec:frob-cardy} we saw that for the model $(1,1,1)$, Frobenius at a split prime is an integral operator on the Cardy lattice. One may ask whether this is an accident of the cubic. It is not, and in this subsection we prove the same statement for the lattice $V_\Z$ of any Gepner model. In fact, we will do better and write Frobenius at a prime $p\equiv1\pmod m$ explicitly as an element of the brane shift algebra $\cS$ of Subsection~\ref{sec:shift-sub}.
\end{any}

\begin{any}[Compatible primitive roots]
Let $p\equiv1\pmod m$. Then $(p-1)a_i/h_i\in\Z$ for every label $\ba$, and the character $\chi_{p,1/m}$ of Notation~\ref{not:residue} has order $m$. The map $g\mapsto\chi_{p,1/m}(g)$ sends the primitive roots modulo $p$ onto the primitive $m$-th roots of unity. We may therefore choose a primitive root $g$ with $\chi_{p,1/m}(g)=\zeta_m$. For $x\in\F_p^\times$ let $n(x)\in\Z/(p-1)\Z$ be the discrete logarithm of $x$ to the base $g$, so that $x=g^{n(x)}$. Then
\begin{equation}
\chi_{p,a_i/h_i}(x)=\chi_{p,1/m}(x)^{w_ia_i}=\zeta_m^{w_ia_in(x)}=\zeta_{h_i}^{a_in(x)} .
\end{equation}
Since $h_i\mid p-1$ and $U_i^{h_i}=1$, the operator $U_i^{n(x)}$ is well defined.
\end{any}

\begin{lemma}\label{lem:hyperplane}
Let $\chi_1,\dots,\chi_r$ be nontrivial characters of $\F_p^\times$ with $\chi_1\cdots\chi_r=\mathbf 1$. Then
\begin{equation}
\frac1p\prod_{i=1}^rg(\chi_i)=\sum_{\substack{x_1,\dots,x_{r-1}\in\F_p^\times\\ x_1+\dots+x_{r-1}=-1}}\ \prod_{i=1}^{r-1}\chi_i(x_i).
\end{equation}
\end{lemma}

\begin{proof}
Let $J_0=\sum_{y_1+\dots+y_r=0}\prod_i\chi_i(y_i)$, where the sum runs over $\F_p^r$. By Proposition~\ref{prop:jacobi}(ii), $J_0=\frac{p-1}p\prod_ig(\chi_i)$. We can also evaluate $J_0$ in a second way.
Since $\chi_i(0)=0$, only tuples with all $y_i\ne0$ contribute. The group $\F_p^\times$ acts freely on these tuples by $y\mapsto\lambda y$, and this does not change the summand because $\prod_i\chi_i(\lambda)=1$. Each orbit contains exactly one tuple with $y_r=1$, and it has $y_1+\dots+y_{r-1}=-1$. Hence $J_0=(p-1)\sum_{x_1+\dots+x_{r-1}=-1}\prod_{i<r}\chi_i(x_i)$, and comparing the two expressions for $J_0$ gives the lemma.
\end{proof}

\begin{theorem}[Split Frobenius]\label{thm:split-frobenius}
Let $p\equiv1\pmod m$ with $p\ne\ell$, and let $g$ and $n$ be as above. Let
\begin{equation}\label{eq:Fp}
F_p=(-1)^d\sum_{\substack{x_1,\dots,x_{r-1}\in\F_p^\times\\ x_1+\dots+x_{r-1}=-1}}U_1^{\,n(x_1)}\cdots U_{r-1}^{\,n(x_{r-1})}\ \in\ \cS .
\end{equation}
Then $\rho^{\mathcal G}_\ell(\Frob^{\mathrm{geom}}_p)=F_p\otimes1$ on $V_\Q\otimes\Qlb$. In particular $\rho^{\mathcal G}_\ell(\Frob^{\mathrm{geom}}_p)$ restricts to an endomorphism of $V_\Z$, and it commutes with $\cS$.
\end{theorem}

\begin{proof}
Let $\ba\in\cR(\bk)$ and $\chi_i=\chi_{p,a_i/h_i}$. These characters are nontrivial, since $h_i\nmid a_i$, and their product is $\chi_{p,\sum_ia_i/h_i}=\mathbf 1$. By Lemma~\ref{lem:hyperplane} and the formula for $\chi_{p,a_i/h_i}$ above,
\begin{equation}
j_p(w\ba)=\frac1p\prod_ig(\chi_i)=\sum_{x_1+\dots+x_{r-1}=-1}\ \prod_{i<r}\zeta_{h_i}^{a_in(x_i)} ,
\end{equation}
and the right side is the eigenvalue of $\sum U_1^{n(x_1)}\cdots U_{r-1}^{n(x_{r-1})}$ on $e_\ba$. So $F_p$ acts on $e_\ba$ by $(-1)^dj_p(w\ba)$.

Since $p\ba=\ba$ for every label, $\Frob^{\mathrm{geom}}_p$ fixes every line (Lemma~\ref{lem:galois-lines}). So $\rho^{\mathcal G}_\ell(\Frob^{\mathrm{geom}}_p)$ is diagonal in the basis $(e_\ba)$, and it does not depend on the conjugation by $T(\Qlb)$ in Definition~\ref{def:construction}. Its eigenvalue on $e_\ba$ is also $(-1)^dj_p(w\ba)$, by Theorem~\ref{thm:etale}, so the two operators are equal. Finally, $F_p$ is an integer combination of products of the $U_i$, so it lies in $\cS$, preserves $V_\Z$ and commutes with $\cS$.
\end{proof}

\begin{any}
The endomorphism of $V_\Z$ given by Theorem~\ref{thm:split-frobenius} has determinant equal to $\pm$ a power of $p$, so it is not an automorphism of $V_\Z$. There is a simple way to picture $F_p$. Each $\F_p$-point of the affine hyperplane $x_1+\dots+x_{r-1}=-1$ in the torus $\mathbb G_m^{r-1}$ contributes one shift of branes, and $F_p$ is the signed sum of these shifts.
\end{any}

\begin{proposition}[Projection to one orbit]\label{prop:split-integral}
Let $O$ be a Galois orbit, and let $P_O$ be the projection onto the span of the lines of $O$.
\begin{enumerate}[label=\textup{(\roman*)}]
\item The lattice $P_O(V_\Z)=\Z[\zeta_{m_O}]\cdot P_O(b_{\mathrm{ref}})$ is a free $\Z[\zeta_{m_O}]$-module of rank one, on which $x\in\Z[\zeta_{m_O}]$ acts on the line of $t\ba_O$ by $\sigma_t(x)$.
\item Let $p\equiv1\pmod{m_O}$ with $p\nmid m\ell$. Then $\rho^{\mathcal G}_\ell(\Frob^{\mathrm{geom}}_p)$ commutes with $P_O$, and it acts on $P_O(V_\Z)$ as multiplication by $\lambda=(-1)^dj_p(w\ba_O)\in\Z[\zeta_{m_O}]$.
\end{enumerate}
\end{proposition}

\begin{proof}
\begin{enumerate}[label=\textup{(\roman*)}]
\item This is Proposition~\ref{prop:shift-algebra}(iv).
\item By Lemma~\ref{lem:denominator}, $p$ lies in the stabilizer of every line of $O$. So $\Frob^{\mathrm{geom}}_p$ fixes these lines, and $\rho^{\mathcal G}_\ell(\Frob^{\mathrm{geom}}_p)$ is diagonal on them, independently of the conjugation by $T(\Qlb)$. By Theorem~\ref{thm:etale} its eigenvalue on the line of $t\ba_O$ is $(-1)^dj_p(tw\ba_O)$. Applying $\sigma_t$ to the Gauss sums replaces each character by its $t$-th power, so $j_p(tw\ba_O)=\sigma_t(j_p(w\ba_O))$. By (i) this is the action of $\lambda$, and $\lambda\in\Z[\zeta_{m_O}]$ by Lemma~\ref{lem:denominator}(iii).
\end{enumerate}
\end{proof}

\begin{any}

For $p\equiv1\pmod m$ this is the projection of Theorem~\ref{thm:split-frobenius} to one orbit. If only $p\equiv1\pmod{m_O}$, the lines of other orbits may move. The cases of $(1,1,1)$ and of the mirror block of the quintic are Propositions~\ref{prop:frob-matrix} and~\ref{prop:quintic-frob}, where the generator $P_O(b_{\mathrm{ref}})$ is $b_0$ and $\beta_0$.
\end{any}

\begin{example}[$(1,1,1)$ at $p=7$]\label{ex:F7}
Let us see how this works for the cubic at $p=7$. Here $m=3$, $d=1$ and $r=3$.
We take the primitive root $g=3$. The number $\chi_{7,1/3}(3)$ is the cube root of unity that is congruent to $3^2=9\equiv2$ modulo $\mathfrak P$, so we have $\chi_{7,1/3}(3)=\omega$ if $\mathfrak P$ is the prime above $7$ at which $\omega\equiv2$. The discrete logarithms $n(x)$ of $x=1,2,3,4,5,6$ are $0,2,1,4,5,3$, in this order.

The equation $x_1+x_2=-1=6$ has the solutions $(1,5),(2,4),(3,3),(4,2),(5,1)$ in $(\F_7^\times)^2$, and their logarithms are $(0,5),(2,4),(1,1),(4,2),(5,0)$. Because $U_i^3=1$, we can reduce the exponents modulo $3$ and obtain
\begin{equation}
F_7=-\big(U_2^2+U_1^2U_2+U_1U_2+U_1U_2^2+U_1^2\big).
\end{equation}

Let us see how this acts on $V_\Z=\Z b_0\oplus\Z b_1$ (Subsection~\ref{sec:ex-111}). Since $b_s$ depends only on $s=\sum_iM_i$, every $U_i$ maps $b_s$ to $b_{s+1}$. If we identify $b_s$ with $\omega^s$, then every $U_i$ becomes multiplication by $\omega$, and
\begin{equation}
F_7=-(\omega^2+1+\omega^2+1+\omega^2)=-(2+3\omega^2)=1+3\omega ,
\end{equation}
which has norm $1-3+9=7$. Proposition~\ref{prop:frob-matrix} with $x=1$ and $y=3$ then gives the matrix $\begin{pmatrix}1&-3\\3&-2\end{pmatrix}$ of $F_7$ in the basis $(b_0,b_1)$. It has trace $-1$ and determinant $7$, so we recover the Euler factor $1+T+7T^2$.

The eigenvalue $1+3\omega$ on $e_{(1,1,1)}$ is the value of $-j_7(1,1,1)$ in Example~\ref{ex:111-p7-p5}. The other prime above $7$ gives its conjugate $-2-3\omega$, which appears in Section~\ref{sec:forms}.
\end{example}

\begin{example}[Other models]
The terms of the sum defining $F_p$ correspond to the solutions of $x_1+\dots+x_{r-1}=-1$ in $(\F_p^\times)^{r-1}$, and there are $\big((p-1)^{r-1}-(-1)^{r-1}\big)/p$ of them. For the quintic and $p=11$ this gives $909$ terms. On the mirror block, $F_{11}$ acts as multiplication by
\begin{equation}
-j_{11}(\one)=26+20\zeta_5-15\zeta_5^2+10\zeta_5^3
\end{equation}
(Example~\ref{ex:q11} and Proposition~\ref{prop:quintic-frob}).
\end{example}

\begin{remark}\label{rmk:k3-no-obstruction}
The obstruction in Subsection~\ref{sec:frob-cardy} comes from the sign of $\rho(\Frob_5)^2=-5$ on the two lines of $(1,1,1)$, and this sign depends on the model. Consider the transcendental pair $\{(1,1,1,3),(5,5,5,3)\}$ of the K3 model $(4,4,4,0)$ at $p=5$, that is, the two lines of Hodge types $(2,0)$ and $(0,2)$. By Lemma~\ref{lem:relative} each of the four relative Gauss sums is $5$ times a root of unity. So $j_{25}(1,1,1,3)=5^4/25=25$, and the square of Frobenius is $+25$ on each line. The rational operator $F(x)=5\bar x$ on $\Q(\omega)$ also exchanges the two eigenlines and has square $25$, and it preserves $\Z[\omega]$. So there is no norm obstruction for this block.

Such questions have to be studied one orbit at a time, because the field $K_O$ depends on the orbit. In the K3 model, for example, $V_\Q$ contains the rational line of $(3,3,3,3)$.
\end{remark}

\subsection{Frobenius at split primes as a symmetry defect}\label{sec:defect-sub}

\begin{any}[Physical meaning of $F_p$]
The expression for $F_p$ in \eqref{eq:Fp} has a physical meaning. The shifts $U_i$ in Theorem~\ref{thm:split-frobenius} are symmetries of the conformal field theory, so Frobenius at a prime $p\equiv1\pmod m$ is an integral combination of topological defects \cite{PetkovaZuber01,FFRS07}. In this subsection we express its trace through twisted Witten indices, and this allows us to recover $\#X(\F_p)$ from the conformal field theory. At the end we will see that the choice of a model over $\Q$ can be interpreted in the same way.
\end{any}

\begin{any}[Symmetry defects]
The Landau--Ginzburg model $W=\sum_ix_i^{h_i}$ has the symmetry group $G=\prod_i\mu_{h_i}$, which acts by $x_i\mapsto\zeta_ix_i$. This action preserves $W$, so it commutes with supersymmetry.

In the minimal model of level $h_i-2$, the generator of $\mu_{h_i}$ is the invertible topological defect line, or Verlinde line, of the simple current that shifts $\mu$ by $2$ \cite{PetkovaZuber01,FFRS07}. It acts on Cardy boundary states by fusion with the simple current \cite{GrahamWatts04}, which is the shift $U_i$ of Proposition~\ref{prop:shift-algebra}(i). It acts on the ground state $e_\ba$ by the phase $\zeta_{h_i}^{a_i}$.

For $\mathbf n=(n_1,\dots,n_r)\in\prod_i\Z/h_i\Z$ we set $g_{\mathbf n}=\prod_iU_i^{n_i}$.
\end{any}

\begin{any}[Twisted Witten index of minimal models]
\label{any:wittenminimal}
For $g$ in the group generated by the $U_i$, let $I(g)=\operatorname{tr}(g\mid V_\C)$ be the trace of $g$ on the Ramond ground states of the untwisted sector. These states all have the same fermion number modulo $2$. So, up to a common sign, $I(g)$ is the Witten index $\operatorname{tr}((-1)^Fg)$ with $g$ inserted, restricted to these states \cite{Witten82,Vafa89,IntriligatorVafa90}.

For the minimal model of level $h-2$ and $n\in\Z/h\Z$ let
\begin{equation}
I_h(n)=\sum_{a=1}^{h-1}\zeta_h^{an}=\begin{cases}h-1,&h\mid n,\\ -1,&h\nmid n.\end{cases}
\end{equation}
This is the Witten index of $W=x^h$ with the symmetry $x\mapsto\zeta_h^nx$ inserted \cite{Vafa89,IntriligatorVafa90}.
\end{any}

\begin{lemma}[Twisted Witten index of Gepner models]\label{lem:twisted-index}
For $\mathbf n\in\prod_i\Z/h_i\Z$,
\begin{equation}
I(g_{\mathbf n})=\frac1m\sum_{s\in\Z/m\Z}\ \prod_{i=1}^rI_{h_i}(n_i+s).
\end{equation}
\end{lemma}

\begin{proof}
A tuple $\ba$ with $1\le a_i\le h_i-1$ lies in $\cR(\bk)$ if and only if $\sum_ia_i/h_i\in\Z$. Since $\sum_ia_i/h_i\in\frac1m\Z$, the indicator function of this condition is $\frac1m\sum_{s\in\Z/m\Z}e^{2\pi is\sum_ia_i/h_i}$. Hence
\begin{equation}
I(g_{\mathbf n})=\sum_{\ba\in\cR(\bk)}\prod_i\zeta_{h_i}^{a_in_i}=\frac1m\sum_{s\in\Z/m\Z}\ \prod_i\ \sum_{a_i=1}^{h_i-1}\zeta_{h_i}^{a_i(n_i+s)},
\end{equation}
and the inner sums are the indices $I_{h_i}(n_i+s)$.
\end{proof}

\begin{any}
The average over $s$ is the projection onto the fixed space of $J$ (Proposition~\ref{prop:VQ}).
\end{any}

\begin{any}[One variable]
We start with the simplest case of a single factor. Let $p\equiv1\pmod h$. As in Subsection~\ref{sec:split-sub}, choose a primitive root modulo $p$ at which $\chi_{p,1/h}$ takes the value $\zeta_h$, and let $n(u)\in\Z/(p-1)\Z$ be the discrete logarithm of $u\in\F_p^\times$.
\end{any}

\begin{lemma}[Frobenius on the Milnor fibre]\label{lem:kummer-fibre}
Let $p\equiv1\pmod h$ and $u\in\F_p^\times$. The Frobenius map $y\mapsto y^p$ acts on the $h$ points of $\{y^h=u\}$ over $\overline\F_p$ as the symmetry $y\mapsto\zeta_h^{n(u)}y$. Here $\zeta_h$ is read in $\overline\F_p$ through the prime fixed in Notation~\ref{not:residue}. Consequently
\begin{equation}
\#\{y\in\F_p:\ y^h=u\}=1+I_h(n(u)).
\end{equation}
\end{lemma}

\begin{proof}
For $y^h=u$ we have $y^p=y\,(y^h)^{(p-1)/h}=y\,u^{(p-1)/h}$, and $u^{(p-1)/h}$ is the reduction of $\chi_{p,1/h}(u)=\zeta_h^{n(u)}$. So Frobenius is the rotation by $\zeta_h^{n(u)}$. It fixes all $h$ points if $h\mid n(u)$, and no point otherwise. Accordingly $1+I_h(n(u))$ equals $h$ or $0$.
\end{proof}

\begin{any}
In other words, Frobenius acts on the Milnor fibre $\{y^h=u\}$ as an element of $\mu_h$, namely the $h$-th power residue symbol of $u$, and Lemma~\ref{lem:kummer-fibre} is the Lefschetz formula for this element. The term $1$ comes from $H^0$, and $I_h(n(u))$ comes from the reduced cohomology of the Milnor fibre \cite{Milnor68,AGZV88}, whose eigenlines correspond to the ground states (Lemma~\ref{lem:ground}).
\end{any}

\begin{notation}
Let $p\equiv1\pmod m$, and let $S_p=\{x\in(\F_p^\times)^{r-1}:\ x_1+\dots+x_{r-1}=-1\}$. For $x\in S_p$ let $\mathbf n(x)=(n(x_1),\dots,n(x_{r-1}),0)$, reduced modulo $(h_1,\dots,h_r)$. For $\mathbf n\in\prod_i\Z/h_i\Z$ let $N_p(\mathbf n)$ be the number of $x\in S_p$ with $\mathbf n(x)=\mathbf n$. Thus $N_p(\mathbf n)$ counts the $\F_p$-points of the linear hyperplane $x_1+\dots+x_{r-1}=-1$ in a given class of power residues.
\end{notation}

\begin{proposition}[Frobenius as integral combination of defects]\label{prop:defect}
Let $p\equiv1\pmod m$ and $p\ne\ell$.
\begin{enumerate}[label=\textup{(\roman*)}]
\item $\rho^{\mathcal G}_\ell(\Frob^{\mathrm{geom}}_p)$ is the action on $V_\Q\otimes\Qlb$ of
\begin{equation}
D_p=(-1)^d\sum_{x\in S_p}g_{\mathbf n(x)},
\end{equation}
which is an integral combination of symmetry defects. Its eigenvalue on $e_\ba$ is $(-1)^dj_p(w\ba)$.
\item $\operatorname{tr}\big(\Frob^{\mathrm{geom}}_p\mid H^d_\et(X_{\Qb},\Qlb)_{\mathrm{prim}}\big)=(-1)^d\sum_{\mathbf n}N_p(\mathbf n)\,I(g_{\mathbf n})$.
\item Suppose that the cohomology of $X_{\Qb}$ outside $H^d_{\mathrm{prim}}$ is spanned by the powers of the hyperplane class. Then
\begin{equation}
\#X(\F_p)=\#\PP^d(\F_p)+\sum_{\mathbf n}N_p(\mathbf n)\,I(g_{\mathbf n}).
\end{equation}
\end{enumerate}
\end{proposition}

\begin{proof}
\begin{enumerate}[label=\textup{(\roman*)}]
\item Since $U_1^{n(x_1)}\cdots U_{r-1}^{n(x_{r-1})}=g_{\mathbf n(x)}$, this is Theorem~\ref{thm:split-frobenius}.
\item Take traces in (i), use Theorem~\ref{thm:etale}, and group the terms of $S_p$ according to the class $\mathbf n(x)$.
\item By the Grothendieck--Lefschetz trace formula \cite{Deligne77}, $\#X(\F_p)=\sum_k(-1)^k\operatorname{tr}(\Frob^{\mathrm{geom}}_p\mid H^k)$, and the powers of the hyperplane class contribute $\sum_{j=0}^dp^j=\#\PP^d(\F_p)$, while the primitive part contributes $(-1)^d$ times the trace in (ii).
\end{enumerate}
\end{proof}

\begin{any}

The essence of Proposition~\ref{prop:defect}(iii) holds for the Fermat varieties and, more generally, for quasi-smooth weighted hypersurfaces \cite{Dolgachev82}. For example, the formula gives $\#X(\F_p)=9$ and $9$ for $(1,1,1)$ at $p=7$ and $13$, $72$ and $312$ for $(4,4,4,0)$ at $p=7$ and $13$, and $1925$ and $47425$ for the quintic at $p=11$ and $31$. A direct count gives the same numbers.
\end{any}

\begin{any}
This is a rather striking feature. $N_p(\mathbf n)$ count points on a linear hyperplane, and while they are arithmetic input in Proposition~\ref{prop:defect}(iii), the equation of $X$ enters only through the twisted indices, which Lemma~\ref{lem:twisted-index} computes from the minimal models.
\end{any}

\begin{remark}[Split primes]\label{rmk:split-meaning}
The reader may wonder why we restrict to split primes. For $p\equiv1\pmod m$ we have $\mu_m\subset\F_p^\times$, so the power residue symbols take values in the groups $\mu_{h_i}$ that make up $G$, and this is why Frobenius lies in the image of $\Z[G]$. At the other primes Frobenius permutes the ground states nontrivially (Lemma~\ref{lem:galois-lines}), and on brane charges it is $\Phi_{p^{-1}}$ twisted by Hecke characters. The operator $\Phi_{p^{-1}}$ comes from Galois conjugation of the $S$-matrix, which is not a symmetry of the theory (Example~\ref{ex:su2-2}), and we do not have a description of Frobenius as a defect.
\end{remark}

\begin{remark}[The case $d=1$]\label{rmk:isogeny}
For $(1,1,1)$ the ring $\cS$ is $\Z[\omega]$, acting on $V_\Z=\Z b_0\oplus\Z b_1$ (Example~\ref{ex:shift}). So $D_p$ is a single element $\pi\in\Z[\omega]$.
\begin{enumerate}[label=\textup{(\alph*)}]
\item The ring $\Z[\omega]$ is the endomorphism ring of the Fermat cubic $E$, and $\pi$ is the endomorphism of norm $p$ that reduces to Frobenius \cite{Deuring41}. For $p=7$, Example~\ref{ex:F7} gives $\pi=1+3\omega$.
\item The Lefschetz number of $\pi$ on $E(\C)$ is the number of its fixed points, $N(1-\pi)=1-\operatorname{tr}\pi+p=\#E(\F_p)$. For $p=7$ this is $N(-3\omega)=9$.
\item In the conformal field theory, topological interfaces between torus models correspond to elements of $O(d,d;\Q)$ \cite{BBR12}. At the point $\tau=\rho=\omega$ of the model $(1,1,1)$, the element defined by $\pi$ on the complex and on the K\"ahler side fixes the moduli, so it should give a non-invertible topological defect of the theory itself. We expect it to act on the Ramond charges by $1$, $\pi$ and $p$ on $H^0$, $H^1$ and $H^2$, so that its twisted Witten index is $\#E(\F_p)$, but we have not proved this.
\end{enumerate}
\end{remark}

\begin{any}[Models over $\Q$ as Galois backgrounds]\label{any:modelsQ}
We return to the choice of a model over $\Q$, which can now be phrased in the language of symmetries. By Kummer theory, $H^1(G_\Q,\mu_h)\cong\Q^\times/(\Q^\times)^h$, where $c\in\Q^\times$ corresponds to the cocycle $\kappa_c(\sigma)=\sigma(c^{1/h})/c^{1/h}$ \cite{Neukirch99}. The coefficients $\mathbf c=(c_1,\dots,c_r)$ of a diagonal model $X_{\mathbf c}:\sum_ic_ix_i^{h_i}=0$ therefore define a class $\kappa_{\mathbf c}\in H^1(G_\Q,G)$ with values in the symmetry group of the Landau--Ginzburg model. Rescaling the equation changes $\kappa_{\mathbf c}$ by the diagonal $\mu_m$, which acts trivially on $V_\C$.

For a split prime $p\nmid c_1\cdots c_r$, the holonomy at $p$ is the symmetry element given by the power residue symbols of the $c_i$. We denote it by $g_{\mathbf c,p}=\prod_iU_i^{n(c_i)}$, so that $\kappa_{\mathbf c}(\Frob^{\mathrm{geom}}_p)$ corresponds to $g_{\mathbf c,p}^{-1}$.
\end{any}

\begin{proposition}[Twisted models]\label{prop:twisted-defect}
Let $\mathbf c\in(\Z\smallsetminus\{0\})^r$, and let $p\equiv1\pmod m$ with $p\nmid\ell c_1\cdots c_r$. Then $\Frob^{\mathrm{geom}}_p$ acts on the line of $w\ba$ in $H^d_\et(X_{\mathbf c,\Qb},\Qlb)_{\mathrm{prim}}$ by the eigenvalue of $D_p\,g_{\mathbf c,p}^{-1}$ on $e_\ba$.  From Proposition~\ref{prop:defect}(iii),
\begin{equation}
\#X_{\mathbf c}(\F_p)=\#\PP^d(\F_p)+\sum_{\mathbf n}N_p(\mathbf n)\,I\big(g_{\mathbf n}\,g_{\mathbf c,p}^{-1}\big).
\end{equation}
\end{proposition}

\begin{proof}
By Theorem~\ref{thm:weil} and the proof of Theorem~\ref{thm:lines}, which treats general coefficients, the eigenvalue on the line of $w\ba$ is $(-1)^d\prod_i\chi_{p,a_i/h_i}(c_i)^{-1}j_p(w\ba)$. Since $\chi_{p,a_i/h_i}(c_i)=\zeta_{h_i}^{a_in(c_i)}$, this is the eigenvalue of $D_p\,g_{\mathbf c,p}^{-1}$ on $e_\ba$. The point count follows as in Proposition~\ref{prop:defect}(iii).
\end{proof}

\begin{any}
For the twist $E':x^3+y^3+3z^3=0$ of Subsection~\ref{sec:arith-input}, Proposition~\ref{prop:twisted-defect} gives $\#E'(\F_7)=3$ and $\#E'(\F_{13})=12$, in agreement with a direct count.

For the diagonal model $g_{\mathbf 1,p}=1$, so Frobenius at every split prime is $D_p$ itself. In hindsight, one can now appreciate why we chose this model in Subsection~\ref{sec:arith-input}.

\end{any}

\section{Archimedean and \texorpdfstring{$p$}{p}-adic amplitudes}\label{sec:dwork}
We now leave the \'etale setting for a while and turn to periods. The purpose of this section is to explain where the values of $\Gamma_p$ in the crystalline Frobenius of Section~\ref{sec:crys} come from, and the short answer is that they are the $p$-adic counterparts of brane periods. A brane $\gamma$ of a Landau--Ginzburg model with superpotential $W$ and a chiral primary $\phi$ pair to the integral $\int_\gamma\phi\,e^{-W}dx$, which is the period, or central charge, of the brane \cite{CecottiVafa91,HIV00}. For $W=x^h$ and the wedge branes of Definition~\ref{def:wedge}, the period of $x^{a-1}$ is $\Gamma(a/h)$ times an entry of $\St$ (Proposition~\ref{prop:arch}). So the period matrix of the Landau--Ginzburg model is the projected $S$-matrix with its columns rescaled by values of $\Gamma$ at the $U(1)$ charges. In Section~\ref{sec:crys} we use these periods to compute periods at the Gepner point.

Over a finite field the integral becomes an exponential sum, which is a sum of Gauss sums (Lemma~\ref{lem:finite}). Over $\Q_p$ the additive character can be replaced by Dwork's splitting function \cite{Dwork60,Koblitz80}, and the Gross--Koblitz formula \cite{GrossKoblitz79} writes each of these Gauss sums as a power of $\pi$ times a value of $\Gamma_p$ at the same $U(1)$ charge (Proposition~\ref{prop:twocompletions}). These values are the coefficients $\gamma_p(\ba)$ of the crystalline Frobenius in Definition~\ref{def:gamma-p}. The comparison is a special case of the analogy between the formula of Chowla and Selberg and the formula of Gross and Koblitz \cite{Gross78,GrossKoblitz79,Ogus90}. In the language of Fres\'an and Jossen \cite{FresanJossen}, the period and the Gauss sum are two realizations of the exponential motive of $(\mathbb A^1,x^h)$ (Subsection~\ref{sec:expmot-sub}).

\subsection{Archimedean amplitude}\label{sec:arch-sub}
\begin{any}
Let $h\ge2$. For $M\in\Z/h\Z$ let $R_M=\{re^{2\pi iM/h}:r\ge0\}$ be the ray of angle $2\pi M/h$, and let $\gamma_M=R_{M+1}-R_M$ be the boundary of the wedge between two consecutive rays. For $1\le a\le h-1$ the \emph{archimedean amplitude} is
\begin{equation}
Z_\infty(M,a)=\int_{\gamma_M}x^{a-1}e^{-x^h}\,dx .
\end{equation}
It is the period of the chiral primary $x^{a-1}$ over the Landau--Ginzburg brane $\gamma_M$ \cite{HIV00}.
\end{any}

\begin{proposition}\label{prop:arch}
For $1\le a\le h-1$ and $M\in\Z/h\Z$,
\begin{equation}
Z_\infty(M,a)=i\,\Gamma\Big(\frac ah\Big)\,\St_{(0,2M+1),\rho(a)} .
\end{equation}
\end{proposition}

\begin{proof}
On the ray $R_N$ the substitution $u=x^h$ gives $\int_{R_N}x^{a-1}e^{-x^h}dx=\frac1h\Gamma(\frac ah)\zeta_h^{Na}$. Hence $Z_\infty(M,a)=\frac1h\Gamma(\frac ah)\big(\zeta_h^{a(M+1)}-\zeta_h^{aM}\big)$, and $\zeta_h^{a(M+1)}-\zeta_h^{aM}=2i\sin(\pi a/h)\,e^{\pi ia(2M+1)/h}=ih\,\St_{(0,2M+1),\rho(a)}$ by Definition~\ref{def:labels}.
\end{proof}

\subsection{Finite field amplitude}\label{sec:finite-sub}

\begin{any}
In this subsection $\xi$ and $\vartheta$ are characters of $\F_q^\times$. The \emph{finite field amplitude} is the exponential sum
\begin{equation}
G_h(\xi)=\sum_{x\in\F_q^\times}\xi(x)\,\mathbf e_q(x^h).
\end{equation}
One should think of it as the finite field version of $Z_\infty$. It is obtained from $Z_\infty$ by replacing $e^{-x}$ by the additive character $\mathbf e_q$, the brane by $\F_q^\times$ and $x^{a-1}$ by $\xi$.
\end{any}

\begin{lemma}\label{lem:finite}
$G_h(\xi)=\sum_{\vartheta^h=\xi}g(\vartheta)$, where the sum runs over the characters $\vartheta$ of $\F_q^\times$ with $\vartheta^h=\xi$. The same holds with $\mathbf e_q$ replaced by any nontrivial additive character of $\F_q$.
\end{lemma}

\begin{proof}
The sum of $\xi(x)$ over the solutions $x\in\F_q^\times$ of $x^h=u$ is $\sum_{\vartheta^h=\xi}\vartheta(u)$ (compare \cite[Chap.~8, \S1]{IrelandRosen90} and \cite[Chap.~1]{BEW98}). Multiply by $\mathbf e_q(u)$ and sum over $u\in\F_q^\times$.
\end{proof}

\subsection{\texorpdfstring{$p$}{p}-adic amplitude}\label{sec:padic-sub}

\begin{any}
In this subsection $p$ is odd. The $p$-adic version of the amplitude needs more input, since $e^{-x}$ does not converge on the $p$-adic unit disc. Over $\Q_p$ we therefore replace $e^{-x}$ by Dwork's splitting function $\theta$ of Definition~\ref{def:theta}, and the brane by the set $\mu_{p-1}\subset\Z_p$ of Teichm\"uller points (Subsection~\ref{sec:padic}). By Proposition~\ref{prop:dwork-facts}(iii), $\theta$ restricts on $\mu_{p-1}$ to the additive character $\mathbf e_\pi$ of $\F_p$. Hence, for $e\in\Z$, the \emph{$p$-adic amplitude} is
\begin{equation}
Z_p(e)=\sum_{x\in\mu_{p-1}}x^e\,\theta(x^h)=\sum_{x\in\F_p^\times}\Teich(x)^e\,\mathbf e_\pi(x^h)=\sum_{\vartheta^h=\Teich^e}g_\pi(\vartheta)
\end{equation}
by Lemma~\ref{lem:finite}, where $g_\pi$ is the Gauss sum with respect to $\mathbf e_\pi$ (Theorem~\ref{thm:GK}). This is Dwork's description of Gauss sums \cite{Dwork60}, see also \cite[Chap.~III]{Koblitz80}.
\end{any}

\subsection{Comparison of amplitudes}

\begin{figure}[htbp]
\centering

\begin{tikzpicture}[>=Stealth]
\begin{scope}
\fill[blue!7] (0,0) -- (2.3,0) arc (0:120:2.3) -- cycle;
\foreach \ang/\n in {0/0,120/1,240/2}{
  \draw[gray!70,thick] (0,0) -- (\ang:2.5);
  \node[gray!50!black] at (\ang:2.9) {$R_{\n}$};
}
\draw[very thick,red!70!black,->] (2.3,0) -- (1.0,0);
\draw[very thick,red!70!black] (1.05,0) -- (0,0);
\draw[very thick,red!70!black,->] (0,0) -- (120:1.25);
\draw[very thick,red!70!black] (120:1.2) -- (120:2.3);
\node[red!70!black] at (60:1.25) {$\gamma_0$};
\fill (0,0) circle (1.3pt);

\node[font=\small] at (0,3.25) {\textcolor{black}{Lefschetz thimble over $\C$}};
\end{scope}
\draw[->,thick] (3.2,0.2) -- (5.0,0.2);
\node[font=\footnotesize,align=center] at (4.1,0.85) {$e^{-t}\rightsquigarrow\theta(t)$};

\begin{scope}[xshift=7.9cm]
\draw[gray!50,dashed] (0,0) circle (1.7);
\foreach \k/\r in {0/1,1/3,2/2,3/6,4/4,5/5}{
  \fill[red!70!black] (\k*60:1.7) circle (2.2pt);
  \node[font=\small] at (\k*60:2.15) {$\widetilde{\r}$};
}
\node[font=\small] at (0,0) {$\mu_6\subset\Z_7$};

\node[font=\small] at (0,3.25) {\textcolor{black}{Teichm\"uller points over $\Q_7$}};
\end{scope}
\end{tikzpicture}
\caption{Left, the wedge brane $\gamma_0=R_1-R_0$ of $W=x^3$, the boundary of the shaded wedge. Right, the six Teichm\"uller points of $\Z_7$, drawn schematically and labelled by the residues they lift. The archimedean integral produces $\Gamma(a/3)$ times an $S$-matrix entry (Proposition~\ref{prop:arch}), and the $p$-adic sum produces Gauss sums, which are $p$-adic Gamma values by the Gross--Koblitz formula (Proposition~\ref{prop:twocompletions}).}\label{fig:amplitudes}

\end{figure}
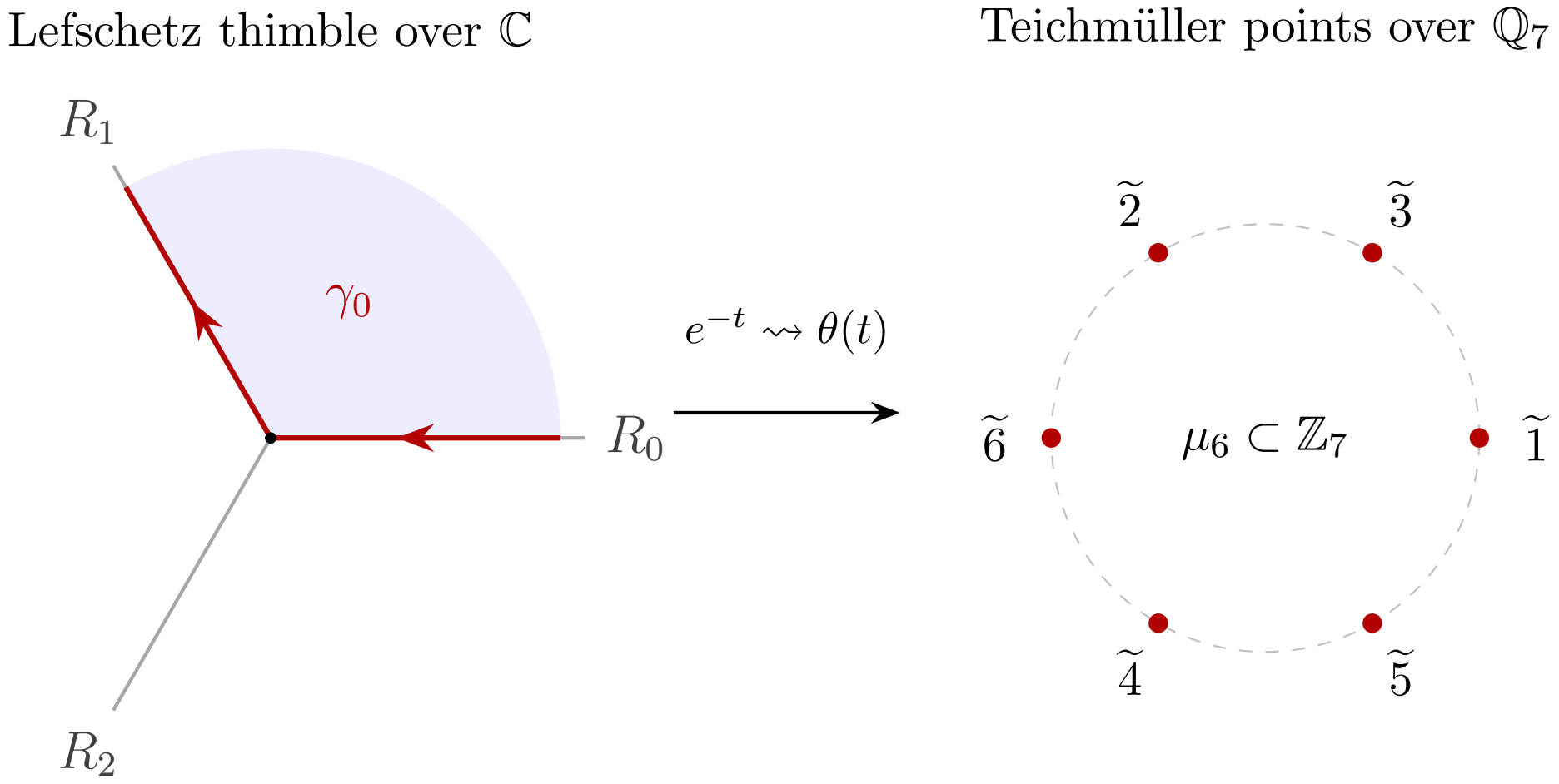

\begin{proposition}\label{prop:twocompletions}
Let $p\equiv1\pmod h$ and $1\le b\le h-1$. Then $Z_\infty(M,b)=i\,\Gamma(\frac bh)\,\St_{(0,2M+1),\rho(b)}$, and the summand $\vartheta=\Teich^{-b(p-1)/h}$ of $Z_p(0)$ is
\begin{equation}
g_\pi\big(\Teich^{-b(p-1)/h}\big)=-\pi^{b(p-1)/h}\,\Gamma_p\Big(\frac bh\Big).
\end{equation}
\end{proposition}

\begin{proof}
The first statement is Proposition~\ref{prop:arch}. The second is the Gross--Koblitz formula (Theorem~\ref{thm:GK}) with $f=1$ and $k=b(p-1)/h$.
\end{proof}

\begin{any}
The same $U(1)$ charge $b/h$ appears as the argument of $\Gamma$ on one side and of $\Gamma_p$ on the other. To pass from these one-variable sums to the Frobenius eigenvalues of the Fermat variety, one takes the product over the factors, divides by $q$ and multiplies by $(-1)^d$ (Theorems~\ref{thm:lines} and~\ref{thm:crys}).
\end{any}

\begin{remark}
The symmetry $x\mapsto\zeta_hx$ preserves the set $\mu_{p-1}$ of Teichm\"uller points, but it does not preserve a wedge brane. For this reason $Z_\infty(M,b)$ is a single value of $\Gamma$ times an entry of $\St$, while $Z_p(e)$ is a sum of $h$ Gauss sums, one for each character $\vartheta$ with $\vartheta^h=\Teich^e$. Summing archimedean wedges with $\Z/h\Z$-weights selects a single sector on the archimedean side:
\begin{equation}
\sum_M\zeta_h^{-sM}\int_{\gamma_M}x^{b-1}e^{-x^h}dx=\frac1h\Gamma(\tfrac bh)(\zeta_h^b-1)\sum_M\zeta_h^{(b-s)M}=\Gamma(\tfrac bh)(\zeta_h^b-1)\,\delta_{b\equiv s}.
\end{equation}

\end{remark}

\subsection{Exponential motives of Landau--Ginzburg models}\label{sec:expmot-sub}

\begin{any}[Exponential motives]
There is a natural framework in which the amplitudes studied in this section ``co-exist". Fres\'an and Jossen construct a $\Q$-linear Tannakian category of exponential motives over a number field $k$ \cite{FresanJossen}. To a variety $Y$ over $k$ with a regular function $f$ they attach motives $H^n(Y,f)$ with the following realizations.
\begin{enumerate}[label=\textup{(\alph*)}]
\item The rapid decay homology $H_n^{\mathrm{rd}}(Y(\C),f)$. This is the homology of $Y(\C)$ relative to the region where $\mathrm{Re}\,f$ is large.
\item The twisted de Rham cohomology $H^n_\dR(Y,f)$, which is the cohomology of the complex $(\Omega^\bullet_Y,d-df\wedge)$.
\item The period pairing $(\gamma,\omega)\mapsto\int_\gamma e^{-f}\omega$ between (a) and (b).
\item An $\ell$-adic realization, whose Frobenius traces at primes of good reduction are exponential sums \cite{Deligne77}.
\end{enumerate}
\end{any}

\begin{any}[The case of one variable]
For $(\mathbb A^1,x^h)$ over $\Q$ these realizations are the objects of this section. The group $H_1^{\mathrm{rd}}(\C,x^h)$ has rank $h-1$. It is spanned by the wedges $\gamma_M$ with the single relation $\sum_M\gamma_M=0$, and $\gamma_M\mapsto w_M$ identifies it with $V^{(k)}_\Z$ (Proposition~\ref{prop:LGlattice} and \cite{HIV00}). The twisted de Rham cohomology $H^1_\dR(\mathbb A^1,x^h)$ has the basis $x^{a-1}dx$, $1\le a\le h-1$, given by the chiral ring. By Proposition~\ref{prop:arch} the period matrix is $\big(i\,\Gamma(a/h)\,\St_{(0,2M+1),\rho(a)}\big)_{M,a}$.

Over $\F_q$ with $q\equiv1\pmod h$, the $\ell$-adic realization splits under $\mu_h$ into the lines of the nontrivial characters $\vartheta$ with $\vartheta^h=\mathbf 1$, and Frobenius acts on the line of $\vartheta$ by $-g(\vartheta)$ \cite[Sommes trig.]{Deligne77}. The $p$-adic realization is Dwork's cohomology of $(\mathbb A^1,\pi x^h)$ \cite{Dwork62,AdolphsonSperber89}. Boyarsky computed its Frobenius in the basis $x^{a-1}dx$ in terms of $\Gamma_p$, which gives a cohomological proof of the Gross--Koblitz formula \cite{Boyarsky80}. Proposition~\ref{prop:twocompletions} is this formula on one line.
\end{any}

\begin{any}[Several variables]
For $W=\sum_ix_i^{h_i}$ the motive $H^r(\mathbb A^r,W)$ is the tensor product of the motives of the factors, by the Thom--Sebastiani theorem \cite{SebastianiThom71,FresanJossen}. The diagonal group $\mu_m$ acts on it, and its invariant part has the labels $\cR(\bk)$ (Proposition~\ref{prop:VQ}). Through Griffiths' residues \cite{Griffiths69,Dolgachev82} and the Laplace transform of Remark~\ref{rmk:CS}, this invariant part is related to $H^d_{\mathrm{prim}}(X)$, with a Tate twist and the factor $1/\Gamma(|w\ba|)$ on the line of $\ba$. We will not prove a comparison of motives in this paper.
\end{any}

\subsection{Comparison with Tate's thesis}\label{sec:tate-sub}

\begin{any}
Since we have now met Gauss sums as local integrals, it is natural to ask how much of Tate's thesis can be seen in the conformal field theory. Let us first recall the setup. By Proposition~\ref{prop:shapiro}, Theorem~\ref{thm:etale} and the inductivity of $L$-functions, the $L$-function of the primitive cohomology factors over the Galois orbits $O\subset\cR(\bk)$:
\begin{equation}
L\big(H^d_{\mathrm{prim}}(X),s\big)=\prod_OL(\mathcal J_{\mathbf B_O},s).
\end{equation}
Here $L(\mathcal J_{\mathbf B_O},s)$ is the Hecke $L$-function of the character $\mathcal J_{\mathbf B_O}$ of $K_O=\Q(\zeta_{m_O})$, and its degree over $\Q$ is $[K_O:\Q]=|O|$.

Tate expressed such an $L$-function as an integral over the id\`ele group of $K_O$ and obtains its continuation and functional equation from local integrals at each place and from Poisson summation on $\mathbb A_{K_O}/K_O$ \cite{Tate67,RamakrishnanValenza99}. The local constants of the functional equation are treated in \cite{Deligne73,Tate79}. We now go through these ingredients one by one and ask which of them have a counterpart in the Gepner model.
\end{any}

\begin{any}[Characters and labels]
The label $\ba_O$ determines the character $\mathcal J_{\mathbf B_O}$. The characters attached to the other labels of $O$ are its conjugates under $\Gal(K_O/\Q)\cong(\Z/m_O\Z)^\times$. This group acts on $O$ by multiplication, which is the permutation of lines implemented by the descent operators.
\end{any}

\begin{any}[Euler factors at $p\nmid m$]
The cycles of multiplication by $p$ on $O$ correspond to the primes $\fq$ of $K_O$ above $p$, and the length $f_C$ of a cycle is the residue degree of its prime. Tate's local factor at $\fq$ is $(1-\mathcal J_{\mathbf B_O}(\fq)N\fq^{-s})^{-1}$ with $N\fq=p^{f_C}$. By Theorem~\ref{thm:etale} the product over the primes above $p$ is
\begin{equation}
\prod_C\big(1-(-1)^dj_{p^{f_C}}(w\ba_C)\,p^{-f_Cs}\big)^{-1}=\det\big(1-\rho^{\mathcal G}_\ell(\Frob^{\mathrm{geom}}_p)\,p^{-s}\mid V_O\big)^{-1}.
\end{equation}

So the decomposition of $p$ in $K_O$ is the cycle structure of $\Phi_p$ on $O$. In particular, $p$ splits completely in $K_O$ if and only if $\Phi_p$ fixes every line of $O$. For $p\equiv1\pmod m$ the local factor is $\det(1-D_p\,p^{-s}\mid V_O)^{-1}$ with the symmetry defect $D_p$ of Proposition~\ref{prop:defect}.
\end{any}

\begin{any}[The factor at infinity]
By Stickelberger's theorem (Fact~\ref{fact:weil-hecke}), the infinity type of $\mathcal J_{\mathbf B_O}$ is given by the charges $\qd(s\ba_O)$, $s\in(\Z/m\Z)^\times$. The line of $\ba$ has Hodge type $(d-\qd(\ba),\qd(\ba))$, and $\qd(-\ba)=d-\qd(\ba)$. Complex conjugation moves the line of $\ba$ to the line of $-\ba$, so on ground states it acts as charge conjugation.

By Serre's description of the archimedean factor in terms of Hodge numbers \cite{Serre70}, the factor at infinity of $L(H^d_{\mathrm{prim}}(X),s)$ is
\begin{equation}
\Gamma_\infty(s)=\prod_{\{\ba,-\ba\},\ \ba\ne-\ba}\Gamma_\C\big(s-\min(\qd(\ba),d-\qd(\ba))\big)\cdot\prod_{\ba=-\ba}\Gamma_\R\big(s-\tfrac d2+\epsilon_\ba\big).
\end{equation}
Here $\Gamma_\R(s)=\pi^{-s/2}\Gamma(s/2)$ and $\Gamma_\C(s)=2(2\pi)^{-s}\Gamma(s)$, and $\epsilon_\ba\in\{0,1\}$ is determined by the sign by which complex conjugation acts on a self-conjugate line. A label with $\ba=-\ba$ has $a_i=h_i/2$ for all $i$.

Thus the $U(1)$ charges and charge conjugation already determine the factor at infinity, while the Euler factors and the root number need arithmetic input.
\end{any}

\begin{any}[Ramified places]
If $p\mid m$, multiplication by $p$ is not a permutation of the labels, and there is no descent operator $\Phi_p$. These are the only primes at which the characters $\mathcal J_{\mathbf B_O}$ can ramify (Fact~\ref{fact:weil-hecke}). Their local factors and conductor exponents are not determined by the Gepner data. For Fermat curves they follow from the stable reduction computed by Coleman and McCallum \cite{ColemanMcCallum88}, and the conductors of Jacobi sum Hecke characters are studied by Miki \cite{Miki94}.
\end{any}

\begin{any}[Galois backgrounds]
The twisted models of Subsection~\ref{sec:defect-sub} are twists by Hecke characters of finite order. Over $\Q(\zeta_m)$ the class $\kappa_{\mathbf c}$ restricts to a homomorphism. By Kummer theory and Artin reciprocity it corresponds to a character of finite order of the id\`ele class group of $\Q(\zeta_m)$, which at primes $\fp\nmid mc_1\cdots c_r$ is given by the power residue symbols of the $c_i$ \cite{Neukirch99}.

By the proof of Proposition~\ref{prop:twisted-defect}, the eigenvalue of Frobenius at $\fp$ on the line of $w\ba$ for the model $X_{\mathbf c}$ is $\mathcal J_{w\ba}(\fp)\prod_i\big(\tfrac{c_i}{\fp}\big)_{h_i}^{-a_i}$. Here $(\tfrac{c}{\fp})_h$ is the $h$-th power residue symbol in the normalization of Notation~\ref{not:residue} \cite{Weil49}. At a split prime the second factor is the eigenvalue of the holonomy $g_{\mathbf c,p}^{-1}$ on $e_\ba$.

In Tate's language the diagonal model corresponds to the trivial character. For other $\mathbf c$ the character can also ramify at the primes dividing the $c_i$, and at these primes we have no description of Frobenius by defects.
\end{any}

\begin{any}[Local integrals]
Let $F_v$ be a local field, $\psi_v$ a nontrivial additive character and $\chi_v$ a quasi-character of $F_v^\times$. The local functional equation of Tate's thesis contains a factor $\rho(\chi_v)$, which is formally the Mellin transform $\int_{F_v^\times}\psi_v(x)\chi_v(x)\,d^\times x$ of the additive character \cite{Tate67}.
\begin{enumerate}[label=\textup{(\alph*)}]
\item For $F_v=\R$ and $\chi_v=|\cdot|^s$ the factor is $2(2\pi)^{-s}\cos(\pi s/2)\Gamma(s)$.
\item If $F_v$ is non-archimedean with residue field $\F_q$ and $\chi_v$ is tamely ramified, then $\rho(\chi_v)$ is, up to a power of $q$ and a value of $\chi_v$, the Gauss sum of the character that $\chi_v$ induces on $\mathcal O_v^\times/(1+\mathfrak p_v)\cong\F_q^\times$ \cite{Tate67,Tate79}.
\end{enumerate}

The amplitudes studied in this section are integrals of this form in which the additive character is composed with $W$. Proposition~\ref{prop:arch} gives $\Gamma(b/h)$ times an entry of $\St$, Lemma~\ref{lem:finite} gives a sum of Gauss sums, and Proposition~\ref{prop:twocompletions} compares the two through the Gross--Koblitz formula.
\end{any}

\begin{any}[Poisson summation]
Tate obtains the functional equation from Poisson summation on $\mathbb A_{K_O}/K_O$. Hecke had obtained it from the inversion formulas of theta series attached to $K_O$ \cite{Hecke18,Hecke20}.
\begin{enumerate}[label=\textup{(\alph*)}]
\item Consider an orbit of two ground states with $K_O$ imaginary quadratic and $\qd(\ba)\ne\qd(-\ba)$. Here the theta series is the CM newform $f_\psi$ of Fact~\ref{fact:hecke}, a function of one variable $\tau$, and the functional equation is its transformation under $\tau\mapsto-1/(N\tau)$. Kondo and Watari realize forms of this kind as sums over states of a rational torus model, weighted by $q^{L_0-c/24}$ and with an insertion \cite{KW19}. It seems likely that the inversion formula of the theta series is part of the modular transformation of the torus amplitude in this realization, but we do not know how the level $N$ enters.
\item When $|O|=2g>2$, the theta series of $K_O$ is a Hilbert modular form in $g$ variables over the real subfield $F_O$ of $K_O$, and its $g$-fold Mellin transform produces $N_{K_O/\Q}(\alpha)^{-s}$. A torus amplitude has one modular variable, and its energy $L_0$ is additive over the factors of a tensor product. The restriction of the Hilbert modular form to the diagonal has the trace $\mathrm{Tr}_{F_O/\Q}(\alpha\bar\alpha)$ in the exponent, and its Mellin transform has no Euler product.
\end{enumerate}
For $|O|>2$ we do not know a counterpart of the global part of Tate's thesis in the conformal field theory setting, and we leave this as an open question.
\end{any}

\section{Periods and crystalline Frobenius}\label{sec:crys}
We now study applications of the amplitudes of Section~\ref{sec:dwork}. At the Gepner point the archimedean amplitudes give the periods of $X$ up to algebraic factors (Subsections~\ref{sec:period-sub} and~\ref{sec:cubic-sub}), in accordance with the formula of Chowla and Selberg and its extension to Fermat varieties \cite{ChowlaSelberg67,Gross78,Anderson89}. Replacing $\Gamma$ by $\Gamma_p$ gives the coefficients of a crystalline Frobenius on $V_\Q\otimes W(\F_q)[1/p]$ (Subsections~\ref{sec:crys-sub} and~\ref{sec:cris-real-sub}). That the crystalline Frobenius of a Fermat variety acts on its eigenlines by Jacobi sums is due to Katz \cite{Katz81}, and Coleman described the Frobenius matrices of Fermat curves through $\Gamma_p$ \cite{Coleman87,Coleman90}. The point here is that this Frobenius can be written on the lattice of Cardy charges, and that its permutation part is given by the very same descent operators that we encountered in Section~\ref{sec:cardy}.

\subsection{Period map at a Gepner point}\label{sec:period-sub}

\begin{any}
Recall that the archimedean amplitude pairs a chiral primary with a Cardy brane. If we do this for all branes in $V_\Z$, we get a period vector, and a good test of the formalism is whether we can recover the modulus of the torus from it in our two elliptic examples. As we shall see, we can do this.

We denote by $\Pi(v)$ the archimedean amplitude of Proposition~\ref{prop:arch}, taken as a product over the factors and extended linearly to $v\in V_\Z$.
\end{any}

\begin{proposition}\label{prop:period-map}
\begin{enumerate}[label=\textup{(\roman*)}]
\item For $(1,1,1)$, the amplitude of the chiral primary $1$, that is, of the line $(1,1,1)$, on the tensor product of wedge branes with $\sum M_i=s$ is
\begin{equation}
\Pi(b_s)=i^3\Gamma(\tfrac13)^3S_{A,(1,1,1)}=i\,3^{-3/2}\Gamma(\tfrac13)^3\omega^s .
\end{equation}
Hence $\Pi(b_1)/\Pi(b_0)=\omega$, and the period lattice $\Pi(V_\Z)$ is $i3^{-3/2}\Gamma(\frac13)^3(\Z+\Z\omega)$, the period lattice of the elliptic curve with $j=0$.\footnote{Another way to see this is that the Eisenstein series $E_4$ vanishes at $\omega$.}
\item For $(2,2,0)$,
\begin{equation}
\Pi(b_s)=i^3\Gamma(\tfrac14)^2\Gamma(\tfrac12)S_{A,(1,1,1)}=\tfrac i8\Gamma(\tfrac14)^2\sqrt\pi\;i^s .
\end{equation}
Hence $\Pi(b_1)/\Pi(b_0)=i$, the period ratio of a curve whose Jacobian has $j=1728$.
\end{enumerate}
\end{proposition}

\begin{proof}
For a product of Landau--Ginzburg models, the amplitude of $\prod x_i^{a_i-1}$ on a product of wedges is the product of the one-variable amplitudes. By Proposition~\ref{prop:arch}, these are $i\,\Gamma(a_i/h_i)\St_{(0,2M_i+1),\rho(a_i)}$. Multiplying them gives $i^3\prod_i\Gamma(a_i/h_i)\,S_{A,\ba}$. It remains to insert $S_{A,(1,1,1)}=-3^{-3/2}\omega^s$ (Subsection~\ref{sec:ex-111}), respectively $S_{A,(1,1,1)}=-\frac18i^s$ (Subsection~\ref{sec:ex-220}), and to use $i^3=-i$.
\end{proof}

\begin{any}
Two features of Proposition~\ref{prop:period-map} deserve comment. First, in both cases the ratio of periods is the generator of the shift action on $V_\Z$, which is multiplication by $\omega$, respectively by $i$. Second, the transcendental factor is a product of Gamma values at the $U(1)$ charges, namely $\Gamma(\frac13)^3$ and $\Gamma(\frac14)^2\Gamma(\frac12)$. These are the Chowla--Selberg periods \cite{ChowlaSelberg67} of $\Q(\sqrt{-3})$ and $\Q(i)$.

Together with $\chi_G(b_0,b_1)=1$ (Subsection~\ref{sec:pairing}), the modular data therefore determine the complex torus with its lattice and an alternating form on it. As we have stressed before, they do not determine a model over $\Q$. For example, the curves $x^3+y^3+z^3=0$ and $x^3+y^3+3z^3=0$ of Subsection~\ref{sec:arith-input} have the same period ratio.
\end{any}

\subsection{Periods of the Fermat cubic}\label{sec:cubic-sub}

\begin{any}
By Proposition~\ref{prop:arch}, the archimedean amplitude pairs the chiral primary $\prod_ix_i^{a_i-1}$ with a product of wedge branes and gives $i^r\prod_i\Gamma(a_i/h_i)\,\St_{A,\ba}$. The Gamma factors are transcendental, while the factor $\St_{A,\ba}\in\Q(\zeta_N)$ is algebraic.

To get actual periods of a Calabi--Yau hypersurface we need one more step. One passes from the Landau--Ginzburg pairing to the period of the residue form by a Laplace transform in the overall scale of $x$. This transform divides by $\Gamma(|w\ba|)$ (Rohrlich's appendix to \cite{Gross78}, see also \cite{Anderson89}). In the simplest case this is the following computation of Rohrlich.
\end{any}

\begin{any}\label{any:CS-cubic}
For the Fermat curve $x^m+y^m=1$ the periods of the form $x^{r-1}y^{s-m}dx$ lie in $(1-\zeta_m^r)(1-\zeta_m^s)\frac1mB(\frac rm,\frac sm)\,\Z[\zeta_m]$, where $B$ is the Beta function (Rohrlich's appendix to \cite{Gross78}). For the Fermat cubic, with $m=3$, $r=s=1$ and the holomorphic form $dx/y^2$, the reflection formula gives
\begin{equation}
(1-\omega)^2\,\tfrac13B(\tfrac13,\tfrac13)=-3\omega\cdot\frac{\sqrt3}{6\pi}\Gamma(\tfrac13)^3 .
\end{equation}
\end{any}

\begin{remark}\label{rmk:CS}
This period is $\Gamma(\frac13)^3/\pi$ times an algebraic number. It is instructive to see where each piece comes from. The three factors $\Gamma(a_i/h_i)=\Gamma(\frac13)$ come from the three Landau--Ginzburg factors. The factor $1/\Gamma(|\ba|/3)=1/\Gamma(1)$, together with the $2\pi i$ of the residue, produces the factor $\pi^{-1}$. This is the Chowla--Selberg formula \cite{ChowlaSelberg67} for $\Q(\sqrt{-3})$, the CM field of the Fermat cubic.

In general one has to keep track of the normalizations of the Laplace transform and of the residue map, including the factors of $2\pi i$, which we have not done.
\end{remark}

\begin{proposition}\label{prop:CS-K3}
The Landau--Ginzburg pairings of the transcendental lines of the cubic model and of the K3 model involve, respectively,
\begin{equation}
\Gamma(\tfrac13)^3\ \ \text{and}\ \ \Gamma(\tfrac16)^3\Gamma(\tfrac12)=\frac{3\sqrt3}{2}\,\pi\Big(\frac{\Gamma(\frac13)^3}{\pi}\Big)^2 .
\end{equation}
So, up to algebraic factors and powers of $\pi$, the K3 period is the square of the period of the Fermat cubic. We will find the same relation $\psi_3=\psi_2^2$ between the Hecke characters in Section~\ref{sec:forms}.
\end{proposition}

\begin{proof}
For $(1,1,1)$ the line $(1,1,1)$ gives $\prod_i\Gamma(a_i/h_i)=\Gamma(\frac13)^3$, and for $(4,4,4,0)$ the line $(1,1,1,1)$ gives $\Gamma(\frac16)^3\Gamma(\frac12)$ (Proposition~\ref{prop:arch}). Legendre's duplication formula at $z=\frac16$ and the reflection formula give $\Gamma(\frac16)=2^{-1/3}\sqrt3\,\pi^{-1/2}\Gamma(\frac13)^2$, and the identity follows.
\end{proof}

\subsection{Crystalline Frobenius on chiral ring lines}\label{sec:crys-sub}

\begin{any}
We now turn to the $p$-adic side of the story. Let $p\nmid m$, let $q=p^f\equiv1\pmod m$, and let $K=W(\F_q)[1/p]$. Here $W(\F_q)$ is the ring of Witt vectors of $\F_q$ (Subsection~\ref{sec:padic}), and $\sigma$ is the automorphism of $K$ that lifts $x\mapsto x^p$ on $\F_q$.

The crystalline cohomology $H^d_\cris(F_{\F_q}/W(\F_q))\otimes K$ is a $K$-vector space with a $\sigma$-semilinear Frobenius $\varphi$. Its $f$-th iterate $\varphi_q=\varphi^f$ is $K$-linear. The theorem of Berthelot and Ogus \cite{BerthelotOgus78} identifies this space with $H^d_\dR(F/K)$, which carries the Hodge filtration and the Griffiths basis $\omega_\ba$ of residue forms of the chiral primaries.
\end{any}

\begin{theorem}[Katz \cite{Katz81}]\label{thm:crys}
Let $j_q$ be computed with $\chi_{q,1/m}=\Teich^{(q-1)/m}$. Then $\varphi_q(\omega_\ba)=(-1)^dj_q(\ba)\,\omega_\ba$, and
\begin{equation}
(-1)^dj_q(\ba)=(-1)^{d+r+E}p^{E-f}\prod_{\nu=0}^{f-1}\prod_{i=1}^r\Gamma_p\Big(\Big\langle\frac{-p^\nu a_i}m\Big\rangle\Big),\ \ \ E=\sum_{\nu<f}|-p^\nu\ba| .
\end{equation}
\end{theorem}

\begin{proof}
Since $q\equiv1\pmod m$, the characters of $\mu_m^r$ take values in $\mu_m(W(\F_q))$. So the argument of Theorem~\ref{thm:lines} applies to crystalline cohomology, with Berthelot's crystalline Lefschetz formula \cite{Berthelot74,KatzMessing74} in place of the $\ell$-adic one. The $\ba$-line of $H^d_\dR$ is spanned by $\omega_\ba$, on which $\mu_m^r$ acts by $\ba$ \cite{Griffiths69}. This gives the eigenvalue.

To get the formula we apply the Gross--Koblitz formula (Theorem~\ref{thm:GK}) to each factor of $j_q(\ba)=q^{-1}\prod_ig(\chi_{q,a_i/m})$. Here $\chi_{q,a_i/m}=\Teich^{-k_i}$ with $k_i=(m-a_i)(q-1)/m$, so that $p^\nu k_i/(q-1)\equiv-p^\nu a_i/m\pmod1$. The powers of $\pi$ combine to $\pi^{(p-1)E}=(-p)^E$.
\end{proof}

\begin{corollary}[Newton slopes]\label{cor:slopes}
In the situation of Theorem~\ref{thm:crys}, with $v_p(p)=1$,
\begin{equation}
v_p\big(j_{p^f}(\ba)\big)=E-f=\sum_{s=0}^{f-1}\big(d-\qd(p^s\ba)\big).
\end{equation}
So the normalized Newton slope on the line of $\ba$ is $\frac1f\sum_{s<f}(d-\qd(p^s\ba))$, the average of the Hodge co-degrees $d-\qd$ over the $p$-orbit of $\ba$.
\begin{enumerate}[label=\textup{(\roman*)}]
\item If $p\equiv1\pmod m$, the slope equals $d-\qd(\ba)$ for every line, and the Newton polygon equals the Hodge polygon.
\item At other primes the two polygons can differ. For the mirror block of the quintic at $p\equiv4\pmod5$, Proposition~\ref{prop:gk-nonsplit} gives $v_p(j_{p^2}(t\one))=3$, that is, slope $3/2$ on all four lines, while the Hodge slopes are $0,1,2,3$.
\end{enumerate}
\end{corollary}

\begin{proof}
For every $\mathbf b\in\mathfrak A$ we have $|{-\mathbf b}|-1=(r-|\mathbf b|)-1=d-\qd(\mathbf b)$. We apply this to $\mathbf b=p^s\ba$ and use $E-f=\sum_{s<f}(|{-p^s\ba}|-1)$.
\end{proof}

\begin{any}
As a consistency check, note that in all cases the Newton polygon lies on or above the Hodge polygon, as Mazur's theorem requires \cite{Mazur72,Ogus94}.
\end{any}

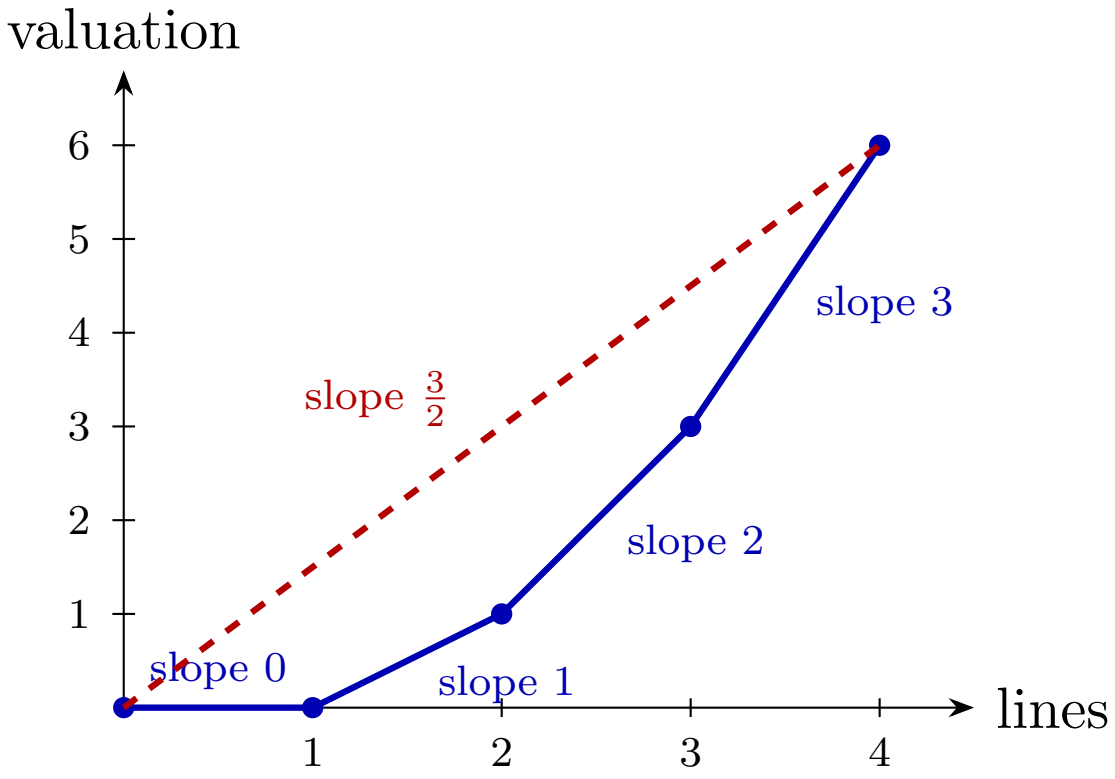
\begin{figure}[htbp]
\centering

\begin{tikzpicture}[>=Stealth,x=1.25cm,y=0.62cm]
\draw[->] (0,0) -- (4.5,0) node[right,font=\small] {lines};
\draw[->] (0,0) -- (0,6.8) node[above,font=\small] {valuation};
\foreach \i in {1,2,3,4}{\draw (\i,0.1) -- (\i,-0.1) node[below,font=\scriptsize] {$\i$};}
\foreach \j in {1,...,6}{\draw (0.06,\j) -- (-0.06,\j) node[left,font=\scriptsize] {$\j$};}
\draw[very thick,blue!70!black] (0,0) -- (1,0) -- (2,1) -- (3,3) -- (4,6);
\foreach \p in {(0,0),(1,0),(2,1),(3,3),(4,6)}{\fill[blue!70!black] \p circle (2pt);}
\node[blue!70!black,font=\scriptsize] at (0.5,0.4) {slope $0$};
\node[blue!70!black,font=\scriptsize,anchor=west] at (1.55,0.25) {slope $1$};
\node[blue!70!black,font=\scriptsize,anchor=west] at (2.55,1.75) {slope $2$};
\node[blue!70!black,font=\scriptsize,anchor=west] at (3.55,4.3) {slope $3$};
\draw[very thick,red!70!black,dashed] (0,0) -- (4,6);
\node[red!70!black,font=\scriptsize,anchor=east] at (1.85,3.3) {slope $\tfrac32$};

\end{tikzpicture}

\caption{Hodge and Newton polygons of the mirror block of the quintic. The slopes are the normalised $p$-adic valuations of the Frobenius eigenvalues on the four lines. At split primes they are the co-degrees $3-\qd$ given by the $U(1)$ charges, and at $p\equiv4\pmod5$ they are averaged over the $2$-cycles $\{\one,4\one\}$ and $\{2\one,3\one\}$ of Frobenius (Corollary~\ref{cor:slopes}, Example~\ref{ex:q11-crys}).}\label{fig:polygons}
\end{figure}
\begin{example}[$p=7$, Fermat cubic curve]\label{ex:crys}
Here $m=3$, $r=3$, $d=1$, $f=1$ and $\ba=(1,1,1)$. Then $\langle-a_i/3\rangle=\frac23$ and $E=|-\ba|=|(2,2,2)|=2$, so
\begin{equation}
(-1)^dj_7(1,1,1)=(-1)^{1+3+2}\,7\,\Gamma_7(\tfrac23)^3=7\cdot47^3\equiv-742\pmod{7^4}.
\end{equation}

So $j_7(1,1,1)\equiv742$, which equals $-1-3\,\Teich(2)$ modulo $7^4$. Since $\chi=\Teich^{2}$ sends the generator $3$ of $\F_7^\times$ to $\Teich(3)^2=\Teich(2)$, this is the value $-1-3\omega$ of Example~\ref{ex:p7} with $\omega\mapsto\Teich(2)$. Its valuation is $1=d-\qd(\ba)$, and $\omega_{(1,1,1)}$ is the holomorphic differential. On the line of $\omega_{(2,2,2)}$ we have $E=1$ and valuation $0$. So the Newton and Hodge polygons agree, and the curve is ordinary at $7$.
\end{example}

\begin{example}[$p=7$, transcendental line of the K3 model]
Here $m=6$, $r=4$, $d=2$, $f=1$ and $\ba=(1,1,1,3)$. Then $\langle-a_i/6\rangle=\frac56,\frac56,\frac56,\frac12$ and $E=|{-\ba}|=3$, and Theorem~\ref{thm:crys} gives
\begin{equation}
j_7(1,1,1,3)=(-1)^{r+E}\,7^{2}\,\Gamma_7(\tfrac56)^3\Gamma_7(\tfrac12)\equiv735\pmod{7^4}.
\end{equation}
Its valuation is $2=d-\qd(\ba)$. On the other hand $j_7(1,1,1,3)=\alpha^2=-5+3\omega$ with $\alpha=-2-3\omega$ (Proposition~\ref{prop:formC}). Under the embedding $\omega\mapsto\Teich(4)$, which is the embedding fixed by $\chi=\Teich$, one finds $-5+3\Teich(4)\equiv735\pmod{7^4}$. So the two computations agree.
\end{example}

\begin{proposition}[Gross--Koblitz at a nonsplit prime]\label{prop:gk-nonsplit}
Let $p\equiv4\pmod5$ and $q=p^2$. For the mirror block of the quintic, Theorem~\ref{thm:crys} gives $j_{q}(t\one)=p^3$ for $t=1,\dots,4$. This agrees with Proposition~\ref{prop:nonsplit}.
\end{proposition}

\begin{proof}
We take $t=1$ (the other values are its conjugates).
Here $f=2$ and $p\equiv-1\pmod5$, so $E=|{-\one}|+|{-p\one}|=|{-\one}|+|\one|=r=5$. The power of $p$ is $p^{E-f}=p^3$, and the sign is $(-1)^{r+E}=1$. For $a=1$ the two arguments of $\Gamma_p$ are $\langle-a/5\rangle=\frac45$ and $\langle-pa/5\rangle=\langle a/5\rangle=\frac15$. By the reflection formula the product of the Gamma factors is
\begin{equation}
\big(\Gamma_p(\tfrac45)\Gamma_p(\tfrac15)\big)^5=(-1)^{5x_0},\ \ x_0\in\{1,\dots,p\},\ \ x_0\equiv\tfrac15\pmod p .
\end{equation}
Since $p\equiv9\pmod{10}$, the number $x_0=\frac{p+1}5$ is even, so $j_q(\one)=p^3$.
\end{proof}

\begin{proposition}[Crystalline versus \'etale]\label{prop:crys-et}
In the situation of Theorem~\ref{thm:crys}, let $\ell\ne p$.
\begin{enumerate}[label=\textup{(\roman*)}]
\item We have $\det(1-T\varphi_q\mid H^d_\cris)=\det(1-T\rho_\ell(\Frob_q)\mid H^d_\et)$.
\item Let $\lambda$ be the eigenvalue of Frobenius on the line of $\ba$. Its $p$-adic valuation is given by Corollary~\ref{cor:slopes}, and $|\lambda|=q^{d/2}$ for every complex embedding.
\end{enumerate}
\end{proposition}

\begin{proof}
Part (i) is a theorem of Katz and Messing \cite{KatzMessing74}. For (ii), Theorem~\ref{thm:crys} gives the valuation, and Lemma~\ref{lem:gauss} gives $|g(\chi)|^2=q$. Hence $|j_q(\ba)|=q^{(r-2)/2}=q^{d/2}$ for every complex embedding.
\end{proof}

\begin{any}
The Jacobi sums enter the definition of $\rho_\ell$ in Theorem~\ref{thm:etale} as algebraic numbers in $\Z[\zeta_m]$. So the equality in Proposition~\ref{prop:crys-et}(i) is the only comparison between crystalline and \'etale cohomology that we need, apart from Remark~\ref{rmk:cris-ellp}.
\end{any}

\subsection{Crystalline realization from Gepner data}\label{sec:cris-real-sub}
\begin{any}[Filtered $\varphi$-modules]
We are now ready to build the crystalline realization out of Gepner data. Its natural home is the category of filtered $\varphi$-modules over $K$ in the sense of Fontaine \cite{FontaineLaffaille82,Fontaine94,BrinonConrad09}, with a $\sigma$-semilinear bijection $\varphi$ and a decreasing filtration with $\mathrm{Fil}^0D=D$ and $\mathrm{Fil}^{d+1}D=0$.
\end{any}

\begin{setting}\label{set:cris}
Throughout this subsection $p$ is an odd prime with $p\nmid m$, and $\ba$ denotes a Gepner label in $\cR(\bk)$, with Fermat character $w\ba$.
\begin{enumerate}[label=\textup{(\alph*)}]
\item The odd prime factors of $N=\mathrm{lcm}(4h_i)$ divide $m$, so also $p\nmid N$.
\item We fix $f\ge1$ with $p^f\equiv1\pmod N$, and we let $q=p^f$, $W=W(\F_q)$ and $K=W[1/p]$, with Frobenius automorphism $\sigma$.
\item The prime $\mathfrak P$ of Notation~\ref{not:residue} gives an embedding $\Q(\zeta_N)\subset K$, which sends a root of unity in $\mu_N$ to the Teichm\"uller lift of its reduction modulo $\mathfrak P$. So $\sigma$ restricts to $\sigma_p$ on $\Q(\zeta_N)$.
\item The coordinates of the vectors $e_\ba$ with respect to $V_\Q$ lie in $\Q(\zeta_N)$. Through this embedding the $e_\ba$ become a $K$-basis of $V_\Q\otimes K$.
\end{enumerate}
\end{setting}

\begin{definition}[Crystalline coefficients]\label{def:gamma-p}
For $\ba\in\cR(\bk)$ let
\begin{equation}
\gamma_p(\ba)=(-1)^{d-\qd(\ba)+1}\,p^{\,d-\qd(\ba)}\prod_{i=1}^r\Gamma_p\Big(1-\frac{a_i}{h_i}\Big)\ \in\ \Q_p .
\end{equation}
\end{definition}
\begin{any}
The arguments $1-a_i/h_i$ lie in $\Z_{(p)}\subset\Z_p$ because $p\nmid h_i$, and $\Gamma_p$ takes values in $\Z_p^\times$ (Lemma~\ref{lem:morita-facts}). So $v_p(\gamma_p(\ba))=d-\qd(\ba)$, which is the Hodge co-degree of the line of $\ba$. We emphasize that the coefficient $\gamma_p(\ba)$ depends only on the $U(1)$ charges $a_i/h_i$ of the factors and on the degree $\qd(\ba)$, so it is basically conformal field theory data evaluated $p$-adically.
\end{any}

\begin{lemma}\label{lem:gamma-product}
For every $\ba\in\cR(\bk)$ we have $\prod_{\nu=0}^{f-1}\gamma_p(p^\nu\ba)=(-1)^dj_q(w\ba)$, with $j_q$ computed as in Theorem~\ref{thm:crys}.
\end{lemma}

\begin{proof}
Let $\mathbf A=w\ba$.
\begin{enumerate}[label=\textup{(\roman*)}]
\item Since $1\le a_i\le h_i-1$, we have $\langle-A_i/m\rangle=\langle-a_i/h_i\rangle=1-a_i/h_i$. Therefore $|{-\mathbf A}|=r-\sum_ia_i/h_i=d-\qd(\ba)+1$, and
\begin{equation}
\gamma_p(\ba)=(-1)^{|-\mathbf A|}p^{|-\mathbf A|-1}\prod_i\Gamma_p(\langle-A_i/m\rangle).
\end{equation}
\item The same formula holds for $p^\nu\ba$, whose Fermat character is $p^\nu\mathbf A$ (Definition~\ref{def:orbits}). With $E=\sum_{\nu<f}|-p^\nu\mathbf A|$, the product over $\nu<f$ is therefore $(-1)^Ep^{E-f}\prod_\nu\prod_i\Gamma_p(\langle-p^\nu A_i/m\rangle)$.
\item Since $d+r=2r-2$ is even, this is the right side of Theorem~\ref{thm:crys} for $\mathbf A$.
\end{enumerate}
\end{proof}

\begin{definition}[Crystalline realization from Gepner data]\label{def:cris-construction}
Let $D^{\mathcal G}=V_\Q\otimes_\Q K$, and let $\Delta_p$ be the $K$-linear operator on $D^{\mathcal G}$ with $\Delta_pe_\ba=\gamma_p(\ba)e_\ba$.
\begin{enumerate}[label=\textup{(\roman*)}]
\item The \emph{Hodge filtration} is $\mathrm{Fil}^iD^{\mathcal G}=\bigoplus_{d-\qd(\ba)\ge i}Ke_\ba$.
\item The \emph{Frobenius} is the $\sigma$-semilinear map $\varphi_{\mathcal G}=(1\otimes\sigma)\circ\Delta_p$, where $1\otimes\sigma$ is the $\sigma$-semilinear automorphism of $V_\Q\otimes K$ that fixes $V_\Q$.
\end{enumerate}
We call $(D^{\mathcal G},\mathrm{Fil}^\bullet,\varphi_{\mathcal G})$ the \emph{crystalline realization} of the Gepner model $\bk$ at $p$.
\end{definition}

\begin{any}
Let us pause to see which parts of Definition~\ref{def:cris-construction} come from the conformal field theory. Both the filtration and the map $1\otimes\sigma$ can be read off from it. The $U(1)$ charges give the filtration, as in Definition~\ref{def:gepner-labels}, and $1\otimes\sigma$ is the descent datum of Remark~\ref{rmk:descent-datum}.

By that remark and Lemma~\ref{lem:gepner-galois}, $(1\otimes\sigma)(e_\ba)=\eps_p(\ba)e_{p\ba}$ and $\Phi_{\sigma_p}\circ(1\otimes\sigma)=\sigma_e$, with $\Phi_{\sigma_p}^{-1}=\Phi_{p^{-1}}$. Here $\sigma_e$ applies $\sigma$ to the coordinates in the basis $(e_\ba)$. Since $\gamma_p(\ba)\in\Q_p$ is fixed by $\sigma$, it follows that
\begin{equation}
\varphi_{\mathcal G}(e_\ba)=\eps_p(\ba)\,\gamma_p(\ba)\,e_{p\ba},\ \ \ \varphi_{\mathcal G}=\Phi_{p^{-1}}\circ\sigma_e\circ\Delta_p .
\end{equation}
\end{any}

\begin{any}
So $\varphi_{\mathcal G}$ maps the line of $\ba$ to the line of $p\ba$, just as the geometric Frobenius does in the \'etale realization (Lemma~\ref{lem:galois-lines}). The parallel with the \'etale case is quite close. In both cases $\Phi_{p^{-1}}$ permutes the lines. It is twisted by Hecke characters in the \'etale realization and by the values $\gamma_p(\ba)$ here, and the composition with $\sigma_e$ makes $\varphi_{\mathcal G}$ semilinear.
\end{any}

\begin{lemma}\label{lem:monomial}
Let $D$ and $D'$ be finite dimensional $K$-vector spaces with $\sigma$-semilinear bijections $\varphi$ and $\varphi'$. Suppose that $D=\bigoplus_{x\in\cR}L_x$ and $D'=\bigoplus_{x\in\cR}L'_x$ are decompositions into lines indexed by the same finite set. Suppose also that there is a permutation $\pi$ of $\cR$ with $\pi^f=1$, $\varphi(L_x)=L_{\pi x}$ and $\varphi'(L'_x)=L'_{\pi x}$ for all $x$.
\begin{enumerate}[label=\textup{(\roman*)}]
\item If the $K$-linear maps $\varphi^f$ and $\varphi'^f$ have the same eigenvalue on $L_x$ and on $L'_x$ for every $x$, then there is a $K$-linear isomorphism $\Lambda:D\to D'$ with $\Lambda(L_x)=L'_x$ for all $x$ and $\Lambda\varphi=\varphi'\Lambda$.
\item Suppose moreover that $L_x$ and $L'_x$ have bases $\ell_x$ and $\ell'_x$ with $\varphi(\ell_x)=c_x\ell_{\pi x}$, $\varphi'(\ell'_x)=c'_x\ell'_{\pi x}$ and $c'_x/c_x\in W^\times$ for all $x$. Then $\Lambda$ can be chosen with $\Lambda(\ell_x)\in W^\times\ell'_x$.
\end{enumerate}
\end{lemma}
\begin{proof}
Choose bases with $\varphi(\ell_x)=c_x\ell_{\pi x}$ and $\varphi'(\ell'_x)=c'_x\ell'_{\pi x}$, and look for $\Lambda$ with $\Lambda(\ell_x)=\lambda_x\ell'_x$. The condition $\Lambda\varphi=\varphi'\Lambda$ reads $\lambda_{\pi x}=u_x\sigma(\lambda_x)$ with $u_x=c'_x/c_x$. On an orbit of $\pi$ of length $n$ through $x$ this determines $\lambda$ along the orbit from $\lambda_x$, subject to the single condition $\lambda_x=U\sigma^n(\lambda_x)$ with $U=\prod_{s=0}^{n-1}\sigma^{n-1-s}(u_{\pi^sx})$. The norm of $U$ from $K$ to the fixed field $K_n$ of $\sigma^n$ is the quotient of the eigenvalues of $\varphi'^f$ and $\varphi^f$ on the lines of $x$, which is $1$. So Hilbert's Theorem~90 for the cyclic extension $K/K_n$ \cite[Chap.~X, \S1]{SerreLF} gives $\lambda_x$, which proves (i). In (ii) the number $U$ is a unit. Since $K/\Q_p$ is unramified we may replace $\lambda_x$ by $p^{-v_p(\lambda_x)}\lambda_x$, and then all $\lambda_{\pi^sx}$ are units.
\end{proof}

\begin{any}[Crystalline equivalent]
Let $H=H^d_\cris(F_{\F_q}/W)\otimes_WK$, with its $\sigma$-semilinear Frobenius $\varphi$ and with the Hodge filtration transported from $H^d_\dR(F/K)$ by the isomorphism of Berthelot and Ogus \cite{BerthelotOgus78}. For a Fermat character $\mathbf A$ let
\begin{equation}
H[\mathbf A]=\{v\in H:\ g^*v=\mathbf A(g)\,v\ \text{for all }g\in\mu_m^r(W)\},
\end{equation}
where the character values lie in $\mu_m(W)\subset K$. We set
\begin{equation}
H^{\mathcal G}=\bigoplus_{\ba\in\cR(\bk)}H[w\ba].
\end{equation}
This is the crystalline counterpart of $H^d_{\mathrm{prim}}(X)=H^d_{\mathrm{prim}}(F)^{G_w}$ in Proposition~\ref{prop:weighted-lines}.
\end{any}

\begin{any}[Frobenius basis]
The ring $\cS\otimes K$ is isomorphic to $K^{\cR(\bk)}$ through the characters $U_i\mapsto\zeta_{h_i}^{a_i}$ on the lines $Ke_\ba$. This holds because $\cS\otimes\Q\cong\prod_O\Q(\zeta_{m_O})$ (Proposition~\ref{prop:shift-algebra}(iii)) and $K$ contains $\mu_m$.

Let $P_\ba\in\cS\otimes K$ be the idempotent that projects onto $Ke_\ba$, and let $\eta_\ba=P_\ba(b_{\mathrm{ref}})$. This vector is nonzero, because $b_{\mathrm{ref}}$ has a nonzero coordinate on every line, so it spans $Ke_\ba$.

The operators $U_i$ preserve $V_\Q$, so they commute with $1\otimes\sigma$, and $\sigma(\zeta_{h_i})=\zeta_{h_i}^p$. Hence $1\otimes\sigma$ maps $Ke_\ba$ onto $Ke_{p\ba}$ and conjugates $P_\ba$ into $P_{p\ba}$. Since $b_{\mathrm{ref}}\in V_\Q$ is fixed by $1\otimes\sigma$, we get $(1\otimes\sigma)(\eta_\ba)=\eta_{p\ba}$, and therefore
\begin{equation}\label{eq:eta-step}
\varphi_{\mathcal G}(\eta_\ba)=\gamma_p(\ba)\,\eta_{p\ba}.
\end{equation}
\end{any}

\begin{theorem}[Crystalline realization]\label{thm:cris-real}
There is an isomorphism of filtered $\varphi$-modules $\Lambda:D^{\mathcal G}\to H^{\mathcal G}$ with $\Lambda(Ke_\ba)=H[w\ba]$ for every $\ba\in\cR(\bk)$.
\end{theorem}

\begin{proof}
\begin{enumerate}[label=\textup{(\roman*)}]
\item For $\mathbf A\in\mathfrak A$ the space $H[\mathbf A]$ is a line, and it lies in $\mathrm{Fil}^{d-\qd(\mathbf A)}$ but not in $\mathrm{Fil}^{d-\qd(\mathbf A)+1}$. Indeed, the isomorphism of Berthelot and Ogus is compatible with the action of $\mu_m^r(W)$, and in $H^d_\dR(F/K)$ the $\mathbf A$-isotypic part is spanned by the residue form $\omega_{\mathbf A}$, which has Hodge type $(d-\qd,\qd)$ (the proof of Theorem~\ref{thm:crys}, Subsection~\ref{sec:eigen-sub}). Since the filtration is preserved by $\mu_m^r(W)$, each $\mathrm{Fil}^iH$ is the sum of its isotypic parts. Hence $\mathrm{Fil}^iH^{\mathcal G}=\bigoplus_{d-\qd(\ba)\ge i}H[w\ba]$, which matches Definition~\ref{def:cris-construction}(i).

\item For $g\in\mu_m^r(W)$ the pull-back $g^*$ on $H$ is induced by the reduction of $g$, which is an automorphism of $F_{\F_q}$. The absolute Frobenius of an $\F_p$-scheme commutes with every morphism of schemes, so $\varphi$ commutes with $g^*$. For $v\in H[\mathbf A]$ this gives
\begin{equation}
g^*(\varphi v)=\varphi(\mathbf A(g)v)=\sigma(\mathbf A(g))\varphi(v)=\mathbf A(g)^p\varphi(v),
\end{equation}
because $\sigma$ raises roots of unity of order prime to $p$ to the $p$-th power. So $\varphi(H[\mathbf A])\subset H[p\mathbf A]$. With $\mathbf A=w\ba$ and $p\,w\ba\equiv w(p\ba)\pmod m$ we get $\varphi(H[w\ba])\subset H[w(p\ba)]$. By Theorem~\ref{thm:crys}, $\varphi^f=\varphi_q$ acts on $H[w\ba]$ by the nonzero number $(-1)^dj_q(w\ba)$, so these inclusions are equalities.

\item Since $\gamma_p(\ba)\in\Q_p$ is fixed by $\sigma$ and $p^f\ba=\ba$, iterating \eqref{eq:eta-step} gives $\varphi_{\mathcal G}^f(\eta_\ba)=\prod_{\nu=0}^{f-1}\gamma_p(p^\nu\ba)\,\eta_\ba$, and $\eta_\ba$ spans $Ke_\ba$. By Lemma~\ref{lem:gamma-product} this product is $(-1)^dj_q(w\ba)$, which is the eigenvalue of $\varphi^f$ on $H[w\ba]$ by Theorem~\ref{thm:crys}.

\item Lemma~\ref{lem:monomial} with $L_\ba=Ke_\ba$, $L'_\ba=H[w\ba]$ and $\pi(\ba)=p\ba$ gives an isomorphism $\Lambda$ of $\varphi$-modules with $\Lambda(Ke_\ba)=H[w\ba]$. By (i) and Definition~\ref{def:cris-construction}(i), both filtrations are sums of lines with the same indices, so $\Lambda$ preserves them.
\end{enumerate}
\end{proof}

\begin{any}

The isomorphism $\Lambda$ is not unique. On an orbit of length $n$ it can be changed by elements of $K_n^\times$, where $K_n$ is the subfield in the proof of Lemma~\ref{lem:monomial}.
\end{any}

\begin{proposition}[Brane lattice and Frobenius]\label{prop:cris-lattice}
Let $M=V_\Z\otimes_\Z W\subset D^{\mathcal G}$ and $\mathrm{Fil}^iM=M\cap\mathrm{Fil}^iD^{\mathcal G}$.
\begin{enumerate}[label=\textup{(\roman*)}]
\item For each $\ba$ the projection $P_\ba$ of $D^{\mathcal G}$ onto $Ke_\ba$ lies in $\cS\otimes W$. With $\eta_\ba=P_\ba(b_{\mathrm{ref}})$ we have $M=\bigoplus_\ba W\eta_\ba$.
\item $\varphi_{\mathcal G}(\eta_\ba)=\gamma_p(\ba)\,\eta_{p\ba}$.
\item $\varphi_{\mathcal G}(M)\subset M$, $\varphi_{\mathcal G}(\mathrm{Fil}^iM)\subset p^iM$ for all $i$, and $M=\sum_ip^{-i}\varphi_{\mathcal G}(\mathrm{Fil}^iM)$. So $M$ is a strongly divisible lattice in $D^{\mathcal G}$ in the sense of \cite{Mazur72,FontaineLaffaille82}.
\end{enumerate}
\end{proposition}

\begin{proof}
\begin{enumerate}[label=\textup{(\roman*)}]
\item The ring $\cS$ is generated by the commuting operators $U_i$ with $U_i^{h_i}=1$. So $\cS\otimes\Z_p$ is a quotient of the group ring $\Z_p[G]$ with $G=\prod_i\Z/h_i\Z$. Since $p\nmid|G|$, the ring $\Z_p[G]$ is a product of rings of integers of unramified extensions of $\Q_p$. The ring $\cS\otimes\Z_p$ is torsion free, as a subring of $\mathrm{End}(V_\Z\otimes\Z_p)$, so it is the product of some of these factors. These factors are generated by roots of unity of order dividing $m$, which lie in $W$. Hence $\cS\otimes W\cong W^n$ with $n=\mathrm{rank}\,\cS=|\cR(\bk)|$ (Proposition~\ref{prop:shift-algebra}(ii)). The $n$ characters of $\cS\otimes W$ are the eigencharacters $U_i\mapsto\zeta_{h_i}^{a_i}$ on the lines $Ke_\ba$, which are distinct. So the idempotents of $\cS\otimes W$ are the projections $P_\ba$. By Proposition~\ref{prop:shift-algebra}(ii), $M=(\cS\otimes W)\,b_{\mathrm{ref}}=\bigoplus_\ba W\,P_\ba(b_{\mathrm{ref}})$.
\item This is \eqref{eq:eta-step}.
\item By (i), $\mathrm{Fil}^iM=\bigoplus_{d-\qd(\ba)\ge i}W\eta_\ba$. Since $v_p(\gamma_p(\ba))=d-\qd(\ba)\ge0$, part (ii) gives $\varphi_{\mathcal G}(M)\subset M$ and $\varphi_{\mathcal G}(\mathrm{Fil}^iM)\subset p^iM$. Finally, $p^{-(d-\qd(\ba))}\varphi_{\mathcal G}(\eta_\ba)$ is a unit multiple of $\eta_{p\ba}$, and $\ba\mapsto p\ba$ is a bijection. So the sum of the $p^{-i}\varphi_{\mathcal G}(\mathrm{Fil}^iM)$ contains every $\eta_\ba$.
\end{enumerate}
\end{proof}

\begin{remark}\label{rmk:cris-integral}
It is worth contrasting Proposition~\ref{prop:cris-lattice} with the \'etale situation. Proposition~\ref{prop:cris-lattice} holds at every prime $p\nmid N$. For $(1,1,1)$, on the other hand, the \'etale Frobenius at an inert prime does not preserve $V_\Q$ with its $\Q(\omega)$-action, because the square of a $\Q$-linear operator on $V_\Q$ that exchanges the two lines is multiplication by a positive norm (Subsection~\ref{sec:frob-cardy}). The crystalline Frobenius escapes this obstruction because it is only $\sigma$-semilinear, and a $\sigma$-semilinear operator can exchange two lines and still preserve the lattice.

The lattice $M$ can also be compared with crystalline cohomology itself.
\begin{enumerate}[label=\textup{(\alph*)}]
\item Let $H_W$ be the image of $H^d_\cris(F_{\F_q}/W)$ in $H$, and let $H^{\mathcal G}_W=H_W\cap H^{\mathcal G}$ with the induced filtration. Since $|\mu_m^r|$ is prime to $p$, $H^{\mathcal G}_W$ is the direct sum of the lattices $H_W\cap H[w\ba]$.
\item Suppose that $H^{\mathcal G}_W$ is strongly divisible, as Mazur's theorem asserts under torsion-freeness assumptions on the Hodge cohomology of $F$ over $W$ \cite{Mazur72,BerthelotOgus78}. Then on both lattices the Frobenius coefficient of the line of $\ba$ has valuation exactly $d-\qd(\ba)$. So the quotients $c'_\ba/c_\ba$ in Lemma~\ref{lem:monomial} are units, and $\Lambda$ can be chosen with $\Lambda(M)=H^{\mathcal G}_W$.

\item If this holds, the brane lattice is identified with integral crystalline cohomology, which is stronger than the isometry of abstract lattices in Corollary~\ref{cor:lattice-iso}. We have not verified the hypothesis in (b).
\end{enumerate}
\end{remark}

\begin{remark}\label{rmk:cris-ellp}
For $p\nmid N$ the Fermat hypersurface $F$ has good reduction at $p$. The crystalline comparison theorem of Faltings {\cite{Faltings89}} (see \cite{BrinonConrad09}) identifies $D_\cris$ of the representation $H^d_\et(F_{\Qb_p},\Q_p)$ of $G_{\Q_p}$ with $H^d_\cris(F_{\F_p}/\Z_p)\otimes\Q_p$ as filtered $\varphi$-modules, compatibly with the action of $\mu_m^r$ after extending scalars to $K$. {(Here $D_\cris$ is Fontaine's functor $D_\cris(V)=(V\otimes_{\Q_p}B_\cris)^{G_{\Q_p}}$.)} Together with Theorem~\ref{thm:cris-real} this gives
\begin{equation}
D_\cris\big(H^d_\et(X_{\Qb_p},\Q_p)_{\mathrm{prim}}\big)\otimes_{\Q_p}K\cong D^{\mathcal G},
\end{equation}
where $H^d_\et(X_{\Qb_p},\Q_p)_{\mathrm{prim}}=H^d_\et(F_{\Qb_p},\Q_p)^{G_w}_{\mathrm{prim}}$.

By Theorem~\ref{thm:etale} for $\ell=p$, this representation becomes isomorphic to the restriction of $\rho^{\mathcal G}_p$ to $G_{\Q_p}$ after extending scalars to $\overline\Q_p$. This is the sense in which the two major themes of the paper fit together. We can think of $\rho^{\mathcal G}_p$ and $D^{\mathcal G}$ as the $p$-adic \'etale and the crystalline realizations of one object, which is built on the brane lattice.
\end{remark}

\begin{example}[The model $(1,1,1)$]\label{ex:cris-111}
Let us return once more to our first running example. Here $m=3$, $N=12$ and $d=1$. The labels $(1,1,1)$ and $(2,2,2)$ have degrees $0$ and $1$. So $\mathrm{Fil}^1D^{\mathcal G}=Ke_{(1,1,1)}$ is the line of the holomorphic differential, and
\begin{equation}
\gamma_p(1,1,1)=p\,\Gamma_p(\tfrac23)^3,\ \ \ \gamma_p(2,2,2)=-\Gamma_p(\tfrac13)^3 .
\end{equation}
By the reflection formula their product is $-p\,(\Gamma_p(\frac13)\Gamma_p(\frac23))^3=-p\,(-1)^{x_0}$, where $x_0\in\{1,\dots,p\}$ and $x_0\equiv\frac13\pmod p$.
\begin{enumerate}[label=\textup{(\alph*)}]
\item \emph{$p=7$.} Here $f=2$, since $7^2\equiv1\pmod{12}$, and $7\ba=\ba$ for both labels. So $\varphi_{\mathcal G}$ preserves each line, with $\varphi_{\mathcal G}(\eta_\ba)=\gamma_7(\ba)\eta_\ba$. The values of $\Gamma_7$ in Example~\ref{ex:morita} give $\gamma_7(1,1,1)=7\cdot47^3\equiv-742$ and $\gamma_7(2,2,2)\equiv-613^3\equiv741\pmod{7^4}$. The first is $(-1)^dj_7(1,1,1)$ of Example~\ref{ex:crys}. Since $x_0=5$, the product of the two is $7$. The coefficient on $\mathrm{Fil}^1M=W\eta_{(1,1,1)}$ is divisible by $7$ and the other coefficient is a unit, which is the ordinary case.
\item \emph{$p=5$.} Here again $f=2$, but now $5\cdot(1,1,1)=(2,2,2)$, and $\varphi_{\mathcal G}$ exchanges the two lines:
\begin{equation}
\varphi_{\mathcal G}(\eta_{(1,1,1)})=5\,\Gamma_5(\tfrac23)^3\,\eta_{(2,2,2)},\ \ \ \varphi_{\mathcal G}(\eta_{(2,2,2)})=-\Gamma_5(\tfrac13)^3\,\eta_{(1,1,1)} .
\end{equation}
Since $x_0=2$, the square $\varphi_{\mathcal G}^2$ acts on each line by $-5$. This is the eigenvalue of the square of Frobenius found in Subsection~\ref{sec:frob-cardy}, with Euler factor $1+5T^2$. There the sign was an obstruction. Here $\varphi_{\mathcal G}$ preserves the brane lattice $M$ and maps $\mathrm{Fil}^1M$ into $5M$, and both Newton slopes are $\frac12$.
\item \emph{The quintic.} For the mirror block of the quintic at $p=11$, the four coefficients $\gamma_{11}(t\one)$ are congruent to $1331$, $2541$, $10395$ and $463$ modulo $11^4$. These are the values of $-j_{11}(\one)=26+20\zeta_5-15\zeta_5^2+10\zeta_5^3$ (Example~\ref{ex:q11}) at the four Teichm\"uller fifth roots of unity in $\Z_{11}$. This is what Theorem~\ref{thm:crys} with $f=1$ predicts, since $\gamma_{11}(t\one)=-j_{11}(t\one)$.
\end{enumerate}
\end{example}

\subsection{\'Etale versus crystalline from conformal field theory}\label{sec:et-cris-sub}

We close this section by comparing the two realizations side by side. Let $p\nmid N\ell$. In both realizations Frobenius maps the line of $\ba$ to that of $p\ba$, and its $f$-th power has the eigenvalues $(-1)^dj_q(w\ba)$. These all have complex absolute value $q^{d/2}$, so their size does not distinguish the lines. In the crystalline realization the coefficient $\gamma_p(\ba)$ has valuation $d-\qd(\ba)$, so the $U(1)$ charges are visible at a single prime. The crystalline Frobenius preserves $V_\Z\otimes W(\F_q)$ at every $p\nmid N$ (Proposition~\ref{prop:cris-lattice}). For the \'etale Frobenius and $V_\Z$ we know this at the primes $p\equiv1\pmod m$ (Theorem~\ref{thm:split-frobenius}), and for $(1,1,1)$ there is an obstruction at the inert primes (Subsection~\ref{sec:frob-cardy}). Table~\ref{tab:real} lists the four realizations.

\begin{table}[htbp]

\centering
\small
\renewcommand{\arraystretch}{1.25}
\begin{tabular}{|>{\raggedright\arraybackslash}p{2.3cm}|>{\raggedright\arraybackslash}p{4.0cm}|>{\raggedright\arraybackslash}p{4.1cm}|>{\raggedright\arraybackslash}p{4.3cm}|}
\hline
\textbf{Realization} & \textbf{Space} & \textbf{Frobenius at $p$} & \textbf{CFT data}\\
\hline\hline
Betti & $V_\Q\supset V_\Z$ & -- & Cardy charges \cite{JKS25}\\
\hline
de Rham & $V_\C$ with $\mathrm{Fil}^\bullet$ & -- & $U(1)$ grading of the chiral ring \cite{JKS25}\\
\hline
$\ell$-adic, $\ell\ne p$ & $V_\Q\otimes\Qlb$ with $\rho^{\mathcal G}_\ell$ & eigenvalues $(-1)^dj_q(w\ba)$ of $\Frob_q$ & $\Phi_t$ (the Hecke characters are arithmetic input)\\
\hline
Crystalline & $V_\Q\otimes K$ with $\mathrm{Fil}^\bullet$ & $\eta_\ba\mapsto\gamma_p(\ba)\,\eta_{p\ba}$ & $1\otimes\sigma$ and $U(1)$ charges\\
\hline
\end{tabular}
\caption{Motivic realizations attached to a Gepner model.}\label{tab:real}
\end{table}

\section{Hecke eigenforms}\label{sec:forms}
For many readers, modular forms are more familiar than Galois representations, so it is natural to ask which modular forms our Gepner models produce. When a Galois orbit has two lines, Theorem~\ref{thm:etale} gives a two-dimensional representation, and in the four examples below its Frobenius traces turn out to be the Fourier coefficients of a CM newform.

\subsection{Hecke characters and eta quotients}\label{sec:hecke-sub}

\begin{any}
Let $K$ be an imaginary quadratic field and $\mathfrak m$ an integral ideal of $K$. An \emph{algebraic Hecke character} of conductor dividing $\mathfrak m$ and infinity type $k-1$ is a homomorphism $\psi$ from the group of fractional ideals prime to $\mathfrak m$ to $\C^\times$ such that $\psi((\alpha))=\alpha^{k-1}$ for $\alpha\equiv1\pmod{^\times\mathfrak m}$. We follow \cite{Schappacher88} and use the following theorem of Hecke.
\end{any}

\begin{fact}[Hecke; {\cite{Ribet77}, \cite[Chap.~12]{Iwaniec97}}]\label{fact:hecke}
Let $\psi$ have exact conductor $\ff$ and infinity type $k-1\ge1$. Then
\begin{equation}
f_\psi=\sum_{(\mathfrak a,\ff)=1}\psi(\mathfrak a)q^{N\mathfrak a}
\end{equation}
is a newform in $S_k(\Gamma_0(|d_K|N\ff),\chi_K\eta_\psi)$, where $\eta_\psi(n)=\psi((n))n^{1-k}$. {Here $q=e^{2\pi i\tau}$ with $\tau$ in the upper half-plane, $N\mathfrak a$ is the norm of $\mathfrak a$, $d_K$ is the discriminant and $\chi_K$ the quadratic character of $K$, and $S_k(\Gamma_0(M),\chi)$ is the space of cusp forms of weight $k$, level $M$ and character $\chi$.}
\end{fact}

\begin{example}
We consider four Gepner models whose relevant Galois orbit $\{\ba_0,-\ba_0\}$ has $K_O=\Q(\zeta_m)$ imaginary quadratic.
\begin{enumerate}[label=(\Alph*)]
\item $\bk=(1,1,1)$, with $m=3$ and $w\ba_0=(1,1,1)$. This is the Fermat cubic curve, with $d=1$.
\item $\bk=(2,2,0)$, with $m=4$ and $w\ba_0=(1,1,2)$. This is the genus-one curve $x_1^4+x_2^4+x_3^2=0$ in $\PP(1,1,2)$, with $d=1$.
\item $\bk=(4,4,4,0)$, with $m=6$ and $w\ba_0=(1,1,1,3)$. This is the transcendental part of the K3 surface of Subsection~\ref{sec:k3}, with $d=2$.
\item $\bk=(1^9)$, with $m=3$ and $\ba_0=(1^9)$. This is the $(3,0)+(0,3)$ part of $H^7_{\mathrm{prim}}(Y)(2)$ of the cubic sevenfold (Subsection~\ref{sec:19}).
\end{enumerate}
\end{example}

\begin{any}
For a prime $\fp\nmid m$ of $K=\Q(\zeta_m)$ of degree one, let
\begin{equation}
\psi_{\mathrm{CFT}}(\fp)=(-1)^dp^{-\tau}j_p(w\ba_0),
\end{equation}
computed with the $m$-th power residue character modulo $\fp$. Here $\tau=0$ in (A)--(C) and $\tau=2$ in (D).

In (A)--(C), Proposition~\ref{prop:psi} and Theorem~\ref{thm:etale} show that these numbers are the values at degree-one primes of the character $\psi_O$, and that the orbit contributes $\Ind_{G_K}^{G_\Q}\psi_O$ to $\rho^{\mathcal G}_\ell$. In (D), Theorem~\ref{thm:etale} does not apply. There the same holds, with $\psi_O$ twisted by $\chi_{\mathrm{cyc}}^{\tau}$, by the extension of Subsection~\ref{sec:19}.
\end{any}

\begin{theorem}\label{thm:eigenforms}
In each case $\psi_{\mathrm{CFT}}$ is the restriction to degree-one primes of the algebraic Hecke character
\begin{equation}
\text{(A) }\psi_2,\ \ \text{(B) }\psi_{(2)},\ \ \text{(C) }\psi_3,\ \ \text{(D) }\psi_4 .
\end{equation}
Here $\psi_k((\alpha))=\alpha^{k-1}$ for $\alpha\equiv1\pmod3$ in $\Z[\omega]$, and $\psi_{(2)}((\alpha))=(\frac2{N\alpha})\alpha$ for $\alpha\equiv1\pmod{2+2i}$ in $\Z[i]$. Consequently the orbit carries the $\ell$-adic representation of the CM newform $f=\sum_{\mathfrak a}\psi(\mathfrak a)q^{N\mathfrak a}$, and
\begin{gather*}
f_A=\eta(3\tau)^2\eta(9\tau)^2\in S_2(\Gamma_0(27)),\ \ \ f_B=\frac{\eta(8\tau)^8}{\eta(4\tau)^2\eta(16\tau)^2}\in S_2(\Gamma_0(64)),\\
f_C=\sum_{\alpha\equiv1\,(3)}\alpha^2q^{N\alpha}\in S_3(\Gamma_0(27),\chi_{-3}),\ \ \ f_D=\eta(3\tau)^8\in S_4(\Gamma_0(9)).
\end{gather*}
{Here $\eta(\tau)=q^{1/24}\prod_{n\ge1}(1-q^n)$ is the Dedekind eta function and $\chi_{-3}$ is the quadratic character of conductor $3$.}
\end{theorem}

\begin{proof}
In case (A) the character is identified in Proposition~\ref{prop:eisenstein}, and in case (C) in Proposition~\ref{prop:formC}. Case (D) follows from Propositions~\ref{prop:19-jacobi} and~\ref{prop:eisenstein}, and case (B) from Lemma~\ref{lem:B-jacobi} and the classical evaluation of quartic Jacobi sums \cite[Chap.~9, \S9]{IrelandRosen90}.

By Hecke's theorem (Fact~\ref{fact:hecke}), $f_\psi$ is a newform of weight $k$, level $|d_K|N\ff$ and character $\chi_K\eta_\psi$. The conductors are $(3)$, $(4)$, $(3)$ and $(\sqrt{-3})$, which gives the levels $27$, $64$, $27$ and $9$. The characters are computed in Proposition~\ref{prop:formA} and in the discussion of (B)--(D) below.

The eta quotients in (A) and (B) are the newforms of the elliptic curves of conductors $27$ and $64$ \cite{MartinOno97}, and $\eta(3\tau)^8$ is the newform in $S_4(\Gamma_0(9))$ \cite{Martin96}. In each of these three cases the newforms of this weight and level with trivial character span a line, so the eta quotient equals $f_\psi$.
\end{proof}

\begin{remark}
We also compared $\psi_{\mathrm{CFT}}(\fp)$ with $\psi(\fp)$ numerically for all split $\fp$ with $N\fp<1600$, and in case (C) for $N\fp<12000$, and found agreement. For the curves of (A) and (B), the same newforms were expressed through Hecke indefinite modular forms built from string functions of affine $SU(2)$ in \cite{SchimmrigkUnderwood02,Schimmrigk06}. For CM elliptic curves such newforms were also obtained from chiral correlation functions of string theory with the curve as target \cite{KW19,Kondo:2019jpi}. The forms $f_C$ and $f_D$ appeared before in \cite{Schimmrigk:2006dy} and \cite{Kharel:2008tht} in the discussion of Examples (C) and (D) below.
\end{remark}

\subsection{Example (A): \texorpdfstring{$(1,1,1)$}{(1,1,1)}}\label{sec:forms-A}

\begin{any}
Here $m=3$, $K=\Q(\omega)$, $\cO_K=\Z[\omega]$ and $d=1$, and the Galois orbit is $\{(1,1,1),(2,2,2)\}$. Every ideal prime to $3$ has a unique \emph{primary} generator $\alpha=a+b\omega$, that is, a generator with $a\equiv1$ and $b\equiv0\pmod 3$. Indeed, the group $(\Z[\omega]/3)^\times$ has order $6$, and the six units $\pm1,\pm\omega,\pm\omega^2$ act simply transitively on it.
\end{any}

\begin{any}
Let $\fp=(\alpha)$ be a split prime of norm $p\equiv1\pmod 3$. Its residue field is $\Z[\omega]/\fp=\F_p$, and $\omega$ maps to $w_\fp:=-a/b\bmod p$. The cubic residue character $\chi_\fp$ sends $x\in\F_p^\times$ to the unique $\zeta\in\{1,\omega,\omega^2\}$ with $\zeta\equiv x^{(p-1)/3}\pmod\fp$. We set
\begin{equation}
\psi_{\mathrm{CFT}}(\fp)=(-1)^dj(1,1,1;\fp)=-J(\chi_\fp,\chi_\fp),
\end{equation}
where the second equality is $j(1,1,1)=g^3/p=J(\chi,\chi)$ (Proposition~\ref{prop:jacobi}).
\end{any}

\begin{any}
Before attempting to prove anything, let us look at some data to convince ourselves. The following table lists these quantities for the first six split primes.
\begin{center}
\begin{tabular}{|c|c|c|c|c|c|}
\hline$p$ & primary $\alpha$ with $\fp=(\alpha)$ & $w_\fp$ & $J(\chi_\fp,\chi_\fp)$ & $\psi_{\mathrm{CFT}}(\fp)$ & $a_p=\mathrm{Tr}\,\alpha$\\
\hline
$7$ & $-2-3\omega$ & $4$ & $2+3\omega$ & $-2-3\omega$ & $-1$\\
$13$ & $1-3\omega$ & $9$ & $-1+3\omega$ & $1-3\omega$ & $5$\\
$19$ & $-5-3\omega$ & $11$ & $5+3\omega$ & $-5-3\omega$ & $-7$\\
$31$ & $-5-6\omega$ & $25$ & $5+6\omega$ & $-5-6\omega$ & $-4$\\
$37$ & $4-3\omega$ & $26$ & $-4+3\omega$ & $4-3\omega$ & $11$\\
$43$ & $1-6\omega$ & $36$ & $-1+6\omega$ & $1-6\omega$ & $8$\\
\hline\end{tabular}
\end{center}
In every case $\psi_{\mathrm{CFT}}((\alpha))=\alpha$ for primary $\alpha$. This is a classical theorem that goes back to Eisenstein \cite[Chap.~9, \S4]{IrelandRosen90}.
\end{any}

\begin{proposition}\label{prop:eisenstein}
Let $p\equiv1\pmod3$, let $\fp\mid p$ be a prime of $\Z[\omega]$, and let $\chi_\fp$ be the cubic residue character modulo $\fp$. Then $-J(\chi_\fp,\chi_\fp)$ is the primary generator of $\fp$.
\end{proposition}

\begin{proof}
See \cite[Chap.~9, \S4]{IrelandRosen90}. There a primary prime $\pi$ is normalized by $\pi\equiv2\pmod 3$, and the statement reads $J(\chi_\pi,\chi_\pi)=\pi$. The proof has three steps.
\begin{enumerate}[label=\textup{(\roman*)}]
\item From $g(\chi)^3=pJ$ one obtains $J\equiv-1\pmod3$.
\item From $\chi(x)\equiv x^{(p-1)/3}\pmod\fp$ one obtains $J\in\fp$.
\item Since $J\bar J=p$, the ideal $(J)$ equals $\fp$.
\end{enumerate}
\end{proof}

\begin{any}
Hence $\psi_{\mathrm{CFT}}(\fp)=-J(\chi_\fp,\chi_\fp)=\alpha$ for every split prime $\fp=(\alpha)$ with $\alpha$ primary. So $\psi_{\mathrm{CFT}}=\psi_2$, where $\psi_2((\alpha))=\alpha$ has conductor $(3)$.
\end{any}

\begin{proposition}\label{prop:formA}
Let $f_A=\sum_{\alpha}\alpha\,q^{N\alpha}$, where the sum runs over primary $\alpha$, equivalently over ideals prime to $3$. Then $f_A=\eta(3\tau)^2\eta(9\tau)^2\in S_2(\Gamma_0(27))$.
\end{proposition}

\begin{proof}
By Fact~\ref{fact:hecke} the level is $|d_K|N\ff=3\cdot9=27$. Let $n\in\Z$ be prime to $3$. The primary generator of $(n)$ is $n$ if $n\equiv1$, and $-n$ if $n\equiv2\pmod 3$. So $\eta_\psi(n)=\pm n/n=\chi_{-3}(n)$, and the character $\chi_K\eta_\psi=\chi_{-3}^2$ is trivial. The space $S_2(\Gamma_0(27))$ is one-dimensional, since $X_0(27)$ has genus one, and it contains $\eta(3\tau)^2\eta(9\tau)^2$ \cite{MartinOno97}. Both $q$-expansions begin with $q$, so the two forms are equal.
\end{proof}

\subsection{Example (B): \texorpdfstring{$(2,2,0)$}{(2,2,0)}}

\begin{any}
Here $m=4$, $K=\Q(i)$ and $w\ba_0=(1,1,2)$. The curve $X:x_1^4+x_2^4+x_3^2=0\subset\PP(1,1,2)$ has genus one, and its Jacobian is $E_X:y^2=x^3-4x$ (Subsection~\ref{sec:ex-220}). The form $f_B$ below is the newform of $E_X$.

Each ideal prime to $2$ has a unique generator $\alpha\equiv1\pmod{2+2i}$. Indeed, $(\Z[i]/(2+2i))^\times$ has order $4$, and the units permute it simply transitively. Let $\chi_\fp$ be the quartic residue character, $\chi_\fp(x)\equiv x^{(p-1)/4}\pmod\fp$, and let $\psi_{\mathrm{CFT}}(\fp)=-j(1,1,2;\fp)=-g(\chi)^2g(\chi^2)/p$. We obtain the following values.
\begin{center}
\begin{tabular}{|c|c|c|c|c|}
\hline
$p$ & $\alpha$ & $(\frac2p)$ & $\psi_{\mathrm{CFT}}(\fp)$ & $(\frac2p)\alpha$\\
\hline
$5$ & $-1-2i$ & $-1$ & $1+2i$ & $1+2i$\\
$13$ & $3-2i$ & $-1$ & $-3+2i$ & $-3+2i$\\
$17$ & $1-4i$ & $+1$ & $1-4i$ & $1-4i$\\
$29$ & $-5-2i$ & $-1$ & $5+2i$ & $5+2i$\\
\hline
\end{tabular}
\end{center}
\end{any}

\begin{lemma}\label{lem:B-jacobi}
Let $p\equiv1\pmod4$, and let $\chi$ be the quartic residue character modulo $\fp$. Then $j_p(1,1,2)=J(\chi,\chi)$ and $\chi(-1)=(\frac2p)$. Hence $\psi_{\mathrm{CFT}}(\fp)=-J(\chi,\chi)$, and the identity $\psi_{\mathrm{CFT}}=\psi_{(2)}$ is equivalent to the classical evaluation $-\chi(-1)J(\chi,\chi)=\alpha$ for the generator $\alpha\equiv1\pmod{2+2i}$ of $\fp$ \cite[Chap.~9, \S9]{IrelandRosen90}.
\end{lemma}

\begin{proof}
\begin{enumerate}[label=\textup{(\roman*)}]
\item The character $\chi^2=\eta$ is the Legendre symbol, and $g(\eta)^2=\eta(-1)p=p$ for $p\equiv1\pmod4$. So $j_p(1,1,2)=g(\chi)^2g(\eta)/p$, while $J(\chi,\chi)=g(\chi)^2/g(\eta)$ (Proposition~\ref{prop:jacobi}). The ratio of the two is $g(\eta)^2/p=1$.
\item We have $\chi(-1)\equiv(-1)^{(p-1)/4}\pmod\fp$ and $(\frac2p)=(-1)^{(p^2-1)/8}$. Both exponents are even for $p\equiv1\pmod8$, and both are odd for $p\equiv5\pmod8$.
\item Finally $-J=\chi(-1)^{-1}\cdot(-\chi(-1)J)=(\frac2p)\alpha$.
\end{enumerate}
\end{proof}

\begin{any}
So $\psi_{\mathrm{CFT}}=\psi_{(2)}$, with $\psi_{(2)}((\alpha))=(\frac2{N\alpha})\alpha$. This character has conductor $(4)$, which gives the level $4\cdot16=64$. Since $\eta_\psi(n)=\chi_{-4}(n)$, the character $\chi_K\eta_\psi$ is trivial. The eta quotient $f_B=\eta(8\tau)^8/(\eta(4\tau)^2\eta(16\tau)^2)$ is the newform of the elliptic curves of conductor $64$, among them $E_X$ \cite{MartinOno97}.
\end{any}

\subsection{Examples (C) and (D)}

\begin{any}
The remaining two examples live over the same field $\Q(\omega)$ as Example (A), and we identify their Hecke characters by reducing to Proposition~\ref{prop:eisenstein}. For (C) we need additional input about identities between Gauss sums. Both forms are known from the string-theory literature. For the K3 surface of (C), Schimmrigk identified the form of its $\Omega$-motive \cite{Schimmrigk:2006dy} and its first $25$ coefficients agree with those of $f_C$ in Table~\ref{tab:forms}. For (D), Kharel, Lynker and Schimmrigk showed that the Tate twisted $\Omega$-motive of the cubic sevenfold has the $L$-function of the weight four level nine form \cite{Kharel:2008tht}. Here the derivation is via Gepner labels, and in (D) the decomposition of the whole of $H^7_{\mathrm{prim}}$ (Corollary~\ref{cor:19-L}).
\end{any}

\begin{lemma}[Hasse--Davenport product formula for $m=2$]\label{lem:HD2}
Let $p$ be odd, let $\eta$ be the quadratic character of $\F_p^\times$, and let $\psi$ be a character with $\psi^2\ne\mathbf1$. Then $g(\psi)g(\psi\eta)=\bar\psi(4)\,g(\psi^2)g(\eta)$.
\end{lemma}

\begin{proof}
This is the case $m=2$ of the Hasse--Davenport product formula \cite{DavenportHasse35}. It follows from Proposition~\ref{prop:jacobi} and the identity $J(\psi,\psi)=\bar\psi(4)J(\psi,\eta)$, which one obtains by counting the solutions of $x(1-x)=u$.
\end{proof}

\begin{proposition}\label{prop:formC}
Let $p\equiv1\pmod6$ and $\fp\mid p$. Let $\chi$ be the sextic residue character modulo $\fp$, so that $\chi^2=\chi_\fp$ is the cubic one and $\chi^3=\eta$. Then
\begin{equation}
j_p(1,1,1,3)=J(\chi_\fp,\chi_\fp)^2,\ \ \text{hence}\ \ \psi_{\mathrm{CFT}}(\fp)=(-1)^2j_p(1,1,1,3)=\alpha^2
\end{equation}
for the primary generator $\alpha$ of $\fp$. So $\psi_{\mathrm{CFT}}=\psi_3$ in Example (C).
\end{proposition}

\begin{proof}
\begin{enumerate}[label=\textup{(\roman*)}]
\item Lemma~\ref{lem:HD2} with $\psi=\chi$, so that $\psi\eta=\chi^4$, gives $g(\chi)=\bar\chi(4)g(\chi^2)g(\eta)/g(\chi^4)$. Cubing and multiplying by $g(\eta)$ gives
\begin{equation}
g(\chi)^3g(\eta)=\bar\chi(64)\,g(\chi^2)^3g(\eta)^4/g(\chi^4)^3 .
\end{equation}
\item Here $\bar\chi(64)=\chi(2)^{-6}=1$ and $g(\eta)^4=(\eta(-1)p)^2=p^2$. Moreover $g(\chi^2)g(\chi^4)=\chi^2(-1)p=p$, so $g(\chi^4)^{-3}=g(\chi^2)^3/p^3$. Therefore
\begin{equation}
j_p(1,1,1,3)=g(\chi)^3g(\eta)/p=g(\chi^2)^6/p^2 .
\end{equation}
\item On the other hand $J(\chi^2,\chi^2)^2=g(\chi^2)^4/g(\chi^4)^2=g(\chi^2)^6/p^2$. Finally Proposition~\ref{prop:eisenstein} gives $J(\chi_\fp,\chi_\fp)=-\alpha$.
\end{enumerate}
\end{proof}

\begin{any}
In Subsection~\ref{sec:k3-table} we list $j_7(1,1,1,3)=-\frac{13}2-\frac{3\sqrt3}2i$. This is $\alpha'^2$ for the primary generator $\alpha'=1+3\omega$ of the prime conjugate to $(-2-3\omega)$. The modular form is $f_C=\sum\alpha^2q^{N\alpha}\in S_3(\Gamma_0(27),\chi_{-3})$.
\end{any}

\begin{any}[Example (D)]
For (D), Proposition~\ref{prop:19-jacobi} gives $\psi_{\mathrm{CFT}}(\fp)=-p^{-2}j_p(1^9)=-J^3=\alpha^3$ directly. So $\psi=\psi_4$, with conductor $(\sqrt{-3})$.

Among the units, only $1,\omega,\omega^2$ are $\equiv1\pmod{\sqrt{-3}}$, because $\omega\equiv1$ and $-1\not\equiv1$ modulo $1-\omega$. So every ideal prime to $3$ has a generator $\beta\equiv1\pmod{\sqrt{-3}}$, unique up to a cube root of unity, and $\beta^3$ is well defined. If $\alpha\equiv1\pmod3$ is the primary generator, then $\beta^3=\alpha^3$. The level is $3\cdot3=9$, and $f_D=\eta(3\tau)^8$ \cite{Martin96}.
\end{any}

\begin{table}[ht]
\centering
\caption{$a_1,\dots,a_{25}$ of the four eigenforms, computed from Gepner labels.}\label{tab:forms}
\small
\begin{tabular}{|c|l|}
\hline
$(1,1,1)$ & $1,0,0,-2,0,0,-1,0,0,0,0,0,5,0,0,4,0,0,-7,0,0,0,0,0,-5$\\ \hline
$(2,2,0)$ & $1,0,0,0,2,0,0,0,-3,0,0,0,-6,0,0,0,2,0,0,0,0,0,0,0,-1$\\ \hline
$(4,4,4,0)$ & $1,0,0,4,0,0,-13,0,0,0,0,0,-1,0,0,16,0,0,11,0,0,0,0,0,25$\\ \hline
$1^9$ & $1,0,0,-8,0,0,20,0,0,0,0,0,-70,0,0,64,0,0,56,0,0,0,0,0,-125$\\
\hline
\end{tabular}
\end{table}

\section{Mumford--Tate and Sato--Tate groups}\label{sec:mtst}

\begin{any}
We now turn to two groups attached to a motive, namely the Mumford--Tate group, which governs the symmetries of its Hodge structure, and the Sato--Tate group, which governs the distribution of its Frobenius eigenvalues. We explain how to obtain them, together with the Hecke eigenvalues, from conformal field theory data.
\end{any}

\subsection{Mumford--Tate groups of CM Hodge structures}\label{sec:mt-sub}

\begin{any}[Mumford--Tate and Hodge groups]
Let $V$ be a $\Q$-Hodge structure of weight $n$, given by $\mu:\mathbb G_{m,\C}\to\GL(V_\C)$ with $\mu(z)=z^{-p}$ on $V^{p,q}$. The \emph{Mumford--Tate group} $\mathrm{MT}(V)$ is the smallest algebraic subgroup of $\GL(V)$ defined over $\Q$ whose base change to $\C$ contains the image of $\mu$ \cite[I, \S3]{DMOS82}.

Let $h:\mathbb S=\mathrm{Res}_{\C/\R}\mathbb G_m\to\GL(V_\R)$ be the Hodge homomorphism, $h(z)|_{V^{p,q}}=z^{-p}\bar z^{-q}$. For $|z|=1$ it acts on $V^{p,q}$ by $z^{q-p}$. The \emph{Hodge group} $\mathrm{Hg}(V)$ is the smallest algebraic subgroup of $\GL(V)$ defined over $\Q$ whose real points contain $h(U(1))$, where $U(1)=\{|z|=1\}\subset\mathbb S(\R)$ \cite[I, \S3]{DMOS82}.

For a pure Hodge structure of weight $n\ne0$ we have $\mathrm{Hg}(V)=(\mathrm{MT}(V)\cap\mathrm{SL}(V))^0$ and $\dim\mathrm{Hg}(V)=\dim\mathrm{MT}(V)-1$. For example, for $V=\Q(-1)$ the map $h$ is trivial on $U(1)$, so $\mathrm{Hg}(V)$ is trivial, while $\mathrm{MT}(V)=\mathbb G_m$.
\end{any}

\begin{setting}\label{set:cm}
Let $K\subset\C$ be an abelian CM field with Galois group $G$, and let $V$ be a one-dimensional $K$-vector space with a $\Q$-Hodge structure on which $K$ acts by endomorphisms. Then $V_\C=\bigoplus_{\tau\in\mathrm{Hom}(K,\C)}V_\tau$ with $V_\tau$ one-dimensional and $V_\tau\subset V^{n-\qd_\tau,\qd_\tau}$. We call the function $\qd:\mathrm{Hom}(K,\C)\to\Z$, $\tau\mapsto \qd_\tau$, the \emph{type}. Fixing $\tau_0$, we view it as a function on $G$ by $\qd(g)=\qd_{\tau_0\circ g}$.
\end{setting}

\begin{lemma}\label{lem:mt-rank}
In Setting~\ref{set:cm}, $\mathrm{MT}(V)$ is a subtorus of $T_K=\mathrm{Res}_{K/\Q}\mathbb G_m$. Its dimension equals the rank of the $\Z$-span of the translates $g\mapsto \qd(sg)$, $s\in G$. Equivalently, $\dim\mathrm{MT}(V)=\#\{\chi\in\widehat G:\hat \qd(\chi)\ne0\}$, where $\widehat G$ is the group of characters $G\to\C^\times$ and $\hat \qd(\chi)=\sum_{g\in G}\qd(g)\chi(g)$.
\end{lemma}

\begin{proof}
We sketch the standard arguments here (cf. \cite{Pohlmann68}, \cite[\S4]{Milne}).
The group $K^\times$ acts on $V$ and commutes with $\mu$, because each $V_\tau$ is a $K$-eigenspace. So $\mu$ factors through the torus $T_{K,\C}$, which is the centralizer of $K$ in $\GL(V_\C)$, and hence $\mathrm{MT}(V)\subset T_K$. Subtori of $T_K$ defined over $\Q$ correspond to $G$-stable saturated sublattices of the cocharacter lattice $X_*(T_K)=\Z^{\mathrm{Hom}(K,\C)}$ \cite[\S4]{Milne}. The smallest such subtorus containing the image of $\mu$ corresponds to the saturation of the $\Z[G]$-span of $\mu$.

Let $c\in G$ be complex conjugation, which is well defined because $K$ is an abelian CM field. Hodge symmetry gives $\qd(cg)=n-\qd(g)$, so the coordinate $-(n-\qd(g))$ of $\mu$ at $g$ is $-\qd(cg)$. Thus $\mu$ is minus the $c$-translate of $\qd$, and the $G$-translates of $\mu$ and of $\qd$ span the same lattice.

The rank of the span of the translates of a function on a finite abelian group is the rank over $\C$ of the convolution operator by that function. This operator is diagonal in the basis of characters, with eigenvalues $\hat \qd(\chi)$ up to complex conjugation of $\chi$.
\end{proof}

\subsection{Mumford--Tate groups of Gepner orbits}

\begin{any}
Let us now apply this to Gepner models. For a Gepner model, or a Fermat model, a Galois orbit $O$ of lines spans a sub-Hodge structure $V_O$. By Section~\ref{sec:fermat}, $V_O$ is a one-dimensional vector space over $K_O$, the factor of $\Q[\mu_m^r]$ cut out by the orbit. Its type is the $U(1)$ charge along the orbit, $\qd(t)=\qd(t\ba_O)$. This is the degree of the chiral primary $\prod x_i^{ta_i-1}$, with indices taken modulo $h_i$.
\end{any}

\begin{proposition}\label{prop:mt-parity}
Suppose that $-\ba_O\ne\ba_O$ and $d\ge1$. Then $\hat \qd(\mathbf 1)=\frac{|O|}2d\ne0$, and $\hat \qd(\chi)=0$ for every nontrivial even character $\chi$, that is, for every $\chi\ne\mathbf 1$ with $\chi(-1)=1$. Hence
\begin{equation}
\dim\mathrm{MT}(V_O)=1+\#\{\chi\ \text{odd}:\hat \qd(\chi)\ne0\}\le1+\tfrac{|O|}2 .
\end{equation}
\end{proposition}

\begin{proof}
Charge conjugation gives $\qd(-\ba)=d-\qd(\ba)$, because $|{-\ba}|=r-|\ba|$ and $d=r-2$. In the weighted case the same holds with $|\ba|$ the weighted degree. So $\qd(-t)+\qd(t)=d$, and for every character
\begin{equation}
\hat \qd(\chi)=\tfrac12\sum_t\big(\qd(t)\chi(t)+\qd(-t)\chi(-t)\big).
\end{equation}
For even $\chi$ this is $\frac d2\sum_t\chi(t)$, which is $\frac{|O|}2d$ for $\chi=\mathbf 1$ and $0$ otherwise.
\end{proof}

\begin{proposition}\label{prop:mt-mirror}
Let $m$ be an odd prime, let $r\equiv0\pmod{m}$ with $r\ge m$, and let $O$ be the orbit of $\mathbf1=(1,\dots,1)$ for the Fermat variety $\sum_{i=1}^ry_i^m=0$. Then $\dim\mathrm{MT}(V_O)=1+\frac{m-1}2$, which is the largest value allowed by Proposition~\ref{prop:mt-parity}.
\end{proposition}

\begin{proof}
Here $K_O=\Q(\zeta_m)$, $G=(\Z/m\Z)^\times$, and $\qd(t)=r\langle t/m\rangle-1$ for $1\le t\le m-1$. For a nontrivial $\chi$ we have $\sum_t\chi(t)=0$, so
\begin{equation}
\hat \qd(\chi)=r\sum_{t=1}^{m-1}\frac tm\chi(t)=r\,B_{1,\chi},
\end{equation}
the generalized Bernoulli number. An odd character $\chi$ is necessarily primitive of conductor $m$, and for it $B_{1,\chi}=-L(0,\chi)\ne0$, by the functional equation and $L(1,\bar\chi)\ne0$ \cite[Chap.~4]{Washington97}.
\end{proof}

\begin{example}\label{ex:mt}
\begin{enumerate}[label=\textup{(\alph*)}]
\item \emph{Cubic $(1,1,1)$.} Here $G=\{1,2\}$, $\qd=(0,1)$ and $\hat\qd=(1,-1)$. So $\mathrm{MT}=T_{\Q(\omega)}$ has dimension $2$, and $\mathrm{Hg}=U(1)$ is the norm-one torus.
\item \emph{Mirror block of the quintic.} Here $G=(\Z/5\Z)^\times=\langle2\rangle$, and $\qd(1),\qd(2),\qd(4),\qd(3)=0,1,3,2$. With $\chi(2)=i^c$ we find $\hat\qd=6,\ -3-i,\ 0,\ -3+i$ for $c=0,1,2,3$. So $\dim\mathrm{MT}=3$ and $\dim\mathrm{Hg}=2$, and $\mathrm{MT}$ is a proper subtorus of the $4$-dimensional torus $T_{\Q(\zeta_5)}$. The missing direction is the quadratic character, which is killed by charge conjugation.

\item \emph{$H^3$ of the quintic.} The $50$ orbits other than the mirror block have types $\{1,1,2,2\}$, and all $51$ orbits have $\dim\mathrm{MT}=3$. The Mumford--Tate group of a direct sum can be larger than those of its summands, so we treat all blocks together. Let $K=\Q(\zeta_5)$, and let $H^3(F)=\bigoplus_OV_O$ be the decomposition into one-dimensional $K$-vector spaces. The coordinates of the cocharacter lattice of $T=\prod_O\mathrm{Res}_{K/\Q}\mathbb G_m$ are indexed by the pairs $(O,t)$ with $t\in G=(\Z/5\Z)^\times$. Up to the weight convention of Lemma~\ref{lem:mt-rank}, the Hodge cocharacter is the vector $\nu=(\qd_O(t))_{O,t}$.

As in Lemma~\ref{lem:mt-rank}, the dimension of $\mathrm{MT}(H^3(F))$ is the rank of the four Galois translates $\nu_s=(\qd_O(st))_{O,t}$ with $s\in G$. This is the number of characters $\chi$ of $G$ such that $\hat\qd_O(\chi)\ne0$ for at least one block. By Proposition~\ref{prop:mt-parity} the nontrivial even character does not occur, so the rank is at most $3$, and the mirror block shows that it is at least $3$. Hence $\dim\mathrm{MT}(H^3(F))=3$.
\item \emph{A K3 model.} The transcendental orbit has $G=\{\pm1\}$ and $\qd=(0,2)$, so $\dim\mathrm{MT}=2$. Each algebraic orbit has constant type $\qd\equiv1$. So $\hat\qd$ is supported on $\mathbf1$, $\mathrm{MT}=\mathbb G_m$, and $\mathrm{Hg}$ is trivial. These classes are Hodge classes, as in Proposition~\ref{prop:k3-picard}(i).
\end{enumerate}
\end{example}

\subsection{Sato--Tate groups}\label{sec:st-sub}

\begin{any}
The Sato--Tate group describes how the Frobenius eigenvalues are distributed as $p$ varies. Let $M$ be a motive of weight $n$ over $\Q$ with $\ell$-adic realization $\rho_\ell$, and consider the normalized Frobenius classes $p^{-n/2}\rho_\ell(\Frob_p)$. The \emph{Sato--Tate group} $\mathrm{ST}(M)$ is a compact Lie group in which these classes are conjecturally equidistributed for the Haar measure \cite{BanaszakKedlaya15,Sutherland19}. It is a maximal compact subgroup of the $\C$-points of an algebraic group built from the Zariski closure of the image of $\rho_\ell$. For CM motives the Sato--Tate group is known.
\end{any}

\begin{fact}[{\cite{Serre68,Sutherland19}}]\label{fact:st-cm}
Let $M=\bigoplus_O\Ind_{G_{K_O}}^{G_\Q}\psi_O$ with $\psi_O$ algebraic Hecke characters.
\begin{enumerate}[label=\textup{(\roman*)}]
\item The identity component $\mathrm{ST}(M)^0$ is the maximal compact subgroup of $\mathrm{Hg}(M)(\C)$, which is a compact torus.
\item $\mathrm{ST}(M)/\mathrm{ST}(M)^0\cong\Gal(L/\Q)$, where the \emph{Sato--Tate field} $L$ is the smallest Galois extension such that the Zariski closure of $\rho_\ell(G_L)$ is connected. The field $L$ contains the compositum of the $K_O$. It can be larger when some $\psi_O$ has a nontrivial finite-order part, as for the algebraic lines of the K3 model, where $\psi_O(\fp)/p=\zeta$ is a root of unity.
\item The normalized Frobenius classes are equidistributed. This follows from Hecke's theorem on the nonvanishing of Hecke $L$-functions on $\mathrm{Re}(s)=1$ {\cite{Hecke18,Hecke20}}.
\end{enumerate}
\end{fact}

\begin{proposition}\label{prop:st-examples}
\begin{enumerate}[label=\textup{(\roman*)}]
\item For $(1,1,1)$, $\mathrm{ST}=N_{\mathrm{SU}(2)}(U(1))$ is the normalizer in $\mathrm{SU}(2)$ of the diagonal torus $U(1)$. We write $\mathbb E$ for the expectation with respect to the pushforward of the Haar measure of $\mathrm{ST}$. The normalized traces $x_p=a_p/\sqrt p$ vanish for $p\equiv2\pmod 3$. For $p\equiv1\pmod3$ they are $2\cos\theta_p$, with $\theta_p$ equidistributed on $[0,\pi]$. Hence $\mathbb E[x^2]=1$ and $\mathbb E[x^4]=3$.
\item For the mirror block of the quintic, $\mathrm{ST}^0=U(1)^2$, embedded in $\mathrm{USp}(4)$ as $\mathrm{diag}(z_1,z_2,\bar z_1,\bar z_2)$. Suppose moreover that the Sato--Tate field is $\Q(\zeta_5)$. Then $\mathrm{ST}/\mathrm{ST}^0\cong\Z/4\Z$, and the following hold. The normalized trace $y_p=a_p/p^{3/2}$ vanishes for $p\not\equiv1\pmod5$. For $p\equiv1\pmod5$ it is $2\cos\theta_1+2\cos\theta_2$, with $(\theta_1,\theta_2)$ equidistributed on the torus. Hence $\mathbb E[y^2]=1$ and $\mathbb E[y^4]=9$, and over split primes $\mathbb E[y^2]=4$ and $\mathbb E[y^4]=36$.
\end{enumerate}
\end{proposition}

\begin{proof}
\begin{enumerate}[label=\textup{(\roman*)}]
\item This is the classical case of an elliptic curve over $\Q$ with complex multiplication by $\Q(\omega)$ \cite[\S\S2.4 and~3.1]{Sutherland19}. Here $L=\Q(\omega)$, and $\mathrm{Hg}=U(1)$ by Example~\ref{ex:mt}(a). The nonidentity component consists of the elements of $N(U(1))$ outside $U(1)$. These have trace $0$ and correspond to the inert primes. For $x=2\cos\theta$ with $\theta$ uniform, $\mathbb E[x^2]=2$ and $\mathbb E[x^4]=6$. Since half of the primes split, the moments over all primes are $1$ and $3$.
\item By Example~\ref{ex:mt}(b), $\dim\mathrm{Hg}=2$, which gives $\mathrm{ST}^0$. At a split prime the four eigenvalues are $\sigma_t(\lambda)/p^{3/2}$, $t\in(\Z/5\Z)^\times$, and $\sigma_4$ is complex conjugation. So they have the form $z_1,z_2,\bar z_1,\bar z_2$. A generator of $\Gal(\Q(\zeta_5)/\Q)$ permutes the four lines cyclically (Subsection~\ref{sec:quintic}). So the nonidentity components consist of matrices without fixed lines, which have trace $0$. These components correspond to the non-split primes, consistent with Proposition~\ref{prop:nonsplit}. On the identity component, let $X=2\cos\theta_1$ and $Y=2\cos\theta_2$, which are independent. Then $\mathbb E[(X+Y)^2]=2+2=4$ and $\mathbb E[(X+Y)^4]=6+6\cdot2\cdot2+6=36$. Since a quarter of the primes split, the moments over all primes are $1$ and $9$.
\end{enumerate}
\end{proof}

\begin{remark}
The rank-four motive of the Fermat quintic cut out by the mirror block. Its Hecke character and its Sato--Tate group are treated by Fit\'e, Kedlaya and Sutherland \cite[Example~7.2]{FKS16}. They identify the group, denoted $F_{ac}$ there, with component group cyclic of order $4$ and trace moments $1$ and $9$, and they give numerical evidence for equidistribution. Proposition~\ref{prop:st-examples}(ii) agrees with their results.
\end{remark}

\begin{example}
\begin{enumerate}[label=\textup{(\alph*)}]
\item For $(1,1,1)$ and the $428$ primes $5\le p<3000$ we find $\frac1{428}\sum x_p^2=0.963$ and $\frac1{428}\sum x_p^4=2.87$, and $51.6\%$ of the $x_p$ vanish.
\item For the mirror block of the quintic and the $563$ split primes $p<20000$ we find $\mathbb E[y^2]\approx3.93$ and $\mathbb E[y^4]\approx35.2$, against the predicted values $4$ and $36$.
\end{enumerate}
\end{example}

\begin{remark}[Component group]\label{rmk:st-components}
The identity component of the Sato--Tate group is the compact form of the Hodge group, which is determined by the $U(1)$ charges along the orbits. The component group is a different matter, and to find it we need to know more than the modular data. By Fact~\ref{fact:st-cm} it is $\Gal(L/\Q)$, where the Sato--Tate field $L$ depends on the arithmetic characters $\psi_O$ and their finite-order parts. Consider for example the model $(1,1,1)$. The projected $S$-matrix entries generate $\Q(\zeta_{12})$, and the operators $\Phi_t$ with $t\in(\Z/12\Z)^\times$ are four distinct operators. One might therefore expect four components, but the component group has order two and the field is $\Q(\omega)$. The reason is that $\Phi_7=-I$ already lies in the identity component.
\end{remark}

\section{Examples}\label{sec:examples}

So far the cubic $(1,1,1)$ has been our main running example, and it has served us well. In this final section we apply the construction to the other models in Table~\ref{tab:models}, each of which illustrates a different feature.

\subsection{Fermat quintic}\label{sec:quintic}

Throughout this subsection $\bk=(3^5)$. Then $h_i=m=5$, $w=\one$ and $d=3$, and $X=F$ is the Fermat quintic. D-branes on this model at the Gepner point were studied in \cite{RecknagelSchomerus98,BDLR00,Recknagel03,BrunnerGaberdiel05}. D-brane superpotentials on the quintic and its mirror, and their arithmetic properties, were studied in \cite{Walcher07,MorrisonWalcher09,Walcher12}.

\subsubsection{Labels and Hodge numbers}
\begin{any}
The label set is $\cR(\bk)=\{\ba\in\{1,2,3,4\}^5:\sum a_i\equiv0\pmod5\}$, with $\qd(\ba)=\sum a_i/5-1$. It has $204$ elements, and the numbers of labels of degree $0,1,2,3$ are $1,101,101,1$. These are the Hodge numbers of the quintic threefold \cite{CdGP91}, and both counts follow from the orthogonality of the characters of $\Z/5\Z$.
\end{any}

\subsubsection{Galois action and mirror block}
\begin{any}
Let $t\in(\Z/5\Z)^\times$. The equation $t\ba=\ba$ forces $(t-1)a_i\equiv0\pmod5$ for all $i$, which is impossible unless $t=1$. So all $51$ Galois orbits have size $4$, and every stabilizer field is $\Q(\zeta_5)$.
\end{any}

\begin{any}[The mirror block]
The orbit of $\one$ is $\{t\one\}$ and plays a special role. It consists of the lines of degree $0,1,2,3$ whose labels have all entries equal. These are exactly the characters that are trivial on the Greene--Plesser group
\begin{equation}
G=\{g\in\mu_5^5:\textstyle\prod g_i=1\}/\mu_5.
\end{equation}
Indeed, the character $\ba(g)=\prod g_i^{a_i}$ is trivial on $G$ if and only if $\ba$ is a multiple of $\one$. Hence the orbit of $\one$ spans $H^3(F)^G$, which is the middle cohomology of the mirror quintic at its Fermat point \cite{GreenePlesser90}. We call it the \emph{mirror block}.
\end{any}

\subsubsection{Euler factors}
\begin{any}[Sign convention]
In this subsection and in Appendix~\ref{sec:tables} we write $a_p$ for $\sum_tj_p(t\one)$. Since $d=3$, this is \emph{minus} the trace of the geometric Frobenius on the mirror block, and it has the opposite sign to the modular form convention $a_p=\tr(\Frob_p)$ that we use in Section~\ref{sec:forms}. The even moments in Section~\ref{sec:mtst} do not depend on this choice.
\end{any}

\begin{any}
By Theorem~\ref{thm:etale}, the Euler factor of the mirror block at $p\ne5$ is a product over the cycles of multiplication by $p$ on $\{\one,2\one,3\one,4\one\}$. Since $d=3$, the sign in front of each Jacobi sum is $-(-1)^3=+1$. There are three cases.
\begin{enumerate}[label=\textup{(\roman*)}]
\item If $p\equiv1\pmod 5$, there are four $1$-cycles, and the factor is $\prod_{t=1}^4(1+j_p(t\one)T)$.
\item If $p\equiv4\pmod5$, there are two $2$-cycles $\{\one,4\one\}$ and $\{2\one,3\one\}$, and the factor is $(1+j_{p^2}(\one)T^2)(1+j_{p^2}(2\one)T^2)$.
\item If $p\equiv2,3\pmod5$, there is one $4$-cycle, and the factor is $1+j_{p^4}(\one)T^4$.
\end{enumerate}
\end{any}

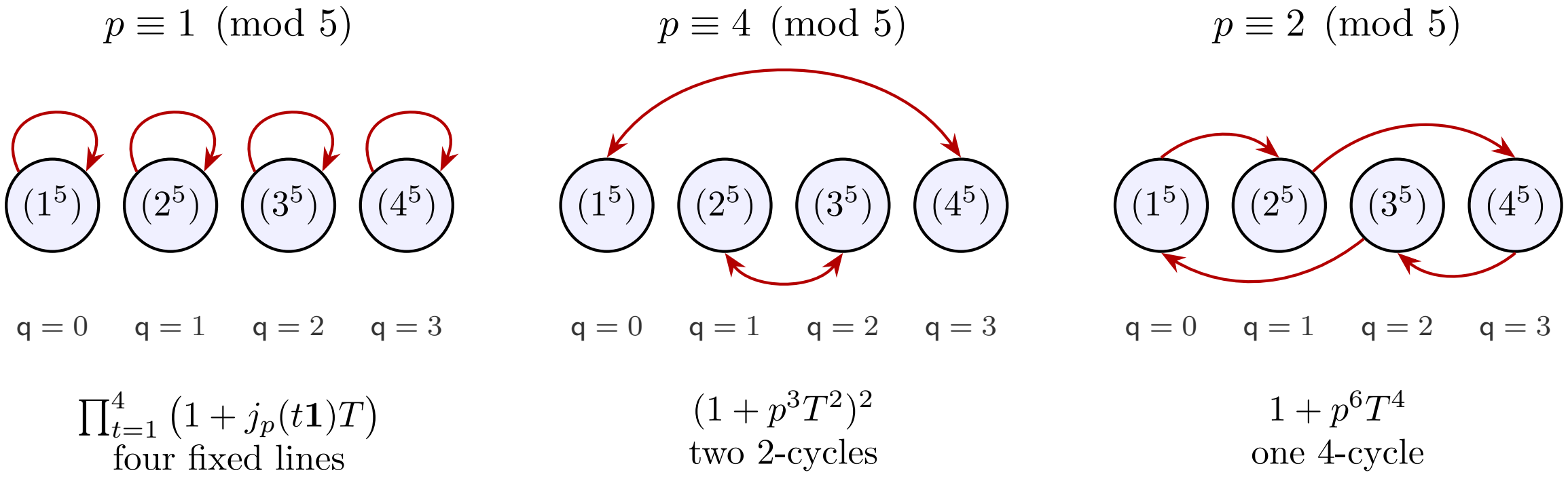
\begin{figure}[htbp]
\centering

\begin{tikzpicture}[>=Stealth,
  line/.style={circle,draw,thick,fill=blue!6,minimum size=9mm,inner sep=0pt,font=\footnotesize},
  fr/.style={->,thick,red!70!black}]
\foreach \panel/\xs/\title in {0/0/{$p\equiv1\pmod5$},1/5.4/{$p\equiv4\pmod5$},2/10.8/{$p\equiv2\pmod5$}}{
  \begin{scope}[xshift=\xs cm]
  \node[font=\small] at (1.72,1.75) {\title};
  \node[line] (a\panel) at (0,0) {$(1^5)$};
  \node[line] (b\panel) at (1.15,0) {$(2^5)$};
  \node[line] (c\panel) at (2.3,0) {$(3^5)$};
  \node[line] (d\panel) at (3.45,0) {$(4^5)$};
  \foreach \n/\q in {a/0,b/1,c/2,d/3}{\node[font=\scriptsize,gray!40!black] at ($(\n\panel)+(0,-1.2)$) {$\qd=\q$};}
  \end{scope}
}
\foreach \n in {a,b,c,d}{\draw[fr] (\n0.north west) .. controls +(-0.35,0.75) and +(0.35,0.75) .. (\n0.north east);}
\draw[fr,<->] (a1.north) to[bend left=55] (d1.north);
\draw[fr,<->] (b1.south) to[bend right=55] (c1.south);
\draw[fr] (a2.north) to[bend left=40] (b2.north);
\draw[fr] (b2.north east) to[bend left=40] (d2.north);
\draw[fr] (d2.south) to[bend left=40] (c2.south);
\draw[fr] (c2.south west) to[bend left=35] (a2.south);
\node[font=\footnotesize,align=center] at (1.72,-2.2) {$\prod_{t=1}^4\big(1+j_p(t\one)T\big)$\\ four fixed lines};
\node[font=\footnotesize,align=center] at (7.12,-2.2) {$(1+p^3T^2)^2$\\ two $2$-cycles};
\node[font=\footnotesize,align=center] at (12.52,-2.2) {$1+p^6T^4$\\ one $4$-cycle};
\end{tikzpicture}

\caption{Frobenius permutes the Ramond ground states. The four lines of the mirror block of the quintic are the labels $t\one=(t^5)$, with $U(1)$ charges $\qd=0,1,2,3$, and the geometric Frobenius at $p$ maps the line of $t\one$ to that of $pt\one$ (Lemma~\ref{lem:galois-lines}). Each cycle of length $f$ contributes a factor $1+j_{p^f}(t\one)T^f$ to the Euler factor (Theorem~\ref{thm:etale} and Proposition~\ref{prop:nonsplit}). For $p\equiv3\pmod5$ the $4$-cycle runs in the opposite direction.}\label{fig:frob-lines}
\end{figure}

Figure~\ref{fig:frob-lines} shows the three cases.

\begin{proposition}[Split primes]
Let $p\equiv1\pmod5$. Then
\begin{equation}
\prod_{t=1}^4(1+j_p(t\one)T)=1+a_pT+b_ppT^2+a_pp^3T^3+p^6T^4
\end{equation}
with $a_p,b_p\in\Z$.
\end{proposition}

\begin{proof}
Let $e_1,\dots,e_4$ be the elementary symmetric functions of the four numbers $j_p(t\one)$.
\begin{enumerate}[label=\textup{(\roman*)}]
\item The $e_k$ lie in $\Z$. Indeed, $\sigma_s(j_p(\ba))=j_p(s\ba)$, because applying $\sigma_s$ replaces the power-residue character by its $s$-th power. So $\Gal(\Q(\zeta_5)/\Q)$ permutes the four numbers, and their symmetric functions are rational algebraic integers.
\item The roots come in pairs $\lambda,p^3/\lambda$. Since $\chi$ has odd order, $\chi(-1)=1$, and Lemma~\ref{lem:gauss}(ii) gives
\begin{equation}
j_p(t\one)j_p(-t\one)=p^{-2}\prod_{i}g(\chi^{t})g(\chi^{-t})=p^{-2}(\chi^t(-1)p)^5=p^3.
\end{equation}
Pairing $t$ with $5-t$, we obtain $e_4=\prod_tj_p(t\one)=p^6$ and $e_3=p^3e_1$. This is the stated shape with $a_p=e_1$.
\item It remains to show that $p\mid e_2$. Fix the canonical power-residue convention and the indexing of Examples~\ref{ex:q11-crys} and~\ref{ex:stickel}. By Theorem~\ref{thm:GK}, or by Stickelberger's theorem (Fact~\ref{fact:stickel}), the valuation of $j_p(t\one)$ at the prime of $\Q(\zeta_5)$ singled out by the embedding $s$ is $4-(st\bmod5)\in\{0,1,2,3\}$. Consider the four pairs $t\ne t'$ with $t+t'\not\equiv0\pmod5$. At each of the four primes above $p$, the sum of the two valuations is at least $1$, as one checks in the sixteen cases. Hence $p\mid j_p(t\one)j_p(t'\one)$. The two pairs with $t+t'\equiv0$ contribute $2p^3$. Hence $e_2\in p\Z$.
\end{enumerate}
\end{proof}

\begin{example}
\begin{enumerate}[label=\textup{(\alph*)}]
\item At $p=11$ we find $a_{11}=-89$ and $b_{11}=351$, so the factor is $1-89T+3861T^2-118459T^3+11^6T^4$.
\item At $p=31$ we find $a_{31}=-409$ and $b_{31}=2641$. At $p=41,61,71$ the pairs $(a_p,b_p)$ are $(981,9211)$, $(1111,10951)$ and $(101,-8379)$.
\item The full trace $\sum_{\ba\in\cR}j_p(\ba)$ equals $\#F(\F_p)-\#\PP^3(\F_p)$. For $p=11,31,41,61,71$ it is $461$, $16641$, $-17469$, $4161$ and $-67349$. We counted points and found the same values.
\end{enumerate}
\end{example}

\begin{example}[Mirror block at $p=11$ in {$\Z[\zeta_5]$}]\label{ex:q11}
The number $2$ is a primitive root modulo $11$, with powers $2,4,8,5,10,9,7,3,6,1$. Let $\zeta=\zeta_5$, let $\chi$ be the character of order $5$ of $\F_{11}^\times$ with $\chi(2^k)=\zeta^k$, and let $\mathbf e(x)=e^{2\pi ix/11}$. Then $j_{11}(\one)=g(\chi)^5/11$.

In the basis $1,\zeta,\zeta^2,\zeta^3$ of $\Z[\zeta]$ one finds
\begin{equation}
j_{11}(\one)=-26-20\zeta+15\zeta^2-10\zeta^3 ,
\end{equation}
and the conjugates $j_{11}(t\one)=\sigma_t(j_{11}(\one))$ are
\begin{equation}
j_{11}(2\one)=-41-25\zeta-35\zeta^2-15\zeta^3,\ \ j_{11}(3\one)=-16+25\zeta+10\zeta^2-10\zeta^3,\ \ j_{11}(4\one)=-6+20\zeta+10\zeta^2+35\zeta^3.
\end{equation}
Their sum is $a_{11}=4\cdot(-26)-(-20+15-10)=-89$, and $\prod_t(1+j_{11}(t\one)T)=1-89T+3861T^2-118459T^3+11^6T^4$, with $3861=11\cdot351$ and $118459=11^3\cdot89$.
\end{example}

\subsubsection{$51$ orbits}
\begin{any}
The $204$ labels fall into three classes under permutation of the five factors and the Galois action. The class of a label is determined by the multiset of its entries.
\begin{center}
\small
\begin{tabular}{|l|l|c|c|}
\hline
Galois orbit of multisets & permutations & orbits & degrees $\qd$ along the orbit\\
\hline
$\{1^5\},\{2^5\},\{3^5\},\{4^5\}$ & $1$ each & $1$ & $0,1,2,3$\\
$\{1^3,3,4\},\{1,2^3,3\},\{2,3^3,4\},\{1,2,4^3\}$ & $20$ each & $20$ & $1,1,2,2$\\
$\{1^2,2^2,4\},\{2^2,3,4^2\},\{1^2,2,3^2\},\{1,3^2,4^2\}$ & $30$ each & $30$ & $1,2,1,2$\\
\hline
\end{tabular}
\end{center}
Multiplying a multiset by $t=2,3,4$ modulo $5$ gives the other members of its row. The multiset $\{1^3,3,4\}$ has $5!/3!=20$ permutations, and $\{1^2,2^2,4\}$ has $5!/(2!2!)=30$.
\end{any}

\begin{any}
\begin{enumerate}[label=\textup{(\roman*)}]
\item The number of lines of degree $1$ is $1+20\cdot2+30\cdot2=101$, in agreement with the Hodge number stated above. The total is $4(1+20+30)=204$.
\item Only the first row contains lines of degree $0$ and $3$. The holomorphic $3$-form and its conjugate therefore lie in the mirror block, so this block governs the periods of the mirror family.
\end{enumerate}
\end{any}

\begin{example}[Crystalline valuations at $p=11$]\label{ex:q11-crys}
Take the canonical character $\chi_{11,1/5}=\Teich^{2}$, so that $\zeta\mapsto\Teich(2)^2$ in Example~\ref{ex:q11}. Then the four values $j_{11}(t\one)$, $t=1,2,3,4$, reduce modulo $11^4$ to $13310$, $12100$, $4246$ and $14178$. Their $11$-adic valuations are $3,2,1,0$.

Theorem~\ref{thm:crys} predicts $j_{11}(t\one)=(-1)^{r+E}11^{E-1}\Gamma_{11}(\frac{5-t}5)^5$ with $E=|{-t\one}|=5-t$. The predicted valuation is $E-1=4-t=d-\qd(t\one)$, and the predicted residues modulo $11^4$ agree with the four numbers above.

So the line of the holomorphic $3$-form ($t=1$, $\qd=0$) carries the eigenvalue of valuation $3$, and the unit root lies on the line of degree $3$. The Newton polygon of the mirror block at $11$ is the Hodge polygon $(0,1,2,3)$.
\end{example}

\begin{example}[Stickelberger's factorization at $p=11$]\label{ex:stickel}
For $s=1,\dots,4$ let $\mathfrak P_s$ be the prime of $\Z[\zeta]$ above $11$ for which $\zeta\equiv\Teich(2)^{2s}$. Reducing the four expressions of Example~\ref{ex:q11} under these four embeddings gives the following $11$-adic valuations.
\begin{equation}
\begin{array}{|c|c|c|c|c|}
\hline
 & \mathfrak P_1 & \mathfrak P_2 & \mathfrak P_3 & \mathfrak P_4\\\hline
j_{11}(\one) & 3&2&1&0\\
j_{11}(2\one) & 2&0&3&1\\
j_{11}(3\one) & 1&3&0&2\\
j_{11}(4\one) & 0&1&2&3  \\ \hline
\end{array}
\end{equation}
\begin{enumerate}[label=\textup{(\roman*)}]
\item The first row says that $(j_{11}(\one))=\mathfrak P_1^3\mathfrak P_2^2\mathfrak P_3$, an ideal of norm $11^{3+2+1}=11^6$.
\item Each row is obtained from the first by permuting the columns, by applying $\sigma_t$. The entry in row $t$ and column $s$ is $3-\qd(st\one)$.
\item The valuation at $\mathfrak P_s$ is the crystalline valuation of Example~\ref{ex:q11-crys} for the conjugate embedding.
\end{enumerate}
This is an instance of Stickelberger's theorem (Fact~\ref{fact:stickel}), which says that the prime factorization of a Jacobi sum is given by the Hodge degrees of the lines in its Galois orbit.
\end{example}

\subsubsection{Frobenius on the Cardy lattice of the mirror block}
\begin{any}
We can now repeat for the quintic what we did for the cubic in Proposition~\ref{prop:frob-matrix}. As for $(1,1,1)$, Frobenius at a split prime acts on the mirror part of the Cardy lattice by an integral matrix. Let $P$ be the projection of $V_\C$ onto the span of the four lines $e_{t\one}$. It is defined over $\Q$ because the mirror block is a union of Galois orbits, and it commutes with $\rho(\Frob_p)$.
\end{any}

\begin{proposition}\label{prop:quintic-frob}
Let $A$ be a wedge tensor product with $\sum_iM_i=s$.
\begin{enumerate}[label=\textup{(\roman*)}]
\item The vector $Pb_A$ depends only on $s\in\Z/5\Z$. We denote it by $\beta_s$.
\item $\beta_0+\dots+\beta_4=0$ and $P(V_\Z)=\bigoplus_{s=0}^3\Z\beta_s$. The assignment $\beta_s\mapsto\zeta^s$ identifies $P(V_\Z)$ with $\Z[\zeta_5]$.
\item Let $p\equiv1\pmod5$. For a suitable choice of the prime of $\Q(\zeta_5)$ above $p$, $\rho(\Frob_p)$ acts on $P(V_\Z)$ as multiplication by $\lambda=-j_p(\one)\in\Z[\zeta_5]$.
\end{enumerate}
\end{proposition}

\begin{proof}
\begin{enumerate}[label=\textup{(\roman*)}]
\item The coefficient of $e_{t\one}$ in $b_A$ is $\prod_ic_t\zeta^{tM_i}=c_t^5\zeta^{ts}$, which depends only on $s$.
\item The relation follows from $\sum_s\zeta^{ts}=0$. The map $\Z[\zeta]\to P(V_\C)$ given by $x\mapsto\sum_tc_t^5\sigma_t(x)e_{t\one}$ sends $\zeta^s$ to $\beta_s$, and it is injective by the Vandermonde determinant.
\item Choose a prime of $\Q(\zeta_5)$ above $p$, and let $\chi$ be the fifth power residue character at this prime. Then the eigenvalue of $\rho(\Frob_p)$ on $e_{t\one}$ is $-j_p(t\one)=\sigma_t(\lambda)$. Multiplying the $t$-th coordinate by $\sigma_t(\lambda)$ is the image of multiplication by $\lambda$ on $\Z[\zeta]$.
\end{enumerate}
\end{proof}
\begin{example}[$p=11$]
Here $\lambda=-j_{11}(\one)=26+20\zeta-15\zeta^2+10\zeta^3$. We multiply the basis $1,\zeta,\zeta^2,\zeta^3$ by $\lambda$ and reduce with $\zeta^4=-1-\zeta-\zeta^2-\zeta^3$. For instance, the second column comes from
\begin{equation}
\lambda\zeta=26\zeta+20\zeta^2-15\zeta^3+10\zeta^4=-10+16\zeta+10\zeta^2-25\zeta^3.
\end{equation}
The result is
\begin{equation}
\rho(\Frob_{11})\big|_{P(V_\Z)}=\begin{pmatrix}26&-10&25&-35\\20&16&15&-10\\-15&10&41&-20\\10&-25&35&6\end{pmatrix}.
\end{equation}
Its characteristic polynomial is $T^4-89T^3+3861T^2-118459T+11^6$, whose reverse is the Euler factor of the mirror block found in Example~\ref{ex:q11}.
\end{example}

\subsubsection{Descent operators on the mirror block}

\begin{proposition}\label{prop:quintic-phi}
Under $\beta_s\mapsto\zeta^s$, the operators $\Phi_t$ act on $P(V_\Z)\cong\Z[\zeta_5]$ as follows.
\begin{enumerate}[label=\textup{(\roman*)}]
\item $\Phi_3(x)=u\,\sigma_3(x)$, where
\begin{equation}
u=-\Big(\frac{1-\zeta^3}{1-\zeta}\Big)^5=-(1+\zeta+\zeta^2)^5=-3+5\zeta^2+5\zeta^3.
\end{equation}
\item $\Phi_9(x)=-\bar x$.
\item $\Phi_{11}=-1$.
\end{enumerate}
Moreover $u$ is a unit with $u\,\sigma_3(u)=-1$. Hence $\Phi_3^2(x)=u\sigma_3(u)\sigma_9(x)=-\bar x=\Phi_9(x)$ and $\Phi_3^4=1$, as Theorem~\ref{thm:descent}\textup{(3)} requires. Here $3^2=9$ and $3^4=81\equiv1\pmod{20}$.
\end{proposition}

\begin{proof}
\begin{enumerate}[label=\textup{(\roman*)}]
\item By the table of Subsection~\ref{sec:ex-k3-galois}, $\sigma_3$ maps the wedge $(0,2M+1)$ to $(2,3(2M+1))$ with sign $-1$. Put $M''=3M+1$, so that $3(2M+1)=2M''+1$. Proposition~\ref{prop:LGlattice}(i) gives
\begin{equation}
v_{(2,2M''+1)}=w_{M''-1}+w_{M''}+w_{M''+1}=w_{3M}+w_{3M+1}+w_{3M+2}.
\end{equation}
For a tensor product of five wedges with $\sum M_i=s$, it follows that $\Phi_3b_A=(-1)^5\bigotimes_i(w_{3M_i}+w_{3M_i+1}+w_{3M_i+2})$. Its projection is $-\sum_{\delta\in\{0,1,2\}^5}\beta_{3s+\sum\delta_i}$, which corresponds in $\Z[\zeta]$ to $-\zeta^{3s}(1+\zeta+\zeta^2)^5=u\,\sigma_3(\zeta^s)$.
\item To expand $u$, note that $(1+x+x^2)^5$ has coefficients $1,5,15,30,45,51,45,30,15,5,1$. Folding them modulo $x^5-1$ gives $53,50,45,45,50$. Subtracting $50(1+\zeta+\dots+\zeta^4)=0$ leaves $3-5\zeta^2-5\zeta^3$, so $u=-3+5\zeta^2+5\zeta^3$.
\item The number $1+\zeta+\zeta^2=(1-\zeta^3)/(1-\zeta)$ is a quotient of two elements of norm $5$, so $u$ is a unit. More explicitly, $1+\zeta+\zeta^2=\zeta\phi$ with $\phi=1+\zeta+\zeta^{-1}=1+2\cos\frac{2\pi}5$, the golden ratio. Hence $u=-\zeta^5\phi^5=-\phi^5$. Since $\sigma_3(\phi)=1+\zeta^3+\zeta^{-3}=1+2\cos\frac{6\pi}5=-\phi^{-1}$, we get $\sigma_3(u)=\phi^{-5}$ and $u\sigma_3(u)=-1$.
\item For $t=9$, $\sigma_9$ maps $(0,\mu)$ to $(0,9\mu)$ with sign $-1$. Since $9(2M+1)=2(-M-1)+1+10(2M+1)$, this sends $M$ to $-M-1$ and $s$ to $-s-5\equiv-s$. Hence $\Phi_9(\zeta^s)=(-1)^5\zeta^{-s}$.
\item For $t=11$ the table gives the identity permutation with sign $-1$ in each factor.
\end{enumerate}
\end{proof}

\begin{remark}
Numerically $u=-\phi^5=-11.0902$ and $\sigma_3(u)=\phi^{-5}=0.0902$. So the descent datum on the mirror block is $\sigma_3$ twisted by the fifth power of the golden ratio, up to sign.
\end{remark}

\begin{proposition}[Non-split primes]\label{prop:nonsplit}
\begin{enumerate}[label=\textup{(\roman*)}]
\item For $p\equiv4\pmod5$ the factor is $(1+p^3T^2)^2$.
\item For $p\equiv2,3\pmod5$ the factor is $1+p^6T^4$.
\end{enumerate}
\end{proposition}

\begin{proof}
\begin{enumerate}[label=\textup{(\roman*)}]
\item Let $\chi$ be a character of order $5$ of $\F_{p^2}^\times$. Its restriction to $\F_p^\times$ has order dividing $\gcd(5,p-1)=1$, so it is trivial. Lemma~\ref{lem:relative} with $Q=p$ gives $g(\chi^t)=p\,\chi^t(y_0)$, where $\mathrm{Tr}(y_0)=y_0+y_0^p=0$. Then $y_0^{p-1}=-1$, so $y_0^{2(p-1)}=1$ and $\chi^t(y_0)^{2(p-1)}=1$. On the other hand $\chi^t(y_0)^5=1$, because $\chi$ has order $5$. Since $p-1\equiv3\pmod5$, we have $\gcd(5,2(p-1))=1$, and therefore $\chi^t(y_0)=1$. Hence $g(\chi^t)=p$ and $j_{p^2}(t\one)=p^{-2}\cdot p^5=p^3$, so each $2$-cycle contributes $1+p^3T^2$.
\item Now $p^2\equiv4\equiv-1\pmod5$. So a character $\chi$ of order $5$ of $\F_{p^4}^\times$ is trivial on $\F_{p^2}^\times$, and Lemma~\ref{lem:relative} with $Q=p^2$ gives $g(\chi^t)=p^2\chi^t(y_0)$ with $y_0$ of trace zero. For odd $p$ this means $y_0^{p^2-1}=-1$. For $p=2$ we have $-1=1$, and the trace-zero elements form $\F_4$, so $y_0\in\F_4^\times$. In both cases the order of $\chi^t(y_0)$ divides $\gcd(5,2(p^2-1))=1$. Hence $g(\chi^t)=p^2$ and $j_{p^4}(t\one)=p^{-4}p^{10}=p^6$.
\end{enumerate}
\end{proof}

\subsubsection{Greene--Plesser orbifold as an average of twists}
\begin{any}
We end our discussion of the quintic with a curious observation about the mirror. Let $G=\{g\in\mu_5^5:\prod g_i=1\}/\mu_5$, a group of order $5^4/5=125$. For $g\in G$ let
\begin{equation}
N_g=\#\{\mathbf y\in F(\overline\F_q):F_q(\mathbf y)=g\mathbf y\}
\end{equation}
be the number of $g$-twisted $\F_q$-points of $F$.
\end{any}

\begin{proposition}\label{prop:gp}
Let $q\equiv1\pmod5$.
\begin{enumerate}[label=\textup{(\roman*)}]
\item The average of the twisted point counts is
\begin{equation}
\frac1{|G|}\sum_{g\in G}N_g=\#\PP^3(\F_q)-\tr\big(F_q\mid H^3(F)^G\big)=\#\PP^3(\F_q)+\sum_{t=1}^4j_q(t\one).
\end{equation}
\item $N_g=\#F_{\mathbf c}(\F_q)$ for any $\mathbf c\in(\F_q^\times)^5$ with $c_i^{(q-1)/5}=g_i$. Such a $\mathbf c$ exists for every $g\in G$, and the $\mathbf c$ that arise in this way are those for which $\prod_ic_i$ is a fifth power.
\end{enumerate}
\end{proposition}

\begin{proof}
\begin{enumerate}[label=\textup{(\roman*)}]
\item By the Grothendieck--Lefschetz trace formula for $g^{-1}F_q$ \cite{Milne80},
\begin{equation}
N_g=\sum_k(-1)^k\tr\big((g^{-1}F_q)^*\mid H^k\big).
\end{equation}
Since $G$ is abelian, $\frac1{|G|}\sum_g(g^{-1})^*$ is the projector onto the $G$-invariants, and it commutes with $F_q^*$. So the average is $\sum_k(-1)^k\tr(F_q^*\mid H^k(F)^G)$. The even cohomology is spanned by the powers of the hyperplane class, which are $G$-invariant, and it contributes $1+q+q^2+q^3$. The only odd cohomology is $H^3$. By the description of the mirror block above, $H^3(F)^G$ is spanned by the lines $t\one$, on which $F_q$ acts by $(-1)^3j_q(t\one)$ (Theorem~\ref{thm:lines}).
\item The proof of Theorem~\ref{thm:lines} identifies $F_{\mathbf c}(\F_q)$ with the fixed points of $\gamma^{-1}F_q$, where $\gamma_i=u_i^{q-1}$ and $u_i^5=c_i$. Thus $\gamma_i=c_i^{(q-1)/5}$. The product $\prod_i\gamma_i=(\prod_ic_i)^{(q-1)/5}$ equals $1$ if and only if $\prod c_i$ is a fifth power.
\end{enumerate}
\end{proof}

\begin{example}
Consider the $125$ twisted quintics $\sum c_iy_i^5=0$ with $c_5=1$, $c_i\in\F_q^\times/(\F_q^\times)^5$ and $\prod c_i\in(\F_q^\times)^5$. Averaging their point counts and subtracting $\#\PP^3(\F_q)$ gives $-89$ for $q=11$ and $-409$ for $q=31$. These agree with the coefficients $a_{11}$ and $a_{31}$ computed earlier in this subsection and listed in Appendix~\ref{sec:tables}. In other words, the Euler factor of the mirror block can be computed from point counts of twisted quintics alone, without ever writing down a Gauss sum. The average is the number of $\F_q$-points of the quotient $F/G$, the mirror quintic at its Fermat point \cite{GreenePlesser90}. Point counts of the Dwork family and of its mirror were compared in \cite{CdORV00,CdORV03} and by Wan \cite{Wan06}.
\end{example}

\begin{remark}
\begin{enumerate}[label=\textup{(\roman*)}]
\item The formula \cite[(6.20)]{JKS25} gives $(1-p^{3\rho/2}T^\rho)^{4/\rho}$ for the residue degree $\rho\in\{2,4\}$. By Proposition~\ref{prop:nonsplit}, the factor is $(1+p^{3\rho/2}T^\rho)^{4/\rho}$ when $P_3(T)=\det(1-F_pT\mid H^3)$.
\item We checked this sign by computing the Greene--Plesser average $\frac1{|G|}\sum_{g\in G}N_g-\#\PP^3(\F_q)$ of twisted point counts, which is equal to $-\tr(F_q\mid H^3(F)^G)$ by the Lefschetz formula for $g^{-1}F_q$. We took $(p,q)=(19,19^2)$, $(29,29^2)$, $(2,2^4)$ and $(3,3^4)$ and found $4p^{3f/2}$ in all four cases. All four eigenvalues of $F_q$ on the block must therefore be $-p^{3f/2}$.

\end{enumerate}
\end{remark}

\subsection{Simple-current fixed point \texorpdfstring{$(6,6,2,2,2)$}{(6,6,2,2,2)}}\label{sec:fixed}

\begin{any}
This example is a bit more delicate, because the variety is singular and the conformal field theory has fixed points of a simple current. In this subsection $h=(8,8,4,4,4)$, $m=8$ and $w=(1,1,2,2,2)$. The variety $X$ is the hypersurface $x_1^8+x_2^8+x_3^4+x_4^4+x_5^4=0$ in $\PP(1,1,2,2,2)$. This is the model $X_{(6,6,2,2,2)}=\PP(1,1,2,2,2)[8]$ of \cite{CdFKM94}. It is singular along the genus-three curve $C=\{x_1=x_2=0\}$, and its crepant resolution $\widetilde X$ has $h^{1,1}=2$ and $h^{2,1}=86$ \cite{CdFKM94}. D-branes on this model at its Gepner point were studied in \cite{KLLW00,DiaconescuDouglas00}.
\end{any}

\begin{any}
We denote labels by the corresponding Fermat characters $\ba=w\cdot(\text{Gepner label})$. Thus $a_1,a_2\in\{1,\dots,7\}$, $a_3,a_4,a_5\in\{2,4,6\}$ and $\sum a_i\equiv0\pmod8$.
\end{any}

\subsubsection{Enumeration}\label{sec:enum}
\begin{any}
A character sum over $\Z/8\Z$, as for the quintic, gives $|\cR|=168$, and the numbers of labels with $\sum a_i=8,16,24,32$ are $1,83,83,1$. These are the Hodge numbers of $H^3$ of the coarse quotient $X$. The crepant resolution, however, has $h^{2,1}=86=83+3$, so three classes are missing. As we shall see, they come from the singular curve (Proposition~\ref{prop:H3-resolution}).
\end{any}

\begin{remark}\label{rmk:fixed-classical}
The computation of the Hodge numbers $h^{1,1}(\widetilde X)=2$ and $h^{2,1}(\widetilde X)=86$ are classical \cite{CdFKM94}. From the point of view of conformal field theory, they follow from Vafa's count of the Ramond ground states of the Landau--Ginzburg orbifold, summed over all twisted sectors \cite{Vafa89}. For $(6,6,2,2,2)$ the sector $J^4$ leaves $x_3,x_4,x_5$ untwisted and contributes the three missing classes of type $(2,1)$ and their conjugates. By Batyrev's theorem the stringy Hodge numbers obtained in this way are the Hodge numbers of any crepant resolution \cite{Batyrev99}. The derivation below identifies the three extra classes as a $G_\Q$-representation, namely $H^1(C)(-1)$ for the Fermat quartic $C$, with Frobenius eigenvalues $q\,j_q(\bb;4)$ given by Hecke characters of $\Q(i)$ (Theorem~\ref{thm:fixed}, Proposition~\ref{prop:H3-resolution}). It also shows that these classes arise in the conformal field theory from the fixed points of the simple current, whose resolution matches the geometric blow-up of $C$ at the level of Frobenius eigenvalues and point counts.
\end{remark}

\subsubsection{Fixed points and the singular curve}
\begin{any}
The labels with $a_1=a_2=4$ are the labels $(4,4,2b_3,2b_4,2b_5)$ with $b_i\in\{1,2,3\}$ and $\sum b_i\equiv0\pmod4$. Thus $\bb$ is a permutation of $(1,1,2)$ or $(3,3,2)$, and there are six such labels. In Gepner language they have $l_1=l_2=3$, so they are the fixed points of the simple current $L$ of \cite[(5.39)]{JKS25}. The fixed-point resolution of \cite{FSS96} replaces each of them by two labels, distinguished by a sign $\psi=\pm$.
\end{any}

\begin{any}
The six vectors $\bb$ are the labels of $H^1$ of the Fermat quartic curve $C:y_3^4+y_4^4+y_5^4=0$, that is, the characters $\bb\in\{1,2,3\}^3$ with $\sum b_i\equiv0\pmod4$. The curve $C$ has genus $3$, so that $2g=6$, and it is the singular locus $\{x_1=x_2=0\}$ of $X$.
\end{any}

\begin{notation}\label{not:UE}
Let $\mathcal B=\{\bb\in\{1,2,3\}^3:\sum_ib_i\equiv0\pmod 4\}$, the six permutations of $(1,1,2)$ and $(3,3,2)$. For $\bb\in\mathcal B$ we denote by $U_\bb$ the untwisted line of the label $(4,4,2\bb)$, that is, the line $V_{(4,4,2\bb)}\subset H^3(X)$ and the line $\C e_{(4,4,b_3,b_4,b_5)}\subset V_\C$. We denote by $E_\bb$ the additional line created by the fixed-point resolution, the $\psi$-odd combination. The lines $U_\bb$ are among the $168$ untwisted lines, and the lines $E_\bb$ lie outside this set.
\end{notation}
\begin{theorem}\label{thm:fixed}
\begin{enumerate}[label=\textup{(\roman*)}]
\item The $\psi$-odd parts of the projected Cardy states vanish on every row whose boundary label is not itself a fixed point. On the rows that are fixed points, their coefficients on the six lines $E_\bb$ are proportional, line by line, to the projected Cardy vectors of the auxiliary tensor product of three $k=2$ minimal models on the labels $\bb$. This correspondence is $\C$-linear and preserves the lines.
\item The degree of the line $(4,4,2\bb)$ is $\sum b_i/4$. This is one more than the Hodge degree $\sum b_i/4-1$ of the line $\bb$ of $H^1(C)$.
\item The Galois action on these lines is $\bb\mapsto t\bb\bmod 4$. The stabilizer field is $\Q(i)$.
\item For $q\equiv1\pmod4$, $j_q((4,4,2\bb);8)=q\,j_q(\bb;4)$.
\item Let $q\equiv1\pmod4$. The geometric Frobenius $F_q$ acts on the untwisted line $U_\bb$ in $H^3$ of the coarse quotient $X$ by $(-1)^3j_q((4,4,2\bb);8)=q\cdot\big(-j_q(\bb;4)\big)$. This is $q$ times the eigenvalue $(-1)^1j_q(\bb;4)$ of $F_q$ on the line $\bb$ of $H^1(C)$. The span of the six lines $U_\bb$ is a $G_\Q$-stable subspace of $H^3(X)$ isomorphic to $H^1(C)(-1)$. {Here $(-1)$ denotes the Tate twist, i.e.\ the tensor product with $\Q_\ell(-1)$, on which $\Frob^{\mathrm{geom}}_p$ acts by $p$.}
\end{enumerate}

\end{theorem}

\begin{proof}
\begin{enumerate}[label=\textup{(\roman*)}]
\item By the structure of the $S$-matrix with resolved fixed points (\cite[(5.46)]{JKS25}, \cite{FSS96,FSW00}),
\begin{equation}
S_{\{L\}_\Psi,(\bl)_\psi}=\mathsf A+\Psi(L)\psi(L)\mathsf B
\end{equation}
with $\mathsf A$ independent of $\psi$. Subtracting the $\psi=-$ entry from the $\psi=+$ entry gives $2\Psi(L)\mathsf B$. The correction term $\mathsf B$ carries the stabilizer factors of \cite[(5.46)]{JKS25}. So it is supported on fixed rows as well as on fixed columns, and the $\psi$-odd difference vanishes on rows that are not fixed points.

On a fixed row, $\mathsf B$ is a constant times a phase in $(M_1,M_2,S_1,S_2)$ times $\prod_{i=3}^5S^{(i)}$. Thus on a fixed row the $\psi$-odd coefficient of a Cardy state on the line of $\bb$ is a nonzero multiple of the corresponding coefficient for $(2,2,2)$. The multiple involves a root of unity that depends on the row through $M_1,M_2,S_1,S_2$, and the normalization constants of \cite[(5.46)]{JKS25}.
Since these roots of unity depend on the row, the argument gives only a $\C$-linear statement that preserves the lines. For a rational or an integral version one would have to go through \cite[(5.46)]{JKS25} term by term and check that the allowed rows span all six lines over $\Q$.

We should mention that $(2,2,2)$ is not itself a Calabi--Yau Gepner model, because $\sum_i1/h_i=3/4\ne1$. We only use this tensor product of minimal models to describe the charges.
\item We have $|(4,4,2\bb)|=(8+2\sum b_i)/8=1+\sum b_i/4$, so the degree is $\sum b_i/4$. For the curve, the degree is $|\bb|-1=\sum b_i/4-1$.
\item For odd $t$, $t\cdot4\equiv4\pmod8$. So the entries $a_1=a_2=4$ are fixed, and their Galois signs are trivial by \cite[(5.64)]{JKS25}. The other entries transform as $2b_i\mapsto2tb_i\bmod8$, that is, $b_i\mapsto tb_i\bmod4$. The stabilizer of $(4,4,2\bb)$ in $(\Z/8\Z)^\times$ is $\{1,5\}$. Indeed $5\cdot2b\equiv2b$ always holds, while $3\cdot2b\equiv2b$ would need every $b_i$ to be even. The fixed field of $\{1,5\}$ is $\Q(\sqrt{-1})$.
\item Let $q\equiv1\pmod4$. The characters entering $j_q((4,4,2\bb);8)$ are $\chi_{q,4/8}=\chi_{q,1/2}=\eta$, the quadratic character, and $\chi_{q,2b_i/8}=\chi_{q,b_i/4}=\chi_4^{b_i}$, where $\chi_4=\chi_{q,1/4}$ has order $4$. Both are defined because $4\mid q-1$. No character of order $8$ is needed, and none exists when $q\equiv5\pmod8$. By Lemma~\ref{lem:gauss}(ii) with $\bar\eta=\eta$ we have $g(\eta)^2=\eta(-1)q$, and $\eta(-1)=(-1)^{(q-1)/2}=1$. Hence
\begin{equation}
j_q((4,4,2\bb);8)=\frac1q\,g(\eta)^2\prod_{i=3}^5g(\chi_4^{b_i})=\frac1q\cdot\eta(-1)q\cdot q\,j_q(\bb;4)=q\,j_q(\bb;4).
\end{equation}
\item The formula for the eigenvalue follows from (iv) and Theorem~\ref{thm:lines}, applied to $F$ (with $d=3$) and to the Fermat quartic curve (with $d=1$). For the isomorphism, note that both sides are direct sums of three induced representations $\Ind_{G_{\Q(i)}}^{G_\Q}$ of characters, indexed by the orbits $\{\bb,3\bb\}$ (Lemma~\ref{lem:galois-lines} on both sides). By the computation just made, the characters agree on Frobenius elements at all primes of $\Q(i)$ not dividing $2\ell$. Hence they agree by the Chebotarev density theorem {\cite{Tschebotareff26}}, and Proposition~\ref{prop:shapiro}(iii) gives the isomorphism.
\end{enumerate}
\end{proof}

\begin{lemma}\label{lem:blowup-count}
Let $p$ be an odd prime. Over $\F_p$ the blow-up $\widetilde X\to X$ of $C$ replaces each point of $C$ by a split conic. Hence $\#\widetilde X(\F_p)=\#X(\F_p)+p\,\#C(\F_p)$.
\end{lemma}

\begin{proof}
We need $p$ to be odd so that $2$ is invertible on $\F_p$ and the following local description is valid. Near $C$, $X$ is locally $C\times(\mathbb A^2/\pm1)$, with $\pm1$ acting on the weight-one coordinates $(x_1,x_2)$. The invariant ring is generated by $u=x_1^2$, $v=x_2^2$ and $w=x_1x_2$, subject to $uv=w^2$. Blowing up the cone point gives the exceptional conic $uv=w^2$ in $\PP^2_{(u:v:w)}$. It contains the rational point $(1:0:0)$ and is parametrised by $(s^2:t^2:st)$. So it has $p+1$ points over $\F_p$, and each of the $\#C(\F_p)$ points of $C$ is replaced by $p+1$ points.
\end{proof}

\begin{corollary}
For odd $p$,
\begin{equation}
\#\widetilde X(\F_p)=1+2p+2p^2+p^3+\sum_{p\ba=\ba}j_p(\ba)+p\sum_{p\bb=\bb}j_p(\bb).
\end{equation}
\end{corollary}

\begin{proof}
By Theorem~\ref{thm:weil} and Proposition~\ref{prop:weighted-lines}, in the weighted case with $X=F/G_w$ and $H^*(X)=H^*(F)^{G_w}$, we have $\#X(\F_p)=\#\PP^3(\F_p)+\sum j_p(\ba)$ and $\#C(\F_p)=p+1+\sum j_p(\bb)$. Inserting both counts into Lemma~\ref{lem:blowup-count} gives the formula.
\end{proof}

\begin{example}
\begin{enumerate}[label=\textup{(\alph*)}]
\item At $p=13\equiv5\pmod 8$, the fixed untwisted lines are the $60$ labels with all $a_i$ even (Proposition~\ref{prop:fields} below), and the six curve lines are fixed. Both sides of the corollary equal $2016$.
\item At $p=41\equiv1\pmod8$ all $174$ lines are fixed, and both sides equal $62992$.
\item At $p\equiv3,7\pmod8$ no line is fixed, and $\#\widetilde X(\F_p)=1+2p+2p^2+p^3$. For example, $\#\widetilde X(\F_3)=52$.
\end{enumerate}
\end{example}

\begin{example}[Decomposition at $p=13$]
\begin{enumerate}[label=\textup{(\roman*)}]
\item If all entries of $\ba$ are even, then $10\le\sum a_i\le30$. So $\sum a_i\in\{16,24\}$ and $\qd=\sum a_i/8-1\in\{1,2\}$. Accordingly, the $60$ fixed untwisted lines at $p=13$ split by degree into $\qd=1$ and $\qd=2$. Their Jacobi sums add up to $-390+260i$ on degree $1$ and $-390-260i$ on degree $2$, in total $S_1=-780$.
\item The six curve lines have $j_{13}(\bb)=3-2i$ for $\bb$ a permutation of $(1,1,2)$, and $3+2i$ for a permutation of $(2,3,3)$. As a check, $3^2+2^2=13$, in accordance with $|j_{13}(\bb)|^2=13$ for a curve ($d=1$). So $S_2=18$.
\item Hence
\begin{equation}
1+2\cdot13+2\cdot13^2+13^3+S_1+13\,S_2=2562-780+234=2016 .
\end{equation}
\end{enumerate}
The factor $13$ in front of $S_2$ is the Tate twist in the summand $H^1(C)(-1)$ of $H^3(\widetilde X)$ (Proposition~\ref{prop:H3-resolution} below). Geometrically it comes from the exceptional divisor, which is a conic bundle over $C$.
\end{example}

\begin{proposition}\label{prop:fields}
$K_\ba=\Q(i)$ if and only if all $a_i$ are even, which happens for $60$ labels. Otherwise $K_\ba=\Q(\zeta_8)$, which happens for $108$ labels. This agrees with \cite[(5.68)]{JKS25}.
\end{proposition}

\begin{proof}
\begin{enumerate}[label=\textup{(\roman*)}]
\item The entries $a_3,a_4,a_5$ are even, so $\sum a_i\equiv0\pmod8$ forces $a_1\equiv a_2\pmod2$.
\item Recall $(\Z/8\Z)^\times=\{1,3,5,7\}$. We have $5\ba=\ba$ if and only if $4a_i\equiv0\pmod8$ for all $i$, that is, if and only if all $a_i$ are even. Next, $3\ba=\ba$ or $7\ba=\ba$ holds if and only if all $a_i\equiv0\pmod 4$, that is, $\ba=(4,4,4,4,4)$. Its sum $20$ is not divisible by $8$, so this does not occur.
\item To count the labels with $a_1,a_2$ even, we use the same character sum with $a_1,a_2\in\{2,4,6\}$. This sum equals $60$.
\item The condition in \cite{JKS25} is ``$l_1\in\{1,5\}$ or $l_2\in\{1,5\}$ or $l_1=l_2=3$''. Since $a=l+1$, this reads ``$a_1\in\{2,6\}$ or $a_2\in\{2,6\}$ or $a_1=a_2=4$''. Since $a_1\equiv a_2\pmod2$, this is equivalent to ``$a_1,a_2$ both even''.
\end{enumerate}
\end{proof}

\subsubsection{Resolution of singularities}\label{sec:resolved-sub}
We still have to deal with the six resolved lines $E_\bb$, which have no counterpart in the cohomology of the coarse quotient. We now construct an arithmetic realization of these lines and compare it with the cohomology of the resolution. All varieties below are defined over $\Q$, and $H^k$ denotes $H^k_\et(-_{\Qb},\Q_\ell)$ with its action of $G_\Q$.

\begin{lemma}\label{lem:local-A1}
\begin{enumerate}[label=\textup{(\roman*)}]
\item The singular locus of $X$ is the curve $C=\{x_1=x_2=0\}$, which is the smooth plane quartic $x_3^4+x_4^4+x_5^4=0$ in $\PP(2,2,2)\cong\PP^2$.
\item Along $C$, \'etale locally, $X$ is isomorphic to $C\times(\mathbb A^2/\mu_2)$ with $\mu_2$ acting by $-1$ on $\mathbb A^2$.
\item Let $\pi:\widetilde X\to X$ be the blow-up of $X$ along $C$, with its reduced structure, and let $D=\pi^{-1}(C)$. Then $\widetilde X$ is smooth and projective, $D$ is a smooth divisor, and $p=\pi|_D:D\to C$ is a smooth conic bundle.
\item The restriction of $\mathcal O_{\widetilde X}(D)$ to each fibre of $p$ has degree $-2$.
\end{enumerate}
\end{lemma}

\begin{proof}
\begin{enumerate}[label=\textup{(\roman*)}]
\item A point of $\PP(1,1,2,2,2)$ with $x_1=x_2=0$ has stabilizer $\mu_2$ in $\mathbb G_m$, acting by $-1$ on $x_1,x_2$ and trivially on $x_3,x_4,x_5$. Points with $(x_1,x_2)\ne(0,0)$ have trivial stabilizer, and there $X$ is smooth because the Fermat polynomial has no singular point off the origin.
\item At a point of $C$ the partial derivatives in $x_3,x_4,x_5$ do not all vanish, because $C$ is a smooth plane curve. So in the orbifold chart $X$ is the quotient of a smooth threefold germ, with coordinates $x_1,x_2$ and a coordinate along $C$, by $\mu_2$ acting by $-1$ on $x_1,x_2$. This is $C\times(\mathbb A^2/\mu_2)$ \'etale locally.
\item The invariants $u=x_1^2$, $v=x_2^2$, $w=x_1x_2$ satisfy $uv=w^2$. Blowing up the vertex of this cone gives a smooth surface whose exceptional curve is the conic $uv=w^2$ in $\PP^2$, a smooth rational curve of self-intersection $-2$. Taking the product with $C$ gives (iii) and (iv).
\end{enumerate}
\end{proof}
\begin{proposition}\label{prop:H3-resolution}
There is an isomorphism of $G_\Q$-representations
\begin{equation}
H^3(\widetilde X)\;\cong\;H^3(X)\oplus H^1(C)(-1),
\end{equation}
where $H^3(X)=H^3(F)^{G_w}$ as in Proposition~\ref{prop:weighted-lines}. The first summand is $\pi^*H^3(X)$. The second is the image of the Gysin map $j_*p^*:H^1(C)(-1)\to H^3(\widetilde X)$, where $j:D\hookrightarrow\widetilde X$ is the inclusion.
\end{proposition}

The argument is the usual computation of the cohomology of a blow-up \cite[Thm.~7.31]{Voisin02}, adapted to the singular variety $X$.

\begin{proof}
\begin{enumerate}[label=\textup{(\roman*)}]
\item Since $\pi$ is proper and an isomorphism over $X\smallsetminus C$, proper base change gives a long exact sequence of $G_\Q$-modules \cite[VI, \S2]{Milne80}
\begin{equation}
\cdots\to H^k(X)\xrightarrow{(\pi^*,\,i^*)}H^k(\widetilde X)\oplus H^k(C)\xrightarrow{\ j^*-p^*\ }H^k(D)\to H^{k+1}(X)\to\cdots.
\end{equation}
To obtain it, apply $H^*$ to the exact sequences $0\to u_!\Q_\ell\to\Q_\ell\to i_*\Q_\ell\to0$ on $X$ and on $\widetilde X$, where $u$ is the inclusion of the complement, and identify the two compactly supported terms.

\item The morphism $p$ is smooth and projective with fibres $\PP^1$ over $\Qb$. So $R^0p_*\Q_\ell=\Q_\ell$, $R^1p_*\Q_\ell=0$ and $R^2p_*\Q_\ell=\Q_\ell(-1)$, the last identification being the trace on fibres. In the Leray spectral sequence the terms $E_2^{a,b}$ vanish unless $b\in\{0,2\}$ and $a\le2$, because $C$ is a curve. So $d_2$ lands in the zero row $b=1$, $d_3$ lands in $H^{\ge3}(C)=0$, and the spectral sequence degenerates. We obtain $H^3(D)\cong H^1(C)(-1)$ and an exact sequence $0\to H^2(C)\to H^2(D)\to\Q_\ell(-1)\to0$, where the last map is the degree on a fibre.

\item The class $c_1(\mathcal O_{\widetilde X}(D))$ restricts to a class on $D$ of fibre degree $-2\ne0$ (Lemma~\ref{lem:local-A1}). By (ii) it spans $H^2(D)$ together with $p^*H^2(C)$, after a choice of generator of $\Q_\ell(1)$, which does not affect surjectivity. So $H^2(\widetilde X)\oplus H^2(C)\to H^2(D)$ is surjective, and the connecting map $H^2(D)\to H^3(X)$ vanishes. Hence $\pi^*:H^3(X)\to H^3(\widetilde X)\oplus H^3(C)=H^3(\widetilde X)$ is injective.

\item  Let $\eta=c_1(\mathcal O_{\widetilde X}(D)|_D)\in H^2(D)(1)$. For $x\in H^1(C)(-1)$ the self-intersection formula gives $j^*j_*p^*x=p^*x\cup\eta$. By (ii) and the projection formula, the class $p^*x\cup\eta\in H^3(D)\cong H^1(C)(-1)$ is $x$ times the degree of $\eta$ on a fibre, which is $-2$ by Lemma~\ref{lem:local-A1}. So $j^*\circ(j_*p^*)=-2\cdot\mathrm{id}$ under the identification of (ii). Hence $j^*:H^3(\widetilde X)\to H^3(D)$ is surjective, with the $G_\Q$-equivariant section $-\frac12j_*p^*$, and (i) gives the split exact sequence
\begin{equation}
0\to H^3(X)\xrightarrow{\ \pi^*\ }H^3(\widetilde X)\xrightarrow{\ j^*\ }H^1(C)(-1)\to0 .
\end{equation}
So $j_*p^*$ is injective, and its image is a $G_\Q$-stable complement of $\ker j^*=\pi^*H^3(X)$. The proposition follows.
\end{enumerate}
\end{proof}

\begin{any}[Resolved sectors]
Let us recap what conformal field theory tells us about the resolved sector.
\begin{enumerate}[label=\textup{(\roman*)}]
\item The six lines $E_\bb$ come with the line-preserving correspondence of Theorem~\ref{thm:fixed}(i).
\item The Galois group permutes the resolved labels through their parent labels \cite[(5.59)--(5.64)]{JKS25}. So $\sigma_t$ moves $E_\bb$ to $E_{t^{-1}\bb}$, as in Theorem~\ref{thm:fixed}(iii).
\item A resolved state has the same $U(1)$ charges as its parent label $(4,4,2\bb)$, and the recipe of Definition~\ref{def:construction} attaches Hecke characters to the $U(1)$ charges.
\end{enumerate}
\end{any}

\begin{definition}\label{def:rho-E}
For each orbit $O=\{\bb,3\bb\}$ of $(\Z/4\Z)^\times$ on $\mathcal B$, let $\psi^E_O:G_{\Q(i)}\to\Qlb^\times$ be the character $\psi_{O'}$ of Definition~\ref{def:construction} for the orbit $O'$ of the parent label $(4,4,2\bb)$. Let $\rho_E$ be the representation of $G_\Q$ on $\bigoplus_{\bb\in\mathcal B}\Qlb E_\bb$ attached by Proposition~\ref{prop:shapiro} to the characters $(\psi^E_O)_O$ and this permutation of lines, so that $\rho_E\cong\bigoplus_O\Ind_{G_{\Q(i)}}^{G_\Q}\psi^E_O$. The \emph{resolved \'etale realization} is $\rho^{\mathrm{res}}_\ell=\rho^{\mathcal G}_\ell\oplus\rho_E$.
\end{definition}

\begin{theorem}\label{thm:resolved}
\begin{enumerate}[label=\textup{(\roman*)}]
\item $\rho_E\cong H^1(C)(-1)$, by an isomorphism carrying $\Qlb E_\bb$ to the eigenline $V_\bb(-1)$ of the Fermat quartic curve $C$.
\item $\rho^{\mathrm{res}}_\ell\cong H^3_\et(\widetilde X_{\Qb},\Qlb)$ as representations of $G_\Q$.
\item For every prime $p\nmid2\ell$,
\begin{equation}
\det\big(1-\Frob^{\mathrm{geom}}_pT\mid H^3(\widetilde X)\big)=\prod_{C'}\big(1+j_{p^{f_{C'}}}(w\ba_{C'})T^{f_{C'}}\big)\cdot\prod_{C''}\big(1+p^{f_{C''}}j_{p^{f_{C''}}}(\bb_{C''};4)T^{f_{C''}}\big).
\end{equation}
The first product runs over the cycles $C'$ of multiplication by $p$ on $\cR(\bk)$, and the second over the cycles $C''$ of multiplication by $p$ on $\mathcal B$.
\end{enumerate}
\end{theorem}

\begin{proof}
\begin{enumerate}[label=\textup{(\roman*)}]
\item Let $U\subset H^3(X)$ be the span of the six lines $U_\bb$. Under the isomorphism of Theorem~\ref{thm:etale}, the line $U_\bb$ corresponds to the parent label $(4,4,2\bb)$, and $G_{\Q(i)}$ acts on it by the character $\psi_{O'}$ of the parent orbit $O'$. By Definition~\ref{def:rho-E}, $\rho_E$ has the same permutation of lines and the same stabilizer characters $\psi^E_O=\psi_{O'}$. The argument of Proposition~\ref{prop:shapiro} therefore gives an isomorphism $\rho_E\cong U$ that carries $E_\bb$ to $U_\bb$. Theorem~\ref{thm:fixed}(v) identifies $U$ with $H^1(C)(-1)$, and its proof, which again uses Proposition~\ref{prop:shapiro}(iii), carries $U_\bb$ to $V_\bb(-1)$.
\item Theorem~\ref{thm:etale} gives $\rho^{\mathcal G}_\ell\cong H^3(X)$, and (i) together with Proposition~\ref{prop:H3-resolution} gives the rest.
\item This follows from (ii) as in the proof of Theorem~\ref{thm:etale}(ii).
\end{enumerate}
\end{proof}

\begin{remark}\label{rmk:resolved}
We should be clear about the status of this construction. The definition of $\rho_E$ requires that we assign to a resolved line the Hecke character of its parent, which is a choice. Twisting $\psi^E_O$ by a character of finite order gives a representation with the same lines, the same Hodge degrees and the same permutation, but in general it is not isomorphic to $H^1(C)(-1)$. We also take the Galois permutation of the resolved labels from \cite[(5.59)--(5.64)]{JKS25}. For a rational or integral structure on the resolved sector we would need a version of Theorem~\ref{thm:descent} for the $S$-matrix with resolved fixed points. For this model, boundary states of the branes on the $3$-cycles that come from the resolution of $C$ were constructed in \cite{BrunnerSchomerus00}.
\end{remark}

\subsection{K3 model \texorpdfstring{$(4,4,4,0)$}{(4,4,4,0)}}\label{sec:k3}

Our next example is a K3 surface, and is the first example which shows how algebraic and transcendental cycles appear side by side. D-branes at its Gepner point, including the boundary states at fixed points of simple currents and their resolution into irreducible components, were studied in \cite{FKLLSW01}. D-branes on K3 surfaces in weighted projective space were also analysed with matrix factorizations in \cite{BGK06}. We will compute its labels, Hodge numbers, Galois orbits, Frobenius eigenvalues and Picard numbers, and we will find the modular form that belongs to it. Here $\bk=(4,4,4,0)$ and $(h_i)=(6,6,6,2)$. Thus $m=6$, $\sum1/h_i=\frac36+\frac12=1$, $r=4$ and $d=2$.

\subsubsection{Labels and Hodge numbers}
\begin{any}
A Gepner label is $(a_1,a_2,a_3,1)$ with $1\le a_i\le5$ and $\frac{a_1+a_2+a_3}6+\frac12\in\Z$, that is, $a_1+a_2+a_3\equiv3\pmod6$. The weights are $m/h_i=(1,1,1,3)$. So in Fermat language the line is $w\ba=(a_1,a_2,a_3,3)$. This is a character of $\mu_6^4$ on $H^2$ of the Fermat sextic $\sum_{i\le3}y_i^6+y_4^6=0$, invariant under the subgroup $G_w$ that defines $X=F/G_w$. Explicitly,
\begin{equation}
X:\ x_1^6+x_2^6+x_3^6+x_4^2=0\subset\PP(1,1,1,3).
\end{equation}
This is a double cover of $\PP^2$ branched along the Fermat sextic curve, that is, a K3 surface with a polarization of degree $2$.
\end{any}

\begin{lemma}\label{lem:k3-count}
There are $21$ labels for the $(4,4,4,0)$ model. Their degrees $\qd=|w\ba|-1=\frac{a_1+a_2+a_3+3}6-1$ take the values $0,1,2$ with multiplicities $1,19,1$, respectively.
\end{lemma}

\begin{proof}
The degree is $0$, $1$ or $2$ according as $a_1+a_2+a_3$ is $3$, $9$ or $15$. The sums $3$ and $15$ occur only for $(1,1,1)$ and $(5,5,5)$, and a direct count gives $19$ triples with sum $9$.
\end{proof}

\begin{any}
So the Hodge numbers of the $21$-dimensional space are $(1,19,1)$. These are the Hodge numbers of $H^2_{\mathrm{prim}}$ of a K3 surface, which has dimension $22-1$ because the hyperplane class is removed. By Corollary~\ref{cor:lattice-iso}(ii), the Cardy lattice is, up to sign, the primitive lattice $U^2\oplus E_8(-1)^2\oplus\langle-2\rangle$ {(with $U$ the hyperbolic plane, $E_8(-1)$ the negative definite $E_8$ lattice and $\langle-2\rangle$ the rank-one lattice with form $-2$)}.
\end{any}

\subsubsection{Galois orbits}
\begin{any}
Here $(\Z/6\Z)^\times=\{\pm1\}$, and $t=-1$ maps $(a_1,a_2,a_3,3)$ to $(6-a_1,6-a_2,6-a_3,3)$. The only fixed label is $(3,3,3,3)$.
\end{any}

\begin{proposition}
The $21$ lines form $11$ Galois orbits.
\begin{enumerate}[label=\textup{(\roman*)}]
\item The orbit $\{(3,3,3,3)\}$ has $K_O=\Q$, and the $10$ pairs $\{\ba,-\ba\}$ have $K_O=\Q(\sqrt{-3})$.
\item Exactly one pair, $\{(1,1,1,3),(5,5,5,3)\}$, is the transcendental part $H^{2,0}\oplus H^{0,2}$. The other $9$ pairs and the fixed line are of type $(1,1)$.
\end{enumerate}
\end{proposition}

\begin{proof}
The stabilizer of a line $\ba$ in $(\Z/6\Z)^\times$ is trivial unless $\ba=-\ba$, and $K_O$ is the fixed field of the stabilizer in $\Q(\zeta_6)=\Q(\sqrt{-3})$. The degree $1$ is preserved by $t=-1$, since $\qd(-\ba)=d-\qd(\ba)=1$. So the $19$ lines of degree $1$ form $9$ pairs and one fixed line.
\end{proof}

\subsubsection{Picard numbers}

\begin{proposition}\label{prop:k3-picard}
\begin{enumerate}[label=\textup{(\roman*)}]
\item The Picard number of $X_\C$ is $20$.
\item For $p\equiv1\pmod6$ and each line $\ba$ of degree $1$, $j_p(w\ba)=p\,\zeta$ with $\zeta^6=1$.
\item For $p\equiv5\pmod6$, every eigenvalue of $F_{p^2}$ on $H^2(X)$ is $p^2$ times a root of unity. Hence $X_{\overline\F_p}$ is supersingular.
\end{enumerate}
\end{proposition}

\begin{proof}
\begin{enumerate}[label=\textup{(\roman*)}]
\item By the Lefschetz $(1,1)$ theorem {\cite{GriffithsHarris78}}, $\mathrm{NS}(X)\otimes\C$ is the $(1,1)$ part of $H^2$ defined over $\Q$. The $(1,1)$ part of $H^2_{\mathrm{prim}}$ is spanned by the $19$ lines of degree $1$. It is a sum of complete Galois orbits, hence defined over $\Q$. Together with the hyperplane class, this gives Picard number $20$.
\item Let $\chi$ be a character of order $6$ of $\F_p^\times$, and put $g_k=g(\chi^k)$. Then $j_p(w\ba)=g_{a_1}g_{a_2}g_{a_3}g_3/p$ with $a_1+a_2+a_3=9$. There are two primes of $\Q(\zeta_6)$ above $p$.
\begin{itemize}
\item At the prime for which $\chi=\Teich^{-(p-1)/6}$, Theorem~\ref{thm:GK} with $f=1$ gives $\mathrm{ord}_pg(\chi^a)=\frac a6$ for $1\le a\le5$. Hence $\mathrm{ord}_pj_p(w\ba)=\frac{a_1+a_2+a_3+3}6-1=\qd(\ba)=1$.
\item The other prime corresponds to replacing $\chi$ by $\bar\chi$, that is, $\ba$ by $-\ba$. It gives the valuation $\qd(-\ba)=d-\qd(\ba)=1$.
\end{itemize}
So $j_p/p$ is a unit at both primes above $p$. It is a unit away from $p$ as well, and all its complex absolute values are $1$ (Lemma~\ref{lem:gauss}). An algebraic integer of $\Q(\zeta_6)$ all of whose conjugates have absolute value $1$ is a root of unity, by Kronecker's theorem {\cite{Kronecker1857}}.
\item Let $p\equiv-1\pmod6$. Then $6\mid p+1$, so a character $\chi$ of order $6$ of $\F_{p^2}^\times$ is trivial on $\F_p^\times$. Lemma~\ref{lem:relative} gives $g(\chi^k)=p\,\chi^k(y_0)$, and therefore $j_{p^2}(w\ba)=p^{-2}\cdot p^4\cdot(\text{root of unity})$. The remaining cohomology is spanned by $1,H,H^2$, where $H$ is the hyperplane class, and $F_{p^2}$ acts on these classes by $1,p^2,p^4$. So every eigenvalue of $F_{p^2}$ on $H^2(X)$ is $p^2$ times a root of unity.
\end{enumerate}
\end{proof}

\begin{any}
Shioda computed the Picard numbers of Fermat surfaces by the same method \cite{Shioda82}. A complex K3 surface of Picard number $20$ is called singular, and such surfaces are classified by their transcendental lattices \cite{ShiodaInose77}. Part (iii) is an instance of the supersingularity of Fermat varieties at primes $p$ with $p^\nu\equiv-1\pmod m$ for some $\nu$ \cite{ShiodaKatsura79}.
\end{any}

\begin{example}[$p=7$]
\begin{enumerate}[label=\textup{(\alph*)}]
\item On the transcendental pair the values $j_7(w\ba)$ are $-\frac{13}2\mp\frac{3\sqrt3}2i$. These are $\bar\alpha^2$ and $\alpha^2$ with $\alpha=-2-3\omega$. Their sum is $a_7=-13$, the coefficient of the form $f_C$ below.
\item On the $19$ algebraic lines the values are $7\zeta$. Here $\zeta=1$ on $7$ lines, the permutations of $(1,3,5)$ and $(3,3,3)$. Next, $\zeta=-1$ on the $6$ permutations of $(2,3,4)$. Finally, $\zeta=e^{\mp\pi i/3}$ on the $3$ permutations of $(1,4,4)$ and on the $3$ permutations of $(2,2,5)$, respectively.
\item The algebraic part sums to $49-42+21\cdot2\cos\frac\pi3=28$, and the total trace is $15$. This gives $\#X(\F_7)=1+7+49+15=72$, and we found the same number by counting points.
\item At $p=5$ only $(3,3,3,3)$ is fixed by Frobenius. Let $\eta$ be the quadratic character. Since $g(\eta)^2=\eta(-1)\cdot5=5$, the eigenvalue is $j_5(3,3,3,3)=g(\eta)^4/5=5$. We get $\#X(\F_5)=1+5+25+5=36$, which we also checked by counting points.
\end{enumerate}
\end{example}

\subsubsection{Associated modular form}
\begin{any}
We end with the modular form attached to the K3 surface. By Theorem~\ref{thm:etale}, $H^2_{\mathrm{prim}}(X)\cong\bigoplus_O\Ind_{G_{K_O}}^{G_\Q}\psi_O$. The transcendental summand is $\Ind_{G_{\Q(\sqrt{-3})}}^{G_\Q}\psi_3$, where $\psi_3((\alpha))=\alpha^2$ for $\alpha\equiv1\pmod3$ (Section~\ref{sec:forms}). Let $T(X)$ be the transcendental motive. Then
\begin{equation}
L(T(X),s)=L(f_C,s),\ \ \ f_C=\sum_{\alpha\equiv1\,(3)}\alpha^2q^{N\alpha}\in S_3(\Gamma_0(27),\chi_{-3}).
\end{equation}
This agrees with Livn\'e's theorem that the transcendental part of a singular K3 surface over $\Q$ is attached to a CM newform of weight $3$ \cite{Livne95}. Here both $L$-functions are defined through the $\ell$-adic realizations, with local factors $\det(1-\Frob^{\mathrm{geom}}_pp^{-s}\mid V^{I_p})$ at every prime. Here $I_p\subset G_{\Q_p}$ is the inertia group and $V^{I_p}$ is the subspace it fixes. The for of the $\Omega$-motive was studied in \cite{Schimmrigk:2006dy}. 
\end{any}

\begin{any}[All primes]
This identity also holds at the primes $p=2,3$. To see this, recall that Theorem~\ref{thm:etale} gives an isomorphism of $G_\Q$-representations, and that the characters $\psi_O$ and $\psi_3$ of $G_{\Q(\omega)}$ are equal by Theorem~\ref{thm:eigenforms} and the Chebotarev density theorem. The $\ell$-adic representation of the CM form $f_C$ is $\Ind_{G_{\Q(\omega)}}^{G_\Q}\psi_3$ \cite{Ribet77}, so the two sides are isomorphic as representations of $G_\Q$. They then have the same inertia invariants, and therefore the same local factors at all primes.
\end{any}

\begin{any}[Algebraic lines]
The $19$ algebraic lines contribute finite-order characters of $G_{K_O}$, tensored with $\Qlb(-1)$ and induced to $G_\Q$ where $|O|=2$. At a split prime $p$ the factor of a line is $1-\zeta pT$ with $\zeta$ a sixth root of unity (Proposition~\ref{prop:k3-picard}(ii)). 
If the corresponding divisor classes were defined over $\Q(\zeta_6)$, then $G_{\Q(\zeta_6)}$ would act trivially on them whiche would force $\zeta = 1$ at every split prime. But this already fails for $(2,3,4)$ at $p=7$. 
\end{any}

\subsection{\texorpdfstring{$1^9$}{1\^{}9}}\label{sec:19}
\begin{any}
Our last example lies outside the class of models we have considered so far, and we include it because much of the construction still goes through. In this subsection $\bk=(1^9)$, so $h_i=3$, $m=3$ and $r=9$, while $\sum1/h_i=3\ne1$. This is not a Calabi--Yau sigma model at a Gepner point in the sense of the previous sections. It has central charge $9$, however, and a $(c,c)$ ring with Hodge numbers $(1,84,84,1)$, which is the mirror of a rigid Calabi--Yau threefold \cite{CDP93}. The Fermat variety with the same characters is the cubic sevenfold $Y:\sum_{i=1}^9y_i^3=0\subset\PP^8$. This was also studied in \cite{Kharel:2008tht}.
\end{any}

\begin{any}[Distinct notions of dimension]
We have to distinguish two notions of dimension in this subsection. The variety $Y$ has dimension $d_{\mathrm{geo}}=7$, but the conformal dimension is $\hat c=c/3=3$. For the same reason there are two degrees of a line. The geometric Hodge degree is $\qd_{\mathrm{geo}}(\ba)=\sum_ia_i/3-1$, and the conformal degree is $\qd_{\mathrm{CFT}}(\ba)=\sum_ia_i/3-3$. The difference between them is $2$, and this is where the Tate twist $(2)$ below comes from. When we refer to the degree $\qd$ of this model in Section~\ref{sec:mtst}, we mean $\qd_{\mathrm{geo}}$.

We cannot use Theorem~\ref{thm:etale} here because $\sum1/h_i=3$. We can however apply Theorem~\ref{thm:lines} and Proposition~\ref{prop:shapiro} directly to $Y$ with $d=d_{\mathrm{geo}}=7$.
\end{any}

\begin{lemma}
The labels are the $\ba\in\{1,2\}^9$ with $\sum a_i\equiv0\pmod3$. There are $170$ of them, and their sums are $9,12,15,18$ with multiplicities $1,84,84,1$. These are exactly the characters occurring in $H^7_{\mathrm{prim}}(Y)$, of Hodge types $(7-\qd,\qd)$ with $\qd=\frac{\sum a_i}3-1\in\{2,3,4,5\}$.
\end{lemma}

\begin{proof}
If $j$ of the $a_i$ equal $2$, then $\sum a_i=9+j$. So $j\in\{0,3,6,9\}$, with $\binom90,\binom93,\binom96,\binom99=1,84,84,1$ choices. The second statement is the description of $H^d_{\mathrm{prim}}$ of Fermat varieties recalled before Lemma~\ref{lem:galois-lines}, with $d=7$ and $|\ba|=\sum a_i/3$.
\end{proof}

So the $(c,c)$ ring is $H^7_{\mathrm{prim}}(Y)(2)$. The Tate twist moves the Hodge types $(5,2)$, $(4,3)$, $(3,4)$, $(2,5)$ to $(3,0)$, $(2,1)$, $(1,2)$, $(0,3)$.

\begin{proposition}\label{prop:19-jacobi}
Let $p\equiv1\pmod3$, let $\chi$ be a cubic character of $\F_p^\times$, and let $J=J(\chi,\chi)$. Then
\begin{equation}
j_p(1^9)=p^2J^3,\ \ \ j_p(1^62^3)=p^3J
\end{equation}
for any arrangement of six $1$'s and three $2$'s. The values $j_p(2^9)$ and $j_p(1^32^6)$ are their complex conjugates.
\end{proposition}

\begin{proof}
Put $g=g(\chi)$ and $\bar g=g(\bar\chi)$. Since $\chi(-1)=1$, we have $g\bar g=p$ (Lemma~\ref{lem:gauss}), and $g^3=pJ$ (Proposition~\ref{prop:jacobi}). Hence
\begin{equation}
j_p(1^9)=g^9/p=(pJ)^3/p=p^2J^3,\ \ \ j_p(1^62^3)=g^6\bar g^3/p=g^3(g\bar g)^3/p=pJ\cdot p^3/p=p^3J.
\end{equation}
\end{proof}

\begin{corollary}\label{cor:19-L}
Let $f_D=\eta(3\tau)^8\in S_4(\Gamma_0(9))$. Let $E$ be the Fermat cubic curve, with newform $f_A=\eta(3\tau)^2\eta(9\tau)^2$ (with $V_\ell(f)$ the $\ell$-adic Galois representation attached to a newform $f$).
\begin{enumerate}[label=\textup{(\roman*)}]
\item For every prime $p\ne3$, the Euler factor of $H^7_{\mathrm{prim}}(Y)(2)$ at $p$ is
\begin{equation}
\big(1-a_p(f_D)T+p^3T^2\big)\cdot\big(1-p\,a_p(f_A)T+p^3T^2\big)^{84}.
\end{equation}
\item $H^7_{\mathrm{prim}}(Y)(2)\cong V_\ell(f_D)\oplus V_\ell(f_A)(-1)^{\oplus84}$ as $G_\Q$-representations.
\item Consequently
\begin{equation}
L\big(H^7_{\mathrm{prim}}(Y)(2),s\big)=L(f_D,s)\,L(f_A,s-1)^{84}
\end{equation}
as complete $L$-functions, with local factors defined by inertia invariants at all primes, including $p=3$.
\end{enumerate}
\end{corollary}

\begin{proof}
The element $t=2$ maps $a_i$ to $2a_i\bmod3=3-a_i$. So the Galois orbits are the $85$ pairs $\{\ba,3-\ba\}$. One pair has sums $\{9,18\}$, and the other $84$ have sums $\{12,15\}$.
\begin{enumerate}[label=\textup{(\roman*)}]
\item The Frobenius eigenvalues are $(-1)^7j_p(\ba)/p^2$. The sign comes from $d=7$, and the factor $p^{-2}$ from the twist. For the first pair the eigenvalues are $-J^3$ and its conjugate. Let $\alpha=-J$ be the primary generator (Section~\ref{sec:forms}). Then $-J^3=\alpha^3=\psi_4(\fp)$, which gives the first factor. For each of the other pairs the eigenvalues are $-pJ=p\alpha$ and $p\bar\alpha$. This gives the factor $1-p(\alpha+\bar\alpha)T+p^3T^2$, and $\alpha+\bar\alpha=a_p(f_A)$.
\item Here each pair forms a $2$-cycle of Frobenius, so its factor is $1-\lambda T^2$ with $\lambda=-j_{p^2}(\ba)/p^4$. Since $3\mid p+1$, a cubic character of $\F_{p^2}^\times$ is trivial on $\F_p^\times$. Lemma~\ref{lem:relative}, with the argument of Proposition~\ref{prop:nonsplit} and $\gcd(3,2(p-1))=1$, gives $g=p$ for every such character. So $j_{p^2}(\ba)=p^9/p^2=p^7$ and $\lambda=-p^3$. On the other side, $a_p(f_D)=a_p(f_A)=0$ for $p\equiv2\pmod3$. So both sides equal $(1+p^3T^2)^{85}$.
\item  By Proposition~\ref{prop:shapiro} applied to $Y$, $H^7_{\mathrm{prim}}(Y)$ is a direct sum of representations induced from characters, hence semisimple. The right-hand side is semisimple as well. Both are unramified outside $3\ell$, and by (i) and (ii) their characteristic polynomials of Frobenius agree at every $p\ne3,\ell$. By the Chebotarev density theorem \cite{Tschebotareff26} and the Brauer--Nesbitt theorem {\cite{CurtisReiner62}}, two semisimple $\ell$-adic representations with the same characteristic polynomials on a dense set of Frobenius elements are isomorphic. Isomorphic representations have the same inertia invariants, hence the same local factors at $p=3$ as well, and at $p=\ell$ by varying $\ell$.
\end{enumerate}
\end{proof}

\begin{remark}
This example deserves a final comment. The conformal field theory has $c=9$, but it has no geometric interpretation as a Calabi--Yau sigma model. Nevertheless, its Galois representation contains the motive of the rigid Calabi--Yau threefold of \cite{CDP93}, with $L$-function $L(f_D,s)$ (c.f. \cite{GouveaYui11}).
\end{remark}

\appendix

\section{Number theory and arithmetic geometry background}\label{sec:arith}

\subsection{Gauss and Jacobi sums}\label{sec:gauss}

\begin{any}
We collect here the facts about Gauss and Jacobi sums that are used in the main text. Let $q=p^f$, let $\mathbf e_q(x)=\exp(2\pi i\,\mathrm{Tr}_{\F_q/\F_p}(x)/p)$, extend each character $\chi\ne\mathbf 1$ of $\F_q^\times$ by $\chi(0)=0$ and set $\mathbf 1(0)=1$, and let $g(\chi)=\sum_{x\in\F_q^\times}\chi(x)\mathbf e_q(x)$. These satisfy the orthogonality relations below.
\begin{enumerate}[label=\textup{(\roman*)}]
\item $\sum_{x\in\F_q}\mathbf e_q(ax)$ equals $q$ if $a=0$ and $0$ otherwise.
\item $\sum_{x\in\F_q^\times}\chi(x)$ equals $q-1$ if $\chi=\mathbf 1$ and $0$ otherwise.
\end{enumerate}
\end{any}

\begin{lemma}\label{lem:gauss}
\begin{enumerate}[label=\textup{(\roman*)}]
\item $g(\mathbf 1)=-1$.
\item For $\chi\ne\mathbf 1$, $g(\chi)g(\bar\chi)=\chi(-1)q$, $\overline{g(\chi)}=\chi(-1)g(\bar\chi)$, and $|g(\chi)|^2=q$.
\item For $\chi\ne\mathbf 1$ and $c\in\F_q^\times$, $\sum_x\chi(x)\mathbf e_q(cx)=\bar\chi(c)g(\chi)$.
\end{enumerate}
\end{lemma}

\begin{proof}
See \cite[Chap.~8, \S2 and Chap.~10, \S3]{IrelandRosen90}. Part (iii) follows by the substitution $x\mapsto x/c$.
\end{proof}

\begin{definition}\label{def:jacobi}
For characters $\chi_1,\dots,\chi_n$ of $\F_q^\times$ we set
\begin{equation}
J(\chi_1,\dots,\chi_n)=\sum_{u_1+\dots+u_n=1}\prod\chi_i(u_i),\ \ \ J_0(\chi_1,\dots,\chi_n)=\sum_{u_1+\dots+u_n=0}\prod\chi_i(u_i).
\end{equation}
\end{definition}

\begin{proposition}\label{prop:jacobi}
Let $\chi_1,\dots,\chi_n$ be characters of $\F_q^\times$.
\begin{enumerate}[label=\textup{(\roman*)}]
\item If all $\chi_i$ are nontrivial and $\chi_1\cdots\chi_n\ne\mathbf 1$, then
\begin{equation}
J(\chi_1,\dots,\chi_n)=\frac{g(\chi_1)\cdots g(\chi_n)}{g(\chi_1\cdots\chi_n)} .
\end{equation}
\item If all $\chi_i$ are nontrivial and $\chi_1\cdots\chi_n=\mathbf 1$, then
\begin{equation}
g(\chi_1)\cdots g(\chi_n)=\chi_n(-1)\,q\,J(\chi_1,\dots,\chi_{n-1}),\ \ \ J_0(\chi_1,\dots,\chi_n)=\frac{q-1}{q}\,g(\chi_1)\cdots g(\chi_n).
\end{equation}
\item If all $\chi_i$ are nontrivial and $\chi_1\cdots\chi_n\ne\mathbf 1$, then $J_0(\chi_1,\dots,\chi_n)=0$. If some but not all of the characters are trivial, then $J_0=0$. For $n$ trivial characters, $J_0(\mathbf 1,\dots,\mathbf 1)=q^{n-1}$.
\end{enumerate}
\end{proposition}

For proofs see \cite[Chap.~8, \S\S3 and~5 and Chap.~10, \S3]{IrelandRosen90}.

\begin{lemma}[Relative Gauss sums]\label{lem:relative}
Let $\chi$ be a nontrivial character of $\F_{Q^2}^\times$ that is trivial on $\F_Q^\times$. Then $g_{Q^2}(\chi)=Q\chi(y_0)$ for any $y_0\ne0$ with $\mathrm{Tr}_{\F_{Q^2}/\F_Q}(y_0)=0$.
\end{lemma}

\begin{proof}
Let $T$ be the relative trace.
\begin{enumerate}[label=\textup{(\roman*)}]
\item By transitivity of traces, $\mathbf e_{Q^2}=\mathbf e_Q\circ T$.
\item Each $x\in\F_{Q^2}^\times$ can be written uniquely as $x=\lambda y$ with $\lambda\in\F_Q^\times$ and $y$ in a fixed set of coset representatives, and then $\chi(x)=\chi(y)$. Thus
\begin{equation}
g(\chi)=\sum_y\chi(y)\sum_{\lambda\in\F_Q^\times}\mathbf e_Q(\lambda T(y)).
\end{equation}
The inner sum is $Q-1$ if $T(y)=0$ and $-1$ otherwise. So $g(\chi)=Q\sum_{T(y)=0}\chi(y)-\sum_y\chi(y)$.
\item The last sum vanishes, since $\chi$ is a nontrivial character of $\F_{Q^2}^\times/\F_Q^\times$.
\item The kernel of $T$ is a line over $\F_Q$, that is, a single coset $y_0\F_Q^\times$ together with $0$. Hence $g(\chi)=Q\chi(y_0)$.
\end{enumerate}
\end{proof}

\begin{theorem}[Davenport--Hasse \cite{DavenportHasse35}]\label{thm:dh}
If $\chi'=\chi\circ N_{\F_{q^s}/\F_q}$, then $-g_{q^s}(\chi')=(-g_q(\chi))^s$.
\end{theorem}

So the Frobenius eigenvalues over $\F_{q^s}$ are powers of those over $\F_q$.

\begin{example}[Cubic characters at $p=7$]\label{ex:p7}
The integer $3$ is a primitive root modulo $7$, with $3^0,\dots,3^5\equiv1,3,2,6,4,5$. Let $\omega=\zeta_3$ and $\chi(3^k)=\omega^k$. Then $\chi(1)=\chi(6)=1$, $\chi(3)=\chi(4)=\omega$ and $\chi(2)=\chi(5)=\omega^2$. In particular $\chi(-1)=\chi(6)=1$.
\begin{enumerate}[label=\textup{(\alph*)}]
\item The Jacobi sum is
\begin{equation}
\begin{split}J(\chi,\chi)&=\sum_{x=2}^{6}\chi(x)\chi(1-x)\\&=\chi(2)\chi(6)+\chi(3)\chi(5)+\chi(4)\chi(4)+\chi(5)\chi(3)+\chi(6)\chi(2)\\
&=\omega^2+1+\omega^2+1+\omega^2=2+3\omega^2.\end{split}
\end{equation}
Thus $J(\chi,\chi)=-1-3\omega$, which has norm $1-3+9=7$.
\item Since $\chi^3=\mathbf 1$, Proposition~\ref{prop:jacobi}(ii) applied to $g(\chi)^3=g(\chi)g(\chi)g(\chi)$ gives $g(\chi)^3=\chi(-1)\cdot7\cdot J(\chi,\chi)=7(-1-3\omega)$. Numerically $g(\chi)=2.37047-1.17511i$, and $g(\chi)^3/7=0.5-2.59808i=-1-3\omega$.
\item The Fermat-type Jacobi sums of Section~\ref{sec:fermat} are therefore $j_7(1,1,1)=g(\chi)^3/7=-1-3\omega$ and $j_7(2,2,2)=g(\chi^2)^3/7=-1-3\omega^2$.
\end{enumerate}
\end{example}

\subsection{Teichm\"uller lifts}\label{sec:padic}

From here to the end of this section, and in Sections~\ref{sec:dwork} and~\ref{sec:crys}, $p$ is an odd prime unless stated otherwise.

\begin{any}
Let $q=p^f$, and let $W=W(\F_q)$ be the ring of Witt vectors. For $f=1$, $W=\Z_p$. For $x\in\F_q^\times$ there is a unique $\Teich(x)\in W$ with $\Teich(x)^{q-1}=1$ and $\Teich(x)\equiv x\pmod p$. It can be computed as $\Teich(x)=\lim_n\tilde x^{q^n}$ for any lift $\tilde x$ of $x$. We set $\Teich(0)=0$.
\end{any}

\begin{any}
The map $\Teich$ is a character $\F_q^\times\to\mu_{q-1}(W)$, the \emph{Teichm\"uller character}. Every character of $\F_q^\times$ is a power $\Teich^{k}$.
\end{any}

\begin{example}
For $p=7$, the residues $\Teich(4)\equiv1047\pmod{7^4}$ and $\Teich(2)\equiv1353\pmod{7^4}$ are the two primitive cube roots of unity in $\Z_7$, modulo $7^4$.
\end{example}

\subsection{Dwork's splitting function}\label{sec:dwork-sub}

Fix $\pi\in\overline\Q_p$ with $\pi^{p-1}=-p$. Then $\mathrm{ord}_p\pi=1/(p-1)$ and $\Q_p(\pi)=\Q_p(\zeta_p)$.

\begin{definition}\label{def:theta}
Let $\theta(T)=\exp(\pi(T-T^p))=\sum_{n\ge0}\lambda_nT^n$, the product of the two power series $\exp(\pi T)$ and $\exp(-\pi T^p)$. Explicitly,
\begin{equation}
\lambda_n=\sum_{i+pj=n}\frac{(-1)^j\pi^{i+j}}{i!\,j!}.
\end{equation}
By Legendre's formula $\mathrm{ord}_p(i!)=(i-s_p(i))/(p-1)$, where $s_p(i)$ is the sum of the $p$-adic digits of $i$, each term is $p$-integral. Hence $\lambda_n\in\Z_p[\pi]$.
\end{definition}

\begin{proposition}[Dwork]\label{prop:dwork-facts}
\begin{enumerate}[label=\textup{(\roman*)}]
\item $\mathrm{ord}_p\lambda_n\ge n(p-1)/p^2$. Hence $\theta$ converges on the disc $|T|<p^{(p-1)/p^2}$, which contains the closed unit disc.
\item $\theta(1)$ is a primitive $p$-th root of unity, and $\theta(1)\equiv1+\pi\pmod{\pi^2}$.
\item For $t\in\mu_{p-1}\cup\{0\}$, $\theta(t)=\theta(1)^{\bar t}$, where $\bar t\in\F_p=\Z/p\Z$ is the reduction of $t$.
\end{enumerate}
\end{proposition}

\begin{any}
For the proofs see \cite{Dwork60}, \cite[Chap.~III]{Koblitz80} or \cite[Chap.~7]{Robert00}.
\begin{enumerate}[label=\textup{(\roman*)}]
\item Part (i) is the main analytic input. Its proof writes $\theta(T)=E(\pi T)\exp\big(-\sum_{i\ge2}\pi^{p^i}T^{p^i}/p^i\big)$, where $E(X)=\exp(\sum_{i\ge0}X^{p^i}/p^i)\in\Z_p[[X]]$ is the Artin--Hasse exponential (Dwork's lemma), and then estimates the second factor.
\item Parts (ii) and (iii) follow from the identity $\theta(T)^p=\exp(p\pi(T-T^p))$ and the congruence $\theta(t)\equiv1+\pi t\pmod{\pi^2}$ for $|t|\le1$.
\end{enumerate}
\end{any}

\begin{any}
Part (iii) says that $\theta$ splits the additive character. The map $\mathbf e_\pi(y):=\theta(1)^y$ is a nontrivial additive character of $\F_p$, and $\theta$ evaluates it on Teichm\"uller points.
\end{any}

\begin{remark}
We cannot compute $\theta(1)$ by inserting $T=1$ into $\exp(\pi(T-T^p))$, which would give $1$, because $\exp(\pi T)$ does not converge at $T=1$.
\end{remark}

\subsection{Morita's \texorpdfstring{$p$}{p}-adic Gamma function}

\begin{definition}[{\cite{Morita75}}]\label{def:morita}
For an integer $n\ge1$, let $\Gamma_p(n)=(-1)^n\prod_{0<j<n,\,p\nmid j}j$.
\end{definition}

\begin{lemma}\label{lem:morita-facts}
\begin{enumerate}[label=\textup{(\roman*)}]
\item $\Gamma_p$ extends uniquely to a continuous function $\Z_p\to\Z_p^\times$. Moreover $\Gamma_p(n)\equiv\Gamma_p(n')\pmod{p^k}$ whenever $n\equiv n'\pmod{p^k}$.
\item $\Gamma_p(x+1)=-x\Gamma_p(x)$ for $x\in\Z_p^\times$, and $\Gamma_p(x+1)=-\Gamma_p(x)$ for $x\in p\Z_p$.
\item $\Gamma_p(x)\Gamma_p(1-x)=(-1)^{x_0}$, where $x_0\in\{1,\dots,p\}$ and $x_0\equiv x\pmod p$.
\end{enumerate}
\end{lemma}

\begin{proof}
See \cite{Morita75} and \cite[Chap.~7]{Robert00}. The congruence in (i) follows from Gauss's generalization of Wilson's theorem, $\prod_{x\in(\Z/p^k\Z)^\times}x\equiv-1\pmod{p^k}$ for odd $p$. The functional equations (ii) and the reflection formula (iii) follow from the definition by continuity.
\end{proof}

\begin{example}[$p=7$]\label{ex:morita}
We have $1/3\equiv5\pmod 7$. Evaluating the definition at the integers $n\equiv1/3,2/3\pmod{7^4}$, one finds $\Gamma_7(1/3)\equiv613$ and $\Gamma_7(2/3)\equiv47$ modulo $7^4$. Their product is $613\cdot47=28811\equiv2400\equiv-1\pmod{2401}$. This agrees with the reflection formula, since $x_0=5$ and $(-1)^5=-1$.
\end{example}

\subsection{Gross--Koblitz formula}

\begin{fact}[Stickelberger \cite{Stickelberger1890}; {\cite[Chap.~14]{IrelandRosen90}}]\label{fact:stickel}
Let $q=p^f$, let $\mathfrak P$ be the prime of $\Q(\zeta_{q-1},\zeta_p)$ above $p$ determined by $\Teich$, and let $0\le k<q-1$. Then $\mathrm{ord}_\mathfrak P\,g(\Teich^{-k})=s(k)$. Here $s(k)$ is the sum of the $p$-adic digits of $k$, and $\mathrm{ord}_\mathfrak P$ is normalised by $\mathrm{ord}_\mathfrak P\,p=p-1$.
\end{fact}

Stickelberger's theorem (Fact~\ref{fact:stickel}) tells us the valuation of a Gauss sum but not its unit part and for this the Gross--Koblitz formula is helpful.

\begin{theorem}[Gross--Koblitz {\cite{GrossKoblitz79}}]\label{thm:GK}
Let $\mathrm{Tr}=\mathrm{Tr}_{\F_q/\F_p}$, let $\mathbf e_\pi(x)=\theta(1)^{\mathrm{Tr}(x)}$, and let $g_\pi(\chi)=\sum_{x\in\F_q^\times}\chi(x)\mathbf e_\pi(x)$. For $0\le k<q-1$ with $p$-adic digit sum $s(k)$,
\begin{equation}
g_\pi(\Teich^{-k})=-\pi^{s(k)}\prod_{\nu=0}^{f-1}\Gamma_p\Big(\Big\langle\frac{p^\nu k}{q-1}\Big\rangle\Big),\ \ \ s(k)=(p-1)\sum_{\nu=0}^{f-1}\Big\langle\frac{p^\nu k}{q-1}\Big\rangle .
\end{equation}
\end{theorem}

\begin{any}
For the proof, we refer the reader to \cite{GrossKoblitz79} where Gross and Koblitz deduce the result from Stickelberger's theorem and a result of Katz on the $p$-adic cohomology of Fermat curves \cite{GrossKoblitz79}. For $f=1$ the formula reads $g_\pi(\Teich^{-k})=-\pi^k\Gamma_p(k/(p-1))$. We see the valuation $k/(p-1)$ of the Gauss sum in the factor $\pi^k$ (Fact~\ref{fact:stickel}). The unit that remains is $-\Gamma_p(k/(p-1))$, and this is the $p$-adic counterpart of $\Gamma(k/(p-1))$ that we have used throughout the paper.
\end{any}

For $f=1$ the leading term of the Gross--Koblitz formula is Stickelberger's congruence.

\begin{proposition}[Stickelberger's congruence]\label{prop:stick-cong}
Let $0\le k<p-1$.
\begin{enumerate}[label=\textup{(\roman*)}]
\item $g_\pi(\Teich^{-k})\equiv-\dfrac{\pi^k}{k!}\pmod{\pi^{k+1}}$.
\item $\Gamma_p\big(\frac k{p-1}\big)\equiv\frac1{k!}\pmod p$. So (i) agrees with Theorem~\ref{thm:GK} modulo $\pi^{k+1}$.
\end{enumerate}
\end{proposition}

\begin{proof}
\begin{enumerate}[label=\textup{(\roman*)}]
\item This is Stickelberger's congruence \cite[\S6.2]{Washington97}, written with $\lambda=\theta(1)-1$. By Proposition~\ref{prop:dwork-facts}(ii), $\lambda$ is congruent to $\pi$ modulo $\pi^2$.
\item Since $\frac k{p-1}\equiv-k\pmod p$, Lemma~\ref{lem:morita-facts} gives $\Gamma_p(\frac k{p-1})\equiv\Gamma_p(-k)\pmod p$. The reflection formula with $x=-k$ and the value $\Gamma_p(1+k)=(-1)^{k+1}k!$ give $\Gamma_p(-k)=1/k!$.
\end{enumerate}
\end{proof}

For example, at $p=7$ and $k=2$ we have $\Gamma_7(\frac13)\equiv613\equiv4\pmod7$ and $\frac1{2!}\equiv4\pmod7$.

\begin{example}[$p=7$, cubic Fermat line]
Take $m=3$ and $\ba=(1,1,1)$, with the convention $\chi=\Teich^{-(p-1)/3}=\Teich^{-2}$. So $k=2$ for each factor, and $k/(p-1)=1/3$.
\begin{enumerate}[label=\textup{(\alph*)}]
\item The Gross--Koblitz formula gives $g_\pi(\chi)=-\pi^2\Gamma_7(1/3)$. Since $\pi^6=\pi^{p-1}=-7$, it follows that $g_\pi(\chi)^3=-\pi^6\Gamma_7(1/3)^3=7\,\Gamma_7(1/3)^3$.
\item We have $g(\chi)g(\chi^2)=\chi(-1)p=7$ and $J(\chi,\chi)=g(\chi)^2/g(\chi^2)$ (Proposition~\ref{prop:jacobi}). Hence
\begin{equation}
j_7(1,1,1)=J(\chi,\chi)=g_\pi(\chi)^3/7=\Gamma_7(1/3)^3\equiv613^3\equiv1660\pmod{7^4}.
\end{equation}
\item Independently, $J(\chi,\chi)$ computed from Teichm\"uller lifts is $\equiv1660$, and $-1-3\omega\equiv1660$ for $\omega=\Teich(4)\equiv1047$.
\end{enumerate}

\end{example}

\section{Tables}\label{sec:tables}

We present data computed from Gepner labels in exact arithmetic or with floating-point
Gauss sums that we rounded to integers. The rounding errors were always below $10^{-6}$, and we checked several of the values by hand in the text.

\subsection{Mirror block of the quintic at split primes}
For $p\equiv1\pmod5$ the Euler factor of the mirror block is $1+a_pT+b_ppT^2+a_pp^3T^3+p^6T^4$ (Subsection~\ref{sec:quintic}). At all other $p\ne5$ it is
$(1+p^3T^2)^2$ or $1+p^6T^4$ (Proposition~\ref{prop:nonsplit}).
\begin{center}
\small
\begin{tabular}{|rrr|rrr|rrr|}
\hline
$p$ & $a_p$ & $b_p$ & $p$ & $a_p$ & $b_p$ & $p$ & $a_p$ & $b_p$\\
\hline
$11$ & $-89$ & $351$ & $131$ & $-4009$ & $62841$ & $251$ & $-9004$ & $205506$\\
$31$ & $-409$ & $2641$ & $151$ & $596$ & $16306$ & $271$ & $-9599$ & $171271$\\
$41$ & $981$ & $9211$ & $181$ & $1691$ & $25441$ & $281$ & $-5659$ & $164391$\\
$61$ & $1111$ & $10951$ & $191$ & $1331$ & $-22989$ & $311$ & $4361$ & $171951$\\
$71$ & $101$ & $-8379$ & $211$ & $961$ & $-28499$ & $331$ & $6541$ & $232741$\\
$101$ & $271$ & $7581$ & $241$ & $-3344$ & $121486$ & $401$ & $1471$ & $-69819$\\
\hline
\end{tabular}
\end{center}
At every split prime the Weil bounds $|a_p|\le4p^{3/2}$ hold {\cite{Deligne74}}, and $p\mid e_2$ is the statement that $b_p$ is an integer.

\subsection{Hecke eigenvalues \texorpdfstring{$a_p$, $p<200$}{ap, p < 200} }
{We list the coefficients of the four forms of Section~\ref{sec:forms}, namely} (A) $\eta(3\tau)^2\eta(9\tau)^2$, (B) $\eta(8\tau)^8/(\eta(4\tau)^2\eta(16\tau)^2)$, (C) $\sum\alpha^2q^{N\alpha}$, (D) $\eta(3\tau)^8$. For
(A), (C), (D), $a_p=0$ for $p\equiv2\pmod3$. For (B), $a_p=0$ for $p\equiv3\pmod4$. We list only the remaining primes.

\begin{center}
\small
\begin{longtable}{|r|r|r|r||r|r|}
\hline
$p\equiv1\ (3)$ & (A) & (C) & (D) & $p\equiv1\ (4)$ & (B)\\
\hline
\endfirsthead
\hline
$p\equiv1\ (3)$ & (A) & (C) & (D) & $p\equiv1\ (4)$ & (B)\\
\hline
\endhead
\hline
\endfoot
$7$ & $-1$ & $-13$ & $20$ & $5$ & $2$\\
$13$ & $5$ & $-1$ & $-70$ & $13$ & $-6$\\
$19$ & $-7$ & $11$ & $56$ & $17$ & $2$\\
$31$ & $-4$ & $-46$ & $308$ & $29$ & $10$\\
$37$ & $11$ & $47$ & $110$ & $37$ & $2$\\
$43$ & $8$ & $-22$ & $-520$ & $41$ & $10$\\
$61$ & $-1$ & $-121$ & $182$ & $53$ & $-14$\\
$67$ & $5$ & $-109$ & $-880$ & $61$ & $10$\\
$73$ & $-7$ & $-97$ & $1190$ & $73$ & $-6$\\
$79$ & $17$ & $131$ & $884$ & $89$ & $10$\\
$97$ & $-19$ & $167$ & $-1330$ & $97$ & $18$\\
$103$ & $-13$ & $-37$ & $1820$ & $101$ & $2$\\
$109$ & $2$ & $-214$ & $-646$ & $109$ & $-6$\\
$127$ & $20$ & $146$ & $380$ & $113$ & $-14$\\
$139$ & $23$ & $251$ & $2576$ & $137$ & $-22$\\
$151$ & $-19$ & $59$ & $1748$ & $149$ & $-14$\\
$157$ & $14$ & $-118$ & $-3850$ & $157$ & $-22$\\
$163$ & $-25$ & $299$ & $-3400$ & $173$ & $26$\\
$181$ & $-7$ & $-313$ & $3458$ & $181$ & $18$\\
$193$ & $23$ & $143$ & $-1150$ & $193$ & $-14$\\
$199$ & $11$ & $-277$ & $-5236$ & $197$ & $2$\\
\end{longtable}
\end{center}
In each case $a_p=\psi(\fp)+\psi(\bar\fp)$ for the Hecke character of Section~\ref{sec:forms}. For instance, in the case of (C) at $p=31$, we have $\alpha=-5-6\omega$, and with $\omega^2=-1-\omega$,
$\alpha^2=25+60\omega+36\omega^2=-11+24\omega$, so $a_{31}=\mathrm{Tr}(\alpha^2)=2(-11)-24=-46$.

\subsection{\texorpdfstring{$21$}{21} lines of the K3 model at \texorpdfstring{$p=7,13$}{p=7,13}}\label{sec:k3-table}
For each line $w\ba=(a_1,a_2,a_3,3)$ of Subsection~\ref{sec:k3} we list the degree $\qd$ and the Frobenius eigenvalue $j_p(w\ba)$. On the $19$ lines of
degree $1$ it is $p\,e^{2\pi ik/6}$ and we list $k$. Lines differing by a permutation of $(a_1,a_2,a_3)$ have the same eigenvalue.
\begin{center}
\small
\begin{tabular}{|l|c|c|c|}
\hline
$(a_1,a_2,a_3)$ up to permutation & $\qd$ & $j_7$ & $j_{13}$\\
\hline
$(1,1,1)$ & $0$ & $-\frac{13}2-\frac{3\sqrt3}2i$ & $-\frac12+\frac{15\sqrt3}2i$\\
$(5,5,5)$ & $2$ & $-\frac{13}2+\frac{3\sqrt3}2i$ & $-\frac12-\frac{15\sqrt3}2i$\\
$(1,3,5)$ \ ($6$ lines) & $1$ & $k=0$ & $k=0$\\
$(3,3,3)$ & $1$ & $k=0$ & $k=0$\\
$(2,3,4)$ \ ($6$ lines) & $1$ & $k=3$ & $k=0$\\
$(1,4,4)$ \ ($3$ lines) & $1$ & $k=5$ & $k=4$\\
$(2,2,5)$ \ ($3$ lines) & $1$ & $k=1$ & $k=2$\\
\hline
\end{tabular}
\end{center}
{The traces are $-13+7(7-6)+7\cdot3\cdot2\cos\frac\pi3=-13+7+21=15$ at $p=7$ and $-1+13(7+6)+13\cdot3\cdot2\cos\frac{2\pi}3=-1+169-39=129$ at $p=13$.} With $1+p+p^2$ these give
$\#X(\F_7)=72$ and $\#X(\F_{13})=312$, both confirmed by direct counting. In Section~\ref{sec:forms} we used the prime $(1-3\omega)$ above $13$, for which $j_{13}(1,1,1,3)=(1-3\omega)^2=-\frac12-\frac{15\sqrt3}2i$. The table lists the value at the conjugate prime.

\section{Computations for K3 Gepner models}\label{sec:diagK3}

\begin{any}
In this appendix we apply the construction to every diagonal Gepner model of a K3 surface. For this, the weighted projective spaces $\PP(w_1,\dots,w_4)$ that contain a quasi-smooth K3 hypersurface of degree $m=\sum_iw_i$ are the $95$ weight systems of Reid and Yonemura \cite{Yonemura90,IanoFletcher00}. Such a system carries a diagonal hypersurface $\sum_ix_i^{h_i}=0$ exactly when $w_i\mid m$ for all $i$, and then $h_i=m/w_i$ and $k_i=h_i-2$. The Calabi--Yau condition \eqref{eq:CY} is $\sum_iw_i=m$, that is, $\sum_i1/h_i=1$, so the Gepner model $\bk=(k_1,\dots,k_4)$ has $c/3=\sum_ik_i/(k_i+2)=4-2\sum_i1/h_i=2$. The solutions of $\sum_{i=1}^41/h_i=1$ with $h_i\ge2$ are already known, and there are $14$ of them up to ordering. These $14$ diagonal K3 Gepner models are listed in Table~\ref{tab:diagK3}. 
\end{any}

\subsection{Labels, orbits and the Cardy lattice}

\begin{table}[ht]
\centering\small
\renewcommand{\arraystretch}{1.15}
\caption{$14$ diagonal K3 Gepner models. Here $|\cR(\bk)|=\dim H^2_{\mathrm{prim}}(X)$ for the coarse surface $X$, $K_O$ is the field of the holomorphic orbit $O\ni(1,1,1,1)$, $\mathrm{MT}$ and $\mathrm{Hg}$ are the Mumford--Tate and Hodge groups of this orbit, and $T$ is the transcendental part. The model $(4,4,4,0)$ has already been considered in Subsection~\ref{sec:k3}.}\label{tab:diagK3}
\begin{tabular}{|l|l|r|r|r|l|r|r|r|}
\hline
$\bk$ & $w$ & $m$ & $|\cR(\bk)|$ & orbits & $K_O$ & $\dim\mathrm{MT}$ & $\dim\mathrm{Hg}$ & $\operatorname{rk}T$\\
\hline
$(2,2,2,2)$ & $(1,1,1,1)$ & $4$ & $21$ & $11$ & $\Q(i)$ & $2$ & $1$ & $2$\\
$(4,4,4,0)$$^\dagger$ & $(1,1,1,3)$ & $6$ & $21$ & $11$ & $\Q(\sqrt{-3})$ & $2$ & $1$ & $2$\\
$(4,4,1,1)$ & $(1,1,2,2)$ & $6$ & $18$ & $9$ & $\Q(\sqrt{-3})$ & $2$ & $1$ & $2$\\
$(6,6,2,0)$ & $(1,1,2,4)$ & $8$ & $19$ & $7$ & $\Q(\zeta_{8})$ & $3$ & $2$ & $4$\\
$(8,3,3,0)$ & $(1,2,2,5)$ & $10$ & $16$ & $4$ & $\Q(\zeta_{10})$ & $3$ & $2$ & $4$\\
$(4,2,2,1)$ & $(2,3,3,4)$ & $12$ & $10$ & $3$ & $\Q(\zeta_{12})$ & $3$ & $2$ & $4$\\
$(10,2,1,1)$ & $(1,3,4,4)$ & $12$ & $12$ & $4$ & $\Q(\zeta_{12})$ & $3$ & $2$ & $4$\\
$(10,4,2,0)$ & $(1,2,3,6)$ & $12$ & $15$ & $6$ & $\Q(\zeta_{12})$ & $3$ & $2$ & $4$\\
$(10,10,1,0)$ & $(1,1,4,6)$ & $12$ & $20$ & $7$ & $\Q(\zeta_{12})$ & $3$ & $2$ & $4$\\
$(16,7,1,0)$ & $(1,2,6,9)$ & $18$ & $16$ & $4$ & $\Q(\zeta_{18})$ & $4$ & $3$ & $6$\\
$(18,3,2,0)$ & $(1,4,5,10)$ & $20$ & $12$ & $2$ & $\Q(\zeta_{20})$ & $5$ & $4$ & $8$\\
$(22,6,1,0)$ & $(1,3,8,12)$ & $24$ & $14$ & $3$ & $\Q(\zeta_{24})$ & $5$ & $4$ & $8$\\
$(13,8,1,0)$ & $(2,3,10,15)$ & $30$ & $10$ & $2$ & $\Q(\zeta_{30})$ & $5$ & $4$ & $8$\\
$(40,5,1,0)$ & $(1,6,14,21)$ & $42$ & $12$ & $1$ & $\Q(\zeta_{42})$ & $7$ & $6$ & $12$\\
\hline
\end{tabular}
\end{table}

\begin{any}
In all $14$ models, $H^2_{\mathrm{prim}}(X)$ has Hodge numbers $(1,|\cR(\bk)|-2,1)$. The holomorphic orbit $O$ of $(1,1,1,1)$ consists of the $\varphi(m)$ lines $t\cdot(1,1,1,1)$ with $t\in(\Z/m\Z)^\times$, and $K_O=\Q(\zeta_m)$. One of its lines has degree $0$, one has degree $2$, and the others have degree $1$. So $O$ gives the transcendental part $T=V_O$, of rank $\varphi(m)$. Every line in the other orbits has degree $1$, so these orbits are algebraic.
\end{any}

\begin{table}[ht]
\centering\small
\renewcommand{\arraystretch}{1.15}
\caption{The Cardy lattice $(V_\Z,\chi_G)$ and the resolution $\widetilde X\to X$. The lattice is even, symmetric and integral in every case. The singular points are cyclic quotient singularities of type $A_{e-1}$, and $\#\{E_j\}$ is the number of exceptional curves of the minimal resolution.}\label{tab:diagK3-lattice}
\begin{tabular}{|l|l|r|l|l|r|r|}
\hline
$\bk$ & signature & $\det$ & discriminant group & singularities of $X$ & $\#\{E_j\}$ & $\rho(\widetilde X_\C)$\\
\hline
$(2,2,2,2)$ & $(19,2)$ & $4$ & $\Z/4$ & smooth & $0$ & $20$\\
$(4,4,4,0)$ & $(19,2)$ & $2$ & $\Z/2$ & smooth & $0$ & $20$\\
$(4,4,1,1)$ & $(16,2)$ & $12$ & $\Z/6\times\Z/2$ & $3\,A_{1}$ & $3$ & $20$\\
$(6,6,2,0)$ & $(17,2)$ & $4$ & $\Z/4$ & $2\,A_{1}$ & $2$ & $18$\\
$(8,3,3,0)$ & $(14,2)$ & $16$ & $(\Z/2)^{4}$ & $5\,A_{1}$ & $5$ & $18$\\
$(4,2,2,1)$ & $(8,2)$ & $108$ & $(\Z/6)^{2}\times\Z/3$ & $3\,A_{1}$, $4\,A_{2}$ & $11$ & $18$\\
$(10,2,1,1)$ & $(10,2)$ & $16$ & $(\Z/4)^{2}$ & $3\,A_{3}$ & $9$ & $18$\\
$(10,4,2,0)$ & $(13,2)$ & $12$ & $\Z/12$ & $2\,A_{1}$, $2\,A_{2}$ & $6$ & $18$\\
$(10,10,1,0)$ & $(18,2)$ & $1$ & $0$ & $A_{1}$ & $1$ & $18$\\
$(16,7,1,0)$ & $(14,2)$ & $4$ & $(\Z/2)^{2}$ & $3\,A_{1}$, $A_{2}$ & $5$ & $16$\\
$(18,3,2,0)$ & $(10,2)$ & $5$ & $\Z/5$ & $A_{1}$, $2\,A_{4}$ & $9$ & $14$\\
$(22,6,1,0)$ & $(12,2)$ & $3$ & $\Z/3$ & $A_{3}$, $2\,A_{2}$ & $7$ & $14$\\
$(13,8,1,0)$ & $(8,2)$ & $12$ & $\Z/6\times\Z/2$ & $3\,A_{1}$, $2\,A_{2}$, $A_{4}$ & $11$ & $14$\\
$(40,5,1,0)$ & $(10,2)$ & $1$ & $0$ & $A_{1}$, $A_{2}$, $A_{6}$ & $9$ & $10$\\
\hline
\end{tabular}
\end{table}

\begin{any}
The Cardy lattice is even of signature $(|\cR(\bk)|-2,2)$ in all $14$ cases. For the two smooth models it is, up to sign, the primitive lattice $\langle h\rangle^\perp\subset H^2(X,\Z)$ of a K3 surface with a polarization of degree $h^2=4$ and $2$, whose discriminant group is $\Z/4$ and $\Z/2$ (compare Corollary~\ref{cor:lattice-iso}). For $(10,10,1,0)$ and $(40,5,1,0)$ the lattice is unimodular, hence isometric to $\mathrm{II}_{18,2}$ and $\mathrm{II}_{10,2}$. We have not identified $V_\Z$ with a sublattice of $H^2(\widetilde X,\Z)$ in the singular cases.
\end{any}

\subsection{Singularities and twisted sectors}

\begin{any}
Let $e=\gcd(w_i,w_j)>1$. Then $X$ meets the stratum $\{x_l=0\text{ for }l\ne i,j\}$ of $\PP(w)$ at the points of $x_i^{h_i}+x_j^{h_j}=0$ in $\PP(w_i,w_j)$. There are $h_j\gcd(w_i,w_j)/w_i$ such points, and each is an $A_{e-1}$ singularity of $X$. The minimal resolution $\widetilde X$ is crepant and is a smooth K3 surface. In all $14$ cases
\begin{equation}
|\cR(\bk)|+1+\#\{E_j\}=22,
\end{equation}
where the $1$ is the hyperplane class, and the Hodge numbers of $H^2(\widetilde X)$ are $(1,20,1)$. The exceptional curves $E_j$ span Tate classes $\Q(-1)$. Assuming that each $E_j$ is defined over the field of definition of its singular point, this gives
\begin{equation}
\#\widetilde X(\F_p)=\#X(\F_p)+\sum_S(e_S-1)\,p\,\#C_S(\F_p),
\end{equation}
where $C_S$ is the set of singular points in the stratum $S$, and we evaluated the right-hand side with direct counts of $X(\F_p)$ and $C_S(\F_p)$ at every prime of Table~\ref{tab:diagK3-frob}.
\end{any}

\begin{any}
The labels $\cR(\bk)$ describe the Ramond ground states of the untwisted sector of the Gepner orbifold, which is the primitive cohomology of the coarse quotient $X=F/G_w$. The exceptional classes correspond to the ground states of the twisted sectors \cite{Vafa89,IntriligatorVafa90}. They are algebraic, so the transcendental motive $T$, its Hecke characters and its crystalline realization come entirely from the untwisted sector, and the construction of this paper sees all of the arithmetic of $\widetilde X$ apart from the Galois action on the Tate classes $E_j$. In particular
\begin{equation}
\rho(\widetilde X_\C)=22-\varphi(m)
\end{equation}
in all $14$ cases, which is $1+\#\{E_j\}$ plus the number of algebraic lines of $\cR(\bk)$.
\end{any}

\subsection{Frobenius, Picard numbers and crystalline Frobenius}

\begin{longtable}{|l|r|r|r|r|l|r|}
\caption{Frobenius data at the tested primes $p\nmid m$. The column $a_p$ is the trace of $\Frob_p$ on $H^2_{\mathrm{prim}}(X)$, and $\#X(\F_p)=1+p+p^2+a_p$. For singular $X$ we also give $\#\widetilde X(\F_p)$. The column ``slopes'' records whether the Newton polygon of $H^2_{\mathrm{prim}}$ is ordinary (ord), supersingular (ss) or neither (--). The last column is the Picard number $\rho(\widetilde X_{\overline\F_p})$, read off from the Frobenius eigenvalues using the Tate conjecture, which is known for K3 surfaces \cite{nygaard1985}.}\label{tab:diagK3-frob}\\
\hline
$\bk$ & $p$ & $a_p$ & $\#X(\F_p)$ & $\#\widetilde X(\F_p)$ & slopes & $\rho(\overline{\F}_p)$\\
\hline
\endfirsthead
\hline
$\bk$ & $p$ & $a_p$ & $\#X(\F_p)$ & $\#\widetilde X(\F_p)$ & slopes & $\rho(\overline{\F}_p)$\\
\hline
\endhead
\hline
\endfoot
$(2,2,2,2)$ & $3$ & $3$ & $16$ &  & ss & $22$\\
 & $5$ & $-31$ & $0$ &  & ord & $20$\\
 & $7$ & $7$ & $64$ &  & ss & $22$\\
 & $13$ & $-55$ & $128$ &  & ord & $20$\\
\hline
$(4,4,4,0)$ & $5$ & $5$ & $36$ &  & ss & $22$\\
 & $7$ & $15$ & $72$ &  & ord & $20$\\
 & $11$ & $11$ & $144$ &  & ss & $22$\\
 & $13$ & $129$ & $312$ &  & ord & $20$\\
\hline
$(4,4,1,1)$ & $5$ & $0$ & $31$ & $36$ & ss & $22$\\
 & $7$ & $12$ & $69$ & $90$ & ord & $20$\\
 & $11$ & $0$ & $133$ & $144$ & ss & $22$\\
 & $13$ & $108$ & $291$ & $330$ & ord & $20$\\
\hline
$(6,6,2,0)$ & $3$ & $3$ & $16$ & $16$ & -- & $18$\\
 & $5$ & $-25$ & $6$ & $16$ & -- & $18$\\
 & $7$ & $7$ & $64$ & $64$ & ss & $22$\\
 & $17$ & $131$ & $438$ & $472$ & ord & $18$\\
 & $41$ & $19$ & $1742$ & $1824$ & ord & $18$\\
\hline
$(8,3,3,0)$ & $3$ & $0$ & $13$ & $16$ & ss & $22$\\
 & $7$ & $0$ & $57$ & $64$ & ss & $22$\\
 & $11$ & $-41$ & $92$ & $147$ & ord & $18$\\
 & $19$ & $0$ & $381$ & $400$ & ss & $22$\\
 & $31$ & $-91$ & $902$ & $1057$ & ord & $18$\\
\hline
$(4,2,2,1)$ & $5$ & $0$ & $31$ & $36$ & -- & $18$\\
 & $7$ & $-14$ & $43$ & $64$ & -- & $18$\\
 & $11$ & $0$ & $133$ & $144$ & ss & $22$\\
 & $13$ & $-38$ & $145$ & $184$ & ord & $18$\\
 & $37$ & $-94$ & $1313$ & $1424$ & ord & $18$\\
\hline
$(10,2,1,1)$ & $5$ & $0$ & $31$ & $46$ & -- & $18$\\
 & $7$ & $-7$ & $50$ & $113$ & -- & $18$\\
 & $11$ & $0$ & $133$ & $166$ & ss & $22$\\
 & $13$ & $-19$ & $164$ & $281$ & ord & $18$\\
 & $37$ & $-133$ & $1274$ & $1607$ & ord & $18$\\
\hline
$(10,4,2,0)$ & $5$ & $-5$ & $26$ & $56$ & -- & $18$\\
 & $7$ & $7$ & $64$ & $64$ & -- & $18$\\
 & $11$ & $11$ & $144$ & $144$ & ss & $22$\\
 & $13$ & $47$ & $230$ & $308$ & ord & $18$\\
 & $37$ & $279$ & $1686$ & $1908$ & ord & $18$\\
\hline
$(10,10,1,0)$ & $5$ & $0$ & $31$ & $36$ & -- & $18$\\
 & $7$ & $-14$ & $43$ & $50$ & -- & $18$\\
 & $11$ & $0$ & $133$ & $144$ & ss & $22$\\
 & $13$ & $56$ & $239$ & $252$ & ord & $18$\\
 & $37$ & $392$ & $1799$ & $1836$ & ord & $18$\\
\hline
$(16,7,1,0)$ & $5$ & $0$ & $31$ & $46$ & ss & $22$\\
 & $7$ & $-7$ & $50$ & $85$ & -- & $16$\\
 & $11$ & $0$ & $133$ & $166$ & ss & $22$\\
 & $17$ & $0$ & $307$ & $358$ & ss & $22$\\
 & $19$ & $71$ & $452$ & $547$ & ord & $16$\\
 & $37$ & $109$ & $1516$ & $1701$ & ord & $16$\\
\hline
$(18,3,2,0)$ & $3$ & $0$ & $13$ & $16$ & -- & $14$\\
 & $7$ & $0$ & $57$ & $64$ & -- & $14$\\
 & $11$ & $-44$ & $89$ & $100$ & -- & $14$\\
 & $19$ & $0$ & $381$ & $400$ & ss & $22$\\
 & $41$ & $204$ & $1927$ & $2296$ & ord & $14$\\
 & $61$ & $524$ & $4307$ & $4856$ & ord & $14$\\
\hline
$(22,6,1,0)$ & $5$ & $0$ & $31$ & $66$ & -- & $14$\\
 & $7$ & $-14$ & $43$ & $64$ & -- & $14$\\
 & $11$ & $0$ & $133$ & $166$ & -- & $14$\\
 & $23$ & $0$ & $553$ & $622$ & ss & $22$\\
 & $73$ & $282$ & $5685$ & $6196$ & ord & $14$\\
 & $97$ & $66$ & $9573$ & $10252$ & ord & $14$\\
\hline
$(13,8,1,0)$ & $7$ & $-14$ & $43$ & $92$ & -- & $14$\\
 & $11$ & $0$ & $133$ & $188$ & -- & $14$\\
 & $13$ & $26$ & $209$ & $352$ & -- & $14$\\
 & $29$ & $0$ & $871$ & $1132$ & ss & $22$\\
 & $31$ & $-115$ & $878$ & $1095$ & ord & $14$\\
 & $61$ & $195$ & $3978$ & $4649$ & ord & $14$\\
\hline
$(40,5,1,0)$ & $5$ & $0$ & $31$ & $76$ & ss & $22$\\
 & $11$ & $0$ & $133$ & $232$ & -- & $10$\\
 & $13$ & $0$ & $183$ & $300$ & -- & $10$\\
 & $41$ & $0$ & $1723$ & $2092$ & ss & $22$\\
 & $43$ & $-13$ & $1880$ & $2267$ & ord & $10$\\
 & $127$ & $832$ & $17089$ & $18232$ & ord & $10$\\
\end{longtable}

\begin{any}
The Newton polygon behaves as Corollary~\ref{cor:slopes} predicts. At $p\equiv1\pmod m$ it is ordinary, with slopes $0,1^{|\cR(\bk)|-2},2$ equal to the degrees $\qd$. If $p^\nu\equiv-1\pmod m$ for some $\nu$, it is supersingular, and then $\rho(\widetilde X_{\overline\F_p})=22$ \cite{ShiodaKatsura79}. Otherwise the slopes on $T$ are the averages of $\qd$ over the Frobenius cycles of $O$, for example $\frac56,\frac76$ for $(40,5,1,0)$ at $p=11$, and at the primes we tested $\rho(\widetilde X_{\overline\F_p})=\rho(\widetilde X_\C)$. The supersingular primes below $200$ are listed in Table~\ref{tab:diagK3-ss}.
\end{any}

\begin{table}[ht]
\centering\small
\caption{Primes $p<200$, $p\nmid m$, with $p^\nu\equiv-1\pmod m$ for some $\nu$. For each K3 model these are exactly the supersingular primes $p<200$, by the slopes of Corollary~\ref{cor:slopes}.}\label{tab:diagK3-ss}
\begin{tabular}{|l|>{\raggedright\arraybackslash}p{0.72\textwidth}|}
\hline
$\bk$ & supersingular primes $p<200$\\
\hline
$(2,2,2,2)$ & $3$, $7$, $11$, $19$, $23$, $31$, $43$, $47$, $59$, $67$, $71$, $79$, $83$, $103$, $107$, $127$, $131$, $139$, $151$, $163$, $167$, $179$, $191$, $199$\\
$(4,4,4,0)$ & $5$, $11$, $17$, $23$, $29$, $41$, $47$, $53$, $59$, $71$, $83$, $89$, $101$, $107$, $113$, $131$, $137$, $149$, $167$, $173$, $179$, $191$, $197$\\
$(4,4,1,1)$ & $5$, $11$, $17$, $23$, $29$, $41$, $47$, $53$, $59$, $71$, $83$, $89$, $101$, $107$, $113$, $131$, $137$, $149$, $167$, $173$, $179$, $191$, $197$\\
$(6,6,2,0)$ & $7$, $23$, $31$, $47$, $71$, $79$, $103$, $127$, $151$, $167$, $191$, $199$\\
$(8,3,3,0)$ & $3$, $7$, $13$, $17$, $19$, $23$, $29$, $37$, $43$, $47$, $53$, $59$, $67$, $73$, $79$, $83$, $89$, $97$, $103$, $107$, $109$, $113$, $127$, $137$, $139$, $149$, $157$, $163$, $167$, $173$, $179$, $193$, $197$, $199$\\
$(4,2,2,1)$ & $11$, $23$, $47$, $59$, $71$, $83$, $107$, $131$, $167$, $179$, $191$\\
$(10,2,1,1)$ & $11$, $23$, $47$, $59$, $71$, $83$, $107$, $131$, $167$, $179$, $191$\\
$(10,4,2,0)$ & $11$, $23$, $47$, $59$, $71$, $83$, $107$, $131$, $167$, $179$, $191$\\
$(10,10,1,0)$ & $11$, $23$, $47$, $59$, $71$, $83$, $107$, $131$, $167$, $179$, $191$\\
$(16,7,1,0)$ & $5$, $11$, $17$, $23$, $29$, $41$, $47$, $53$, $59$, $71$, $83$, $89$, $101$, $107$, $113$, $131$, $137$, $149$, $167$, $173$, $179$, $191$, $197$\\
$(18,3,2,0)$ & $19$, $59$, $79$, $139$, $179$, $199$\\
$(22,6,1,0)$ & $23$, $47$, $71$, $167$, $191$\\
$(13,8,1,0)$ & $29$, $59$, $89$, $149$, $179$\\
$(40,5,1,0)$ & $5$, $17$, $41$, $47$, $59$, $83$, $89$, $101$, $131$, $167$, $173$\\
\hline
\end{tabular}
\end{table}

\begin{any}
At every prime of Table~\ref{tab:diagK3-frob}, the crystalline coefficients $\gamma_p(\ba)$ of Theorem~\ref{thm:crys} satisfy $v_p(\gamma_p(\ba))=d-\qd(\ba)$ on all lines of $\cR(\bk)$, so $M=V_\Z\otimes W$ is a strongly divisible lattice (Section~\ref{sec:crys}). For $(40,5,1,0)$ at $p=5$, for instance, the twelve lines of $O$ form two Frobenius cycles of length $6$, and the coefficient on the holomorphic line is $\gamma_5(1,1,1,1)\equiv200\pmod{5^4}$, of valuation $2$.
\end{any}

\subsection{Mumford--Tate groups}\label{sec:diagK3-mt}

\begin{proposition}\label{prop:diagK3-mt}
Let $K=\Q(\zeta_m)$, let $U_K=\{x\in\mathrm{Res}_{K/\Q}\mathbb G_m:x\bar x=1\}$ be the norm-one torus, and let $T=V_O$ be the transcendental part, with $O$ the orbit of $(1,1,1,1)$. Then $\mathrm{Hg}(T)=U_K$ and $\mathrm{MT}(T)=\mathbb G_m\cdot U_K$, of dimension $\varphi(m)/2+1$. This is the largest value allowed by Proposition~\ref{prop:mt-parity}, and $\mathrm{MT}(H^2(\widetilde X))=\mathrm{MT}(T)$.
\end{proposition}

\begin{proof}
On $O$ the degrees are $\qd(1)=0$, $\qd(-1)=2$ and $\qd(t)=1$ otherwise, so $\hat\qd(\chi)=2\chi(-1)+\sum_{t\ne\pm1}\chi(t)=-2$ for every odd character $\chi$. By Lemma~\ref{lem:mt-rank}, $\dim\mathrm{MT}(T)=1+\varphi(m)/2$, and the cocharacters span the trivial and the odd parts of $X_*(\mathrm{Res}_{K/\Q}\mathbb G_m)\otimes\Q$, which are those of $\mathbb G_m\cdot U_K$. All other classes in $H^2(\widetilde X)$ have degree $1$, so they only contribute the weight cocharacter.
\end{proof}

\begin{any}
This agrees with Zarhin's theorem \cite{Zarhin83}, by which the Hodge group of the transcendental lattice of a K3 surface with CM by $K$ is $U_K$. It follows that $\mathrm{ST}^0=U(1)^{\varphi(m)/2}$, which is used in Subsection~\ref{sec:diagK3-st}.
\end{any}

\subsection{Hecke characters and modular forms}

\begin{any}
By Theorem~\ref{thm:etale}, $T\cong\Ind_{G_{\Q(\zeta_m)}}^{G_\Q}\psi_O$ with $\psi_O$ the Jacobi sum Hecke character of $O$. For the three models with $\varphi(m)=2$, the surface $\widetilde X$ is a singular K3 surface over $\Q$, and $\psi_O$ gives a CM newform of weight $3$, as in Livn\'e's theorem \cite{Livne95}.
\begin{enumerate}[label=\textup{(\roman*)}]
\item $(2,2,2,2)$: $f\in S_3(\Gamma_0(16),\chi_{-4})$, with $a_5=-6$, $a_{13}=10$, $a_{17}=-30$ and $a_p=0$ for $p\equiv3\pmod4$. Here $\psi_O((\alpha))=\alpha^2$ for the primary generator $\alpha$ of a prime of $\Z[i]$.
\item $(4,4,4,0)$: $f_C\in S_3(\Gamma_0(27),\chi_{-3})$, with $a_7=-13$, $a_{13}=-1$ and $a_{19}=11$, as in Subsection~\ref{sec:k3}.
\item $(4,4,1,1)$: $f\in S_3(\Gamma_0(48),\chi_{-3})$, with $a_7=-2$, $a_{13}=-22$ and $a_{19}=-26$. Here $\psi_O((\alpha))=\alpha^2\zeta(\alpha)$ for the primary generator $\alpha$ and a sixth root of unity $\zeta(\alpha)$, for example $\zeta=1+\omega$, $\omega$, $-\omega$ at $p=7,13,19$. So $\psi_O$ is the character of $(4,4,4,0)$ twisted by a character of finite order.
\end{enumerate}
In the other $11$ models $\varphi(m)\ge4$, and $T$ is irreducible over $\Q$ of rank $\varphi(m)$ (Proposition~\ref{prop:diagK3-mt}), so it is not attached to a classical modular form. The algebraic orbits of size two carry the finite order characters $(-1)^dj_p(w\ba)/p$.
\end{any}

\subsection{Sato--Tate moments}\label{sec:diagK3-st}

\begin{any}
Let $y_p=\tr(\Frob_p\mid T)/p$ at primes $p\equiv1\pmod m$. If $\mathrm{ST}^0=U(1)^{\varphi(m)/2}$ is the compact form of $\mathrm{Hg}(T)=U_K$ (Proposition~\ref{prop:diagK3-mt}) and the Sato--Tate field is $\Q(\zeta_m)$, as in Subsection~\ref{sec:st-sub}, then $E[y^2]=\varphi(m)$ and $E[y^4]$ is the number of ways of writing $\chi_1+\chi_2=\chi_3+\chi_4$ with $\chi_i$ among the $\varphi(m)$ characters of $\mathrm{ST}^0$ on $T$. Table~\ref{tab:diagK3-st} compares this with the first 1000 split primes.

\begin{table}[H]
\centering\small
\caption{Predicted and observed moments of $y_p=\tr(\Frob_p\mid T)/p$ over the first $1000$ split primes $p\equiv1\pmod m$, the largest of which is $p_{\max}$. The predictions are $E[y^2]=\varphi(m)$ and $E[y^4]=3\varphi(m)^2-3\varphi(m)$. This is the distribution of the trace on $\mathrm{ST}^0=U(1)^{\varphi(m)/2}$ (Proposition~\ref{prop:diagK3-mt}).}\label{tab:diagK3-st}
\begin{tabular}{|l|r|r|r|r|r|r|}
\hline
$\bk$ & $m$ & $p_{\max}$ & $E[y^2]$ predicted & observed & $E[y^4]$ predicted & observed\\
\hline
$(2,2,2,2)$ & $4$ & $17657$ & $2$ & $1.982$ & $6$ & $5.911$\\
$(4,4,4,0)$ & $6$ & $17539$ & $2$ & $1.983$ & $6$ & $5.885$\\
$(4,4,1,1)$ & $6$ & $17539$ & $2$ & $1.973$ & $6$ & $5.866$\\
$(6,6,2,0)$ & $8$ & $38609$ & $4$ & $3.866$ & $36$ & $33.586$\\
$(8,3,3,0)$ & $10$ & $38231$ & $4$ & $3.837$ & $36$ & $33.948$\\
$(4,2,2,1)$ & $12$ & $38569$ & $4$ & $3.920$ & $36$ & $34.469$\\
$(10,2,1,1)$ & $12$ & $38569$ & $4$ & $3.858$ & $36$ & $33.576$\\
$(10,4,2,0)$ & $12$ & $38569$ & $4$ & $3.929$ & $36$ & $34.473$\\
$(10,10,1,0)$ & $12$ & $38569$ & $4$ & $3.778$ & $36$ & $32.320$\\
$(16,7,1,0)$ & $18$ & $59833$ & $6$ & $5.874$ & $90$ & $86.401$\\
$(18,3,2,0)$ & $20$ & $83621$ & $8$ & $7.512$ & $168$ & $148.636$\\
$(22,6,1,0)$ & $24$ & $83689$ & $8$ & $7.732$ & $168$ & $150.729$\\
$(13,8,1,0)$ & $30$ & $83311$ & $8$ & $7.836$ & $168$ & $165.074$\\
$(40,5,1,0)$ & $42$ & $128941$ & $12$ & $11.559$ & $396$ & $347.820$\\
\hline
\end{tabular}
\end{table}
\end{any}

\begin{any}
As a sanity check, we compared  the Sato--Tate moments with the method of Section~\ref{sec:crys} against standard methods with Gaussian periods for all K3 models, for $p<3000$. 
\begin{center}
\setlength{\tabcolsep}{3pt}
\begin{longtable}{|l|r|r|r|r||l|r|r|r|r|}
\caption{Comparison of the Sato--Tate moments. The columns give the numbers of split primes and of all primes $p\nmid m$ used (which are the same for both methods) and $\Delta=\lfloor\log_{10}\max|\cdot|\rfloor$ of the largest difference among the moments $E[y^2]$, $E[y^4]$ at split primes and at all primes. }\label{tab:diagK3-stcmp}\\
\hline
$\bk$ & $m$ & split & all & $\Delta$ & $\bk$ & $m$ & split & all & $\Delta$\\
\hline
\endfirsthead
\hline
$\bk$ & $m$ & split & all & $\Delta$ & $\bk$ & $m$ & split & all & $\Delta$\\
\hline
\endhead
\hline
\endfoot
$(2,2,2,2)$ & $4$ & $211$ & $429$ & $-75$ & $(10,4,2,0)$ & $12$ & $99$ & $428$ & $-74$\\
$(4,4,4,0)$ & $6$ & $207$ & $428$ & $-75$ & $(10,10,1,0)$ & $12$ & $99$ & $428$ & $-74$\\
$(4,4,1,1)$ & $6$ & $207$ & $428$ & $-75$ & $(16,7,1,0)$ & $18$ & $71$ & $428$ & $-74$\\
$(6,6,2,0)$ & $8$ & $101$ & $429$ & $-74$ & $(18,3,2,0)$ & $20$ & $48$ & $428$ & $-74$\\
$(8,3,3,0)$ & $10$ & $103$ & $428$ & $-74$ & $(22,6,1,0)$ & $24$ & $46$ & $428$ & $-74$\\
$(4,2,2,1)$ & $12$ & $99$ & $428$ & $-74$ & $(13,8,1,0)$ & $30$ & $50$ & $427$ & $-74$\\
$(10,2,1,1)$ & $12$ & $99$ & $428$ & $-74$ & $(40,5,1,0)$ & $42$ & $32$ & $427$ & $-73$\\
\end{longtable}
\end{center}

\end{any}

\begin{any}
In both approaches, the second moments are close to what we predict. The fourth moments in both approaches are below the prediction in every case, and the gap grows with $m$. The fourth moments as computationally restricted rather than in conflict with the prediction, and a match against prediction needs a much larger bound on $p_{\text{max}}$.\footnote{These experiments will be re-run with higher precision, bounds and computational power in the future and values will be updated on the author's webpage.}
\end{any}

\section{Computations for Calabi--Yau threefold Gepner models}\label{sec:diagCY3}

\begin{any}
In this appendix we apply the construction to the diagonal Gepner models of Calabi--Yau threefolds, in the same way as Appendix~\ref{sec:diagK3} does for K3 surfaces. The weight systems $(w_1,\dots,w_5)$ that define spaces in which Calabi--Yau hypersurfaces of degree $m=\sum_iw_i$ can be embedded are the $184{,}026$ weight systems of Skarke \cite{Skarke96}. Among them are the $7555$ weighted projective spaces $\PP(w_1,\dots,w_5)$ that admit a transverse polynomial of degree $m$ \cite{KreuzerSkarke92,KreuzerSkarke92b}. Just as before, a weight system carries the diagonal hypersurface $\sum_ix_i^{h_i}=0$ exactly when $w_i\mid m$ for all $i$, and then $h_i=m/w_i$, $k_i=h_i-2$ and $\sum_i1/h_i=1$, so that $c=9$. Exactly $147$ of the $184{,}026$ systems are diagonal. Since a diagonal polynomial is transverse, they are among the $7555$. They give $147$ distinct Gepner models, $39$ with five nontrivial factors and $108$ with one factor of level $0$.
\end{any}

\begin{any}[Other $c=9$ Gepner models]
There are $168$ tensor products of $\mathcal N=2$ minimal models with $c=9$ and all $k_i\ge1$. By number of factors $r=4,\dots,9$ they split as $108,39,14,4,2,1$, and the $147$ diagonal models account for all those with $r\le5$. Each of the other $21$ contains a sub-product with $c=3$, namely $(1,1,1)$, $(2,2)$ or $(4,1)$, whose complement has $c=6$. They are not hypersurfaces in a weighted $\PP^4$, and we leave them aside for now. The only considered model of this type is the $1^9$ of Subsection~\ref{sec:19}.
\end{any}

\begin{any}
Complete results have been obtained for $141$ of the $147$ models. These are all models with $m\le546$. The Cardy lattice was computed for $98$ of them. The remaining {$6$} models are listed in Table~\ref{tab:diagCY3-rem}, with the reasons in Subsection~\ref{sec:diagCY3-rem}.\footnote{They need more computing power, and will be linked to the authors webpage after the second round of computing accompanying this paper once they have been computed.}
\end{any}

\subsection{Labels, orbits and the Cardy lattice}

\begin{center}
\small
\renewcommand{\arraystretch}{1.1}
\begin{longtable}{|l|l|r|r|r|l|r|r|r|}
\caption{The {$141$} diagonal Calabi--Yau Gepner models with complete results, ordered by degree $m$. Here $|\cR(\bk)|=\dim H^3_{\mathrm{prim}}(X)$ for the coarse threefold $X$. $K_O$ is the field of the holomorphic orbit $O\ni(1,1,1,1,1)$, $\mathrm{MT}$ and $\mathrm{Hg}$ are the Mumford--Tate and Hodge groups of $O$, and $\varphi(m)=|O|$.}\label{tab:diagCY3}\\
\hline
$\bk$ & $w$ & $m$ & $|\cR(\bk)|$ & orbits & $K_O$ & $\dim\mathrm{MT}$ & $\dim\mathrm{Hg}$ & $|O|$\\
\hline
\endfirsthead
\hline
$\bk$ & $w$ & $m$ & $|\cR(\bk)|$ & orbits & $K_O$ & $\dim\mathrm{MT}$ & $\dim\mathrm{Hg}$ & $|O|$\\
\hline
\endhead
\hline
\endfoot
$(3,3,3,3,3)$ & $(1,1,1,1,1)$ & $5$ & $204$ & $51$ & $\Q(\zeta_{5})$ & $3$ & $2$ & $4$\\
$(4,4,4,4,1)$ & $(1,1,1,1,2)$ & $6$ & $208$ & $104$ & $\Q(\sqrt{-3})$ & $2$ & $1$ & $2$\\
$(6,6,6,6,0)$ & $(1,1,1,1,4)$ & $8$ & $300$ & $80$ & $\Q(\zeta_{8})$ & $3$ & $2$ & $4$\\
$(6,6,2,2,2)$ & $(1,1,2,2,2)$ & $8$ & $168$ & $57$ & $\Q(\zeta_{8})$ & $3$ & $2$ & $4$\\
$(7,7,7,1,1)$ & $(1,1,1,3,3)$ & $9$ & $226$ & $41$ & $\Q(\zeta_{9})$ & $4$ & $3$ & $6$\\
$(8,8,8,3,0)$ & $(1,1,1,2,5)$ & $10$ & $292$ & $73$ & $\Q(\zeta_{10})$ & $3$ & $2$ & $4$\\
$(10,10,10,2,0)$ & $(1,1,1,3,6)$ & $12$ & $332$ & $93$ & $\Q(\zeta_{12})$ & $3$ & $2$ & $4$\\
$(10,10,4,4,0)$ & $(1,1,2,2,6)$ & $12$ & $254$ & $90$ & $\Q(\zeta_{12})$ & $3$ & $2$ & $4$\\
$(10,10,4,1,1)$ & $(1,1,2,4,4)$ & $12$ & $202$ & $71$ & $\Q(\zeta_{12})$ & $3$ & $2$ & $4$\\
$(10,10,2,2,1)$ & $(1,1,3,3,4)$ & $12$ & $180$ & $47$ & $\Q(\zeta_{12})$ & $3$ & $2$ & $4$\\
$(10,4,4,2,1)$ & $(1,2,2,3,4)$ & $12$ & $142$ & $46$ & $\Q(\zeta_{12})$ & $3$ & $2$ & $4$\\
$(10,4,2,2,2)$ & $(1,2,3,3,3)$ & $12$ & $128$ & $38$ & $\Q(\zeta_{12})$ & $3$ & $2$ & $4$\\
$(4,4,4,2,2)$ & $(2,2,2,3,3)$ & $12$ & $102$ & $31$ & $\Q(\zeta_{12})$ & $3$ & $2$ & $4$\\
$(12,5,5,5,0)$ & $(1,2,2,2,7)$ & $14$ & $216$ & $36$ & $\Q(\zeta_{14})$ & $4$ & $3$ & $6$\\
$(13,13,3,1,1)$ & $(1,1,3,5,5)$ & $15$ & $208$ & $26$ & $\Q(\zeta_{15})$ & $5$ & $4$ & $8$\\
$(13,3,3,3,1)$ & $(1,3,3,3,5)$ & $15$ & $128$ & $16$ & $\Q(\zeta_{15})$ & $5$ & $4$ & $8$\\
$(14,14,6,2,0)$ & $(1,1,2,4,8)$ & $16$ & $296$ & $58$ & $\Q(\zeta_{16})$ & $5$ & $4$ & $8$\\
$(16,16,16,1,0)$ & $(1,1,1,6,9)$ & $18$ & $546$ & $105$ & $\Q(\zeta_{18})$ & $4$ & $3$ & $6$\\
$(16,7,4,4,0)$ & $(1,2,3,3,9)$ & $18$ & $192$ & $46$ & $\Q(\zeta_{18})$ & $4$ & $3$ & $6$\\
$(16,7,4,1,1)$ & $(1,2,3,6,6)$ & $18$ & $154$ & $37$ & $\Q(\zeta_{18})$ & $4$ & $3$ & $6$\\
$(7,7,7,4,0)$ & $(2,2,2,3,9)$ & $18$ & $170$ & $31$ & $\Q(\zeta_{18})$ & $4$ & $3$ & $6$\\
$(18,18,3,3,0)$ & $(1,1,4,4,10)$ & $20$ & $288$ & $52$ & $\Q(\zeta_{20})$ & $4$ & $3$ & $8$\\
$(18,8,8,2,0)$ & $(1,2,2,5,10)$ & $20$ & $234$ & $39$ & $\Q(\zeta_{20})$ & $5$ & $4$ & $8$\\
$(18,3,2,2,2)$ & $(1,4,5,5,5)$ & $20$ & $108$ & $14$ & $\Q(\zeta_{20})$ & $5$ & $4$ & $8$\\
$(8,3,3,2,2)$ & $(2,4,4,5,5)$ & $20$ & $68$ & $10$ & $\Q(\zeta_{20})$ & $4$ & $3$ & $8$\\
$(19,5,5,1,1)$ & $(1,3,3,7,7)$ & $21$ & $132$ & $11$ & $\Q(\zeta_{21})$ & $7$ & $6$ & $12$\\
$(22,22,10,1,0)$ & $(1,1,2,8,12)$ & $24$ & $486$ & $99$ & $\Q(\zeta_{24})$ & $4$ & $3$ & $8$\\
$(22,22,4,2,0)$ & $(1,1,4,6,12)$ & $24$ & $330$ & $68$ & $\Q(\zeta_{24})$ & $4$ & $3$ & $8$\\
$(22,22,2,1,1)$ & $(1,1,6,8,8)$ & $24$ & $264$ & $52$ & $\Q(\zeta_{24})$ & $4$ & $3$ & $8$\\
$(22,10,6,2,0)$ & $(1,2,3,6,12)$ & $24$ & $224$ & $50$ & $\Q(\zeta_{24})$ & $5$ & $4$ & $8$\\
$(22,6,4,4,0)$ & $(1,3,4,4,12)$ & $24$ & $170$ & $36$ & $\Q(\zeta_{24})$ & $5$ & $4$ & $8$\\
$(22,6,4,1,1)$ & $(1,3,4,8,8)$ & $24$ & $136$ & $28$ & $\Q(\zeta_{24})$ & $5$ & $4$ & $8$\\
$(22,6,2,2,1)$ & $(1,3,6,6,8)$ & $24$ & $126$ & $23$ & $\Q(\zeta_{24})$ & $5$ & $4$ & $8$\\
$(10,6,6,4,0)$ & $(2,3,3,4,12)$ & $24$ & $118$ & $24$ & $\Q(\zeta_{24})$ & $4$ & $3$ & $8$\\
$(10,6,6,1,1)$ & $(2,3,3,8,8)$ & $24$ & $86$ & $15$ & $\Q(\zeta_{24})$ & $4$ & $3$ & $8$\\
$(6,6,4,2,1)$ & $(3,3,4,6,8)$ & $24$ & $74$ & $13$ & $\Q(\zeta_{24})$ & $4$ & $3$ & $8$\\
$(26,12,5,2,0)$ & $(1,2,4,7,14)$ & $28$ & $228$ & $25$ & $\Q(\zeta_{28})$ & $7$ & $6$ & $12$\\
$(28,28,8,1,0)$ & $(1,1,3,10,15)$ & $30$ & $504$ & $66$ & $\Q(\zeta_{30})$ & $4$ & $3$ & $8$\\
$(28,13,13,1,0)$ & $(1,2,2,10,15)$ & $30$ & $392$ & $52$ & $\Q(\zeta_{30})$ & $5$ & $4$ & $8$\\
$(28,13,3,3,0)$ & $(1,2,6,6,15)$ & $30$ & $224$ & $36$ & $\Q(\zeta_{30})$ & $5$ & $4$ & $8$\\
$(28,8,4,3,0)$ & $(1,3,5,6,15)$ & $30$ & $176$ & $26$ & $\Q(\zeta_{30})$ & $4$ & $3$ & $8$\\
$(28,8,3,1,1)$ & $(1,3,6,10,10)$ & $30$ & $136$ & $17$ & $\Q(\zeta_{30})$ & $4$ & $3$ & $8$\\
$(13,13,4,3,0)$ & $(2,2,5,6,15)$ & $30$ & $156$ & $21$ & $\Q(\zeta_{30})$ & $5$ & $4$ & $8$\\
$(13,8,4,4,0)$ & $(2,3,5,5,15)$ & $30$ & $108$ & $17$ & $\Q(\zeta_{30})$ & $5$ & $4$ & $8$\\
$(13,8,4,1,1)$ & $(2,3,5,10,10)$ & $30$ & $88$ & $14$ & $\Q(\zeta_{30})$ & $5$ & $4$ & $8$\\
$(8,4,3,3,1)$ & $(3,5,6,6,10)$ & $30$ & $56$ & $7$ & $\Q(\zeta_{30})$ & $4$ & $3$ & $8$\\
$(34,34,7,1,0)$ & $(1,1,4,12,18)$ & $36$ & $544$ & $76$ & $\Q(\zeta_{36})$ & $7$ & $6$ & $12$\\
$(34,16,10,1,0)$ & $(1,2,3,12,18)$ & $36$ & $366$ & $68$ & $\Q(\zeta_{36})$ & $7$ & $6$ & $12$\\
$(34,16,4,2,0)$ & $(1,2,6,9,18)$ & $36$ & $250$ & $43$ & $\Q(\zeta_{36})$ & $7$ & $6$ & $12$\\
$(34,16,2,1,1)$ & $(1,2,9,12,12)$ & $36$ & $200$ & $34$ & $\Q(\zeta_{36})$ & $7$ & $6$ & $12$\\
$(34,7,7,2,0)$ & $(1,4,4,9,18)$ & $36$ & $184$ & $22$ & $\Q(\zeta_{36})$ & $7$ & $6$ & $12$\\
$(16,10,7,2,0)$ & $(2,3,4,9,18)$ & $36$ & $130$ & $20$ & $\Q(\zeta_{36})$ & $5$ & $4$ & $12$\\
$(16,7,2,2,1)$ & $(2,4,9,9,12)$ & $36$ & $74$ & $10$ & $\Q(\zeta_{36})$ & $5$ & $4$ & $12$\\
$(38,38,3,2,0)$ & $(1,1,8,10,20)$ & $40$ & $456$ & $46$ & $\Q(\zeta_{40})$ & $9$ & $8$ & $16$\\
$(38,8,6,2,0)$ & $(1,4,5,10,20)$ & $40$ & $186$ & $22$ & $\Q(\zeta_{40})$ & $9$ & $8$ & $16$\\
$(18,6,6,3,0)$ & $(2,5,5,8,20)$ & $40$ & $100$ & $9$ & $\Q(\zeta_{40})$ & $6$ & $5$ & $16$\\
$(40,12,12,1,0)$ & $(1,3,3,14,21)$ & $42$ & $338$ & $29$ & $\Q(\zeta_{42})$ & $6$ & $5$ & $12$\\
$(40,5,4,4,0)$ & $(1,6,7,7,21)$ & $42$ & $150$ & $13$ & $\Q(\zeta_{42})$ & $7$ & $6$ & $12$\\
$(40,5,4,1,1)$ & $(1,6,7,14,14)$ & $42$ & $120$ & $10$ & $\Q(\zeta_{42})$ & $7$ & $6$ & $12$\\
$(19,19,12,1,0)$ & $(2,2,3,14,21)$ & $42$ & $266$ & $23$ & $\Q(\zeta_{42})$ & $7$ & $6$ & $12$\\
$(19,5,5,4,0)$ & $(2,6,6,7,21)$ & $42$ & $102$ & $11$ & $\Q(\zeta_{42})$ & $7$ & $6$ & $12$\\
$(43,7,3,1,1)$ & $(1,5,9,15,15)$ & $45$ & $128$ & $8$ & $\Q(\zeta_{45})$ & $13$ & $12$ & $24$\\
$(46,46,6,1,0)$ & $(1,1,6,16,24)$ & $48$ & $644$ & $69$ & $\Q(\zeta_{48})$ & $9$ & $8$ & $16$\\
$(46,14,10,1,0)$ & $(1,3,4,16,24)$ & $48$ & $324$ & $39$ & $\Q(\zeta_{48})$ & $9$ & $8$ & $16$\\
$(46,14,4,2,0)$ & $(1,3,8,12,24)$ & $48$ & $222$ & $31$ & $\Q(\zeta_{48})$ & $9$ & $8$ & $16$\\
$(46,14,2,1,1)$ & $(1,3,12,16,16)$ & $48$ & $174$ & $20$ & $\Q(\zeta_{48})$ & $9$ & $8$ & $16$\\
$(22,14,14,1,0)$ & $(2,3,3,16,24)$ & $48$ & $226$ & $23$ & $\Q(\zeta_{48})$ & $7$ & $6$ & $16$\\
$(52,25,7,1,0)$ & $(1,2,6,18,27)$ & $54$ & $416$ & $40$ & $\Q(\zeta_{54})$ & $10$ & $9$ & $18$\\
$(58,28,3,2,0)$ & $(1,2,12,15,30)$ & $60$ & $344$ & $37$ & $\Q(\zeta_{60})$ & $7$ & $6$ & $16$\\
$(58,18,8,1,0)$ & $(1,3,6,20,30)$ & $60$ & $342$ & $33$ & $\Q(\zeta_{60})$ & $7$ & $6$ & $16$\\
$(58,13,10,1,0)$ & $(1,4,5,20,30)$ & $60$ & $304$ & $38$ & $\Q(\zeta_{60})$ & $8$ & $7$ & $16$\\
$(58,13,4,2,0)$ & $(1,4,10,15,30)$ & $60$ & $208$ & $25$ & $\Q(\zeta_{60})$ & $8$ & $7$ & $16$\\
$(58,13,2,1,1)$ & $(1,4,15,20,20)$ & $60$ & $168$ & $20$ & $\Q(\zeta_{60})$ & $8$ & $7$ & $16$\\
$(58,10,3,3,0)$ & $(1,5,12,12,30)$ & $60$ & $172$ & $19$ & $\Q(\zeta_{60})$ & $7$ & $6$ & $16$\\
$(58,3,3,2,1)$ & $(1,12,12,15,20)$ & $60$ & $96$ & $8$ & $\Q(\zeta_{60})$ & $7$ & $6$ & $16$\\
$(28,18,10,1,0)$ & $(2,3,5,20,30)$ & $60$ & $204$ & $25$ & $\Q(\zeta_{60})$ & $6$ & $5$ & $16$\\
$(28,18,4,2,0)$ & $(2,3,10,15,30)$ & $60$ & $142$ & $19$ & $\Q(\zeta_{60})$ & $6$ & $5$ & $16$\\
$(28,18,2,1,1)$ & $(2,3,15,20,20)$ & $60$ & $110$ & $12$ & $\Q(\zeta_{60})$ & $6$ & $5$ & $16$\\
$(18,18,13,1,0)$ & $(3,3,4,20,30)$ & $60$ & $180$ & $17$ & $\Q(\zeta_{60})$ & $6$ & $5$ & $16$\\
$(18,10,4,3,0)$ & $(3,5,10,12,30)$ & $60$ & $76$ & $8$ & $\Q(\zeta_{60})$ & $6$ & $5$ & $16$\\
$(18,10,3,1,1)$ & $(3,5,12,20,20)$ & $60$ & $56$ & $5$ & $\Q(\zeta_{60})$ & $6$ & $5$ & $16$\\
$(18,4,3,2,1)$ & $(3,10,12,15,20)$ & $60$ & $48$ & $4$ & $\Q(\zeta_{60})$ & $6$ & $5$ & $16$\\
$(13,10,8,2,0)$ & $(4,5,6,15,30)$ & $60$ & $74$ & $9$ & $\Q(\zeta_{60})$ & $6$ & $5$ & $16$\\
$(13,8,2,2,1)$ & $(4,6,15,15,20)$ & $60$ & $44$ & $4$ & $\Q(\zeta_{60})$ & $6$ & $5$ & $16$\\
$(31,20,9,1,0)$ & $(2,3,6,22,33)$ & $66$ & $220$ & $11$ & $\Q(\zeta_{66})$ & $11$ & $10$ & $20$\\
$(68,5,5,3,0)$ & $(1,10,10,14,35)$ & $70$ & $144$ & $6$ & $\Q(\zeta_{70})$ & $13$ & $12$ & $24$\\
$(33,12,3,3,0)$ & $(2,5,14,14,35)$ & $70$ & $108$ & $7$ & $\Q(\zeta_{70})$ & $13$ & $12$ & $24$\\
$(70,34,6,1,0)$ & $(1,2,9,24,36)$ & $72$ & $484$ & $50$ & $\Q(\zeta_{72})$ & $13$ & $12$ & $24$\\
$(70,22,7,1,0)$ & $(1,3,8,24,36)$ & $72$ & $364$ & $42$ & $\Q(\zeta_{72})$ & $12$ & $11$ & $24$\\
$(70,7,6,2,0)$ & $(1,8,9,18,36)$ & $72$ & $168$ & $16$ & $\Q(\zeta_{72})$ & $13$ & $12$ & $24$\\
$(76,11,11,1,0)$ & $(1,6,6,26,39)$ & $78$ & $288$ & $12$ & $\Q(\zeta_{78})$ & $12$ & $11$ & $24$\\
$(82,82,5,1,0)$ & $(1,1,12,28,42)$ & $84$ & $984$ & $61$ & $\Q(\zeta_{84})$ & $13$ & $12$ & $24$\\
$(82,12,10,1,0)$ & $(1,6,7,28,42)$ & $84$ & $284$ & $23$ & $\Q(\zeta_{84})$ & $12$ & $11$ & $24$\\
$(82,12,4,2,0)$ & $(1,6,14,21,42)$ & $84$ & $194$ & $17$ & $\Q(\zeta_{84})$ & $12$ & $11$ & $24$\\
$(82,12,2,1,1)$ & $(1,6,21,28,28)$ & $84$ & $154$ & $11$ & $\Q(\zeta_{84})$ & $12$ & $11$ & $24$\\
$(40,10,5,2,0)$ & $(2,7,12,21,42)$ & $84$ & $102$ & $7$ & $\Q(\zeta_{84})$ & $8$ & $7$ & $24$\\
$(40,5,2,2,1)$ & $(2,12,21,21,28)$ & $84$ & $60$ & $3$ & $\Q(\zeta_{84})$ & $8$ & $7$ & $24$\\
$(26,19,10,1,0)$ & $(3,4,7,28,42)$ & $84$ & $142$ & $11$ & $\Q(\zeta_{84})$ & $10$ & $9$ & $24$\\
$(26,19,4,2,0)$ & $(3,4,14,21,42)$ & $84$ & $100$ & $9$ & $\Q(\zeta_{84})$ & $10$ & $9$ & $24$\\
$(26,19,2,1,1)$ & $(3,4,21,28,28)$ & $84$ & $78$ & $6$ & $\Q(\zeta_{84})$ & $10$ & $9$ & $24$\\
$(88,16,8,1,0)$ & $(1,5,9,30,45)$ & $90$ & $304$ & $26$ & $\Q(\zeta_{90})$ & $12$ & $11$ & $24$\\
$(43,28,7,1,0)$ & $(2,3,10,30,45)$ & $90$ & $236$ & $22$ & $\Q(\zeta_{90})$ & $13$ & $12$ & $24$\\
$(43,7,4,3,0)$ & $(2,10,15,18,45)$ & $90$ & $96$ & $6$ & $\Q(\zeta_{90})$ & $13$ & $12$ & $24$\\
$(94,30,6,1,0)$ & $(1,3,12,32,48)$ & $96$ & $434$ & $29$ & $\Q(\zeta_{96})$ & $17$ & $16$ & $32$\\
$(98,23,3,2,0)$ & $(1,4,20,25,50)$ & $100$ & $284$ & $15$ & $\Q(\zeta_{100})$ & $21$ & $20$ & $40$\\
$(108,9,3,3,0)$ & $(1,10,22,22,55)$ & $110$ & $160$ & $4$ & $\Q(\zeta_{110})$ & $20$ & $19$ & $40$\\
$(118,28,6,1,0)$ & $(1,4,15,40,60)$ & $120$ & $404$ & $32$ & $\Q(\zeta_{120})$ & $14$ & $13$ & $32$\\
$(118,22,3,2,0)$ & $(1,5,24,30,60)$ & $120$ & $276$ & $18$ & $\Q(\zeta_{120})$ & $14$ & $13$ & $32$\\
$(118,6,4,3,0)$ & $(1,15,20,24,60)$ & $120$ & $140$ & $9$ & $\Q(\zeta_{120})$ & $14$ & $13$ & $32$\\
$(118,6,3,1,1)$ & $(1,15,24,40,40)$ & $120$ & $112$ & $6$ & $\Q(\zeta_{120})$ & $14$ & $13$ & $32$\\
$(58,38,6,1,0)$ & $(2,3,15,40,60)$ & $120$ & $274$ & $20$ & $\Q(\zeta_{120})$ & $12$ & $11$ & $32$\\
$(38,22,8,1,0)$ & $(3,5,12,40,60)$ & $120$ & $142$ & $11$ & $\Q(\zeta_{120})$ & $11$ & $10$ & $32$\\
$(124,61,5,1,0)$ & $(1,2,18,42,63)$ & $126$ & $744$ & $34$ & $\Q(\zeta_{126})$ & $19$ & $18$ & $36$\\
$(124,19,7,1,0)$ & $(1,6,14,42,63)$ & $126$ & $320$ & $20$ & $\Q(\zeta_{126})$ & $17$ & $16$ & $36$\\
$(138,8,5,2,0)$ & $(1,14,20,35,70)$ & $140$ & $162$ & $6$ & $\Q(\zeta_{140})$ & $24$ & $23$ & $48$\\
$(68,26,3,2,0)$ & $(2,5,28,35,70)$ & $140$ & $164$ & $7$ & $\Q(\zeta_{140})$ & $15$ & $14$ & $48$\\
$(154,11,10,1,0)$ & $(1,12,13,52,78)$ & $156$ & $264$ & $8$ & $\Q(\zeta_{156})$ & $24$ & $23$ & $48$\\
$(154,11,4,2,0)$ & $(1,12,26,39,78)$ & $156$ & $180$ & $6$ & $\Q(\zeta_{156})$ & $24$ & $23$ & $48$\\
$(154,11,2,1,1)$ & $(1,12,39,52,52)$ & $156$ & $144$ & $4$ & $\Q(\zeta_{156})$ & $24$ & $23$ & $48$\\
$(166,54,5,1,0)$ & $(1,3,24,56,84)$ & $168$ & $660$ & $27$ & $\Q(\zeta_{168})$ & $24$ & $23$ & $48$\\
{$(166,26,6,1,0)$} & {$(1,6,21,56,84)$} & {$168$} & {$378$} & {$19$} & {$\Q(\zeta_{168})$} & {$22$} & {$21$} & {$48$}\\
{$(54,40,6,1,0)$} & {$(3,4,21,56,84)$} & {$168$} & {$194$} & {$11$} & {$\Q(\zeta_{168})$} & {$15$} & {$14$} & {$48$}\\
$(178,18,7,1,0)$ & $(1,9,20,60,90)$ & $180$ & $302$ & $19$ & $\Q(\zeta_{180})$ & $23$ & $22$ & $48$\\
{$(43,34,3,2,0)$} & {$(4,5,36,45,90)$} & {$180$} & {$104$} & {$5$} & {$\Q(\zeta_{180})$} & {$16$} & {$15$} & {$48$}\\
{$(97,20,7,1,0)$} & {$(2,9,22,66,99)$} & {$198$} & {$174$} & {$7$} & {$\Q(\zeta_{198})$} & {$31$} & {$30$} & {$60$}\\
{$(103,68,5,1,0)$} & {$(2,3,30,70,105)$} & {$210$} & {$420$} & {$14$} & {$\Q(\zeta_{210})$} & {$25$} & {$24$} & {$48$}\\
{$(33,13,12,1,0)$} & {$(6,14,15,70,105)$} & {$210$} & {$68$} & {$3$} & {$\Q(\zeta_{210})$} & {$15$} & {$14$} & {$48$}\\
{$(214,25,6,1,0)$} & {$(1,8,27,72,108)$} & {$216$} & {$362$} & {$17$} & {$\Q(\zeta_{216})$} & {$37$} & {$36$} & {$72$}\\
{$(218,20,3,2,0)$} & {$(1,10,44,55,110)$} & {$220$} & {$252$} & {$6$} & {$\Q(\zeta_{220})$} & {$40$} & {$39$} & {$80$}\\
{$(238,14,8,1,0)$} & {$(1,15,24,80,120)$} & {$240$} & {$270$} & {$12$} & {$\Q(\zeta_{240})$} & {$28$} & {$27$} & {$64$}\\
{$(86,31,6,1,0)$} & {$(3,8,33,88,132)$} & {$264$} & {$152$} & {$5$} & {$\Q(\zeta_{264})$} & {$26$} & {$25$} & {$80$}\\
{$(292,47,5,1,0)$} & {$(1,6,42,98,147)$} & {$294$} & {$576$} & {$12$} & {$\Q(\zeta_{294})$} & {$43$} & {$42$} & {$84$}\\
{$(310,24,6,1,0)$} & {$(1,12,39,104,156)$} & {$312$} & {$350$} & {$9$} & {$\Q(\zeta_{312})$} & {$47$} & {$46$} & {$96$}\\
{$(108,13,9,1,0)$} & {$(3,22,30,110,165)$} & {$330$} & {$100$} & {$2$} & {$\Q(\zeta_{330})$} & {$22$} & {$21$} & {$80$}\\
{$(334,46,5,1,0)$} & {$(1,7,48,112,168)$} & {$336$} & {$564$} & {$14$} & {$\Q(\zeta_{336})$} & {$47$} & {$46$} & {$96$}\\
{$(340,17,7,1,0)$} & {$(1,18,38,114,171)$} & {$342$} & {$288$} & {$4$} & {$\Q(\zeta_{342})$} & {$55$} & {$54$} & {$108$}\\
{$(187,52,5,1,0)$} & {$(2,7,54,126,189)$} & {$378$} & {$324$} & {$7$} & {$\Q(\zeta_{378})$} & {$55$} & {$54$} & {$108$}\\
{$(418,19,3,2,0)$} & {$(1,20,84,105,210)$} & {$420$} & {$240$} & {$6$} & {$\Q(\zeta_{420})$} & {$44$} & {$43$} & {$96$}\\
{$(138,58,5,1,0)$} & {$(3,7,60,140,210)$} & {$420$} & {$240$} & {$6$} & {$\Q(\zeta_{420})$} & {$26$} & {$25$} & {$96$}\\
{$(229,12,9,1,0)$} & {$(2,33,42,154,231)$} & {$462$} & {$140$} & {$2$} & {$\Q(\zeta_{462})$} & {$60$} & {$59$} & {$120$}\\
{$(89,76,5,1,0)$} & {$(6,7,78,182,273)$} & {$546$} & {$156$} & {$2$} & {$\Q(\zeta_{546})$} & {$42$} & {$41$} & {$144$}\\
\end{longtable}
\end{center}

\begin{any}
In all {$141$} models, $H^3_{\mathrm{prim}}(X)$ has Hodge numbers $(1,h^{2,1}(X),h^{2,1}(X),1)$, so that $|\cR(\bk)|=2h^{2,1}(X)+2$. The labels fall into the Galois orbits counted in Table~\ref{tab:diagCY3}. An orbit $O$ has $m_O\mid m$, field $K_O=\Q(\zeta_{m_O})$ and $|O|=\varphi(m_O)$ lines. It contains $-\ba$ with $\ba$, and $\qd(-\ba)=3-\qd(\ba)$. There are two kinds of orbit.

The holomorphic orbit of $(1,1,1,1,1)$ has $m_O=m$ and consists of the $\varphi(m)$ lines $t\cdot(1,1,1,1,1)$ with $t\in(\Z/m\Z)^\times$. One of its lines has degree $0$, one has degree $3$, and the others have degree $1$ or $2$. It is the only orbit that meets $H^{3,0}\oplus H^{0,3}$, and it carries the $\Omega$-motive as studied in \cite{Schimmrigk:2011emergent}.

Every other orbit has lines of degrees $1$ and $2$ only, and by charge conjugation it has as many of degree $1$ as of degree $2$. So $V_O$ has Hodge types $(2,1)$ and $(1,2)$, each with multiplicity $|O|/2$, and it is the Tate twist $W(-1)$ of a Hodge structure $W$ of weight $1$. The smallest such orbits have size two and $K_O=\Q(i)$ or $\Q(\sqrt{-3})$, and give the CM elliptic curves of Table~\ref{tab:diagCY3-w2}. The larger ones have $K_O$ of degree at least $4$.
\end{any}

\begin{center}
\small
\renewcommand{\arraystretch}{1.1}
\begin{longtable}{|l|r|r|l|>{\raggedright\arraybackslash}p{4cm}|r|r|}
\caption{The Cardy lattice $(V_\Z,\chi_G)$ and the resolution $\widetilde X\to X$. We list the determinant of $\chi_G$ and its invariant factors other than $1$. The singular locus is given as $A_{e-1}^{(g)}$ for a curve of genus $g$ of $A_{e-1}$ singularities, and as $n\mu_e$ for $n$ isolated points with stabilizer $\mu_e$.}\label{tab:diagCY3-lattice}\\
\hline
$\bk$ & $|\cR(\bk)|$ & $\det$ & inv.\ factors & singularities of $X$ & $h^{2,1}(X)$ & $h^{2,1}(\widetilde X)$\\
\hline
\endfirsthead
\hline
$\bk$ & $|\cR(\bk)|$ & $\det$ & inv.\ factors & singularities of $X$ & $h^{2,1}(X)$ & $h^{2,1}(\widetilde X)$\\
\hline
\endhead
\hline
\endfoot
$(3,3,3,3,3)$ & $204$ & $1$ & $1$ & smooth & $101$ & $101$\\
$(4,4,4,4,1)$ & $208$ & $1$ & $1$ & smooth & $103$ & $103$\\
$(6,6,6,6,0)$ & $300$ & -- & -- & smooth & $149$ & $149$\\
$(6,6,2,2,2)$ & $168$ & $64$ & $2^{6}$ & $A_{1}^{(3)}$ & $83$ & $86$\\
$(7,7,7,1,1)$ & $226$ & $1$ & $1$ & $3\mu_{3}$ & $112$ & $112$\\
$(8,8,8,3,0)$ & $292$ & -- & -- & smooth & $145$ & $145$\\
$(10,10,10,2,0)$ & $332$ & $1$ & $1$ & $2\mu_{3}$ & $165$ & $165$\\
$(10,10,4,4,0)$ & $254$ & -- & -- & $A_{1}^{(2)}$ & $126$ & $128$\\
$(10,10,4,1,1)$ & $202$ & $4$ & $2^{2}$ & $A_{1}^{(1)}$, $3\mu_{4}$ & $100$ & $101$\\
$(10,10,2,2,1)$ & $180$ & $1$ & $1$ & $4\mu_{3}$ & $89$ & $89$\\
$(10,4,4,2,1)$ & $142$ & $256$ & $2^{8}$ & $A_{1}^{(4)}$ & $70$ & $74$\\
$(10,4,2,2,2)$ & $128$ & $729$ & $3^{6}$ & $A_{2}^{(3)}$ & $63$ & $69$\\
$(4,4,4,2,2)$ & $102$ & $1048576$ & $2^{20}$ & $A_{1}^{(10)}$, $4\mu_{3}$ & $50$ & $60$\\
$(12,5,5,5,0)$ & $216$ & $1073741824$ & $2^{30}$ & $A_{1}^{(15)}$ & $107$ & $122$\\
$(13,13,3,1,1)$ & $208$ & $1$ & $1$ & $3\mu_{5}$ & $103$ & $103$\\
$(13,3,3,3,1)$ & $128$ & $531441$ & $3^{12}$ & $A_{2}^{(6)}$ & $63$ & $75$\\
$(14,14,6,2,0)$ & $296$ & -- & -- & $A_{1}^{(1)}$, $2\mu_{4}$ & $147$ & $148$\\
$(16,16,16,1,0)$ & $546$ & -- & -- & $\mu_{3}$ & $272$ & $272$\\
$(16,7,4,4,0)$ & $192$ & $81$ & $3^{4}$ & $A_{2}^{(2)}$ & $95$ & $99$\\
$(16,7,4,1,1)$ & $154$ & $36$ & $6^{2}$ & $A_{1}^{(1)}$, $A_{2}^{(1)}$, $3\mu_{6}$ & $76$ & $79$\\
$(7,7,7,4,0)$ & $170$ & $72057594037927936$ & $2^{56}$ & $A_{1}^{(28)}$, $2\mu_{3}$ & $84$ & $112$\\
$(18,18,3,3,0)$ & $288$ & -- & -- & $A_{1}^{(0)}$, $5\mu_{4}$ & $143$ & $143$\\
$(18,8,8,2,0)$ & $234$ & $256$ & $2^{8}$ & $A_{1}^{(4)}$, $2\mu_{5}$ & $116$ & $120$\\
$(18,3,2,2,2)$ & $108$ & $15625$ & $5^{6}$ & $A_{4}^{(3)}$ & $53$ & $65$\\
$(8,3,3,2,2)$ & $68$ & $4096$ & $2^{12}$ & $A_{1}^{(6)}$, $5\mu_{4}$, $4\mu_{5}$ & $33$ & $39$\\
$(19,5,5,1,1)$ & $132$ & $1$ & $1$ & $7\mu_{3}$, $3\mu_{7}$ & $65$ & $65$\\
$(22,22,10,1,0)$ & $486$ & -- & -- & $A_{1}^{(1)}$, $\mu_{4}$ & $242$ & $243$\\
$(22,22,4,2,0)$ & $330$ & $1$ & $1$ & $A_{1}^{(0)}$, $2\mu_{4}$, $2\mu_{6}$ & $164$ & $164$\\
$(22,22,2,1,1)$ & $264$ & -- & -- & $A_{1}^{(0)}$, $3\mu_{8}$ & $131$ & $131$\\
$(22,10,6,2,0)$ & $224$ & $36$ & $6^{2}$ & $A_{1}^{(1)}$, $A_{2}^{(1)}$, $2\mu_{6}$ & $111$ & $114$\\
$(22,6,4,4,0)$ & $170$ & $256$ & $4^{4}$ & $A_{3}^{(2)}$, $2\mu_{3}$ & $84$ & $90$\\
$(22,6,4,1,1)$ & $136$ & $16$ & $4^{2}$ & $A_{3}^{(1)}$, $3\mu_{8}$ & $67$ & $70$\\
$(22,6,2,2,1)$ & $126$ & $729$ & $3^{6}$ & $A_{1}^{(0)}$, $A_{2}^{(3)}$, $4\mu_{6}$ & $62$ & $68$\\
$(10,6,6,4,0)$ & $118$ & $11664$ & $3^{2}\,6^{4}$ & $A_{1}^{(2)}$, $A_{2}^{(3)}$, $2\mu_{4}$ & $58$ & $66$\\
$(10,6,6,1,1)$ & $86$ & $4$ & $2^{2}$ & $A_{1}^{(1)}$, $8\mu_{3}$, $3\mu_{8}$ & $42$ & $43$\\
$(6,6,4,2,1)$ & $74$ & $1549681956$ & $3^{16}\,6^{2}$ & $A_{1}^{(1)}$, $A_{2}^{(9)}$, $3\mu_{4}$ & $36$ & $55$\\
$(26,12,5,2,0)$ & $228$ & $64$ & $2^{6}$ & $A_{1}^{(3)}$, $2\mu_{7}$ & $113$ & $116$\\
$(28,28,8,1,0)$ & $504$ & -- & -- & $2\mu_{3}$, $\mu_{5}$ & $251$ & $251$\\
$(28,13,13,1,0)$ & $392$ & $67108864$ & $2^{26}$ & $A_{1}^{(13)}$, $\mu_{5}$ & $195$ & $208$\\
$(28,13,3,3,0)$ & $224$ & $4096$ & $2^{12}$ & $A_{1}^{(6)}$, $A_{2}^{(0)}$, $5\mu_{6}$ & $111$ & $117$\\
$(28,8,4,3,0)$ & $176$ & $81$ & $3^{4}$ & $A_{2}^{(2)}$, $2\mu_{5}$ & $87$ & $91$\\
$(28,8,3,1,1)$ & $136$ & $1$ & $1$ & $A_{1}^{(0)}$, $5\mu_{3}$, $3\mu_{10}$ & $67$ & $67$\\
$(13,13,4,3,0)$ & $156$ & $4503599627370496$ & $2^{52}$ & $A_{1}^{(26)}$, $\mu_{3}$, $2\mu_{5}$ & $77$ & $103$\\
$(13,8,4,4,0)$ & $108$ & $625$ & $5^{4}$ & $A_{4}^{(2)}$, $2\mu_{3}$ & $53$ & $61$\\
$(13,8,4,1,1)$ & $88$ & $100$ & $10^{2}$ & $A_{1}^{(1)}$, $A_{4}^{(1)}$, $3\mu_{10}$ & $43$ & $48$\\
$(8,4,3,3,1)$ & $56$ & $531441$ & $3^{12}$ & $A_{1}^{(0)}$, $A_{2}^{(6)}$, $3\mu_{5}$, $5\mu_{6}$ & $27$ & $39$\\
$(34,34,7,1,0)$ & $544$ & -- & -- & $A_{1}^{(0)}$, $3\mu_{4}$, $\mu_{6}$ & $271$ & $271$\\
$(34,16,10,1,0)$ & $366$ & $36$ & $6^{2}$ & $A_{1}^{(1)}$, $A_{2}^{(1)}$, $\mu_{6}$ & $182$ & $185$\\
$(34,16,4,2,0)$ & $250$ & -- & -- & $A_{1}^{(2)}$, $A_{2}^{(0)}$, $2\mu_{6}$, $2\mu_{9}$ & $124$ & $126$\\
$(34,16,2,1,1)$ & $200$ & $4$ & $2^{2}$ & $A_{1}^{(1)}$, $A_{2}^{(0)}$, $3\mu_{12}$ & $99$ & $100$\\
$(34,7,7,2,0)$ & $184$ & $1$ & $1$ & $A_{1}^{(0)}$, $9\mu_{4}$, $2\mu_{9}$ & $91$ & $91$\\
$(16,10,7,2,0)$ & $130$ & $2304$ & $2^{6}\,6^{2}$ & $A_{1}^{(4)}$, $A_{2}^{(1)}$, $2\mu_{9}$ & $64$ & $70$\\
$(16,7,2,2,1)$ & $74$ & $16384$ & $2^{14}$ & $A_{1}^{(7)}$, $A_{2}^{(0)}$, $3\mu_{4}$, $4\mu_{9}$ & $36$ & $43$\\
$(38,38,3,2,0)$ & $456$ & -- & -- & $A_{1}^{(0)}$, $\mu_{4}$, $2\mu_{10}$ & $227$ & $227$\\
$(38,8,6,2,0)$ & $186$ & $25$ & $5^{2}$ & $A_{1}^{(0)}$, $A_{4}^{(1)}$, $2\mu_{4}$, $2\mu_{10}$ & $92$ & $96$\\
$(18,6,6,3,0)$ & $100$ & $250000$ & $5^{2}\,10^{4}$ & $A_{1}^{(2)}$, $A_{4}^{(3)}$, $\mu_{4}$ & $49$ & $63$\\
$(40,12,12,1,0)$ & $338$ & $531441$ & $3^{12}$ & $A_{2}^{(6)}$, $\mu_{7}$ & $168$ & $180$\\
$(40,5,4,4,0)$ & $150$ & $2401$ & $7^{4}$ & $A_{6}^{(2)}$, $\mu_{3}$ & $74$ & $86$\\
$(40,5,4,1,1)$ & $120$ & $49$ & $7^{2}$ & $A_{1}^{(0)}$, $A_{6}^{(1)}$, $3\mu_{14}$ & $59$ & $65$\\
$(19,19,12,1,0)$ & $266$ & -- & -- & $A_{1}^{(19)}$, $2\mu_{3}$, $\mu_{7}$ & $132$ & $151$\\
$(19,5,5,4,0)$ & $102$ & $1073741824$ & $2^{30}$ & $A_{1}^{(15)}$, $A_{2}^{(0)}$, $7\mu_{6}$, $2\mu_{7}$ & $50$ & $65$\\
$(43,7,3,1,1)$ & $128$ & $25$ & $5^{2}$ & $A_{2}^{(0)}$, $A_{4}^{(1)}$, $3\mu_{15}$ & $63$ & $67$\\
$(46,46,6,1,0)$ & $644$ & -- & -- & $A_{1}^{(0)}$, $2\mu_{6}$, $\mu_{8}$ & $321$ & $321$\\
$(46,14,10,1,0)$ & $324$ & $16$ & $4^{2}$ & $A_{3}^{(1)}$, $2\mu_{3}$, $\mu_{8}$ & $161$ & $164$\\
$(46,14,4,2,0)$ & $222$ & $9$ & $3^{2}$ & $A_{2}^{(1)}$, $A_{3}^{(0)}$, $2\mu_{8}$, $2\mu_{12}$ & $110$ & $112$\\
$(46,14,2,1,1)$ & $174$ & $1$ & $1$ & $A_{3}^{(0)}$, $4\mu_{3}$, $3\mu_{16}$ & $86$ & $86$\\
$(22,14,14,1,0)$ & $226$ & $19131876$ & $3^{12}\,6^{2}$ & $A_{1}^{(1)}$, $A_{2}^{(7)}$, $\mu_{8}$ & $112$ & $127$\\
$(52,25,7,1,0)$ & $416$ & -- & -- & $A_{1}^{(7)}$, $A_{2}^{(0)}$, $3\mu_{6}$, $\mu_{9}$ & $207$ & $214$\\
$(58,28,3,2,0)$ & $344$ & $16$ & $2^{4}$ & $A_{1}^{(2)}$, $A_{2}^{(0)}$, $\mu_{6}$, $2\mu_{15}$ & $171$ & $173$\\
$(58,18,8,1,0)$ & $342$ & $6561$ & $3^{8}$ & $A_{1}^{(0)}$, $A_{2}^{(4)}$, $2\mu_{6}$, $\mu_{10}$ & $170$ & $178$\\
$(58,13,10,1,0)$ & $304$ & $25$ & $5^{2}$ & $A_{1}^{(0)}$, $A_{4}^{(1)}$, $3\mu_{4}$, $\mu_{10}$ & $151$ & $155$\\
$(58,13,4,2,0)$ & $208$ & $4$ & $2^{2}$ & $A_{1}^{(1)}$, $A_{4}^{(0)}$, $2\mu_{10}$, $2\mu_{15}$ & $103$ & $104$\\
$(58,13,2,1,1)$ & $168$ & $16$ & $4^{2}$ & $A_{3}^{(1)}$, $A_{4}^{(0)}$, $3\mu_{20}$ & $83$ & $86$\\
$(58,10,3,3,0)$ & $172$ & $1$ & $1$ & $A_{5}^{(0)}$, $2\mu_{5}$, $5\mu_{12}$ & $85$ & $85$\\
$(58,3,3,2,1)$ & $96$ & $1$ & $1$ & $A_{2}^{(0)}$, $A_{3}^{(0)}$, $\mu_{5}$, $5\mu_{12}$ & $47$ & $47$\\
$(28,18,10,1,0)$ & $204$ & $100$ & $10^{2}$ & $A_{1}^{(1)}$, $A_{4}^{(1)}$, $2\mu_{3}$, $\mu_{10}$ & $101$ & $106$\\
$(28,18,4,2,0)$ & $142$ & $144$ & $2^{2}\,6^{2}$ & $A_{1}^{(2)}$, $A_{2}^{(1)}$, $A_{4}^{(0)}$, $2\mu_{10}$, $2\mu_{15}$ & $70$ & $74$\\
$(28,18,2,1,1)$ & $110$ & $4$ & $2^{2}$ & $A_{1}^{(1)}$, $A_{4}^{(0)}$, $4\mu_{3}$, $3\mu_{20}$ & $54$ & $55$\\
$(18,18,13,1,0)$ & $180$ & $387420489$ & $3^{18}$ & $A_{1}^{(0)}$, $A_{2}^{(9)}$, $3\mu_{4}$, $\mu_{10}$ & $89$ & $107$\\
$(18,10,4,3,0)$ & $76$ & $50625$ & $15^{4}$ & $A_{1}^{(0)}$, $A_{2}^{(2)}$, $A_{4}^{(2)}$, $\mu_{6}$, $2\mu_{10}$ & $37$ & $49$\\
$(18,10,3,1,1)$ & $56$ & $25$ & $5^{2}$ & $A_{3}^{(0)}$, $A_{4}^{(1)}$, $5\mu_{3}$, $3\mu_{20}$ & $27$ & $31$\\
$(18,4,3,2,1)$ & $48$ & $13286025$ & $3^{10}\,15^{2}$ & $A_{1}^{(0)}$, $A_{2}^{(6)}$, $A_{4}^{(1)}$, $\mu_{4}$, $3\mu_{10}$ & $23$ & $39$\\
$(13,10,8,2,0)$ & $74$ & $400$ & $2^{2}\,10^{2}$ & $A_{1}^{(2)}$, $A_{2}^{(0)}$, $A_{4}^{(1)}$, $2\mu_{6}$, $2\mu_{15}$ & $36$ & $42$\\
$(13,8,2,2,1)$ & $44$ & $2304$ & $2^{6}\,6^{2}$ & $A_{1}^{(4)}$, $A_{2}^{(1)}$, $A_{4}^{(0)}$, $3\mu_{4}$, $4\mu_{15}$ & $21$ & $27$\\
$(31,20,9,1,0)$ & $220$ & $61917364224$ & $2^{10}\,6^{10}$ & $A_{1}^{(10)}$, $A_{2}^{(5)}$, $\mu_{11}$ & $109$ & $129$\\
$(68,5,5,3,0)$ & $144$ & $1$ & $1$ & $A_{1}^{(0)}$, $A_{4}^{(0)}$, $\mu_{7}$, $7\mu_{10}$ & $71$ & $71$\\
$(33,12,3,3,0)$ & $108$ & $4096$ & $2^{12}$ & $A_{1}^{(6)}$, $A_{6}^{(0)}$, $2\mu_{5}$, $5\mu_{14}$ & $53$ & $59$\\
$(70,34,6,1,0)$ & $484$ & -- & -- & $A_{1}^{(1)}$, $A_{2}^{(0)}$, $2\mu_{9}$, $\mu_{12}$ & $241$ & $242$\\
$(70,22,7,1,0)$ & $364$ & $9$ & $3^{2}$ & $A_{2}^{(1)}$, $A_{3}^{(0)}$, $3\mu_{8}$, $\mu_{12}$ & $181$ & $183$\\
$(70,7,6,2,0)$ & $168$ & $81$ & $9^{2}$ & $A_{1}^{(0)}$, $A_{8}^{(1)}$, $\mu_{4}$, $2\mu_{18}$ & $83$ & $91$\\
$(76,11,11,1,0)$ & $288$ & -- & -- & $A_{1}^{(0)}$, $A_{2}^{(0)}$, $13\mu_{6}$, $\mu_{13}$ & $143$ & $143$\\
$(82,82,5,1,0)$ & $984$ & -- & -- & $A_{1}^{(0)}$, $\mu_{4}$, $\mu_{6}$, $\mu_{14}$ & $491$ & $491$\\
$(82,12,10,1,0)$ & $284$ & -- & -- & $A_{1}^{(0)}$, $A_{6}^{(1)}$, $2\mu_{6}$, $\mu_{14}$ & $141$ & $147$\\
$(82,12,4,2,0)$ & $194$ & $1$ & $1$ & $A_{1}^{(0)}$, $A_{2}^{(0)}$, $A_{6}^{(0)}$, $2\mu_{6}$, $2\mu_{14}$, $2\mu_{21}$ & $96$ & $96$\\
$(82,12,2,1,1)$ & $154$ & $1$ & $1$ & $A_{1}^{(0)}$, $A_{6}^{(0)}$, $2\mu_{3}$, $3\mu_{28}$ & $76$ & $76$\\
$(40,10,5,2,0)$ & $102$ & $3136$ & $2^{4}\,14^{2}$ & $A_{1}^{(3)}$, $A_{2}^{(0)}$, $A_{6}^{(1)}$, $\mu_{6}$, $2\mu_{21}$ & $50$ & $59$\\
$(40,5,2,2,1)$ & $60$ & $4096$ & $2^{12}$ & $A_{1}^{(6)}$, $A_{2}^{(0)}$, $A_{6}^{(0)}$, $\mu_{4}$, $4\mu_{21}$ & $29$ & $35$\\
$(26,19,10,1,0)$ & $142$ & $49$ & $7^{2}$ & $A_{1}^{(0)}$, $A_{6}^{(1)}$, $2\mu_{3}$, $3\mu_{4}$, $\mu_{14}$ & $70$ & $76$\\
$(26,19,4,2,0)$ & $100$ & $36$ & $6^{2}$ & $A_{1}^{(1)}$, $A_{2}^{(1)}$, $A_{6}^{(0)}$, $2\mu_{14}$, $2\mu_{21}$ & $49$ & $52$\\
$(26,19,2,1,1)$ & $78$ & $16$ & $4^{2}$ & $A_{3}^{(1)}$, $A_{6}^{(0)}$, $4\mu_{3}$, $3\mu_{28}$ & $38$ & $41$\\
$(88,16,8,1,0)$ & $304$ & $25$ & $5^{2}$ & $A_{2}^{(0)}$, $A_{4}^{(1)}$, $2\mu_{9}$, $\mu_{15}$ & $151$ & $155$\\
$(43,28,7,1,0)$ & $236$ & $147456$ & $2^{12}\,6^{2}$ & $A_{1}^{(7)}$, $A_{2}^{(1)}$, $A_{4}^{(0)}$, $3\mu_{10}$, $\mu_{15}$ & $117$ & $126$\\
$(43,7,4,3,0)$ & $96$ & $107374182400$ & $2^{30}\,10^{2}$ & $A_{1}^{(16)}$, $A_{2}^{(0)}$, $A_{4}^{(1)}$, $\mu_{9}$, $2\mu_{15}$ & $47$ & $67$\\
$(94,30,6,1,0)$ & $434$ & -- & -- & $A_{2}^{(3)}$, $A_{3}^{(0)}$, $2\mu_{12}$, $\mu_{16}$ & $216$ & $222$\\
$(98,23,3,2,0)$ & $284$ & -- & -- & $A_{1}^{(0)}$, $A_{4}^{(0)}$, $5\mu_{4}$, $\mu_{10}$, $2\mu_{25}$ & $141$ & $141$\\
$(108,9,3,3,0)$ & $160$ & $1$ & $1$ & $A_{1}^{(0)}$, $A_{10}^{(0)}$, $\mu_{5}$, $5\mu_{22}$ & $79$ & $79$\\
$(118,28,6,1,0)$ & $404$ & -- & -- & $A_{3}^{(1)}$, $A_{4}^{(0)}$, $2\mu_{15}$, $\mu_{20}$ & $201$ & $204$\\
$(118,22,3,2,0)$ & $276$ & -- & -- & $A_{4}^{(1)}$, $A_{5}^{(0)}$, $\mu_{12}$, $2\mu_{30}$ & $137$ & $141$\\
$(118,6,4,3,0)$ & $140$ & $1$ & $1$ & $A_{2}^{(0)}$, $A_{3}^{(0)}$, $A_{4}^{(0)}$, $\mu_{12}$, $2\mu_{15}$, $2\mu_{20}$ & $69$ & $69$\\
$(118,6,3,1,1)$ & $112$ & $1$ & $1$ & $A_{4}^{(0)}$, $A_{7}^{(0)}$, $\mu_{3}$, $3\mu_{40}$ & $55$ & $55$\\
$(58,38,6,1,0)$ & $274$ & -- & -- & $A_{1}^{(1)}$, $A_{2}^{(3)}$, $A_{4}^{(0)}$, $2\mu_{15}$, $\mu_{20}$ & $136$ & $143$\\
$(38,22,8,1,0)$ & $142$ & $164025$ & $3^{6}\,15^{2}$ & $A_{2}^{(4)}$, $A_{3}^{(0)}$, $A_{4}^{(1)}$, $2\mu_{12}$, $\mu_{20}$ & $70$ & $82$\\
$(124,61,5,1,0)$ & $744$ & -- & -- & $A_{1}^{(6)}$, $A_{2}^{(0)}$, $\mu_{6}$, $\mu_{9}$, $\mu_{21}$ & $371$ & $377$\\
$(124,19,7,1,0)$ & $320$ & $4$ & $2^{2}$ & $A_{1}^{(1)}$, $A_{2}^{(0)}$, $A_{6}^{(0)}$, $3\mu_{6}$, $3\mu_{14}$, $\mu_{21}$ & $159$ & $160$\\
$(138,8,5,2,0)$ & $162$ & $1$ & $1$ & $A_{1}^{(0)}$, $A_{4}^{(0)}$, $A_{6}^{(0)}$, $\mu_{10}$, $2\mu_{14}$, $2\mu_{35}$ & $80$ & $80$\\
$(68,26,3,2,0)$ & $164$ & $400$ & $2^{2}\,10^{2}$ & $A_{1}^{(2)}$, $A_{4}^{(1)}$, $A_{6}^{(0)}$, $\mu_{14}$, $2\mu_{35}$ & $81$ & $87$\\
$(154,11,10,1,0)$ & $264$ & $169$ & $13^{2}$ & $A_{1}^{(0)}$, $A_{12}^{(1)}$, $\mu_{4}$, $\mu_{6}$, $\mu_{26}$ & $131$ & $143$\\
$(154,11,4,2,0)$ & $180$ & $1$ & $1$ & $A_{1}^{(0)}$, $A_{2}^{(0)}$, $A_{12}^{(0)}$, $\mu_{6}$, $2\mu_{26}$, $2\mu_{39}$ & $89$ & $89$\\
$(154,11,2,1,1)$ & $144$ & $1$ & $1$ & $A_{3}^{(0)}$, $A_{12}^{(0)}$, $\mu_{3}$, $3\mu_{52}$ & $71$ & $71$\\
$(166,54,5,1,0)$ & $660$ & -- & -- & $A_{2}^{(3)}$, $A_{3}^{(0)}$, $\mu_{8}$, $\mu_{12}$, $\mu_{28}$ & $329$ & $335$\\
{$(166,26,6,1,0)$} & {$378$} & {$9$} & {$3^{2}$} & {$A_{1}^{(0)}$, $A_{2}^{(1)}$, $A_{6}^{(0)}$, $2\mu_{6}$, $2\mu_{21}$, $\mu_{28}$} & {$188$} & {$190$}\\
{$(54,40,6,1,0)$} & {$194$} & {$11664$} & {$3^{4}\,12^{2}$} & {$A_{2}^{(3)}$, $A_{3}^{(1)}$, $A_{6}^{(0)}$, $2\mu_{21}$, $\mu_{28}$} & {$96$} & {$105$}\\
$(178,18,7,1,0)$ & $302$ & -- & -- & $A_{2}^{(0)}$, $A_{9}^{(0)}$, $2\mu_{9}$, $3\mu_{20}$, $\mu_{30}$ & $150$ & $150$\\
{$(43,34,3,2,0)$} & {$104$} & {$25$} & {$5^{2}$} & {$A_{1}^{(0)}$, $A_{4}^{(1)}$, $A_{8}^{(0)}$, $5\mu_{4}$, $\mu_{18}$, $2\mu_{45}$} & {$51$} & {$55$}\\
{$(97,20,7,1,0)$} & {$174$} & {$16384$} & {$2^{14}$} & {$A_{1}^{(7)}$, $A_{2}^{(0)}$, $A_{10}^{(0)}$, $2\mu_{9}$, $3\mu_{22}$, $\mu_{33}$} & {$86$} & {$93$}\\
{$(103,68,5,1,0)$} & {$420$} & {--} & {--} & {$A_{1}^{(6)}$, $A_{2}^{(3)}$, $A_{4}^{(0)}$, $\mu_{10}$, $\mu_{15}$, $\mu_{35}$} & {$209$} & {$221$}\\
{$(33,13,12,1,0)$} & {$68$} & {--} & {--} & {$A_{1}^{(4)}$, $A_{2}^{(3)}$, $A_{4}^{(0)}$, $A_{6}^{(0)}$, $3\mu_{14}$, $2\mu_{15}$, $\mu_{35}$} & {$33$} & {$43$}\\
{$(214,25,6,1,0)$} & {$362$} & {--} & {--} & {$A_{3}^{(0)}$, $A_{8}^{(0)}$, $3\mu_{8}$, $2\mu_{27}$, $\mu_{36}$} & {$180$} & {$180$}\\
{$(218,20,3,2,0)$} & {$252$} & {--} & {--} & {$A_{1}^{(0)}$, $A_{4}^{(0)}$, $A_{10}^{(0)}$, $2\mu_{10}$, $\mu_{22}$, $2\mu_{55}$} & {$125$} & {$125$}\\
{$(238,14,8,1,0)$} & {$270$} & {--} & {--} & {$A_{2}^{(0)}$, $A_{4}^{(0)}$, $A_{7}^{(0)}$, $2\mu_{15}$, $2\mu_{24}$, $\mu_{40}$} & {$134$} & {$134$}\\
{$(86,31,6,1,0)$} & {$152$} & {--} & {--} & {$A_{2}^{(3)}$, $A_{3}^{(0)}$, $A_{10}^{(0)}$, $3\mu_{8}$, $2\mu_{33}$, $\mu_{44}$} & {$75$} & {$81$}\\
{$(292,47,5,1,0)$} & {$576$} & {--} & {--} & {$A_{1}^{(0)}$, $A_{2}^{(0)}$, $A_{6}^{(0)}$, $7\mu_{6}$, $\mu_{14}$, $\mu_{21}$, $\mu_{49}$} & {$287$} & {$287$}\\
{$(310,24,6,1,0)$} & {$350$} & {--} & {--} & {$A_{2}^{(0)}$, $A_{3}^{(0)}$, $A_{12}^{(0)}$, $2\mu_{12}$, $2\mu_{39}$, $\mu_{52}$} & {$174$} & {$174$}\\
{$(108,13,9,1,0)$} & {$100$} & {--} & {--} & {$A_{1}^{(0)}$, $A_{2}^{(5)}$, $A_{4}^{(0)}$, $A_{10}^{(0)}$, $\mu_{10}$, $\mu_{15}$, $3\mu_{22}$, $\mu_{55}$} & {$49$} & {$59$}\\
{$(334,46,5,1,0)$} & {$564$} & {--} & {--} & {$A_{6}^{(1)}$, $A_{7}^{(0)}$, $\mu_{16}$, $\mu_{24}$, $\mu_{56}$} & {$281$} & {$287$}\\
{$(340,17,7,1,0)$} & {$288$} & {--} & {--} & {$A_{1}^{(0)}$, $A_{2}^{(0)}$, $A_{18}^{(0)}$, $\mu_{6}$, $\mu_{9}$, $3\mu_{38}$, $\mu_{57}$} & {$143$} & {$143$}\\
{$(187,52,5,1,0)$} & {$324$} & {--} & {--} & {$A_{1}^{(6)}$, $A_{6}^{(1)}$, $A_{8}^{(0)}$, $\mu_{18}$, $\mu_{27}$, $\mu_{63}$} & {$161$} & {$173$}\\
{$(418,19,3,2,0)$} & {$240$} & {--} & {--} & {$A_{1}^{(0)}$, $A_{4}^{(0)}$, $A_{20}^{(0)}$, $\mu_{4}$, $\mu_{10}$, $\mu_{42}$, $2\mu_{105}$} & {$119$} & {$119$}\\
{$(138,58,5,1,0)$} & {$240$} & {--} & {--} & {$A_{2}^{(3)}$, $A_{6}^{(1)}$, $A_{9}^{(0)}$, $\mu_{20}$, $\mu_{30}$, $\mu_{70}$} & {$119$} & {$131$}\\
{$(229,12,9,1,0)$} & {$140$} & {--} & {--} & {$A_{1}^{(10)}$, $A_{2}^{(0)}$, $A_{6}^{(0)}$, $A_{10}^{(0)}$, $\mu_{14}$, $\mu_{21}$, $2\mu_{33}$, $\mu_{77}$} & {$69$} & {$79$}\\
{$(89,76,5,1,0)$} & {$156$} & {--} & {--} & {$A_{1}^{(0)}$, $A_{2}^{(0)}$, $A_{6}^{(1)}$, $A_{12}^{(0)}$, $7\mu_{6}$, $\mu_{26}$, $\mu_{39}$, $\mu_{91}$} & {$77$} & {$83$}\\
\end{longtable}
\end{center}

\begin{any}
    The entry -- in Table \ref{tab:diagCY3-lattice} means that the lattice was not computed, either because $|\cR(\bk)|>400$ {($16$ models)} or, for {$27$ models with $68\le|\cR(\bk)|\le362$}, to save computing time. Its rank, $|\cR(\bk)|$, is the size of an integer matrix over $\Z[\zeta_m]$ built from several thousand wedge branes, and the cost grows with the rank and with $m$.\footnote{This will also be covered in future computations and updated on the author's webpage.} 
\end{any}

\begin{any}
The form $\chi_G$ is alternating because $d$ is odd. Of the {$98$} lattices computed, $22$ are unimodular, the quintic among them. Each of these is the standard symplectic lattice of rank $|\cR(\bk)|$. For the quintic this agrees with Corollary~\ref{cor:lattice-iso}(i), by which $(V_\Z,\chi_G)$ is isometric to $H^3(F,\Z)$ with the cup product.
\end{any}

\subsection{Singularities and the twisted sectors}
\label{sec:twistedsectors}
\begin{any}
Let $e=\gcd(w_i,w_j)>1$ for a pair $i,j$. If $e$ divides a third weight $w_l$, then $X$ meets the stratum where only $x_i,x_j,x_l$ are nonzero in a Fermat curve $C$, and $X$ has a curve of $A_{e-1}$ singularities along $C$. Otherwise $X$ meets the stratum $\{x_l=0\text{ for }l\ne i,j\}$ in isolated points. Over a curve $C$ the crepant resolution has $e-1$ exceptional divisors and each one is a ruled surface over $C$, and each contributes $H^1(C)(-1)$ to $H^3(\widetilde X)$, as in Proposition~\ref{prop:H3-resolution}. Isolated singular points have toric crepant resolutions, whose exceptional divisors have no odd cohomology, so they do not change $H^3$. This gives
\begin{equation}
h^{2,1}(\widetilde X)=h^{2,1}(X)+\sum_C(e_C-1)\,g(C),
\end{equation}
where $g(C)$ is half the number of primitive lines of the Fermat curve $C$. This is the last column of Table~\ref{tab:diagCY3-lattice}. It agrees with the known values in all cases we compared: $101$, $103$, $149$, $145$ and $272$ for $\PP(1,1,1,1,1)[5]$, $\PP(1,1,1,1,2)[6]$, $\PP(1,1,1,1,4)[8]$, $\PP(1,1,1,2,5)[10]$ and $\PP(1,1,1,6,9)[18]$, and $86$, $128$ and $243$ for $\PP(1,1,2,2,2)[8]$, $\PP(1,1,2,2,6)[12]$ and $\PP(1,1,2,8,12)[24]$, whose coarse values are $83$, $126$ and $242$ \cite{CdGP91,CdFKM94,KreuzerSkarke00}. Of the {$141$} models:
\begin{enumerate}[label=\textup{(\roman*)}]
\item $4$ have $X$ smooth;
\item {$130$} have singular curves;
\item $7$ have only isolated singular points;
\item in {$99$} the resolution adds to $H^3$.
\end{enumerate}
When $X$ has only curve singularities, we also compute
\begin{equation}
\#\widetilde X(\F_p)=\#X(\F_p)+\sum_C(e_C-1)\,p\,\#C(\F_p),
\end{equation}
assuming each exceptional divisor is defined over the field of definition of its curve. We evaluate the right-hand side with direct counts of $X(\F_p)$ and $C(\F_p)$. These values are given in Table~\ref{tab:diagCY3-frob}.
\end{any}

\begin{any}
The labels $\cR(\bk)$ describe the Ramond ground states of the untwisted sector of the Gepner orbifold, which is the primitive cohomology of the coarse quotient $X=F/G_w$. The classes $H^1(C)(-1)$ are Ramond ground states of twisted sectors \cite{Vafa89,IntriligatorVafa90}. Unlike the K3 case, they are not algebraic. Their Galois representations are those of the Jacobians of the Fermat curves $C$ with a Tate twist and are again given by Jacobi sums. So for a threefold the construction of this paper sees the untwisted sector, which contains the holomorphic orbit and therefore the $\Omega$-motive, and $H^3(\widetilde X)$ in addition needs the twisted sectors, as for $(6,6,2,2,2)$ in Subsection~\ref{sec:fixed}.
\end{any}

\begin{any}
Twisted sectors can be treated in the same way as in Subsection~\ref{sec:fixed}. In the sector $J^l$, $0\le l<m$, the factors $U_l=\{i:h_i\mid l\}$ stay untwisted and form a tensor product of minimal models with Gepner labels $\cR_{U_l}$, with tuples $(b_i)_{i\in U_l}$, $1\le b_i\le h_i-1$ and $|\bb|=\sum_{i\in U_l}b_i/h_i\in\Z$. The twisted factors shift the degree by
\begin{equation}
e(l)=\sum_{i}\Big\langle\frac{l\,w_i}{m}\Big\rangle,
\end{equation}
an integer since $\sum_iw_i=m$. For $l=0$ we recover $\cR(\bk)$, and for $(6,6,2,2,2)$ and $l=4$ the labels of $(2,2,2)$ with $e(4)=1$, as in Theorem~\ref{thm:fixed}.
\end{any}

\begin{any}\label{prop:diagCY3-sectors}
A label $\bb\in\cR_{U_l}$ contributes one class of type $(P,Q)$ to $H^*(\widetilde X)$, with $P=e(l)+|\bb|-1$ and $P+Q=3+2e(l)-\#U_l^c$, where $U_l^c$ is the set of twisted factors. Summing over $l$ gives all Hodge numbers of $\widetilde X$. This is precisely Vafa's count \cite{Vafa89} in terms of Gepner labels, and by Batyrev's theorem \cite{Batyrev99} it gives the Hodge numbers of any crepant resolution. 
\end{any}

\begin{any}
On the arithmetic side we expect Frobenius to act on the line of $\bb$ by $p^{e(l)}$ times its Jacobi sum, so that for $p\equiv1\pmod m$
\begin{equation}\label{eq:diagCY3-sectorcount}
\#\widetilde X(\F_p)=\sum_{l=0}^{m-1}p^{e(l)}\sum_{\bb\in\cR_{U_l}}j_p(\bb),\qquad j_p(\bb)=p^{-1}\prod_{i\in U_l}g(\chi^{b_iw_i}),
\end{equation}
with $\chi$ of order $m$ and $j_p(\emptyset)=p^{-1}$. In general we have no proof of this statement, but we compared \eqref{eq:diagCY3-sectorcount} with a direct count given by\footnote{A point of $X(\F_p)$ with nonzero coordinates $S$ has stabilizer $\mu_{g_S}$, $g_S=\gcd(w_i:i\in S)$, and is replaced in $\widetilde X$ by $\sum_{k\bmod g_S}p^{a_S(k)}$ points, where $a_S(k)=\sum_{i\notin S}\langle kw_i/g_S\rangle$.}
\begin{equation}\label{eq:diagCY3-stratacount}
\#\widetilde X(\F_p)=\sum_SN_S(p)\sum_{k\bmod g_S}p^{a_S(k)},
\end{equation}
where $N_S(p)$ counts the points of $X(\F_p)$ with nonzero coordinates exactly $S$. Both formulas agree for all $147$ models at the three smallest primes $p\equiv1\pmod m$, and the resulting $h^{2,1}(\widetilde X)$ in Table~\ref{tab:diagCY3-hodge} agree with Table~\ref{tab:diagCY3-lattice}. 
\end{any}

\begin{center}
\setlength{\tabcolsep}{3pt}
\begin{longtable}{|l|r|r|r|r||l|r|r|r|r|}
\caption{Hodge numbers of the crepant resolution $\widetilde X$ of $X$ from (\ref{prop:diagCY3-sectors}), and $\#\widetilde X(\F_p)$ at the smallest prime $p\equiv1\pmod m$. At this prime the Jacobi-sum formula \eqref{eq:diagCY3-sectorcount} and the direct count \eqref{eq:diagCY3-stratacount} give the same value. Models marked $\dagger$ are those of Table~\ref{tab:diagCY3-rem}.}\label{tab:diagCY3-hodge}\\
\hline
$\bk$ & $h^{1,1}$ & $h^{2,1}$ & $p$ & $\#\widetilde X(\F_p)$ & $\bk$ & $h^{1,1}$ & $h^{2,1}$ & $p$ & $\#\widetilde X(\F_p)$\\
\hline
\endfirsthead
\hline
$\bk$ & $h^{1,1}$ & $h^{2,1}$ & $p$ & $\#\widetilde X(\F_p)$ & $\bk$ & $h^{1,1}$ & $h^{2,1}$ & $p$ & $\#\widetilde X(\F_p)$\\
\hline
\endhead
\hline
\endfoot
$(3,3,3,3,3)$ & $1$ & $101$ & $11$ & $1925$ & $(58,3,3,2,1)$ & $23$ & $47$ & $61$ & $309054$\\
$(4,4,4,4,1)$ & $1$ & $103$ & $7$ & $12$ & $(28,18,10,1,0)$ & $10$ & $106$ & $61$ & $257216$\\
$(6,6,6,6,0)$ & $1$ & $149$ & $17$ & $8344$ & $(28,18,4,2,0)$ & $20$ & $74$ & $61$ & $297928$\\
$(6,6,2,2,2)$ & $2$ & $86$ & $17$ & $4856$ & $(28,18,2,1,1)$ & $31$ & $55$ & $61$ & $336516$\\
$(7,7,7,1,1)$ & $4$ & $112$ & $19$ & $9504$ & $(18,18,13,1,0)$ & $11$ & $107$ & $61$ & $272858$\\
$(8,8,8,3,0)$ & $1$ & $145$ & $11$ & $1106$ & $(18,10,4,3,0)$ & $13$ & $49$ & $61$ & $266860$\\
$(10,10,10,2,0)$ & $3$ & $165$ & $13$ & $3300$ & $(18,10,3,1,1)$ & $31$ & $31$ & $61$ & $346944$\\
$(10,10,4,4,0)$ & $2$ & $128$ & $13$ & $2616$ & $(18,4,3,2,1)$ & $15$ & $39$ & $61$ & $278816$\\
$(10,10,4,1,1)$ & $5$ & $101$ & $13$ & $2424$ & $(13,10,8,2,0)$ & $18$ & $42$ & $61$ & $288716$\\
$(10,10,2,2,1)$ & $5$ & $89$ & $13$ & $3444$ & $(13,8,2,2,1)$ & $27$ & $27$ & $61$ & $265414$\\
$(10,4,4,2,1)$ & $2$ & $74$ & $13$ & $2000$ & $(31,20,9,1,0)$ & $9$ & $129$ & $67$ & $345970$\\
$(10,4,2,2,2)$ & $3$ & $69$ & $13$ & $4508$ & $(68,5,5,3,0)$ & $23$ & $71$ & $71$ & $473434$\\
$(4,4,4,2,2)$ & $6$ & $60$ & $13$ & $3336$ & $(33,12,3,3,0)$ & $27$ & $59$ & $71$ & $476435$\\
$(12,5,5,5,0)$ & $2$ & $122$ & $29$ & $24526$ & $(70,34,6,1,0)$ & $14$ & $242$ & $73$ & $460296$\\
$(13,13,3,1,1)$ & $7$ & $103$ & $31$ & $38955$ & $(70,22,7,1,0)$ & $15$ & $183$ & $73$ & $471744$\\
$(13,3,3,3,1)$ & $3$ & $75$ & $31$ & $37081$ & $(70,7,6,2,0)$ & $19$ & $91$ & $73$ & $496436$\\
$(14,14,6,2,0)$ & $4$ & $148$ & $17$ & $6896$ & $(76,11,11,1,0)$ & $23$ & $143$ & $79$ & $648575$\\
$(16,16,16,1,0)$ & $2$ & $272$ & $19$ & $10290$ & $(82,82,5,1,0)$ & $11$ & $491$ & $337$ & $39725204$\\
$(16,7,4,4,0)$ & $3$ & $99$ & $19$ & $11026$ & $(82,12,10,1,0)$ & $15$ & $147$ & $337$ & $40196384$\\
$(16,7,4,1,1)$ & $7$ & $79$ & $19$ & $10434$ & $(82,12,4,2,0)$ & $30$ & $96$ & $337$ & $41631048$\\
$(7,7,7,4,0)$ & $4$ & $112$ & $19$ & $9480$ & $(82,12,2,1,1)$ & $40$ & $76$ & $337$ & $42859975$\\
$(18,18,3,3,0)$ & $7$ & $143$ & $41$ & $83358$ & $(40,10,5,2,0)$ & $23$ & $59$ & $337$ & $40806022$\\
$(18,8,8,2,0)$ & $6$ & $120$ & $41$ & $76864$ & $(40,5,2,2,1)$ & $35$ & $35$ & $337$ & $42164136$\\
$(18,3,2,2,2)$ & $5$ & $65$ & $41$ & $70244$ & $(26,19,10,1,0)$ & $16$ & $76$ & $337$ & $40190049$\\
$(8,3,3,2,2)$ & $15$ & $39$ & $41$ & $91014$ & $(26,19,4,2,0)$ & $28$ & $52$ & $337$ & $41465422$\\
$(19,5,5,1,1)$ & $17$ & $65$ & $43$ & $115734$ & $(26,19,2,1,1)$ & $41$ & $41$ & $337$ & $42948897$\\
$(22,22,10,1,0)$ & $3$ & $243$ & $73$ & $417744$ & $(88,16,8,1,0)$ & $17$ & $155$ & $181$ & $6438972$\\
$(22,22,4,2,0)$ & $8$ & $164$ & $73$ & $461008$ & $(43,28,7,1,0)$ & $18$ & $126$ & $181$ & $6473694$\\
$(22,22,2,1,1)$ & $11$ & $131$ & $73$ & $490146$ & $(43,7,4,3,0)$ & $19$ & $67$ & $181$ & $6513414$\\
$(22,10,6,2,0)$ & $6$ & $114$ & $73$ & $441856$ & $(94,30,6,1,0)$ & $18$ & $222$ & $97$ & $1067804$\\
$(22,6,4,4,0)$ & $6$ & $90$ & $73$ & $429484$ & $(98,23,3,2,0)$ & $33$ & $141$ & $101$ & $1358209$\\
$(22,6,4,1,1)$ & $10$ & $70$ & $73$ & $460969$ & $(108,9,3,3,0)$ & $39$ & $79$ & $331$ & $40530277$\\
$(22,6,2,2,1)$ & $8$ & $68$ & $73$ & $452176$ & $(118,28,6,1,0)$ & $24$ & $204$ & $241$ & $15307346$\\
$(10,6,6,4,0)$ & $6$ & $66$ & $73$ & $437024$ & $(118,22,3,2,0)$ & $33$ & $141$ & $241$ & $16010200$\\
$(10,6,6,1,1)$ & $19$ & $43$ & $73$ & $451866$ & $(118,6,4,3,0)$ & $33$ & $69$ & $241$ & $15943244$\\
$(6,6,4,2,1)$ & $7$ & $55$ & $73$ & $441312$ & $(118,6,3,1,1)$ & $55$ & $55$ & $241$ & $17176417$\\
$(26,12,5,2,0)$ & $8$ & $116$ & $29$ & $28966$ & $(58,38,6,1,0)$ & $23$ & $143$ & $241$ & $15299192$\\
$(28,28,8,1,0)$ & $5$ & $251$ & $31$ & $33680$ & $(38,22,8,1,0)$ & $22$ & $82$ & $241$ & $15249936$\\
$(28,13,13,1,0)$ & $4$ & $208$ & $31$ & $31315$ & $(124,61,5,1,0)$ & $17$ & $377$ & $127$ & $2356657$\\
$(28,13,3,3,0)$ & $9$ & $117$ & $31$ & $38962$ & $(124,19,7,1,0)$ & $28$ & $160$ & $127$ & $2519386$\\
$(28,8,4,3,0)$ & $7$ & $91$ & $31$ & $30090$ & $(138,8,5,2,0)$ & $44$ & $80$ & $281$ & $25727410$\\
$(28,8,3,1,1)$ & $19$ & $67$ & $31$ & $54635$ & $(68,26,3,2,0)$ & $39$ & $87$ & $281$ & $25304668$\\
$(13,13,4,3,0)$ & $7$ & $103$ & $31$ & $30115$ & $(154,11,10,1,0)$ & $23$ & $143$ & $157$ & $4437685$\\
$(13,8,4,4,0)$ & $7$ & $61$ & $31$ & $32236$ & $(154,11,4,2,0)$ & $53$ & $89$ & $157$ & $5264760$\\
$(13,8,4,1,1)$ & $12$ & $48$ & $31$ & $41329$ & $(154,11,2,1,1)$ & $71$ & $71$ & $157$ & $5665267$\\
$(8,4,3,3,1)$ & $15$ & $39$ & $31$ & $48400$ & $(166,54,5,1,0)$ & $23$ & $335$ & $337$ & $40765872$\\
$(34,34,7,1,0)$ & $7$ & $271$ & $37$ & $61758$ & $(166,26,6,1,0)$ & $34$ & $190$ & $337$ & $42035556$\\
$(34,16,10,1,0)$ & $5$ & $185$ & $37$ & $61392$ & $(54,40,6,1,0)$ & $33$ & $105$ & $337$ & $42012204$\\
$(34,16,4,2,0)$ & $12$ & $126$ & $37$ & $68280$ & $(178,18,7,1,0)$ & $42$ & $150$ & $181$ & $7307499$\\
$(34,16,2,1,1)$ & $16$ & $100$ & $37$ & $72143$ & $(43,34,3,2,0)$ & $55$ & $55$ & $181$ & $7731674$\\
$(34,7,7,2,0)$ & $19$ & $91$ & $37$ & $73629$ & $(97,20,7,1,0)$ & $45$ & $93$ & $199$ & $9435237$\\
$(16,10,7,2,0)$ & $10$ & $70$ & $37$ & $62046$ & $(103,68,5,1,0)$ & $29$ & $221$ & $211$ & $10629665$\\
$(16,7,2,2,1)$ & $19$ & $43$ & $37$ & $60278$ & $(33,13,12,1,0)$ & $43$ & $43$ & $211$ & $10958097$\\
$(38,38,3,2,0)$ & $11$ & $227$ & $41$ & $76632$ & $(214,25,6,1,0)$ & $48$ & $180$ & $433$ & $90223368$\\
$(38,8,6,2,0)$ & $12$ & $96$ & $41$ & $82808$ & $(218,20,3,2,0)$ & $65$ & $125$ & $661$ & $317237488$\\
$(18,6,6,3,0)$ & $7$ & $63$ & $41$ & $73520$ & $(238,14,8,1,0)$ & $50$ & $134$ & $241$ & $16956712$\\
$(40,12,12,1,0)$ & $6$ & $180$ & $43$ & $92152$ & $(86,31,6,1,0)$ & $57$ & $81$ & $1321$ & $2404991780$\\
$(40,5,4,4,0)$ & $8$ & $86$ & $43$ & $100388$ & $(292,47,5,1,0)$ & $47$ & $287$ & $883$ & $724900651$\\
$(40,5,4,1,1)$ & $17$ & $65$ & $43$ & $113883$ & $(310,24,6,1,0)$ & $66$ & $174$ & $313$ & $37241232$\\
$(19,19,12,1,0)$ & $7$ & $151$ & $43$ & $91723$ & $(108,13,9,1,0)$ & $59$ & $59$ & $331$ & $42818844$\\
$(19,5,5,4,0)$ & $17$ & $65$ & $43$ & $102708$ & $(334,46,5,1,0)$ & $47$ & $287$ & $337$ & $43713376$\\
$(43,7,3,1,1)$ & $19$ & $67$ & $181$ & $6549549$ & $(340,17,7,1,0)$ & $71$ & $143$ & $2053$ & $8950095399$\\
$(46,46,6,1,0)$ & $9$ & $321$ & $97$ & $988520$ & $(187,52,5,1,0)$ & $53$ & $173$ & $379$ & $62240967$\\
$(46,14,10,1,0)$ & $8$ & $164$ & $97$ & $958000$ & $(418,19,3,2,0)$ & $119$ & $119$ & $421$ & $95662476$\\
$(46,14,4,2,0)$ & $16$ & $112$ & $97$ & $1046696$ & $(138,58,5,1,0)$ & $59$ & $131$ & $421$ & $85167324$\\
$(46,14,2,1,1)$ & $26$ & $86$ & $97$ & $1175241$ & $(229,12,9,1,0)$ & $79$ & $79$ & $463$ & $111901505$\\
$(22,14,14,1,0)$ & $7$ & $127$ & $97$ & $946168$ & $(89,76,5,1,0)$ & $83$ & $83$ & $547$ & $188282958$\\
$(52,25,7,1,0)$ & $10$ & $214$ & $109$ & $1422303$ & $(598,23,6,1,0)^{\dagger}$ & $119$ & $167$ & $601$ & $260520442$\\
$(58,28,3,2,0)$ & $17$ & $173$ & $61$ & $288850$ & $(628,43,5,1,0)^{\dagger}$ & $95$ & $263$ & $631$ & $289199293$\\
$(58,18,8,1,0)$ & $10$ & $178$ & $61$ & $264022$ & $(236,49,5,1,0)^{\dagger}$ & $107$ & $107$ & $1429$ & $3135800480$\\
$(58,13,10,1,0)$ & $11$ & $155$ & $61$ & $242892$ & $(922,42,5,1,0)^{\dagger}$ & $137$ & $257$ & $3697$ & $52406671025$\\
$(58,13,4,2,0)$ & $20$ & $104$ & $61$ & $296554$ & $(481,44,5,1,0)^{\dagger}$ & $143$ & $143$ & $967$ & $1026921937$\\
$(58,13,2,1,1)$ & $26$ & $86$ & $61$ & $316214$ & $(1804,41,5,1,0)^{\dagger}$ & $251$ & $251$ & $3613$ & $50442978277$\\
$(58,10,3,3,0)$ & $25$ & $85$ & $61$ & $303747$ & & & & &\\
\end{longtable}
\end{center}

\subsection{Frobenius and crystalline Frobenius}

\begin{center}
\renewcommand{\arraystretch}{1.05}
\begin{longtable}{|l|r|r|r|r|l|}
\caption{Frobenius at the primes $p\nmid m$. $a_p=\tr(\Frob_p\mid H^3_{\mathrm{prim}}(X))$, so that $\#X(\F_p)=1+p+p^2+p^3-a_p$, and $\#\widetilde X(\F_p)$ is given when the resolution was computed. The Newton polygon of $H^3_{\mathrm{prim}}$ is ordinary (ord), supersingular (ss) or neither (--).}\label{tab:diagCY3-frob}\\
\hline
$\bk$ & $p$ & $a_p$ & $\#X(\F_p)$ & $\#\widetilde X(\F_p)$ & slopes\\
\hline
\endfirsthead
\hline
$\bk$ & $p$ & $a_p$ & $\#X(\F_p)$ & $\#\widetilde X(\F_p)$ & slopes\\
\hline
\endhead
\hline
\endfoot
$(3,3,3,3,3)$ & $2$ & $0$ & $15$ &  & ss\\
 & $3$ & $0$ & $40$ &  & ss\\
 & $7$ & $0$ & $400$ &  & ss\\
 & $11$ & $-461$ & $1925$ &  & ord\\
 & $19$ & $0$ & $7240$ &  & ss\\
 & $31$ & $-16641$ & $47425$ &  & ord\\
\hline
$(4,4,4,4,1)$ & $5$ & $0$ & $156$ &  & ss\\
 & $7$ & $388$ & $12$ &  & ord\\
 & $11$ & $0$ & $1464$ &  & ss\\
 & $13$ & $388$ & $1992$ &  & ord\\
\hline
$(6,6,6,6,0)$ & $3$ & $0$ & $40$ &  & --\\
 & $5$ & $20$ & $136$ &  & --\\
 & $7$ & $0$ & $400$ &  & ss\\
 & $11$ & $0$ & $1464$ &  & --\\
 & $17$ & $-3124$ & $8344$ &  & ord\\
\hline
$(6,6,2,2,2)$ & $3$ & $0$ & $40$ & $52$ & --\\
 & $5$ & $-100$ & $256$ & $256$ & --\\
 & $7$ & $0$ & $400$ & $456$ & ss\\
 & $17$ & $568$ & $4652$ & $4856$ & ord\\
 & $41$ & $8144$ & $62500$ & $62992$ & ord\\
\hline
$(7,7,7,1,1)$ & $2$ & $0$ & $15$ &  & ss\\
 & $5$ & $0$ & $156$ &  & ss\\
 & $7$ & $-35$ & $435$ &  & --\\
 & $17$ & $0$ & $5220$ &  & ss\\
 & $19$ & $-1124$ & $8364$ &  & ord\\
 & $37$ & $10891$ & $41169$ &  & ord\\
\hline
$(8,8,8,3,0)$ & $3$ & $0$ & $40$ &  & ss\\
 & $7$ & $0$ & $400$ &  & ss\\
 & $11$ & $358$ & $1106$ &  & ord\\
 & $13$ & $0$ & $2380$ &  & ss\\
\hline
$(10,10,10,2,0)$ & $5$ & $20$ & $136$ &  & --\\
 & $7$ & $-56$ & $456$ &  & --\\
 & $11$ & $0$ & $1464$ &  & ss\\
 & $13$ & $-556$ & $2936$ &  & ord\\
 & $37$ & $-10108$ & $62168$ &  & ord\\
\hline
$(10,10,4,4,0)$ & $5$ & $10$ & $146$ & $176$ & --\\
 & $7$ & $112$ & $288$ & $288$ & --\\
 & $11$ & $0$ & $1464$ & $1596$ & ss\\
 & $13$ & $-106$ & $2486$ & $2616$ & ord\\
 & $13$ & $-106$ & $2486$ & $2616$ & ord\\
\hline
$(10,10,4,1,1)$ & $5$ & $0$ & $156$ &  & --\\
 & $7$ & $217$ & $183$ &  & --\\
 & $11$ & $0$ & $1464$ &  & ss\\
 & $13$ & $619$ & $1761$ &  & ord\\
 & $37$ & $-9803$ & $61863$ &  & ord\\
\hline
$(10,10,2,2,1)$ & $5$ & $0$ & $156$ &  & --\\
 & $7$ & $-14$ & $414$ &  & --\\
 & $11$ & $0$ & $1464$ &  & ss\\
 & $13$ & $-1064$ & $3444$ &  & ord\\
 & $37$ & $8776$ & $43284$ &  & ord\\
\hline
$(10,4,4,2,1)$ & $5$ & $0$ & $156$ & $186$ & --\\
 & $7$ & $210$ & $190$ & $232$ & --\\
 & $11$ & $0$ & $1464$ & $1596$ & ss\\
 & $13$ & $536$ & $1844$ & $2000$ & ord\\
 & $37$ & $-7156$ & $59216$ & $60992$ & ord\\
\hline
$(10,4,2,2,2)$ & $5$ & $20$ & $136$ & $136$ & --\\
 & $7$ & $-56$ & $456$ & $568$ & --\\
 & $11$ & $0$ & $1464$ & $1728$ & ss\\
 & $13$ & $-1296$ & $3676$ & $4508$ & ord\\
 & $37$ & $4184$ & $47876$ & $50244$ & ord\\
\hline
$(4,4,4,2,2)$ & $5$ & $10$ & $146$ &  & --\\
 & $7$ & $-56$ & $456$ &  & --\\
 & $11$ & $0$ & $1464$ &  & ss\\
 & $13$ & $-722$ & $3102$ &  & ord\\
 & $37$ & $2758$ & $49302$ &  & ord\\
\hline
$(12,5,5,5,0)$ & $3$ & $0$ & $40$ & $52$ & ss\\
 & $5$ & $0$ & $156$ & $186$ & ss\\
 & $11$ & $0$ & $1464$ & $1596$ & --\\
 & $13$ & $0$ & $2380$ & $2562$ & ss\\
 & $29$ & $1343$ & $23917$ & $24526$ & ord\\
 & $43$ & $-4325$ & $85725$ & $90842$ & ord\\
\hline
$(13,13,3,1,1)$ & $2$ & $0$ & $15$ &  & --\\
 & $7$ & $0$ & $400$ &  & --\\
 & $11$ & $0$ & $1464$ &  & --\\
 & $29$ & $0$ & $25260$ &  & ss\\
 & $31$ & $-2219$ & $33003$ &  & ord\\
 & $61$ & $1297$ & $229467$ &  & ord\\
\hline
$(13,3,3,3,1)$ & $2$ & $0$ & $15$ &  & --\\
 & $7$ & $0$ & $400$ & $512$ & --\\
 & $11$ & $0$ & $1464$ & $1794$ & --\\
 & $29$ & $0$ & $25260$ & $27000$ & ss\\
 & $31$ & $-2267$ & $33051$ & $37081$ & ord\\
 & $61$ & $8473$ & $222291$ & $230221$ & ord\\
\hline
$(14,14,6,2,0)$ & $3$ & $0$ & $40$ &  & --\\
 & $5$ & $20$ & $136$ &  & --\\
 & $7$ & $0$ & $400$ &  & --\\
 & $11$ & $0$ & $1464$ &  & --\\
 & $17$ & $-792$ & $6012$ &  & ord\\
\hline
$(16,16,16,1,0)$ & $5$ & $0$ & $156$ &  & ss\\
 & $7$ & $210$ & $190$ &  & --\\
 & $11$ & $0$ & $1464$ &  & ss\\
 & $17$ & $0$ & $5220$ &  & ss\\
 & $19$ & $-2670$ & $9910$ &  & ord\\
 & $37$ & $-10668$ & $62728$ &  & ord\\
\hline
$(16,7,4,4,0)$ & $5$ & $0$ & $156$ & $216$ & ss\\
 & $7$ & $210$ & $190$ & $190$ & --\\
 & $11$ & $0$ & $1464$ & $1728$ & ss\\
 & $17$ & $0$ & $5220$ & $5832$ & ss\\
 & $19$ & $-2418$ & $9658$ & $11026$ & ord\\
 & $37$ & $-2514$ & $54574$ & $58866$ & ord\\
\hline
$(16,7,4,1,1)$ & $5$ & $0$ & $156$ &  & ss\\
 & $7$ & $49$ & $351$ &  & --\\
 & $11$ & $0$ & $1464$ &  & ss\\
 & $17$ & $0$ & $5220$ &  & ss\\
 & $19$ & $-515$ & $7755$ &  & ord\\
 & $37$ & $5311$ & $46749$ &  & ord\\
\hline
$(7,7,7,4,0)$ & $5$ & $0$ & $156$ &  & ss\\
 & $7$ & $91$ & $309$ &  & --\\
 & $11$ & $0$ & $1464$ &  & ss\\
 & $17$ & $0$ & $5220$ &  & ss\\
 & $19$ & $-1727$ & $8967$ &  & ord\\
 & $37$ & $-5212$ & $57272$ &  & ord\\
\hline
$(18,18,3,3,0)$ & $3$ & $0$ & $40$ &  & --\\
 & $7$ & $0$ & $400$ &  & --\\
 & $11$ & $22$ & $1442$ &  & --\\
 & $13$ & $0$ & $2380$ &  & --\\
 & $41$ & $-2382$ & $73026$ &  & ord\\
\hline
$(18,8,8,2,0)$ & $3$ & $0$ & $40$ &  & --\\
 & $7$ & $0$ & $400$ &  & --\\
 & $11$ & $-132$ & $1596$ &  & --\\
 & $19$ & $0$ & $7240$ &  & ss\\
 & $41$ & $3702$ & $66942$ &  & ord\\
 & $61$ & $-4678$ & $235442$ &  & ord\\
\hline
$(18,3,2,2,2)$ & $3$ & $0$ & $40$ & $88$ & --\\
 & $7$ & $0$ & $400$ & $624$ & --\\
 & $11$ & $44$ & $1420$ & $1948$ & --\\
 & $19$ & $0$ & $7240$ & $8760$ & ss\\
 & $41$ & $2368$ & $68276$ & $70244$ & ord\\
 & $61$ & $14512$ & $216252$ & $224060$ & ord\\
\hline
$(8,3,3,2,2)$ & $3$ & $0$ & $40$ &  & ss\\
 & $7$ & $0$ & $400$ &  & ss\\
 & $11$ & $33$ & $1431$ &  & --\\
 & $19$ & $0$ & $7240$ &  & ss\\
 & $41$ & $2631$ & $68013$ &  & ord\\
 & $61$ & $3493$ & $227271$ &  & ord\\
\hline
$(19,5,5,1,1)$ & $2$ & $0$ & $15$ &  & --\\
 & $5$ & $0$ & $156$ &  & ss\\
 & $11$ & $0$ & $1464$ &  & --\\
 & $41$ & $0$ & $70644$ &  & ss\\
 & $43$ & $-4062$ & $85462$ &  & ord\\
 & $127$ & $31251$ & $2033389$ &  & ord\\
\hline
$(22,22,10,1,0)$ & $5$ & $0$ & $156$ &  & --\\
 & $7$ & $210$ & $190$ &  & --\\
 & $11$ & $0$ & $1464$ &  & --\\
 & $23$ & $0$ & $12720$ &  & ss\\
 & $73$ & $-11790$ & $406210$ &  & ord\\
 & $97$ & $15210$ & $906970$ &  & ord\\
\hline
$(22,22,4,2,0)$ & $5$ & $30$ & $126$ &  & --\\
 & $7$ & $-56$ & $456$ &  & --\\
 & $11$ & $0$ & $1464$ &  & --\\
 & $23$ & $0$ & $12720$ &  & ss\\
 & $73$ & $-28774$ & $423194$ &  & ord\\
 & $97$ & $36746$ & $885434$ &  & ord\\
\hline
$(22,22,2,1,1)$ & $5$ & $0$ & $156$ &  & --\\
 & $7$ & $182$ & $218$ &  & --\\
 & $11$ & $0$ & $1464$ &  & --\\
 & $13$ & $806$ & $1574$ &  & --\\
 & $73$ & $-41706$ & $436126$ &  & ord\\
\hline
$(22,10,6,2,0)$ & $5$ & $20$ & $136$ &  & --\\
 & $7$ & $-56$ & $456$ &  & --\\
 & $11$ & $0$ & $1464$ &  & --\\
 & $23$ & $0$ & $12720$ &  & ss\\
 & $73$ & $-19112$ & $413532$ &  & ord\\
 & $97$ & $39328$ & $882852$ &  & ord\\
\hline
$(22,6,4,4,0)$ & $5$ & $10$ & $146$ &  & --\\
 & $7$ & $-56$ & $456$ &  & --\\
 & $11$ & $0$ & $1464$ &  & --\\
 & $23$ & $0$ & $12720$ &  & ss\\
 & $73$ & $-3674$ & $398094$ &  & ord\\
 & $97$ & $35638$ & $886542$ &  & ord\\
\hline
$(22,6,4,1,1)$ & $5$ & $0$ & $156$ &  & --\\
 & $7$ & $182$ & $218$ &  & --\\
 & $11$ & $0$ & $1464$ &  & --\\
 & $23$ & $0$ & $12720$ &  & ss\\
 & $73$ & $-16398$ & $410818$ &  & ord\\
 & $97$ & $6550$ & $915630$ &  & ord\\
\hline
$(22,6,2,2,1)$ & $5$ & $0$ & $156$ &  & --\\
 & $7$ & $-28$ & $428$ &  & --\\
 & $11$ & $0$ & $1464$ &  & --\\
 & $23$ & $0$ & $12720$ &  & ss\\
 & $73$ & $-17314$ & $411734$ &  & ord\\
 & $97$ & $28542$ & $893638$ &  & ord\\
\hline
$(10,6,6,4,0)$ & $5$ & $30$ & $126$ &  & --\\
 & $7$ & $-56$ & $456$ &  & --\\
 & $11$ & $0$ & $1464$ &  & --\\
 & $23$ & $0$ & $12720$ &  & ss\\
 & $73$ & $-12674$ & $407094$ &  & ord\\
 & $97$ & $34382$ & $887798$ &  & ord\\
\hline
$(10,6,6,1,1)$ & $5$ & $0$ & $156$ &  & --\\
 & $7$ & $7$ & $393$ &  & --\\
 & $11$ & $0$ & $1464$ &  & --\\
 & $23$ & $0$ & $12720$ &  & ss\\
 & $73$ & $-2915$ & $397335$ &  & ord\\
 & $97$ & $-11575$ & $933755$ &  & ord\\
\hline
$(6,6,4,2,1)$ & $5$ & $0$ & $156$ &  & --\\
 & $7$ & $-28$ & $428$ &  & --\\
 & $11$ & $0$ & $1464$ &  & --\\
 & $23$ & $0$ & $12720$ &  & ss\\
 & $73$ & $-9370$ & $403790$ &  & ord\\
 & $97$ & $10478$ & $911702$ &  & ord\\
\hline
$(26,12,5,2,0)$ & $3$ & $0$ & $40$ &  & ss\\
 & $5$ & $0$ & $156$ &  & --\\
 & $11$ & $0$ & $1464$ &  & --\\
 & $29$ & $2210$ & $23050$ &  & ord\\
 & $83$ & $0$ & $578760$ &  & ss\\
 & $113$ & $-14082$ & $1469862$ &  & ord\\
\hline
$(28,28,8,1,0)$ & $7$ & $-14$ & $414$ &  & --\\
 & $11$ & $0$ & $1464$ &  & --\\
 & $13$ & $26$ & $2354$ &  & --\\
 & $29$ & $0$ & $25260$ &  & ss\\
 & $31$ & $-912$ & $31696$ &  & ord\\
 & $61$ & $-782$ & $231546$ &  & ord\\
\hline
$(28,13,13,1,0)$ & $7$ & $91$ & $309$ &  & --\\
 & $11$ & $0$ & $1464$ &  & --\\
 & $13$ & $143$ & $2237$ &  & --\\
 & $29$ & $0$ & $25260$ &  & ss\\
 & $31$ & $3499$ & $27285$ &  & ord\\
 & $61$ & $9269$ & $221495$ &  & ord\\
\hline
$(28,13,3,3,0)$ & $7$ & $0$ & $400$ &  & --\\
 & $11$ & $11$ & $1453$ &  & --\\
 & $13$ & $0$ & $2380$ &  & --\\
 & $29$ & $0$ & $25260$ &  & ss\\
 & $31$ & $781$ & $30003$ &  & ord\\
 & $61$ & $2159$ & $228605$ &  & ord\\
\hline
$(28,8,4,3,0)$ & $7$ & $0$ & $400$ &  & --\\
 & $11$ & $-22$ & $1486$ &  & --\\
 & $13$ & $0$ & $2380$ &  & --\\
 & $29$ & $0$ & $25260$ &  & ss\\
 & $31$ & $2926$ & $27858$ &  & ord\\
 & $61$ & $3790$ & $226974$ &  & ord\\
\hline
$(28,8,3,1,1)$ & $7$ & $0$ & $400$ &  & --\\
 & $11$ & $0$ & $1464$ &  & --\\
 & $13$ & $0$ & $2380$ &  & --\\
 & $29$ & $0$ & $25260$ &  & ss\\
 & $31$ & $-5995$ & $36779$ &  & ord\\
 & $61$ & $-10022$ & $240786$ &  & ord\\
\hline
$(13,13,4,3,0)$ & $7$ & $0$ & $400$ &  & --\\
 & $11$ & $33$ & $1431$ &  & --\\
 & $13$ & $0$ & $2380$ &  & --\\
 & $29$ & $0$ & $25260$ &  & ss\\
 & $31$ & $2436$ & $28348$ &  & ord\\
 & $61$ & $15270$ & $215494$ &  & ord\\
\hline
$(13,8,4,4,0)$ & $7$ & $-14$ & $414$ &  & --\\
 & $11$ & $44$ & $1420$ &  & --\\
 & $13$ & $26$ & $2354$ &  & --\\
 & $29$ & $0$ & $25260$ &  & ss\\
 & $31$ & $1524$ & $29260$ &  & ord\\
 & $61$ & $6310$ & $224454$ &  & ord\\
\hline
$(13,8,4,1,1)$ & $7$ & $91$ & $309$ &  & --\\
 & $11$ & $0$ & $1464$ &  & --\\
 & $13$ & $143$ & $2237$ &  & --\\
 & $29$ & $0$ & $25260$ &  & ss\\
 & $31$ & $987$ & $29797$ &  & ord\\
 & $61$ & $7549$ & $223215$ &  & ord\\
\hline
$(8,4,3,3,1)$ & $7$ & $0$ & $400$ &  & --\\
 & $11$ & $0$ & $1464$ &  & --\\
 & $13$ & $0$ & $2380$ &  & --\\
 & $29$ & $0$ & $25260$ &  & ss\\
 & $31$ & $-1682$ & $32466$ &  & ord\\
 & $61$ & $4268$ & $226496$ &  & ord\\
\hline
$(34,34,7,1,0)$ & $5$ & $0$ & $156$ &  & --\\
 & $7$ & $182$ & $218$ &  & --\\
 & $11$ & $0$ & $1464$ &  & ss\\
 & $37$ & $-1262$ & $53322$ &  & ord\\
 & $71$ & $0$ & $363024$ &  & ss\\
 & $73$ & $-6194$ & $400614$ &  & ord\\
\hline
$(34,16,10,1,0)$ & $5$ & $0$ & $156$ &  & --\\
 & $7$ & $210$ & $190$ &  & --\\
 & $11$ & $0$ & $1464$ &  & ss\\
 & $37$ & $-2598$ & $54658$ &  & ord\\
 & $71$ & $0$ & $363024$ &  & ss\\
 & $73$ & $-10266$ & $404686$ &  & ord\\
\hline
$(34,16,4,2,0)$ & $5$ & $10$ & $146$ &  & --\\
 & $7$ & $-56$ & $456$ &  & --\\
 & $11$ & $0$ & $1464$ &  & ss\\
 & $13$ & $-442$ & $2822$ &  & --\\
 & $37$ & $-14$ & $52074$ &  & ord\\
\hline
$(34,16,2,1,1)$ & $5$ & $0$ & $156$ &  & --\\
 & $7$ & $182$ & $218$ &  & --\\
 & $11$ & $0$ & $1464$ &  & ss\\
 & $37$ & $600$ & $51460$ &  & ord\\
 & $71$ & $0$ & $363024$ &  & ss\\
 & $73$ & $-11314$ & $405734$ &  & ord\\
\hline
$(34,7,7,2,0)$ & $5$ & $0$ & $156$ &  & --\\
 & $7$ & $7$ & $393$ &  & --\\
 & $11$ & $0$ & $1464$ &  & ss\\
 & $37$ & $3739$ & $48321$ &  & ord\\
 & $71$ & $0$ & $363024$ &  & ss\\
 & $73$ & $9077$ & $385343$ &  & ord\\
\hline
$(16,10,7,2,0)$ & $5$ & $0$ & $156$ &  & --\\
 & $7$ & $-14$ & $414$ &  & --\\
 & $11$ & $0$ & $1464$ &  & ss\\
 & $37$ & $2224$ & $49836$ &  & ord\\
 & $71$ & $0$ & $363024$ &  & ss\\
 & $73$ & $-8254$ & $402674$ &  & ord\\
\hline
$(16,7,2,2,1)$ & $5$ & $0$ & $156$ &  & --\\
 & $7$ & $7$ & $393$ &  & --\\
 & $11$ & $0$ & $1464$ &  & ss\\
 & $37$ & $-633$ & $52693$ &  & ord\\
 & $71$ & $0$ & $363024$ &  & ss\\
 & $73$ & $-1179$ & $395599$ &  & ord\\
\hline
$(38,38,3,2,0)$ & $3$ & $0$ & $40$ &  & --\\
 & $7$ & $0$ & $400$ &  & --\\
 & $11$ & $-22$ & $1486$ &  & --\\
 & $41$ & $11232$ & $59412$ &  & ord\\
 & $79$ & $0$ & $499360$ &  & ss\\
 & $241$ & $-37368$ & $14093212$ &  & ord\\
\hline
$(38,8,6,2,0)$ & $3$ & $0$ & $40$ &  & --\\
 & $7$ & $0$ & $400$ &  & --\\
 & $11$ & $88$ & $1376$ &  & --\\
 & $41$ & $5138$ & $65506$ &  & ord\\
 & $79$ & $0$ & $499360$ &  & ss\\
 & $241$ & $-69550$ & $14125394$ &  & ord\\
\hline
$(18,6,6,3,0)$ & $3$ & $0$ & $40$ &  & --\\
 & $7$ & $0$ & $400$ &  & --\\
 & $11$ & $44$ & $1420$ &  & --\\
 & $41$ & $4504$ & $66140$ &  & ord\\
 & $79$ & $0$ & $499360$ &  & ss\\
 & $241$ & $8776$ & $14047068$ &  & ord\\
\hline
$(40,12,12,1,0)$ & $5$ & $0$ & $156$ &  & ss\\
 & $11$ & $0$ & $1464$ &  & --\\
 & $13$ & $26$ & $2354$ &  & --\\
 & $41$ & $0$ & $70644$ &  & ss\\
 & $43$ & $2148$ & $79252$ &  & ord\\
 & $127$ & $33328$ & $2031312$ &  & ord\\
\hline
$(40,5,4,4,0)$ & $5$ & $0$ & $156$ &  & ss\\
 & $11$ & $0$ & $1464$ &  & --\\
 & $13$ & $0$ & $2380$ &  & --\\
 & $41$ & $0$ & $70644$ &  & ss\\
 & $43$ & $-1616$ & $83016$ &  & ord\\
 & $127$ & $-32896$ & $2097536$ &  & ord\\
\hline
$(40,5,4,1,1)$ & $5$ & $0$ & $156$ &  & ss\\
 & $11$ & $0$ & $1464$ &  & --\\
 & $13$ & $0$ & $2380$ &  & --\\
 & $41$ & $0$ & $70644$ &  & ss\\
 & $43$ & $-4275$ & $85675$ &  & ord\\
 & $127$ & $39246$ & $2025394$ &  & ord\\
\hline
$(19,19,12,1,0)$ & $5$ & $0$ & $156$ &  & ss\\
 & $11$ & $0$ & $1464$ &  & --\\
 & $13$ & $65$ & $2315$ &  & --\\
 & $17$ & $0$ & $5220$ &  & ss\\
 & $43$ & $-777$ & $82177$ &  & ord\\
\hline
$(19,5,5,4,0)$ & $5$ & $0$ & $156$ &  & ss\\
 & $11$ & $0$ & $1464$ &  & --\\
 & $13$ & $0$ & $2380$ &  & --\\
 & $41$ & $0$ & $70644$ &  & ss\\
 & $43$ & $837$ & $80563$ &  & ord\\
 & $127$ & $-30108$ & $2094748$ &  & ord\\
\hline
$(43,7,3,1,1)$ & $2$ & $0$ & $15$ &  & --\\
 & $7$ & $0$ & $400$ &  & --\\
 & $11$ & $0$ & $1464$ &  & --\\
 & $89$ & $0$ & $712980$ &  & ss\\
 & $181$ & $11159$ & $5951525$ &  & ord\\
 & $271$ & $27083$ & $19949141$ &  & ord\\
\hline
$(46,46,6,1,0)$ & $5$ & $0$ & $156$ &  & --\\
 & $7$ & $-14$ & $414$ &  & --\\
 & $11$ & $0$ & $1464$ &  & --\\
 & $47$ & $0$ & $106080$ &  & ss\\
 & $97$ & $9708$ & $912472$ &  & ord\\
 & $193$ & $-92076$ & $7318576$ &  & ord\\
\hline
$(46,14,10,1,0)$ & $5$ & $0$ & $156$ &  & --\\
 & $7$ & $-14$ & $414$ &  & --\\
 & $11$ & $0$ & $1464$ &  & --\\
 & $47$ & $0$ & $106080$ &  & ss\\
 & $97$ & $26648$ & $895532$ &  & ord\\
 & $193$ & $40824$ & $7185676$ &  & ord\\
\hline
$(46,14,4,2,0)$ & $5$ & $30$ & $126$ &  & --\\
 & $7$ & $-56$ & $456$ &  & --\\
 & $11$ & $0$ & $1464$ &  & --\\
 & $47$ & $0$ & $106080$ &  & ss\\
 & $97$ & $14582$ & $907598$ &  & ord\\
 & $193$ & $7342$ & $7219158$ &  & ord\\
\hline
$(46,14,2,1,1)$ & $5$ & $0$ & $156$ &  & --\\
 & $7$ & $7$ & $393$ &  & --\\
 & $11$ & $0$ & $1464$ &  & --\\
 & $47$ & $0$ & $106080$ &  & ss\\
 & $97$ & $-15411$ & $937591$ &  & ord\\
 & $193$ & $-122077$ & $7348577$ &  & ord\\
\hline
$(22,14,14,1,0)$ & $5$ & $0$ & $156$ &  & --\\
 & $7$ & $-28$ & $428$ &  & --\\
 & $11$ & $0$ & $1464$ &  & --\\
 & $47$ & $0$ & $106080$ &  & ss\\
 & $97$ & $35182$ & $886998$ &  & ord\\
 & $193$ & $-3550$ & $7230050$ &  & ord\\
\hline
$(52,25,7,1,0)$ & $5$ & $0$ & $156$ &  & ss\\
 & $7$ & $91$ & $309$ &  & --\\
 & $11$ & $0$ & $1464$ &  & ss\\
 & $53$ & $0$ & $151740$ &  & ss\\
 & $109$ & $-3013$ & $1310033$ &  & ord\\
 & $163$ & $-18998$ & $4376478$ &  & ord\\
\hline
$(58,28,3,2,0)$ & $7$ & $0$ & $400$ &  & --\\
 & $11$ & $-22$ & $1486$ &  & --\\
 & $13$ & $0$ & $2380$ &  & --\\
 & $59$ & $0$ & $208920$ &  & ss\\
 & $61$ & $3402$ & $227362$ &  & ord\\
 & $181$ & $-7050$ & $5969734$ &  & ord\\
\hline
$(58,18,8,1,0)$ & $7$ & $-28$ & $428$ &  & --\\
 & $11$ & $0$ & $1464$ &  & --\\
 & $13$ & $130$ & $2250$ &  & --\\
 & $59$ & $0$ & $208920$ &  & ss\\
 & $61$ & $4684$ & $226080$ &  & ord\\
 & $181$ & $107016$ & $5855668$ &  & ord\\
\hline
$(58,13,10,1,0)$ & $7$ & $182$ & $218$ &  & --\\
 & $11$ & $0$ & $1464$ &  & --\\
 & $13$ & $598$ & $1782$ &  & --\\
 & $59$ & $0$ & $208920$ &  & ss\\
 & $61$ & $22276$ & $208488$ &  & ord\\
 & $181$ & $113440$ & $5849244$ &  & ord\\
\hline
$(58,13,4,2,0)$ & $7$ & $-14$ & $414$ &  & --\\
 & $11$ & $44$ & $1420$ &  & --\\
 & $13$ & $-130$ & $2510$ &  & --\\
 & $59$ & $0$ & $208920$ &  & ss\\
 & $61$ & $5214$ & $225550$ &  & ord\\
 & $181$ & $-61030$ & $6023714$ &  & ord\\
\hline
$(58,13,2,1,1)$ & $7$ & $91$ & $309$ &  & --\\
 & $11$ & $0$ & $1464$ &  & --\\
 & $13$ & $325$ & $2055$ &  & --\\
 & $59$ & $0$ & $208920$ &  & ss\\
 & $61$ & $9283$ & $221481$ &  & ord\\
 & $181$ & $20803$ & $5941881$ &  & ord\\
\hline
$(58,10,3,3,0)$ & $7$ & $0$ & $400$ &  & --\\
 & $11$ & $33$ & $1431$ &  & --\\
 & $13$ & $0$ & $2380$ &  & --\\
 & $59$ & $0$ & $208920$ &  & ss\\
 & $61$ & $17785$ & $212979$ &  & ord\\
 & $181$ & $-5609$ & $5968293$ &  & ord\\
\hline
$(58,3,3,2,1)$ & $7$ & $0$ & $400$ &  & --\\
 & $11$ & $0$ & $1464$ &  & --\\
 & $13$ & $0$ & $2380$ &  & --\\
 & $59$ & $0$ & $208920$ &  & ss\\
 & $61$ & $4914$ & $225850$ &  & ord\\
 & $181$ & $686$ & $5961998$ &  & ord\\
\hline
$(28,18,10,1,0)$ & $7$ & $-14$ & $414$ &  & --\\
 & $11$ & $0$ & $1464$ &  & --\\
 & $13$ & $-130$ & $2510$ &  & --\\
 & $59$ & $0$ & $208920$ &  & ss\\
 & $61$ & $3316$ & $227448$ &  & ord\\
 & $181$ & $78580$ & $5884104$ &  & ord\\
\hline
$(28,18,4,2,0)$ & $7$ & $-56$ & $456$ &  & --\\
 & $11$ & $88$ & $1376$ &  & --\\
 & $13$ & $-442$ & $2822$ &  & --\\
 & $59$ & $0$ & $208920$ &  & ss\\
 & $61$ & $1766$ & $228998$ &  & ord\\
 & $181$ & $-24074$ & $5986758$ &  & ord\\
\hline
$(28,18,2,1,1)$ & $7$ & $7$ & $393$ &  & --\\
 & $11$ & $0$ & $1464$ &  & --\\
 & $13$ & $-143$ & $2523$ &  & --\\
 & $59$ & $0$ & $208920$ &  & ss\\
 & $61$ & $-7359$ & $238123$ &  & ord\\
 & $181$ & $14891$ & $5947793$ &  & ord\\
\hline
$(18,18,13,1,0)$ & $7$ & $0$ & $400$ &  & --\\
 & $11$ & $0$ & $1464$ &  & --\\
 & $13$ & $-156$ & $2536$ &  & --\\
 & $59$ & $0$ & $208920$ &  & ss\\
 & $61$ & $-1590$ & $232354$ &  & ord\\
 & $181$ & $72390$ & $5890294$ &  & ord\\
\hline
$(18,10,4,3,0)$ & $7$ & $0$ & $400$ &  & --\\
 & $11$ & $44$ & $1420$ &  & --\\
 & $13$ & $0$ & $2380$ &  & --\\
 & $59$ & $0$ & $208920$ &  & ss\\
 & $61$ & $4408$ & $226356$ &  & ord\\
 & $181$ & $61580$ & $5901104$ &  & ord\\
\hline
$(18,10,3,1,1)$ & $7$ & $0$ & $400$ &  & --\\
 & $11$ & $0$ & $1464$ &  & --\\
 & $13$ & $0$ & $2380$ &  & --\\
 & $59$ & $0$ & $208920$ &  & ss\\
 & $61$ & $-2476$ & $233240$ &  & ord\\
 & $181$ & $-9200$ & $5971884$ &  & ord\\
\hline
$(18,4,3,2,1)$ & $7$ & $0$ & $400$ &  & --\\
 & $11$ & $0$ & $1464$ &  & --\\
 & $13$ & $0$ & $2380$ &  & --\\
 & $59$ & $0$ & $208920$ &  & ss\\
 & $61$ & $4408$ & $226356$ &  & ord\\
 & $181$ & $29648$ & $5933036$ &  & ord\\
\hline
$(13,10,8,2,0)$ & $7$ & $-28$ & $428$ &  & --\\
 & $11$ & $44$ & $1420$ &  & --\\
 & $13$ & $130$ & $2250$ &  & --\\
 & $59$ & $0$ & $208920$ &  & ss\\
 & $61$ & $4878$ & $225886$ &  & ord\\
 & $181$ & $13176$ & $5949508$ &  & ord\\
\hline
$(13,8,2,2,1)$ & $7$ & $0$ & $400$ &  & --\\
 & $11$ & $0$ & $1464$ &  & --\\
 & $13$ & $-156$ & $2536$ &  & --\\
 & $59$ & $0$ & $208920$ &  & ss\\
 & $61$ & $547$ & $230217$ &  & ord\\
 & $181$ & $-11243$ & $5973927$ &  & ord\\
\hline
$(31,20,9,1,0)$ & $5$ & $0$ & $156$ &  & --\\
 & $7$ & $0$ & $400$ &  & --\\
 & $13$ & $0$ & $2380$ &  & --\\
 & $67$ & $-3465$ & $308785$ &  & ord\\
 & $131$ & $0$ & $2265384$ &  & ss\\
 & $199$ & $-29733$ & $7950133$ &  & ord\\
\hline
$(68,5,5,3,0)$ & $3$ & $0$ & $40$ &  & --\\
 & $11$ & $0$ & $1464$ &  & --\\
 & $13$ & $0$ & $2380$ &  & --\\
 & $71$ & $2054$ & $360970$ &  & ord\\
 & $139$ & $0$ & $2705080$ &  & ss\\
 & $211$ & $-159350$ & $9598014$ &  & ord\\
\hline
$(33,12,3,3,0)$ & $3$ & $0$ & $40$ &  & --\\
 & $11$ & $33$ & $1431$ &  & --\\
 & $13$ & $0$ & $2380$ &  & --\\
 & $71$ & $-4994$ & $368018$ &  & ord\\
 & $139$ & $0$ & $2705080$ &  & ss\\
 & $211$ & $-15207$ & $9453871$ &  & ord\\
\hline
$(70,34,6,1,0)$ & $5$ & $0$ & $156$ &  & --\\
 & $7$ & $-14$ & $414$ &  & --\\
 & $11$ & $0$ & $1464$ &  & --\\
 & $71$ & $0$ & $363024$ &  & ss\\
 & $73$ & $5080$ & $389340$ &  & ord\\
 & $433$ & $-109020$ & $81479680$ &  & ord\\
\hline
$(70,22,7,1,0)$ & $5$ & $0$ & $156$ &  & --\\
 & $7$ & $182$ & $218$ &  & --\\
 & $11$ & $0$ & $1464$ &  & --\\
 & $71$ & $0$ & $363024$ &  & ss\\
 & $73$ & $-236$ & $394656$ &  & ord\\
 & $433$ & $52156$ & $81318504$ &  & ord\\
\hline
$(70,7,6,2,0)$ & $5$ & $0$ & $156$ &  & --\\
 & $7$ & $-28$ & $428$ &  & --\\
 & $11$ & $0$ & $1464$ &  & --\\
 & $71$ & $0$ & $363024$ &  & ss\\
 & $73$ & $-1276$ & $395696$ &  & ord\\
 & $433$ & $-63316$ & $81433976$ &  & ord\\
\hline
$(76,11,11,1,0)$ & $5$ & $0$ & $156$ &  & --\\
 & $7$ & $0$ & $400$ &  & --\\
 & $11$ & $0$ & $1464$ &  & ss\\
 & $17$ & $0$ & $5220$ &  & ss\\
 & $79$ & $-10175$ & $509535$ &  & ord\\
\hline
$(82,82,5,1,0)$ & $5$ & $0$ & $156$ &  & --\\
 & $11$ & $0$ & $1464$ &  & --\\
 & $13$ & $0$ & $2380$ &  & --\\
 & $83$ & $0$ & $578760$ &  & ss\\
 & $337$ & $-199484$ & $38586144$ &  & ord\\
 & $421$ & $-479446$ & $75275570$ &  & ord\\
\hline
$(82,12,10,1,0)$ & $5$ & $0$ & $156$ &  & --\\
 & $11$ & $0$ & $1464$ &  & --\\
 & $13$ & $104$ & $2276$ &  & --\\
 & $17$ & $0$ & $5220$ &  & --\\
 & $337$ & $-146292$ & $38532952$ &  & ord\\
\hline
$(82,12,4,2,0)$ & $5$ & $10$ & $146$ &  & --\\
 & $11$ & $0$ & $1464$ &  & --\\
 & $13$ & $78$ & $2302$ &  & --\\
 & $83$ & $0$ & $578760$ &  & ss\\
 & $337$ & $58886$ & $38327774$ &  & ord\\
 & $421$ & $-32834$ & $74828958$ &  & ord\\
\hline
$(82,12,2,1,1)$ & $5$ & $0$ & $156$ &  & --\\
 & $11$ & $0$ & $1464$ &  & --\\
 & $13$ & $-91$ & $2471$ &  & --\\
 & $83$ & $0$ & $578760$ &  & ss\\
 & $337$ & $-30981$ & $38417641$ &  & ord\\
 & $421$ & $8079$ & $74788045$ &  & ord\\
\hline
$(40,10,5,2,0)$ & $5$ & $0$ & $156$ &  & --\\
 & $11$ & $0$ & $1464$ &  & --\\
 & $13$ & $0$ & $2380$ &  & --\\
 & $83$ & $0$ & $578760$ &  & ss\\
 & $337$ & $57588$ & $38329072$ &  & ord\\
 & $421$ & $-134478$ & $74930602$ &  & ord\\
\hline
$(40,5,2,2,1)$ & $5$ & $0$ & $156$ &  & --\\
 & $11$ & $0$ & $1464$ &  & --\\
 & $13$ & $0$ & $2380$ &  & --\\
 & $83$ & $0$ & $578760$ &  & ss\\
 & $337$ & $77130$ & $38309530$ &  & ord\\
 & $421$ & $49539$ & $74746585$ &  & ord\\
\hline
$(26,19,10,1,0)$ & $5$ & $0$ & $156$ &  & --\\
 & $11$ & $0$ & $1464$ &  & --\\
 & $13$ & $-91$ & $2471$ &  & --\\
 & $83$ & $0$ & $578760$ &  & ss\\
 & $337$ & $-26051$ & $38412711$ &  & ord\\
 & $421$ & $-40602$ & $74836726$ &  & ord\\
\hline
$(26,19,4,2,0)$ & $5$ & $0$ & $156$ &  & --\\
 & $11$ & $0$ & $1464$ &  & --\\
 & $13$ & $-182$ & $2562$ &  & --\\
 & $83$ & $0$ & $578760$ &  & ss\\
 & $337$ & $-3974$ & $38390634$ &  & ord\\
 & $421$ & $-61020$ & $74857144$ &  & ord\\
\hline
$(26,19,2,1,1)$ & $5$ & $0$ & $156$ &  & --\\
 & $11$ & $0$ & $1464$ &  & --\\
 & $13$ & $-65$ & $2445$ &  & --\\
 & $83$ & $0$ & $578760$ &  & ss\\
 & $337$ & $-11052$ & $38397712$ &  & ord\\
 & $421$ & $8920$ & $74787204$ &  & ord\\
\hline
$(88,16,8,1,0)$ & $7$ & $-14$ & $414$ &  & --\\
 & $11$ & $0$ & $1464$ &  & --\\
 & $13$ & $26$ & $2354$ &  & --\\
 & $89$ & $0$ & $712980$ &  & ss\\
 & $181$ & $31960$ & $5930724$ &  & ord\\
 & $271$ & $-40008$ & $20016232$ &  & ord\\
\hline
$(43,28,7,1,0)$ & $7$ & $91$ & $309$ &  & --\\
 & $11$ & $0$ & $1464$ &  & --\\
 & $13$ & $143$ & $2237$ &  & --\\
 & $89$ & $0$ & $712980$ &  & ss\\
 & $181$ & $19139$ & $5943545$ &  & ord\\
 & $271$ & $19411$ & $19956813$ &  & ord\\
\hline
$(43,7,4,3,0)$ & $7$ & $0$ & $400$ &  & --\\
 & $11$ & $0$ & $1464$ &  & --\\
 & $13$ & $0$ & $2380$ &  & --\\
 & $89$ & $0$ & $712980$ &  & ss\\
 & $181$ & $17610$ & $5945074$ &  & ord\\
 & $271$ & $48558$ & $19927666$ &  & ord\\
\hline
$(94,30,6,1,0)$ & $5$ & $0$ & $156$ &  & --\\
 & $7$ & $-28$ & $428$ &  & --\\
 & $11$ & $0$ & $1464$ &  & --\\
 & $97$ & $8606$ & $913574$ &  & ord\\
 & $191$ & $0$ & $7004544$ &  & ss\\
 & $193$ & $23154$ & $7203346$ &  & ord\\
\hline
$(98,23,3,2,0)$ & $3$ & $0$ & $40$ &  & --\\
 & $7$ & $0$ & $400$ &  & --\\
 & $11$ & $33$ & $1431$ &  & --\\
 & $13$ & $0$ & $2380$ &  & --\\
 & $101$ & $12059$ & $1028545$ &  & ord\\
\hline
$(108,9,3,3,0)$ & $3$ & $0$ & $40$ &  & --\\
 & $7$ & $0$ & $400$ &  & ss\\
 & $13$ & $0$ & $2380$ &  & ss\\
 & $109$ & $0$ & $1307020$ &  & ss\\
 & $331$ & $20203$ & $36354381$ &  & ord\\
 & $661$ & $83515$ & $289158849$ &  & ord\\
\hline
$(118,28,6,1,0)$ & $7$ & $-14$ & $414$ &  & --\\
 & $11$ & $0$ & $1464$ &  & --\\
 & $13$ & $-130$ & $2510$ &  & --\\
 & $239$ & $0$ & $13709280$ &  & ss\\
 & $241$ & $79782$ & $13976062$ &  & ord\\
 & $601$ & $280796$ & $217162808$ &  & ord\\
\hline
$(118,22,3,2,0)$ & $7$ & $0$ & $400$ &  & --\\
 & $11$ & $44$ & $1420$ &  & --\\
 & $13$ & $0$ & $2380$ &  & --\\
 & $17$ & $0$ & $5220$ &  & --\\
 & $241$ & $-59132$ & $14114976$ &  & ord\\
\hline
$(118,6,4,3,0)$ & $7$ & $0$ & $400$ &  & --\\
 & $11$ & $44$ & $1420$ &  & --\\
 & $13$ & $0$ & $2380$ &  & --\\
 & $239$ & $0$ & $13709280$ &  & ss\\
 & $241$ & $-21096$ & $14076940$ &  & ord\\
 & $601$ & $53108$ & $217390496$ &  & ord\\
\hline
$(118,6,3,1,1)$ & $7$ & $0$ & $400$ &  & --\\
 & $11$ & $0$ & $1464$ &  & --\\
 & $13$ & $0$ & $2380$ &  & --\\
 & $239$ & $0$ & $13709280$ &  & ss\\
 & $241$ & $28815$ & $14027029$ &  & ord\\
 & $601$ & $-134404$ & $217578008$ &  & ord\\
\hline
$(58,38,6,1,0)$ & $7$ & $-28$ & $428$ &  & --\\
 & $11$ & $0$ & $1464$ &  & --\\
 & $13$ & $26$ & $2354$ &  & --\\
 & $17$ & $0$ & $5220$ &  & --\\
 & $241$ & $25758$ & $14030086$ &  & ord\\
\hline
$(38,22,8,1,0)$ & $7$ & $-28$ & $428$ &  & --\\
 & $11$ & $0$ & $1464$ &  & --\\
 & $13$ & $130$ & $2250$ &  & --\\
 & $239$ & $0$ & $13709280$ &  & ss\\
 & $241$ & $32598$ & $14023246$ &  & ord\\
 & $601$ & $101590$ & $217342014$ &  & ord\\
\hline
$(124,61,5,1,0)$ & $5$ & $0$ & $156$ &  & ss\\
 & $11$ & $0$ & $1464$ &  & --\\
 & $13$ & $0$ & $2380$ &  & --\\
 & $127$ & $-28111$ & $2092751$ &  & ord\\
 & $251$ & $0$ & $15876504$ &  & ss\\
 & $379$ & $188705$ & $54395255$ &  & ord\\
\hline
$(124,19,7,1,0)$ & $5$ & $0$ & $156$ &  & ss\\
 & $11$ & $0$ & $1464$ &  & --\\
 & $13$ & $143$ & $2237$ &  & --\\
 & $127$ & $-18374$ & $2083014$ &  & ord\\
 & $251$ & $0$ & $15876504$ &  & ss\\
 & $379$ & $-11744$ & $54595704$ &  & ord\\
\hline
$(138,8,5,2,0)$ & $3$ & $0$ & $40$ &  & --\\
 & $11$ & $0$ & $1464$ &  & --\\
 & $13$ & $0$ & $2380$ &  & --\\
 & $139$ & $0$ & $2705080$ &  & ss\\
 & $281$ & $-52720$ & $22320004$ &  & ord\\
 & $421$ & $-231474$ & $75027598$ &  & ord\\
\hline
$(68,26,3,2,0)$ & $3$ & $0$ & $40$ &  & --\\
 & $11$ & $44$ & $1420$ &  & --\\
 & $13$ & $0$ & $2380$ &  & --\\
 & $139$ & $0$ & $2705080$ &  & ss\\
 & $281$ & $-32932$ & $22300216$ &  & ord\\
 & $421$ & $-14872$ & $74810996$ &  & ord\\
\hline
$(154,11,10,1,0)$ & $5$ & $0$ & $156$ &  & --\\
 & $7$ & $0$ & $400$ &  & --\\
 & $11$ & $0$ & $1464$ &  & --\\
 & $157$ & $-23629$ & $3918329$ &  & ord\\
 & $311$ & $0$ & $30177264$ &  & ss\\
 & $313$ & $-13807$ & $30776387$ &  & ord\\
\hline
$(154,11,4,2,0)$ & $5$ & $0$ & $156$ &  & --\\
 & $7$ & $0$ & $400$ &  & --\\
 & $11$ & $0$ & $1464$ &  & --\\
 & $157$ & $-80148$ & $3974848$ &  & ord\\
 & $311$ & $0$ & $30177264$ &  & ss\\
 & $313$ & $-30652$ & $30793232$ &  & ord\\
\hline
$(154,11,2,1,1)$ & $5$ & $0$ & $156$ &  & --\\
 & $7$ & $0$ & $400$ &  & --\\
 & $11$ & $0$ & $1464$ &  & --\\
 & $157$ & $-34147$ & $3928847$ &  & ord\\
 & $311$ & $0$ & $30177264$ &  & ss\\
 & $313$ & $-19128$ & $30781708$ &  & ord\\
\hline
$(166,54,5,1,0)$ & $5$ & $0$ & $156$ &  & --\\
 & $11$ & $0$ & $1464$ &  & --\\
 & $13$ & $0$ & $2380$ &  & --\\
 & $167$ & $0$ & $4685520$ &  & ss\\
 & $337$ & $141548$ & $38245112$ &  & ord\\
 & $673$ & $9885$ & $305264935$ &  & ord\\
\hline
{$(166,26,6,1,0)$} & {$5$} & {$0$} & {$156$} &  & {--}\\
 & {$11$} & {$0$} & {$1464$} &  & {--}\\
 & {$13$} & {$26$} & {$2354$} &  & {--}\\
 & {$167$} & {$0$} & {$4685520$} &  & {ss}\\
 & {$337$} & {$97870$} & {$38288790$} &  & {ord}\\
 & {$673$} & {$337682$} & {$304937138$} &  & {ord}\\
\hline
{$(54,40,6,1,0)$} & {$5$} & {$0$} & {$156$} &  & {--}\\
 & {$11$} & {$0$} & {$1464$} &  & {--}\\
 & {$13$} & {$-182$} & {$2562$} &  & {--}\\
 & {$167$} & {$0$} & {$4685520$} &  & {ss}\\
 & {$337$} & {$60562$} & {$38326098$} &  & {ord}\\
 & {$673$} & {$328648$} & {$304946172$} &  & {ord}\\
\hline
$(178,18,7,1,0)$ & $7$ & $7$ & $393$ &  & --\\
 & $11$ & $0$ & $1464$ &  & --\\
 & $13$ & $-91$ & $2471$ &  & --\\
 & $17$ & $0$ & $5220$ &  & --\\
 & $181$ & $5807$ & $5956877$ &  & ord\\
\hline
{$(43,34,3,2,0)$} & {$7$} & {$0$} & {$400$} &  & {--}\\
 & {$11$} & {$0$} & {$1464$} &  & {--}\\
 & {$13$} & {$0$} & {$2380$} &  & {--}\\
 & {$179$} & {$0$} & {$5767560$} &  & {ss}\\
 & {$181$} & {$-3154$} & {$5965838$} &  & {ord}\\
 & {$541$} & {$-30685$} & {$158664329$} &  & {ord}\\
\hline
{$(97,20,7,1,0)$} & {$5$} & {$0$} & {$156$} &  & {--}\\
 & {$7$} & {$7$} & {$393$} &  & {--}\\
 & {$13$} & {$65$} & {$2315$} &  & {--}\\
 & {$197$} & {$0$} & {$7684380$} &  & {ss}\\
 & {$199$} & {$14478$} & {$7905922$} &  & {ord}\\
 & {$397$} & {$-130077$} & {$62858857$} &  & {ord}\\
\hline
{$(103,68,5,1,0)$} & {$11$} & {$0$} & {$1464$} &  & {--}\\
 & {$13$} & {$0$} & {$2380$} &  & {--}\\
 & {$17$} & {$0$} & {$5220$} &  & {--}\\
 & {$19$} & {$0$} & {$7240$} &  & {--}\\
 & {$211$} & {$54110$} & {$9384554$} &  & {ord}\\
\hline
{$(33,13,12,1,0)$} & {$11$} & {$0$} & {$1464$} &  & {--}\\
 & {$13$} & {$0$} & {$2380$} &  & {--}\\
 & {$17$} & {$0$} & {$5220$} &  & {--}\\
 & {$19$} & {$0$} & {$7240$} &  & {--}\\
 & {$211$} & {$5042$} & {$9433622$} &  & {ord}\\
\hline
{$(214,25,6,1,0)$} & {$5$} & {$0$} & {$156$} &  & {--}\\
 & {$7$} & {$7$} & {$393$} &  & {--}\\
 & {$11$} & {$0$} & {$1464$} &  & {--}\\
 & {$13$} & {$-91$} & {$2471$} &  & {--}\\
 & {$433$} & {$-20374$} & {$81391034$} &  & {ord}\\
\hline
{$(218,20,3,2,0)$} & {$3$} & {$0$} & {$40$} &  & {--}\\
 & {$7$} & {$0$} & {$400$} &  & {--}\\
 & {$13$} & {$0$} & {$2380$} &  & {--}\\
 & {$17$} & {$0$} & {$5220$} &  & {--}\\
 & {$661$} & {$10124$} & {$289232240$} &  & {ord}\\
\hline
{$(238,14,8,1,0)$} & {$7$} & {$-28$} & {$428$} &  & {--}\\
 & {$11$} & {$0$} & {$1464$} &  & {--}\\
 & {$13$} & {$130$} & {$2250$} &  & {--}\\
 & {$17$} & {$0$} & {$5220$} &  & {--}\\
 & {$241$} & {$-43090$} & {$14098934$} &  & {ord}\\
\hline
{$(86,31,6,1,0)$} & {$5$} & {$0$} & {$156$} &  & {--}\\
 & {$7$} & {$0$} & {$400$} &  & {--}\\
 & {$13$} & {$-156$} & {$2536$} &  & {--}\\
 & {$17$} & {$0$} & {$5220$} &  & {--}\\
 & {$1321$} & {$-139020$} & {$2307084544$} &  & {ord}\\
\hline
{$(292,47,5,1,0)$} & {$5$} & {$0$} & {$156$} &  & {ss}\\
 & {$11$} & {$0$} & {$1464$} &  & {--}\\
 & {$13$} & {$0$} & {$2380$} &  & {--}\\
 & {$17$} & {$0$} & {$5220$} &  & {ss}\\
 & {$883$} & {$251621$} & {$688994339$} &  & {ord}\\
\hline
{$(310,24,6,1,0)$} & {$5$} & {$0$} & {$156$} &  & {--}\\
 & {$7$} & {$-28$} & {$428$} &  & {--}\\
 & {$11$} & {$0$} & {$1464$} &  & {--}\\
 & {$17$} & {$0$} & {$5220$} &  & {--}\\
 & {$313$} & {$-90322$} & {$30852902$} &  & {ord}\\
\hline
{$(108,13,9,1,0)$} & {$7$} & {$0$} & {$400$} &  & {--}\\
 & {$13$} & {$0$} & {$2380$} &  & {--}\\
 & {$17$} & {$0$} & {$5220$} &  & {--}\\
 & {$19$} & {$0$} & {$7240$} &  & {--}\\
 & {$331$} & {$-49340$} & {$36423924$} &  & {ord}\\
\hline
{$(334,46,5,1,0)$} & {$5$} & {$0$} & {$156$} &  & {--}\\
 & {$11$} & {$0$} & {$1464$} &  & {--}\\
 & {$13$} & {$0$} & {$2380$} &  & {--}\\
 & {$17$} & {$0$} & {$5220$} &  & {--}\\
 & {$337$} & {$-18292$} & {$38404952$} &  & {ord}\\
\hline
{$(340,17,7,1,0)$} & {$5$} & {$0$} & {$156$} &  & {--}\\
 & {$7$} & {$0$} & {$400$} &  & {--}\\
 & {$11$} & {$0$} & {$1464$} &  & {--}\\
 & {$13$} & {$0$} & {$2380$} &  & {--}\\
 & {$2053$} & {$2304681$} & {$8654915059$} &  & {ord}\\
\hline
{$(187,52,5,1,0)$} & {$5$} & {$0$} & {$156$} &  & {ss}\\
 & {$11$} & {$0$} & {$1464$} &  & {--}\\
 & {$13$} & {$0$} & {$2380$} &  & {--}\\
 & {$17$} & {$0$} & {$5220$} &  & {ss}\\
 & {$379$} & {$-106569$} & {$54690529$} &  & {ord}\\
\hline
{$(418,19,3,2,0)$} & {$11$} & {$0$} & {$1464$} &  & {--}\\
 & {$13$} & {$0$} & {$2380$} &  & {--}\\
 & {$17$} & {$0$} & {$5220$} &  & {--}\\
 & {$19$} & {$0$} & {$7240$} &  & {--}\\
 & {$421$} & {$97764$} & {$74698360$} &  & {ord}\\
\hline
{$(138,58,5,1,0)$} & {$11$} & {$0$} & {$1464$} &  & {--}\\
 & {$13$} & {$0$} & {$2380$} &  & {--}\\
 & {$17$} & {$0$} & {$5220$} &  & {--}\\
 & {$19$} & {$0$} & {$7240$} &  & {--}\\
 & {$421$} & {$-39860$} & {$74835984$} &  & {ord}\\
\hline
{$(229,12,9,1,0)$} & {$5$} & {$0$} & {$156$} &  & {--}\\
 & {$13$} & {$0$} & {$2380$} &  & {--}\\
 & {$17$} & {$0$} & {$5220$} &  & {ss}\\
 & {$19$} & {$0$} & {$7240$} &  & {--}\\
 & {$463$} & {$17171$} & {$99450509$} &  & {ord}\\
\hline
{$(89,76,5,1,0)$} & {$5$} & {$0$} & {$156$} &  & {--}\\
 & {$11$} & {$0$} & {$1464$} &  & {--}\\
 & {$17$} & {$0$} & {$5220$} &  & {ss}\\
 & {$19$} & {$0$} & {$7240$} &  & {--}\\
 & {$547$} & {$132834$} & {$163834246$} &  & {ord}\\
\end{longtable}
\end{center}

\begin{any}
The identity $\#X(\F_p)=1+p+p^2+p^3-a_p$ holds at all {$806$} primes. For the quintic it gives $\#X(\F_{11})=1925$ and $\#X(\F_{31})=47425$, as in Subsection~\ref{sec:defect-sub}. The Newton polygon behaves as Corollary~\ref{cor:slopes} predicts. Of the {$806$} primes:
\begin{enumerate}[label=\textup{(\roman*)}]
\item {$253$} are ordinary. These are exactly the primes $p\equiv1\pmod m$, and their slopes $0,1^{h^{2,1}},2^{h^{2,1}},3$ are the degrees $\qd$.
\item {$163$} are supersingular, with all slopes $\frac32$.
\item {$390$} are neither. Their slopes are the averages of $\qd$ over the Frobenius cycles.
\end{enumerate}
Every prime with $p^\nu\equiv-1\pmod m$ for some $\nu$ is supersingular \cite{ShiodaKatsura79}.

\begin{remark}
 The converse fails because $X$ needs only the $G_w$-invariant lines of the Fermat cover $F$, those indexed by $\cR(\bk)$, to be supersingular, whereas $p^\nu\equiv-1\pmod m$ is the condition for all lines of $F$. We computed the slopes of Corollary~\ref{cor:slopes} at every prime $p<200$, $p\nmid m$, for all $14$ K3 and $141$ Calabi--Yau models. For all K3 models and for $136$  the Calabi--Yau models, the supersingular primes are exactly those with $p^\nu\equiv-1\pmod m$. For remaining five Calabi--Yau models that we studied (Table~\ref{tab:diagCY3-ss-extra}) there are further supersingular primes. At each of these primes, every Frobenius cycle of every orbit has average degree $\frac32$, although no power of $p$ is $-1$ modulo $m$. For the five models of Table~\ref{tab:diagCY3-ss-extra} the primes listed there must be added.
\end{remark}
\begin{table}[ht]
\centering
\caption{Supersingular primes $p<200$ with no $\nu$ such that $p^\nu\equiv-1\pmod m$.}\label{tab:diagCY3-ss-extra}
\begin{tabular}{|l|r|>{\raggedright\arraybackslash}p{0.6\textwidth}|}
\hline
$\bk$ & $m$ & further supersingular primes $p<200$\\
\hline
$(8,3,3,2,2)$ & $20$ & $3$, $7$, $23$, $43$, $47$, $67$, $83$, $103$, $107$, $127$, $163$, $167$\\
$(8,4,3,3,1)$ & $30$ & $17$, $23$, $47$, $53$, $83$, $107$, $113$, $137$, $167$, $173$, $197$\\
$(58,3,3,2,1)$ & $60$ & $23$, $47$, $83$, $107$, $167$\\
$(76,11,11,1,0)$ & $78$ & $11$, $41$, $59$, $71$, $89$, $137$, $149$, $167$, $197$\\
$(108,9,3,3,0)$ & $110$ & $7$, $13$, $17$, $73$, $83$, $107$, $127$, $167$, $173$, $193$\\
\hline
\end{tabular}
\end{table}

\begin{remark}
In the conformal field theory, the condition $p^\nu\equiv-1\pmod m$ says that a power of $\Frob_p$ acts on the labels as charge conjugation $\ba\mapsto-\ba$, which sends $\qd$ to $d-\qd$. Every Frobenius orbit then has average charge $\frac d2$. This condition sees the full Fermat cover, so it depends only on $m$. By Corollary~\ref{cor:slopes}, supersingularity only requires that every Frobenius orbit of the projected spectrum $\cR(\bk)$ has average charge $\frac d2$. At the primes listed in Table~\ref{tab:diagCY3-ss-extra}, no power of $\Frob_p$ acts as charge conjugation on $\cR(\bk)$, and the charges balance by averaging around each orbit instead. This means that supersingular primes can be read off directly from the Gepner spectrum, while the those additionally studied by Shioda--Katsura \cite{ShiodaKatsura79} are the special case in which charge conjugation lies in the decomposition group.
\end{remark}

\end{any}

\begin{center}
\begin{longtable}{|r|r|>{\raggedright\arraybackslash}p{0.7\textwidth}|}
\caption{Primes $p<200$, $p\nmid m$, with $p^\nu\equiv-1\pmod m$ for some $\nu$, for each degree $m$ that occurs, with the number of models of that degree.}\label{tab:diagCY3-ss}\\
\hline
$m$ & Models & Primes $p<200$ with $p^\nu\equiv-1\pmod m$\\
\hline
\endfirsthead
\hline
$m$ & Models & Primes $p<200$ with $p^\nu\equiv-1\pmod m$\\
\hline
\endhead
\hline
\endfoot
$5$ & $1$ & $2$, $3$, $7$, $13$, $17$, $19$, $23$, $29$, $37$, $43$, $47$, $53$, $59$, $67$, $73$, $79$, $83$, $89$, $97$, $103$, $107$, $109$, $113$, $127$, $137$, $139$, $149$, $157$, $163$, $167$, $173$, $179$, $193$, $197$, $199$\\
$6$ & $1$ & $5$, $11$, $17$, $23$, $29$, $41$, $47$, $53$, $59$, $71$, $83$, $89$, $101$, $107$, $113$, $131$, $137$, $149$, $167$, $173$, $179$, $191$, $197$\\
$8$ & $2$ & $7$, $23$, $31$, $47$, $71$, $79$, $103$, $127$, $151$, $167$, $191$, $199$\\
$9$ & $1$ & $2$, $5$, $11$, $17$, $23$, $29$, $41$, $47$, $53$, $59$, $71$, $83$, $89$, $101$, $107$, $113$, $131$, $137$, $149$, $167$, $173$, $179$, $191$, $197$\\
$10$ & $1$ & $3$, $7$, $13$, $17$, $19$, $23$, $29$, $37$, $43$, $47$, $53$, $59$, $67$, $73$, $79$, $83$, $89$, $97$, $103$, $107$, $109$, $113$, $127$, $137$, $139$, $149$, $157$, $163$, $167$, $173$, $179$, $193$, $197$, $199$\\
$12$ & $7$ & $11$, $23$, $47$, $59$, $71$, $83$, $107$, $131$, $167$, $179$, $191$\\
$14$ & $1$ & $3$, $5$, $13$, $17$, $19$, $31$, $41$, $47$, $59$, $61$, $73$, $83$, $89$, $97$, $101$, $103$, $131$, $139$, $157$, $167$, $173$, $181$, $199$\\
$15$ & $2$ & $29$, $59$, $89$, $149$, $179$\\
$16$ & $1$ & $31$, $47$, $79$, $127$, $191$\\
$18$ & $4$ & $5$, $11$, $17$, $23$, $29$, $41$, $47$, $53$, $59$, $71$, $83$, $89$, $101$, $107$, $113$, $131$, $137$, $149$, $167$, $173$, $179$, $191$, $197$\\
$20$ & $4$ & $19$, $59$, $79$, $139$, $179$, $199$\\
$21$ & $1$ & $5$, $17$, $41$, $47$, $59$, $83$, $89$, $101$, $131$, $167$, $173$\\
$24$ & $10$ & $23$, $47$, $71$, $167$, $191$\\
$28$ & $1$ & $3$, $19$, $31$, $47$, $59$, $83$, $103$, $131$, $139$, $167$, $199$\\
$30$ & $9$ & $29$, $59$, $89$, $149$, $179$\\
$36$ & $7$ & $11$, $23$, $47$, $59$, $71$, $83$, $107$, $131$, $167$, $179$, $191$\\
$40$ & $3$ & $79$, $199$\\
$42$ & $5$ & $5$, $17$, $41$, $47$, $59$, $83$, $89$, $101$, $131$, $167$, $173$\\
$45$ & $1$ & $29$, $59$, $89$, $149$, $179$\\
$48$ & $5$ & $47$, $191$\\
$54$ & $1$ & $5$, $11$, $17$, $23$, $29$, $41$, $47$, $53$, $59$, $71$, $83$, $89$, $101$, $107$, $113$, $131$, $137$, $149$, $167$, $173$, $179$, $191$, $197$\\
$60$ & $16$ & $59$, $179$\\
$66$ & $1$ & $17$, $29$, $41$, $83$, $101$, $107$, $131$, $149$, $167$, $173$, $197$\\
$70$ & $2$ & $19$, $59$, $89$, $139$, $199$\\
$72$ & $3$ & $23$, $47$, $71$, $167$, $191$\\
$78$ & $1$ & $17$, $23$, $101$, $173$, $179$\\
$84$ & $9$ & $47$, $59$, $83$, $131$, $167$\\
$90$ & $3$ & $29$, $59$, $89$, $149$, $179$\\
$96$ & $1$ & $191$\\
$100$ & $1$ & $19$, $59$, $79$, $139$, $179$, $199$\\
$110$ & $1$ & $19$, $29$, $79$, $109$, $139$, $149$\\
$120$ & $6$ & none\\
$126$ & $2$ & $5$, $17$, $41$, $47$, $59$, $83$, $89$, $101$, $131$, $167$, $173$\\
$140$ & $2$ & $19$, $59$, $139$, $199$\\
$156$ & $3$ & $23$, $179$\\
$168$ & {$3$} & $47$, $167$\\
$180$ & {$2$} & $59$, $179$\\
{$198$} & {$1$} & {$17$, $29$, $41$, $83$, $101$, $107$, $131$, $149$, $167$, $173$, $197$}\\
{$210$} & {$2$} & {$59$, $89$}\\
{$216$} & {$1$} & {$23$, $47$, $71$, $167$, $191$}\\
{$220$} & {$1$} & {$19$, $79$, $139$}\\
{$240$} & {$1$} & {none}\\
{$264$} & {$1$} & {$167$}\\
{$294$} & {$1$} & {$5$, $17$, $41$, $47$, $59$, $83$, $89$, $101$, $131$, $167$, $173$}\\
{$312$} & {$1$} & {$23$}\\
{$330$} & {$1$} & {$29$, $149$}\\
{$336$} & {$1$} & {$47$}\\
{$342$} & {$1$} & {$29$, $41$, $53$, $59$, $71$, $89$, $107$, $113$, $167$, $173$, $179$}\\
{$378$} & {$1$} & {$5$, $17$, $41$, $47$, $59$, $83$, $89$, $101$, $131$, $167$, $173$}\\
{$420$} & {$2$} & {$59$}\\
{$462$} & {$1$} & {$17$, $41$, $83$, $101$, $131$, $167$, $173$}\\
{$546$} & {$1$} & {$17$, $101$, $173$}\\
\end{longtable}
\end{center}

\begin{any}
At every odd prime $p\nmid m$ of Table~\ref{tab:diagCY3-frob}, the crystalline coefficients $\gamma_p(\ba)$ of Theorem~\ref{thm:crys} satisfy $v_p(\gamma_p(\ba))=d-\qd(\ba)$ on all lines of $\cR(\bk)$. So $M=V_\Z\otimes W$ is a strongly divisible lattice (Section~\ref{sec:crys}).
\begin{enumerate}[label=\textup{(\roman*)}]
\item For the quintic, the holomorphic line $(1,1,1,1,1)$ has $\gamma_{11}(1,1,1,1,1)\equiv1331=11^3\pmod{11^4}$, mapping it to itself since $11\equiv1\pmod5$.
\item For $\PP(1,1,1,1,2)[6]$ at $p=5$, the holomorphic line is exchanged with $(5,5,5,5,2)$. The two coefficients are $\gamma_5\equiv125\pmod{5^4}$ with valuation $3$, and $\gamma_5\equiv-66\pmod{5^4}$ which is a unit.
\end{enumerate}
\end{any}

\subsection{Mumford--Tate groups}

\begin{any}
For a K3 surface the type of the holomorphic orbit is $0,1,\dots,1,2$, and this forces $\dim\mathrm{MT}=\varphi(m)/2+1$ (Proposition~\ref{prop:diagK3-mt}). For a threefold the type takes both values $1$ and $2$ on the lines other than $(1,1,1,1,1)$ and $-(1,1,1,1,1)$, and $\hat\qd(\chi)$ can vanish for an odd character $\chi$. By Lemma~\ref{lem:mt-rank},
\begin{equation}
\dim\mathrm{MT}(V_O)=1+\#\{\chi\text{ odd}:\hat\qd(\chi)\ne0\}\le1+\varphi(m)/2 .
\end{equation}
This bound is saturated in {$68$} of the {$141$} models. In the others, $\mathrm{MT}(V_O)$ is a proper subtorus of $\mathbb G_m\cdot U_{\Q(\zeta_m)}$. The missing directions are the odd characters of $(\Z/m\Z)^\times$ for which the twisted sum of the $U(1)$ charges over the orbit of the chiral primary $1$ vanishes. The first case is $m=20$, for example $(18,18,3,3,0)$ and $(8,3,3,2,2)$, where $\dim\mathrm{MT}=4<5$. For the quintic $\dim\mathrm{MT}=3$, and the missing direction is the even quadratic character, as in Example~\ref{ex:mt}. 
\end{any}

\begin{any}
    The Mumford--Tate group of all of $H^3_{\mathrm{prim}}(X)$ contains $\mathrm{MT}(V_O)$. In {$41$} models it is strictly larger, because other orbits contribute characters that the holomorphic orbit does not, for example $\dim\mathrm{MT}(H^3_{\mathrm{prim}})=5>4$ for $(18,18,3,3,0)$.
\end{any}

\subsection{Hecke characters and modular forms}

\begin{any}
\label{any:d13}
By Theorem~\ref{thm:etale}, $H^3_{\mathrm{prim}}(X)\cong\bigoplus_O\Ind_{G_{K_O}}^{G_\Q}\psi_O$. Each orbit gives a Hecke character $\psi_O$ of $K_O$ of infinity type given by its degrees.
\begin{enumerate}[label=\textup{(\roman*)}]
\item The holomorphic orbit gives a classical modular form only when $\varphi(m)=2$. Among the $147$ models this happens only for $m=6$, the model $(4,4,4,4,1)$, that is $\PP(1,1,1,1,2)[6]$. There $V_O$ is the induction of a Hecke character of $\Q(\sqrt{-3})$ with $\psi_O((\alpha))=\alpha^3\zeta(\alpha)$ for the primary generator $\alpha$ and a sixth root of unity $\zeta(\alpha)$: $p=7$: $\psi=18+19\omega$, $\alpha=1+3\omega$, $\zeta=\omega$, $p=13$: $\psi=53+17\omega$, $\alpha=4+3\omega$, $\zeta=-1-\omega$, $p=19$: $\psi=17-73\omega$, $\alpha=-2+3\omega$, $\zeta=-1-\omega$, $p=31$: $\psi=199+90\omega$, $\alpha=-5-6\omega$, $\zeta=1$. It gives the weight $4$ newform $f\in S_4(\Gamma_0(108))$ with $a_7=17$, $a_{13}=89$, $a_{19}=107$ and $a_p=0$ for $p\equiv2\pmod3$. For the other {$140$} models $\varphi(m)\ge4$, and $V_O$ is irreducible of rank $\varphi(m)$, so it is not attached to a classical modular form.
\item  Orbits of size two with Hodge types $(2,1)+(1,2)$ have $K_O=\Q(i)$ or $\Q(\sqrt{-3})$. Their Hecke characters have infinity type $\alpha\mapsto\alpha$ and give weight $2$ CM newforms, that is, CM elliptic curves $E$ with $V_O\cong H^1(E)(-1)$. They occur in {$78$} of the {$141$} models, {$635$} orbits in all, and only eight newforms appear. These have levels $27$, $36$, $108$, $144$ and two of level $432$ over $\Q(\sqrt{-3})$, and $32$, $64$ over $\Q(i)$. Table~\ref{tab:diagCY3-w2} lists them by model, and Table~\ref{tab:diagCY3-w2coef} gives their coefficients.
\end{enumerate}
\end{any}

\begin{example}\label{ex:diagCY3-sextic}
Consider $\bk=(4,4,4,4,1)$, where $m=6$ and $|\cR(\bk)|=208$. Since $(\Z/6\Z)^\times=\{\pm1\}$, every orbit is $\{\ba,-\ba\}$ with $K_O=\Q(\sqrt{-3})$.
\begin{enumerate}[label=\textup{(\alph*)}]
\item The holomorphic orbit $\{(1,1,1,1,1),(5,5,5,5,2)\}$ has types $(3,0)+(0,3)$ and gives the weight $4$ form in (i).
\item The other $206$ lines form $103$ orbits of types $(2,1)+(1,2)$. On such an orbit $V_O$, Frobenius at a prime $\fp$ of $\Q(\sqrt{-3})$ above $p\equiv1\pmod3$ acts by the Jacobi sum $j_p(w\ba)$. Then $\psi_O(\fp)=j_p(w\ba)/p$ is a Hecke character of infinity type $\alpha\mapsto\alpha$. By Theorem~\ref{thm:etale}, $V_O\cong\Ind_{G_{\Q(\sqrt{-3})}}^{G_\Q}\psi_O\cong H^1(E_O)(-1)$ as $\ell$-adic representations, for an elliptic curve $E_O$ over $\Q$ with CM by $\Q(\sqrt{-3})$. Its $L$-function is that of a weight $2$ CM newform, shifted by one.
\item Different orbits can have different Jacobi sums. In every case $\psi_O((\alpha))=\alpha\,\zeta_O(\alpha)$ for the primary generator $\alpha$, with $\zeta_O(\alpha)$ a sixth root of unity. So the characters $\psi_O$ differ by characters of finite order, and the curves $E_O$ are sextic twists of one another, for instance of $y^2=x^3+1$. Since twisting changes the conductor, the $103$ orbits give six different newforms. The table lists, for each newform by its level, the number of orbits that give it and two labels $\ba$ from such orbits. These numbers are the exponents in the entry for $(4,4,4,4,1)$ in Table~\ref{tab:diagCY3-w2}.
\begin{center}
\begin{tabular}{|l|r|l|}
\hline
newform & orbits & example labels $\ba$\\
\hline
$27$ & $5$ & $(2,2,2,2,2)$, $(2,2,2,4,1)$\\
$36$ & $16$ & $(1,1,3,5,1)$, $(1,3,3,3,1)$\\
$108$ & $10$ & $(1,1,1,5,2)$, $(1,1,3,3,2)$\\
$144$ & $36$ & $(1,2,2,3,2)$, $(1,2,3,4,1)$\\
$432a$ & $18$ & $(1,1,2,4,2)$, $(1,1,4,4,1)$\\
$432b$ & $18$ & $(1,2,2,5,1)$, $(1,4,4,5,2)$\\
\hline
\end{tabular}
\end{center}
The exponents add up to $5+16+10+36+18+18=103$. The two newforms of level $432$ differ by a twist: $(a_7,a_{13},a_{19})$ is $(-5,-7,1)$ for $432a$ and $(1,5,7)$ for $432b$.
\item Many orbits share a newform because permuting the four factors of level $4$ permutes the Gauss sums in $j_p(w\ba)$ and leaves the Jacobi sum unchanged. 
\end{enumerate}
Together, up to isogeny of $\ell$-adic representations,
\begin{multline}
L(H^3_{\mathrm{prim}}(X),s)=L(f^{(4)}_{108},s)\,L(E_{27},s-1)^5\,L(E_{36},s-1)^{16}\,L(E_{108},s-1)^{10}\\
\cdot L(E_{144},s-1)^{36}\,L(E_{432a},s-1)^{18}\,L(E_{432b},s-1)^{18},
\end{multline}
where $f^{(4)}_{108}\in S_4(\Gamma_0(108))$ is the form in \ref{any:d13}(i) and $E_N$ is the elliptic curve with the newform $N$ of Table~\ref{tab:diagCY3-w2coef}. One can check that the degrees match i.e. $2+2\cdot103=208$. So the part of $H^3$ of types $(2,1)+(1,2)$ is a sum of Tate twists of $H^1$ of CM elliptic curves from only six isogeny classes. This is the first row of Table~\ref{tab:diagCY3-L}.
\end{example}

\begin{any}
The same decomposition holds for every model of Table~\ref{tab:diagCY3-w2}. Table~\ref{tab:diagCY3-L} lists the resulting factorizations of $L(H^3_{\mathrm{prim}}(X),s)$. Only for $(4,4,4,4,1)$ is the whole $L$-function a product of $L$-functions of classical modular forms, because it is the only model with $m\in\{3,4,6\}$. In every other model, the orbits of size greater than two contribute Hecke $L$-functions of $\Q(\zeta_{m_O})$ of rank $\varphi(m_O)\ge4$, with total rank given in the last column. When the CM type of such an orbit is not primitive, part of it may still be expressible in terms of modular forms over a number field, but we have not examined this.
\end{any}

\begin{center}
\small
\renewcommand{\arraystretch}{1.15}
\begin{longtable}{|l|r|r|>{\raggedright\arraybackslash}p{0.55\textwidth}|l|}
\caption{Factorization of $L(H^3_{\mathrm{prim}}(X),s)$ for the {$78$} models of Table~\ref{tab:diagCY3-w2}, up to isogeny of $\ell$-adic representations. The fourth column is the $L$-function of the orbits of size two with Hodge types $(2,1)+(1,2)$. Every factor $L(E_N)$ there stands for $L(E_N,s-1)$, where $E_N$ is the CM elliptic curve with the newform $N$ of Table~\ref{tab:diagCY3-w2coef}, so this part has rank $2\times$(orbits). The last column gives the rest of $H^3_{\mathrm{prim}}$. }\label{tab:diagCY3-L}\\
\hline
$\bk$ & $|\cR(\bk)|$ & orbits & size-two part of $L(H^3_{\mathrm{prim}}(X),s)$ & rest\\
\hline
\endfirsthead
\hline
$\bk$ & $|\cR(\bk)|$ & orbits & size-two part of $L(H^3_{\mathrm{prim}}(X),s)$ & rest\\
\hline
\endhead
\hline
\endfoot
$(4,4,4,4,1)$ & $208$ & $103$ & $L(E_{27})^{5}$ $L(E_{36})^{16}$ $L(E_{108})^{10}$ $L(E_{144})^{36}$ $L(E_{432a})^{18}$ $L(E_{432b})^{18}$ & $L(f^{(4)}_{108},s)$\\
$(6,6,6,6,0)$ & $300$ & $10$ & $L(E_{32})^{4}$ $L(E_{64})^{6}$ & $280$\\
$(6,6,2,2,2)$ & $168$ & $30$ & $L(E_{32})^{20}$ $L(E_{64})^{10}$ & $108$\\
$(7,7,7,1,1)$ & $226$ & $5$ & $L(E_{27})^{5}$ & $216$\\
$(10,10,10,2,0)$ & $332$ & $20$ & $L(E_{32})^{4}$ $L(E_{36})^{6}$ $L(E_{64})^{6}$ $L(E_{108})^{3}$ $L(E_{432b})$ & $292$\\
$(10,10,4,4,0)$ & $254$ & $53$ & $L(E_{36})^{24}$ $L(E_{64})$ $L(E_{108})^{12}$ $L(E_{144})^{12}$ $L(E_{432b})^{4}$ & $148$\\
$(10,10,4,1,1)$ & $202$ & $41$ & $L(E_{27})^{5}$ $L(E_{144})^{18}$ $L(E_{432a})^{9}$ $L(E_{432b})^{9}$ & $120$\\
$(10,10,2,2,1)$ & $180$ & $4$ & $L(E_{36})^{2}$ $L(E_{108})$ $L(E_{432b})$ & $172$\\
$(10,4,4,2,1)$ & $142$ & $21$ & $L(E_{36})^{6}$ $L(E_{108})^{3}$ $L(E_{144})^{9}$ $L(E_{432b})^{3}$ & $100$\\
$(10,4,2,2,2)$ & $128$ & $12$ & $L(E_{32})^{4}$ $L(E_{36})^{2}$ $L(E_{64})^{6}$ & $104$\\
$(4,4,4,2,2)$ & $102$ & $11$ & $L(E_{36})^{6}$ $L(E_{64})$ $L(E_{108})^{3}$ $L(E_{432b})$ & $80$\\
$(14,14,6,2,0)$ & $296$ & $10$ & $L(E_{32})^{4}$ $L(E_{64})^{6}$ & $276$\\
$(16,16,16,1,0)$ & $546$ & $21$ & $L(E_{36})^{6}$ $L(E_{108})^{3}$ $L(E_{144})^{9}$ $L(E_{432b})^{3}$ & $504$\\
$(16,7,4,4,0)$ & $192$ & $21$ & $L(E_{36})^{6}$ $L(E_{108})^{3}$ $L(E_{144})^{9}$ $L(E_{432b})^{3}$ & $150$\\
$(16,7,4,1,1)$ & $154$ & $17$ & $L(E_{27})^{5}$ $L(E_{144})^{6}$ $L(E_{432a})^{3}$ $L(E_{432b})^{3}$ & $120$\\
$(7,7,7,4,0)$ & $170$ & $4$ & $L(E_{144})^{3}$ $L(E_{432b})$ & $162$\\
$(18,8,8,2,0)$ & $234$ & $1$ & $L(E_{64})$ & $232$\\
$(22,22,10,1,0)$ & $486$ & $21$ & $L(E_{36})^{6}$ $L(E_{108})^{3}$ $L(E_{144})^{9}$ $L(E_{432b})^{3}$ & $444$\\
$(22,22,4,2,0)$ & $330$ & $13$ & $L(E_{36})^{6}$ $L(E_{64})^{3}$ $L(E_{108})^{3}$ $L(E_{432b})$ & $304$\\
$(22,22,2,1,1)$ & $264$ & $8$ & $L(E_{144})^{6}$ $L(E_{432b})^{2}$ & $248$\\
$(22,10,6,2,0)$ & $224$ & $12$ & $L(E_{32})^{4}$ $L(E_{36})^{2}$ $L(E_{64})^{6}$ & $200$\\
$(22,6,4,4,0)$ & $170$ & $11$ & $L(E_{36})^{6}$ $L(E_{64})$ $L(E_{108})^{3}$ $L(E_{432b})$ & $148$\\
$(22,6,4,1,1)$ & $136$ & $8$ & $L(E_{144})^{6}$ $L(E_{432b})^{2}$ & $120$\\
$(22,6,2,2,1)$ & $126$ & $1$ & $L(E_{36})$ & $124$\\
$(10,6,6,4,0)$ & $118$ & $5$ & $L(E_{36})^{2}$ $L(E_{64})^{3}$ & $108$\\
$(10,6,6,1,1)$ & $86$ & $1$ & $L(E_{432b})$ & $84$\\
$(6,6,4,2,1)$ & $74$ & $1$ & $L(E_{36})$ & $72$\\
$(28,28,8,1,0)$ & $504$ & $4$ & $L(E_{36})^{2}$ $L(E_{108})$ $L(E_{432b})$ & $496$\\
$(28,13,13,1,0)$ & $392$ & $4$ & $L(E_{144})^{3}$ $L(E_{432b})$ & $384$\\
$(13,8,4,4,0)$ & $108$ & $4$ & $L(E_{36})^{2}$ $L(E_{108})$ $L(E_{432b})$ & $100$\\
$(13,8,4,1,1)$ & $88$ & $4$ & $L(E_{144})^{3}$ $L(E_{432b})$ & $80$\\
$(34,34,7,1,0)$ & $544$ & $8$ & $L(E_{144})^{6}$ $L(E_{432b})^{2}$ & $528$\\
$(34,16,10,1,0)$ & $366$ & $21$ & $L(E_{36})^{6}$ $L(E_{108})^{3}$ $L(E_{144})^{9}$ $L(E_{432b})^{3}$ & $324$\\
$(34,16,4,2,0)$ & $250$ & $11$ & $L(E_{36})^{6}$ $L(E_{64})$ $L(E_{108})^{3}$ $L(E_{432b})$ & $228$\\
$(34,16,2,1,1)$ & $200$ & $8$ & $L(E_{144})^{6}$ $L(E_{432b})^{2}$ & $184$\\
$(34,7,7,2,0)$ & $184$ & $1$ & $L(E_{432b})$ & $182$\\
$(16,10,7,2,0)$ & $130$ & $4$ & $L(E_{36})^{2}$ $L(E_{108})$ $L(E_{432b})$ & $122$\\
$(16,7,2,2,1)$ & $74$ & $1$ & $L(E_{432b})$ & $72$\\
$(38,8,6,2,0)$ & $186$ & $3$ & $L(E_{64})^{3}$ & $180$\\
$(40,12,12,1,0)$ & $338$ & $1$ & $L(E_{36})$ & $336$\\
$(19,19,12,1,0)$ & $266$ & $1$ & $L(E_{432b})$ & $264$\\
$(46,46,6,1,0)$ & $644$ & $4$ & $L(E_{36})^{2}$ $L(E_{108})$ $L(E_{432b})$ & $636$\\
$(46,14,10,1,0)$ & $324$ & $4$ & $L(E_{36})^{2}$ $L(E_{108})$ $L(E_{432b})$ & $316$\\
$(46,14,4,2,0)$ & $222$ & $5$ & $L(E_{36})^{2}$ $L(E_{64})^{3}$ & $212$\\
$(46,14,2,1,1)$ & $174$ & $1$ & $L(E_{432b})$ & $172$\\
$(22,14,14,1,0)$ & $226$ & $1$ & $L(E_{36})$ & $224$\\
$(52,25,7,1,0)$ & $416$ & $4$ & $L(E_{144})^{3}$ $L(E_{432b})$ & $408$\\
$(58,18,8,1,0)$ & $342$ & $1$ & $L(E_{36})$ & $340$\\
$(58,13,10,1,0)$ & $304$ & $8$ & $L(E_{144})^{6}$ $L(E_{432b})^{2}$ & $288$\\
$(58,13,4,2,0)$ & $208$ & $4$ & $L(E_{36})^{2}$ $L(E_{108})$ $L(E_{432b})$ & $200$\\
$(58,13,2,1,1)$ & $168$ & $4$ & $L(E_{144})^{3}$ $L(E_{432b})$ & $160$\\
$(28,18,10,1,0)$ & $204$ & $4$ & $L(E_{36})^{2}$ $L(E_{108})$ $L(E_{432b})$ & $196$\\
$(28,18,4,2,0)$ & $142$ & $3$ & $L(E_{36})^{2}$ $L(E_{64})$ & $136$\\
$(28,18,2,1,1)$ & $110$ & $1$ & $L(E_{432b})$ & $108$\\
$(13,10,8,2,0)$ & $74$ & $1$ & $L(E_{36})$ & $72$\\
$(70,34,6,1,0)$ & $484$ & $4$ & $L(E_{36})^{2}$ $L(E_{108})$ $L(E_{432b})$ & $476$\\
$(70,22,7,1,0)$ & $364$ & $8$ & $L(E_{144})^{6}$ $L(E_{432b})^{2}$ & $348$\\
$(70,7,6,2,0)$ & $168$ & $1$ & $L(E_{36})$ & $166$\\
$(82,12,10,1,0)$ & $284$ & $4$ & $L(E_{36})^{2}$ $L(E_{108})$ $L(E_{432b})$ & $276$\\
$(82,12,4,2,0)$ & $194$ & $3$ & $L(E_{36})^{2}$ $L(E_{64})$ & $188$\\
$(82,12,2,1,1)$ & $154$ & $1$ & $L(E_{432b})$ & $152$\\
$(26,19,10,1,0)$ & $142$ & $1$ & $L(E_{432b})$ & $140$\\
$(26,19,4,2,0)$ & $100$ & $1$ & $L(E_{36})$ & $98$\\
$(26,19,2,1,1)$ & $78$ & $1$ & $L(E_{432b})$ & $76$\\
$(88,16,8,1,0)$ & $304$ & $4$ & $L(E_{36})^{2}$ $L(E_{108})$ $L(E_{432b})$ & $296$\\
$(43,28,7,1,0)$ & $236$ & $4$ & $L(E_{144})^{3}$ $L(E_{432b})$ & $228$\\
$(94,30,6,1,0)$ & $434$ & $1$ & $L(E_{36})$ & $432$\\
$(118,28,6,1,0)$ & $404$ & $4$ & $L(E_{36})^{2}$ $L(E_{108})$ $L(E_{432b})$ & $396$\\
$(58,38,6,1,0)$ & $274$ & $1$ & $L(E_{36})$ & $272$\\
$(38,22,8,1,0)$ & $142$ & $1$ & $L(E_{36})$ & $140$\\
$(124,19,7,1,0)$ & $320$ & $4$ & $L(E_{144})^{3}$ $L(E_{432b})$ & $312$\\
{$(166,26,6,1,0)$} & {$378$} & {$1$} & {$L(E_{36})$} & {$376$}\\
{$(54,40,6,1,0)$} & {$194$} & {$1$} & {$L(E_{36})$} & {$192$}\\
$(178,18,7,1,0)$ & $302$ & $1$ & $L(E_{432b})$ & $300$\\
{$(97,20,7,1,0)$} & {$174$} & {$1$} & {$L(E_{432b})$} & {$172$}\\
{$(214,25,6,1,0)$} & {$362$} & {$1$} & {$L(E_{432b})$} & {$360$}\\
{$(238,14,8,1,0)$} & {$270$} & {$1$} & {$L(E_{36})$} & {$268$}\\
{$(310,24,6,1,0)$} & {$350$} & {$1$} & {$L(E_{36})$} & {$348$}\\
\end{longtable}
\end{center}

\begin{center}
\small
\begin{longtable}{|l|l|r|l|}
\caption{Orbits of size two with Hodge types $(2,1)+(1,2)$ and their weight $2$ CM newforms. Each entry $N^c$ in the last column is a weight $2$ CM newform of Table~\ref{tab:diagCY3-w2coef}, identified by its level $N$, and $c$ is the number of orbits whose Hecke character gives that newform. The exponents add up to the number of orbits. See Example~\ref{ex:diagCY3-sextic}.}\label{tab:diagCY3-w2}\\
\hline
$\bk$ & $K_O$ & orbits & levels\\
\hline
\endfirsthead
\hline
$\bk$ & $K_O$ & orbits & levels\\
\hline
\endhead
\hline
\endfoot
$(4,4,4,4,1)$ & $\Q(\sqrt{-3})$ & $103$ & $27^{5}$, $36^{16}$, $108^{10}$, $144^{36}$, $432a^{18}$, $432b^{18}$\\
$(6,6,6,6,0)$ & $\Q(i)$ & $10$ & $32^{4}$, $64^{6}$\\
$(6,6,2,2,2)$ & $\Q(i)$ & $30$ & $32^{20}$, $64^{10}$\\
$(7,7,7,1,1)$ & $\Q(\sqrt{-3})$ & $5$ & $27^{5}$\\
$(10,10,10,2,0)$ & $\Q(\sqrt{-3})$, $\Q(i)$ & $20$ & $32^{4}$, $36^{6}$, $64^{6}$, $108^{3}$, $432b$\\
$(10,10,4,4,0)$ & $\Q(\sqrt{-3})$, $\Q(i)$ & $53$ & $36^{24}$, $64$, $108^{12}$, $144^{12}$, $432b^{4}$\\
$(10,10,4,1,1)$ & $\Q(\sqrt{-3})$ & $41$ & $27^{5}$, $144^{18}$, $432a^{9}$, $432b^{9}$\\
$(10,10,2,2,1)$ & $\Q(\sqrt{-3})$ & $4$ & $36^{2}$, $108$, $432b$\\
$(10,4,4,2,1)$ & $\Q(\sqrt{-3})$ & $21$ & $36^{6}$, $108^{3}$, $144^{9}$, $432b^{3}$\\
$(10,4,2,2,2)$ & $\Q(\sqrt{-3})$, $\Q(i)$ & $12$ & $32^{4}$, $36^{2}$, $64^{6}$\\
$(4,4,4,2,2)$ & $\Q(\sqrt{-3})$, $\Q(i)$ & $11$ & $36^{6}$, $64$, $108^{3}$, $432b$\\
$(14,14,6,2,0)$ & $\Q(i)$ & $10$ & $32^{4}$, $64^{6}$\\
$(16,16,16,1,0)$ & $\Q(\sqrt{-3})$ & $21$ & $36^{6}$, $108^{3}$, $144^{9}$, $432b^{3}$\\
$(16,7,4,4,0)$ & $\Q(\sqrt{-3})$ & $21$ & $36^{6}$, $108^{3}$, $144^{9}$, $432b^{3}$\\
$(16,7,4,1,1)$ & $\Q(\sqrt{-3})$ & $17$ & $27^{5}$, $144^{6}$, $432a^{3}$, $432b^{3}$\\
$(7,7,7,4,0)$ & $\Q(\sqrt{-3})$ & $4$ & $144^{3}$, $432b$\\
$(18,8,8,2,0)$ & $\Q(i)$ & $1$ & $64$\\
$(22,22,10,1,0)$ & $\Q(\sqrt{-3})$ & $21$ & $36^{6}$, $108^{3}$, $144^{9}$, $432b^{3}$\\
$(22,22,4,2,0)$ & $\Q(\sqrt{-3})$, $\Q(i)$ & $13$ & $36^{6}$, $64^{3}$, $108^{3}$, $432b$\\
$(22,22,2,1,1)$ & $\Q(\sqrt{-3})$ & $8$ & $144^{6}$, $432b^{2}$\\
$(22,10,6,2,0)$ & $\Q(\sqrt{-3})$, $\Q(i)$ & $12$ & $32^{4}$, $36^{2}$, $64^{6}$\\
$(22,6,4,4,0)$ & $\Q(\sqrt{-3})$, $\Q(i)$ & $11$ & $36^{6}$, $64$, $108^{3}$, $432b$\\
$(22,6,4,1,1)$ & $\Q(\sqrt{-3})$ & $8$ & $144^{6}$, $432b^{2}$\\
$(22,6,2,2,1)$ & $\Q(\sqrt{-3})$ & $1$ & $36$\\
$(10,6,6,4,0)$ & $\Q(\sqrt{-3})$, $\Q(i)$ & $5$ & $36^{2}$, $64^{3}$\\
$(10,6,6,1,1)$ & $\Q(\sqrt{-3})$ & $1$ & $432b$\\
$(6,6,4,2,1)$ & $\Q(\sqrt{-3})$ & $1$ & $36$\\
$(28,28,8,1,0)$ & $\Q(\sqrt{-3})$ & $4$ & $36^{2}$, $108$, $432b$\\
$(28,13,13,1,0)$ & $\Q(\sqrt{-3})$ & $4$ & $144^{3}$, $432b$\\
$(13,8,4,4,0)$ & $\Q(\sqrt{-3})$ & $4$ & $36^{2}$, $108$, $432b$\\
$(13,8,4,1,1)$ & $\Q(\sqrt{-3})$ & $4$ & $144^{3}$, $432b$\\
$(34,34,7,1,0)$ & $\Q(\sqrt{-3})$ & $8$ & $144^{6}$, $432b^{2}$\\
$(34,16,10,1,0)$ & $\Q(\sqrt{-3})$ & $21$ & $36^{6}$, $108^{3}$, $144^{9}$, $432b^{3}$\\
$(34,16,4,2,0)$ & $\Q(\sqrt{-3})$, $\Q(i)$ & $11$ & $36^{6}$, $64$, $108^{3}$, $432b$\\
$(34,16,2,1,1)$ & $\Q(\sqrt{-3})$ & $8$ & $144^{6}$, $432b^{2}$\\
$(34,7,7,2,0)$ & $\Q(\sqrt{-3})$ & $1$ & $432b$\\
$(16,10,7,2,0)$ & $\Q(\sqrt{-3})$ & $4$ & $36^{2}$, $108$, $432b$\\
$(16,7,2,2,1)$ & $\Q(\sqrt{-3})$ & $1$ & $432b$\\
$(38,8,6,2,0)$ & $\Q(i)$ & $3$ & $64^{3}$\\
$(40,12,12,1,0)$ & $\Q(\sqrt{-3})$ & $1$ & $36$\\
$(19,19,12,1,0)$ & $\Q(\sqrt{-3})$ & $1$ & $432b$\\
$(46,46,6,1,0)$ & $\Q(\sqrt{-3})$ & $4$ & $36^{2}$, $108$, $432b$\\
$(46,14,10,1,0)$ & $\Q(\sqrt{-3})$ & $4$ & $36^{2}$, $108$, $432b$\\
$(46,14,4,2,0)$ & $\Q(\sqrt{-3})$, $\Q(i)$ & $5$ & $36^{2}$, $64^{3}$\\
$(46,14,2,1,1)$ & $\Q(\sqrt{-3})$ & $1$ & $432b$\\
$(22,14,14,1,0)$ & $\Q(\sqrt{-3})$ & $1$ & $36$\\
$(52,25,7,1,0)$ & $\Q(\sqrt{-3})$ & $4$ & $144^{3}$, $432b$\\
$(58,18,8,1,0)$ & $\Q(\sqrt{-3})$ & $1$ & $36$\\
$(58,13,10,1,0)$ & $\Q(\sqrt{-3})$ & $8$ & $144^{6}$, $432b^{2}$\\
$(58,13,4,2,0)$ & $\Q(\sqrt{-3})$ & $4$ & $36^{2}$, $108$, $432b$\\
$(58,13,2,1,1)$ & $\Q(\sqrt{-3})$ & $4$ & $144^{3}$, $432b$\\
$(28,18,10,1,0)$ & $\Q(\sqrt{-3})$ & $4$ & $36^{2}$, $108$, $432b$\\
$(28,18,4,2,0)$ & $\Q(\sqrt{-3})$, $\Q(i)$ & $3$ & $36^{2}$, $64$\\
$(28,18,2,1,1)$ & $\Q(\sqrt{-3})$ & $1$ & $432b$\\
$(13,10,8,2,0)$ & $\Q(\sqrt{-3})$ & $1$ & $36$\\
$(70,34,6,1,0)$ & $\Q(\sqrt{-3})$ & $4$ & $36^{2}$, $108$, $432b$\\
$(70,22,7,1,0)$ & $\Q(\sqrt{-3})$ & $8$ & $144^{6}$, $432b^{2}$\\
$(70,7,6,2,0)$ & $\Q(\sqrt{-3})$ & $1$ & $36$\\
$(82,12,10,1,0)$ & $\Q(\sqrt{-3})$ & $4$ & $36^{2}$, $108$, $432b$\\
$(82,12,4,2,0)$ & $\Q(\sqrt{-3})$, $\Q(i)$ & $3$ & $36^{2}$, $64$\\
$(82,12,2,1,1)$ & $\Q(\sqrt{-3})$ & $1$ & $432b$\\
$(26,19,10,1,0)$ & $\Q(\sqrt{-3})$ & $1$ & $432b$\\
$(26,19,4,2,0)$ & $\Q(\sqrt{-3})$ & $1$ & $36$\\
$(26,19,2,1,1)$ & $\Q(\sqrt{-3})$ & $1$ & $432b$\\
$(88,16,8,1,0)$ & $\Q(\sqrt{-3})$ & $4$ & $36^{2}$, $108$, $432b$\\
$(43,28,7,1,0)$ & $\Q(\sqrt{-3})$ & $4$ & $144^{3}$, $432b$\\
$(94,30,6,1,0)$ & $\Q(\sqrt{-3})$ & $1$ & $36$\\
$(118,28,6,1,0)$ & $\Q(\sqrt{-3})$ & $4$ & $36^{2}$, $108$, $432b$\\
$(58,38,6,1,0)$ & $\Q(\sqrt{-3})$ & $1$ & $36$\\
$(38,22,8,1,0)$ & $\Q(\sqrt{-3})$ & $1$ & $36$\\
$(124,19,7,1,0)$ & $\Q(\sqrt{-3})$ & $4$ & $144^{3}$, $432b$\\
{$(166,26,6,1,0)$} & {$\Q(\sqrt{-3})$} & {$1$} & {$36$}\\
{$(54,40,6,1,0)$} & {$\Q(\sqrt{-3})$} & {$1$} & {$36$}\\
$(178,18,7,1,0)$ & $\Q(\sqrt{-3})$ & $1$ & $432b$\\
{$(97,20,7,1,0)$} & {$\Q(\sqrt{-3})$} & {$1$} & {$432b$}\\
{$(214,25,6,1,0)$} & {$\Q(\sqrt{-3})$} & {$1$} & {$432b$}\\
{$(238,14,8,1,0)$} & {$\Q(\sqrt{-3})$} & {$1$} & {$36$}\\
{$(310,24,6,1,0)$} & {$\Q(\sqrt{-3})$} & {$1$} & {$36$}\\
\end{longtable}
\end{center}

\begin{table}[H]
\centering\small
\caption{Eight weight $2$ CM newforms of Table~\ref{tab:diagCY3-w2}, all with trivial character, and the number of orbits giving each. Note that there are two newforms of level $432$, labelled $432a$ and $432b$.}\label{tab:diagCY3-w2coef}
\begin{tabular}{|l|r|r|r|r|r|r|r|r|}
\hline
$N$ & $a_5$ & $a_7$ & $a_{11}$ & $a_{13}$ & $a_{17}$ & $a_{19}$ & $a_{23}$ & orbits\\
\hline
$27$ & $0$ & $-1$ & $0$ & $5$ & $0$ & $-7$ & $0$ & $20$\\
$32$ & $-2$ & $0$ & $0$ & $6$ & $2$ & $0$ & $0$ & $40$\\
$36$ & $0$ & $-4$ & $0$ & $2$ & $0$ & $8$ & $0$ & {$151$}\\
$64$ & $2$ & $0$ & $0$ & $-6$ & $2$ & $0$ & $0$ & $59$\\
$108$ & $0$ & $5$ & $0$ & $-7$ & $0$ & $-1$ & $0$ & $64$\\
$144$ & $0$ & $4$ & $0$ & $2$ & $0$ & $-8$ & $0$ & $174$\\
$432a$ & $0$ & $-5$ & $0$ & $-7$ & $0$ & $1$ & $0$ & $30$\\
$432b$ & $0$ & $1$ & $0$ & $5$ & $0$ & $7$ & $0$ & {$97$}\\
\hline
\end{tabular}
\end{table}

\subsection{Sato--Tate moments}

\begin{any}
Let $y_p=\tr(\Frob_p\mid V_O)/p^{3/2}$ for the holomorphic orbit. If $\mathrm{ST}^0$ is the compact form of $\mathrm{Hg}(V_O)$ and the Sato--Tate field is $\Q(\zeta_m)$, as in Subsection~\ref{sec:st-sub}, then at split primes $E[y^2]=\varphi(m)$, and $E[y^4]$ counts the solutions of $\chi_1+\chi_2=\chi_3+\chi_4$ among the characters of $\mathrm{ST}^0$ on $V_O$. Over all primes the predictions are those of the full Sato--Tate group. 
\end{any}

\begin{center}
\renewcommand{\arraystretch}{1.05}
\setlength{\tabcolsep}{3pt}
\begin{longtable}{|l|r|r|r|r|r|r|r|r|r|r|}
\caption{Predicted (pred.) and observed (obs.) moments of $y_p=\tr(\Frob_p\mid V_O)/p^{3/2}$ for the holomorphic orbit $O$. The split columns are over the first $1000$ split primes $p\equiv1\pmod m$, the largest of which is $p_{\max}$. The all-primes columns are over all primes $p\nmid m$ up to $p_{\max}$; at a non-split prime the trace on $V_O$ is $0$.}\label{tab:diagCY3-st}\\
\hline
\multicolumn{3}{|c|}{} & \multicolumn{4}{c|}{split primes} & \multicolumn{4}{c|}{all primes}\\
\cline{4-11}
\multicolumn{3}{|c|}{} & \multicolumn{2}{c|}{$E[y^2]$} & \multicolumn{2}{c|}{$E[y^4]$} & \multicolumn{2}{c|}{$E[y^2]$} & \multicolumn{2}{c|}{$E[y^4]$}\\
\cline{4-11}
$\bk$ & $m$ & $p_{\max}$ & pred. & obs. & pred. & obs. & pred. & obs. & pred. & obs.\\
\hline
\endfirsthead
\hline
\multicolumn{3}{|c|}{} & \multicolumn{4}{c|}{split primes} & \multicolumn{4}{c|}{all primes}\\
\cline{4-11}
\multicolumn{3}{|c|}{} & \multicolumn{2}{c|}{$E[y^2]$} & \multicolumn{2}{c|}{$E[y^4]$} & \multicolumn{2}{c|}{$E[y^2]$} & \multicolumn{2}{c|}{$E[y^4]$}\\
\cline{4-11}
$\bk$ & $m$ & $p_{\max}$ & pred. & obs. & pred. & obs. & pred. & obs. & pred. & obs.\\
\hline
\endhead
\hline
\endfoot
$(3,3,3,3,3)$ & $5$ & $38231$ & $4$ & $3.989$ & $36$ & $35.542$ & $1$ & $0.989$ & $9$ & $8.811$\\
$(4,4,4,4,1)$ & $6$ & $17539$ & $2$ & $1.975$ & $6$ & $5.860$ & $1$ & $0.980$ & $3$ & $2.908$\\
$(6,6,6,6,0)$ & $8$ & $38609$ & $4$ & $3.862$ & $36$ & $34.048$ & $1$ & $0.950$ & $9$ & $8.374$\\
$(6,6,2,2,2)$ & $8$ & $38609$ & $4$ & $3.900$ & $36$ & $34.291$ & $1$ & $0.959$ & $9$ & $8.434$\\
$(7,7,7,1,1)$ & $9$ & $59833$ & $6$ & $5.904$ & $90$ & $88.200$ & $1$ & $0.977$ & $15$ & $14.588$\\
$(8,8,8,3,0)$ & $10$ & $38231$ & $4$ & $4.063$ & $36$ & $37.229$ & $1$ & $1.007$ & $9$ & $9.231$\\
$(10,10,10,2,0)$ & $12$ & $38569$ & $4$ & $3.787$ & $36$ & $32.728$ & $1$ & $0.932$ & $9$ & $8.057$\\
$(10,10,4,4,0)$ & $12$ & $38569$ & $4$ & $3.898$ & $36$ & $34.121$ & $1$ & $0.960$ & $9$ & $8.400$\\
$(10,10,4,1,1)$ & $12$ & $38569$ & $4$ & $3.940$ & $36$ & $34.483$ & $1$ & $0.970$ & $9$ & $8.489$\\
$(10,10,2,2,1)$ & $12$ & $38569$ & $4$ & $3.792$ & $36$ & $32.242$ & $1$ & $0.934$ & $9$ & $7.938$\\
$(10,4,4,2,1)$ & $12$ & $38569$ & $4$ & $3.859$ & $36$ & $33.338$ & $1$ & $0.950$ & $9$ & $8.207$\\
$(10,4,2,2,2)$ & $12$ & $38569$ & $4$ & $3.864$ & $36$ & $33.558$ & $1$ & $0.951$ & $9$ & $8.261$\\
$(4,4,4,2,2)$ & $12$ & $38569$ & $4$ & $3.928$ & $36$ & $34.783$ & $1$ & $0.967$ & $9$ & $8.563$\\
$(12,5,5,5,0)$ & $14$ & $59627$ & $6$ & $6.297$ & $90$ & $98.011$ & $1$ & $1.045$ & $15$ & $16.267$\\
$(13,13,3,1,1)$ & $15$ & $83311$ & $8$ & $7.764$ & $168$ & $152.631$ & $1$ & $0.955$ & $21$ & $18.769$\\
$(13,3,3,3,1)$ & $15$ & $83311$ & $8$ & $7.746$ & $168$ & $163.132$ & $1$ & $0.953$ & $21$ & $20.061$\\
$(14,14,6,2,0)$ & $16$ & $82913$ & $8$ & $7.977$ & $168$ & $165.060$ & $1$ & $0.985$ & $21$ & $20.375$\\
$(16,16,16,1,0)$ & $18$ & $59833$ & $6$ & $5.971$ & $90$ & $90.644$ & $1$ & $0.988$ & $15$ & $14.995$\\
$(16,7,4,4,0)$ & $18$ & $59833$ & $6$ & $6.436$ & $90$ & $97.791$ & $1$ & $1.065$ & $15$ & $16.177$\\
$(16,7,4,1,1)$ & $18$ & $59833$ & $6$ & $6.076$ & $90$ & $93.750$ & $1$ & $1.005$ & $15$ & $15.509$\\
$(7,7,7,4,0)$ & $18$ & $59833$ & $6$ & $6.113$ & $90$ & $91.131$ & $1$ & $1.011$ & $15$ & $15.075$\\
$(18,18,3,3,0)$ & $20$ & $83621$ & $8$ & $7.642$ & $216$ & $197.615$ & $1$ & $0.937$ & $27$ & $24.217$\\
$(18,8,8,2,0)$ & $20$ & $83621$ & $8$ & $7.995$ & $168$ & $169.135$ & $1$ & $0.980$ & $21$ & $20.727$\\
$(18,3,2,2,2)$ & $20$ & $83621$ & $8$ & $8.041$ & $168$ & $173.080$ & $1$ & $0.985$ & $21$ & $21.211$\\
$(8,3,3,2,2)$ & $20$ & $83621$ & $8$ & $7.959$ & $216$ & $211.593$ & $1$ & $0.975$ & $27$ & $25.931$\\
$(19,5,5,1,1)$ & $21$ & $128941$ & $12$ & $11.859$ & $396$ & $386.833$ & $1$ & $0.983$ & $33$ & $32.060$\\
$(22,22,10,1,0)$ & $24$ & $83689$ & $8$ & $7.548$ & $216$ & $182.682$ & $1$ & $0.924$ & $27$ & $22.374$\\
$(22,22,4,2,0)$ & $24$ & $83689$ & $8$ & $7.662$ & $216$ & $195.079$ & $1$ & $0.938$ & $27$ & $23.892$\\
$(22,22,2,1,1)$ & $24$ & $83689$ & $8$ & $7.458$ & $216$ & $185.154$ & $1$ & $0.913$ & $27$ & $22.677$\\
$(22,10,6,2,0)$ & $24$ & $83689$ & $8$ & $7.957$ & $168$ & $165.616$ & $1$ & $0.974$ & $21$ & $20.284$\\
$(22,6,4,4,0)$ & $24$ & $83689$ & $8$ & $7.515$ & $168$ & $147.140$ & $1$ & $0.920$ & $21$ & $18.021$\\
$(22,6,4,1,1)$ & $24$ & $83689$ & $8$ & $7.619$ & $168$ & $144.049$ & $1$ & $0.933$ & $21$ & $17.642$\\
$(22,6,2,2,1)$ & $24$ & $83689$ & $8$ & $7.716$ & $168$ & $158.252$ & $1$ & $0.945$ & $21$ & $19.382$\\
$(10,6,6,4,0)$ & $24$ & $83689$ & $8$ & $7.387$ & $216$ & $185.579$ & $1$ & $0.905$ & $27$ & $22.729$\\
$(10,6,6,1,1)$ & $24$ & $83689$ & $8$ & $7.250$ & $216$ & $182.414$ & $1$ & $0.888$ & $27$ & $22.341$\\
$(6,6,4,2,1)$ & $24$ & $83689$ & $8$ & $7.475$ & $216$ & $189.583$ & $1$ & $0.915$ & $27$ & $23.219$\\
$(26,12,5,2,0)$ & $28$ & $130369$ & $12$ & $11.302$ & $396$ & $336.347$ & $1$ & $0.927$ & $33$ & $27.590$\\
$(28,28,8,1,0)$ & $30$ & $83311$ & $8$ & $7.400$ & $216$ & $196.580$ & $1$ & $0.910$ & $27$ & $24.177$\\
$(28,13,13,1,0)$ & $30$ & $83311$ & $8$ & $8.071$ & $168$ & $172.078$ & $1$ & $0.993$ & $21$ & $21.163$\\
$(28,13,3,3,0)$ & $30$ & $83311$ & $8$ & $8.060$ & $168$ & $172.015$ & $1$ & $0.991$ & $21$ & $21.155$\\
$(28,8,4,3,0)$ & $30$ & $83311$ & $8$ & $7.872$ & $216$ & $204.646$ & $1$ & $0.968$ & $27$ & $25.169$\\
$(28,8,3,1,1)$ & $30$ & $83311$ & $8$ & $8.020$ & $216$ & $225.474$ & $1$ & $0.986$ & $27$ & $27.730$\\
$(13,13,4,3,0)$ & $30$ & $83311$ & $8$ & $7.355$ & $168$ & $150.162$ & $1$ & $0.905$ & $21$ & $18.468$\\
$(13,8,4,4,0)$ & $30$ & $83311$ & $8$ & $8.189$ & $168$ & $182.298$ & $1$ & $1.007$ & $21$ & $22.420$\\
$(13,8,4,1,1)$ & $30$ & $83311$ & $8$ & $7.433$ & $168$ & $153.504$ & $1$ & $0.914$ & $21$ & $18.879$\\
$(8,4,3,3,1)$ & $30$ & $83311$ & $8$ & $7.985$ & $216$ & $215.258$ & $1$ & $0.982$ & $27$ & $26.474$\\
$(34,34,7,1,0)$ & $36$ & $128629$ & $12$ & $11.693$ & $396$ & $349.517$ & $1$ & $0.971$ & $33$ & $29.027$\\
$(34,16,10,1,0)$ & $36$ & $128629$ & $12$ & $11.735$ & $396$ & $369.401$ & $1$ & $0.975$ & $33$ & $30.679$\\
$(34,16,4,2,0)$ & $36$ & $128629$ & $12$ & $11.676$ & $396$ & $368.030$ & $1$ & $0.970$ & $33$ & $30.565$\\
$(34,16,2,1,1)$ & $36$ & $128629$ & $12$ & $10.960$ & $396$ & $332.987$ & $1$ & $0.910$ & $33$ & $27.654$\\
$(34,7,7,2,0)$ & $36$ & $128629$ & $12$ & $11.669$ & $396$ & $380.004$ & $1$ & $0.969$ & $33$ & $31.559$\\
$(16,10,7,2,0)$ & $36$ & $128629$ & $12$ & $11.698$ & $540$ & $531.187$ & $1$ & $0.971$ & $45$ & $44.115$\\
$(16,7,2,2,1)$ & $36$ & $128629$ & $12$ & $12.025$ & $540$ & $570.347$ & $1$ & $0.999$ & $45$ & $47.367$\\
$(38,38,3,2,0)$ & $40$ & $177761$ & $16$ & $15.565$ & $720$ & $705.941$ & $1$ & $0.965$ & $45$ & $43.749$\\
$(38,8,6,2,0)$ & $40$ & $177761$ & $16$ & $15.111$ & $720$ & $657.215$ & $1$ & $0.936$ & $45$ & $40.730$\\
$(18,6,6,3,0)$ & $40$ & $177761$ & $16$ & $15.099$ & $1008$ & $954.049$ & $1$ & $0.936$ & $63$ & $59.125$\\
$(40,12,12,1,0)$ & $42$ & $128941$ & $12$ & $11.393$ & $396$ & $344.217$ & $1$ & $0.944$ & $33$ & $28.530$\\
$(40,5,4,4,0)$ & $42$ & $128941$ & $12$ & $11.195$ & $396$ & $331.088$ & $1$ & $0.928$ & $33$ & $27.442$\\
$(40,5,4,1,1)$ & $42$ & $128941$ & $12$ & $11.886$ & $396$ & $388.313$ & $1$ & $0.985$ & $33$ & $32.185$\\
$(19,19,12,1,0)$ & $42$ & $128941$ & $12$ & $11.195$ & $396$ & $342.731$ & $1$ & $0.928$ & $33$ & $28.407$\\
$(19,5,5,4,0)$ & $42$ & $128941$ & $12$ & $10.441$ & $396$ & $309.360$ & $1$ & $0.865$ & $33$ & $25.641$\\
$(43,7,3,1,1)$ & $45$ & $279991$ & $24$ & $23.553$ & $1656$ & $1596.6$ & $1$ & $0.964$ & $69$ & $65.354$\\
$(46,46,6,1,0)$ & $48$ & $180001$ & $16$ & $15.716$ & $720$ & $651.867$ & $1$ & $0.962$ & $45$ & $39.891$\\
$(46,14,10,1,0)$ & $48$ & $180001$ & $16$ & $16.544$ & $720$ & $775.133$ & $1$ & $1.012$ & $45$ & $47.435$\\
$(46,14,4,2,0)$ & $48$ & $180001$ & $16$ & $16.848$ & $720$ & $787.053$ & $1$ & $1.031$ & $45$ & $48.164$\\
$(46,14,2,1,1)$ & $48$ & $180001$ & $16$ & $17.814$ & $720$ & $885.971$ & $1$ & $1.090$ & $45$ & $54.218$\\
$(22,14,14,1,0)$ & $48$ & $180001$ & $16$ & $14.971$ & $816$ & $653.841$ & $1$ & $0.916$ & $51$ & $40.012$\\
$(52,25,7,1,0)$ & $54$ & $198937$ & $18$ & $17.386$ & $918$ & $850.542$ & $1$ & $0.971$ & $51$ & $47.524$\\
$(58,28,3,2,0)$ & $60$ & $178441$ & $16$ & $16.796$ & $816$ & $868.528$ & $1$ & $1.037$ & $51$ & $53.636$\\
$(58,18,8,1,0)$ & $60$ & $178441$ & $16$ & $15.435$ & $816$ & $822.901$ & $1$ & $0.953$ & $51$ & $50.818$\\
$(58,13,10,1,0)$ & $60$ & $178441$ & $16$ & $15.831$ & $720$ & $700.066$ & $1$ & $0.978$ & $45$ & $43.233$\\
$(58,13,4,2,0)$ & $60$ & $178441$ & $16$ & $15.933$ & $720$ & $693.182$ & $1$ & $0.984$ & $45$ & $42.808$\\
$(58,13,2,1,1)$ & $60$ & $178441$ & $16$ & $15.911$ & $720$ & $689.797$ & $1$ & $0.983$ & $45$ & $42.598$\\
$(58,10,3,3,0)$ & $60$ & $178441$ & $16$ & $15.638$ & $816$ & $818.767$ & $1$ & $0.966$ & $51$ & $50.563$\\
$(58,3,3,2,1)$ & $60$ & $178441$ & $16$ & $15.069$ & $816$ & $731.540$ & $1$ & $0.931$ & $51$ & $45.176$\\
$(28,18,10,1,0)$ & $60$ & $178441$ & $16$ & $15.839$ & $1008$ & $1030.3$ & $1$ & $0.978$ & $63$ & $63.629$\\
$(28,18,4,2,0)$ & $60$ & $178441$ & $16$ & $14.399$ & $1008$ & $792.677$ & $1$ & $0.889$ & $63$ & $48.952$\\
$(28,18,2,1,1)$ & $60$ & $178441$ & $16$ & $14.780$ & $1008$ & $911.964$ & $1$ & $0.913$ & $63$ & $56.318$\\
$(18,18,13,1,0)$ & $60$ & $178441$ & $16$ & $16.757$ & $1008$ & $1098.8$ & $1$ & $1.035$ & $63$ & $67.858$\\
$(18,10,4,3,0)$ & $60$ & $178441$ & $16$ & $14.791$ & $1008$ & $881.338$ & $1$ & $0.913$ & $63$ & $54.427$\\
$(18,10,3,1,1)$ & $60$ & $178441$ & $16$ & $16.044$ & $1008$ & $1034.9$ & $1$ & $0.991$ & $63$ & $63.913$\\
$(18,4,3,2,1)$ & $60$ & $178441$ & $16$ & $15.222$ & $1008$ & $946.126$ & $1$ & $0.940$ & $63$ & $58.428$\\
$(13,10,8,2,0)$ & $60$ & $178441$ & $16$ & $14.697$ & $1008$ & $864.474$ & $1$ & $0.908$ & $63$ & $53.386$\\
$(13,8,2,2,1)$ & $60$ & $178441$ & $16$ & $15.466$ & $1008$ & $1010.3$ & $1$ & $0.955$ & $63$ & $62.392$\\
$(31,20,9,1,0)$ & $66$ & $225919$ & $20$ & $18.914$ & $1140$ & $1012.0$ & $1$ & $0.941$ & $57$ & $50.366$\\
$(68,5,5,3,0)$ & $70$ & $278111$ & $24$ & $23.948$ & $1656$ & $1675.9$ & $1$ & $0.986$ & $69$ & $69.014$\\
$(33,12,3,3,0)$ & $70$ & $278111$ & $24$ & $23.222$ & $1656$ & $1548.1$ & $1$ & $0.956$ & $69$ & $63.752$\\
$(70,34,6,1,0)$ & $72$ & $277273$ & $24$ & $24.109$ & $1656$ & $1709.6$ & $1$ & $0.995$ & $69$ & $70.576$\\
$(70,22,7,1,0)$ & $72$ & $277273$ & $24$ & $23.803$ & $1656$ & $1582.4$ & $1$ & $0.983$ & $69$ & $65.322$\\
$(70,7,6,2,0)$ & $72$ & $277273$ & $24$ & $24.559$ & $1656$ & $1627.8$ & $1$ & $1.014$ & $69$ & $67.197$\\
$(76,11,11,1,0)$ & $78$ & $276823$ & $24$ & $24.840$ & $1656$ & $1804.0$ & $1$ & $1.027$ & $69$ & $74.590$\\
$(82,82,5,1,0)$ & $84$ & $282493$ & $24$ & $24.848$ & $1656$ & $1809.4$ & $1$ & $1.008$ & $69$ & $73.432$\\
$(82,12,10,1,0)$ & $84$ & $282493$ & $24$ & $24.535$ & $1656$ & $1598.3$ & $1$ & $0.996$ & $69$ & $64.865$\\
$(82,12,4,2,0)$ & $84$ & $282493$ & $24$ & $24.339$ & $1656$ & $1567.2$ & $1$ & $0.988$ & $69$ & $63.601$\\
$(82,12,2,1,1)$ & $84$ & $282493$ & $24$ & $25.558$ & $1656$ & $1829.2$ & $1$ & $1.037$ & $69$ & $74.234$\\
$(40,10,5,2,0)$ & $84$ & $282493$ & $24$ & $23.438$ & $2376$ & $2343.7$ & $1$ & $0.951$ & $99$ & $95.115$\\
$(40,5,2,2,1)$ & $84$ & $282493$ & $24$ & $23.520$ & $2376$ & $2378.2$ & $1$ & $0.955$ & $99$ & $96.515$\\
$(26,19,10,1,0)$ & $84$ & $282493$ & $24$ & $24.091$ & $1800$ & $1811.7$ & $1$ & $0.978$ & $75$ & $73.525$\\
$(26,19,4,2,0)$ & $84$ & $282493$ & $24$ & $24.117$ & $1800$ & $1734.0$ & $1$ & $0.979$ & $75$ & $70.372$\\
$(26,19,2,1,1)$ & $84$ & $282493$ & $24$ & $24.356$ & $1800$ & $1873.8$ & $1$ & $0.988$ & $75$ & $76.044$\\
$(88,16,8,1,0)$ & $90$ & $279991$ & $24$ & $23.380$ & $1656$ & $1573.5$ & $1$ & $0.957$ & $69$ & $64.412$\\
$(43,28,7,1,0)$ & $90$ & $279991$ & $24$ & $23.019$ & $1656$ & $1611.5$ & $1$ & $0.942$ & $69$ & $65.968$\\
$(43,7,4,3,0)$ & $90$ & $279991$ & $24$ & $21.866$ & $1656$ & $1352.6$ & $1$ & $0.895$ & $69$ & $55.369$\\
$(94,30,6,1,0)$ & $96$ & $380641$ & $32$ & $35.859$ & $2976$ & $3781.0$ & $1$ & $1.109$ & $93$ & $116.897$\\
$(98,23,3,2,0)$ & $100$ & $475301$ & $40$ & $36.055$ & $4680$ & $3809.6$ & $1$ & $0.910$ & $117$ & $96.105$\\
$(108,9,3,3,0)$ & $110$ & $479821$ & $40$ & $41.359$ & $4680$ & $5348.4$ & $1$ & $1.034$ & $117$ & $133.746$\\
$(118,28,6,1,0)$ & $120$ & $381841$ & $32$ & $31.635$ & $2976$ & $2751.6$ & $1$ & $0.975$ & $93$ & $84.833$\\
$(118,22,3,2,0)$ & $120$ & $381841$ & $32$ & $29.865$ & $2976$ & $2671.1$ & $1$ & $0.921$ & $93$ & $82.352$\\
$(118,6,4,3,0)$ & $120$ & $381841$ & $32$ & $33.991$ & $2976$ & $3369.6$ & $1$ & $1.048$ & $93$ & $103.886$\\
$(118,6,3,1,1)$ & $120$ & $381841$ & $32$ & $32.904$ & $2976$ & $3160.5$ & $1$ & $1.014$ & $93$ & $97.442$\\
$(58,38,6,1,0)$ & $120$ & $381841$ & $32$ & $31.429$ & $3168$ & $2775.8$ & $1$ & $0.969$ & $99$ & $85.579$\\
$(38,22,8,1,0)$ & $120$ & $381841$ & $32$ & $30.902$ & $3552$ & $3592.3$ & $1$ & $0.953$ & $111$ & $110.755$\\
$(124,61,5,1,0)$ & $126$ & $430543$ & $36$ & $34.609$ & $3780$ & $3245.1$ & $1$ & $0.956$ & $105$ & $89.662$\\
$(124,19,7,1,0)$ & $126$ & $430543$ & $36$ & $36.373$ & $3780$ & $3871.3$ & $1$ & $1.005$ & $105$ & $106.962$\\
$(138,8,5,2,0)$ & $140$ & $599341$ & $48$ & $47.440$ & $6768$ & $6536.7$ & $1$ & $0.967$ & $141$ & $133.283$\\
$(68,26,3,2,0)$ & $140$ & $599341$ & $48$ & $50.134$ & $7632$ & $8009.0$ & $1$ & $1.022$ & $159$ & $163.303$\\
$(154,11,10,1,0)$ & $156$ & $600289$ & $48$ & $50.392$ & $6768$ & $7479.5$ & $1$ & $1.026$ & $141$ & $152.284$\\
$(154,11,4,2,0)$ & $156$ & $600289$ & $48$ & $45.379$ & $6768$ & $5496.4$ & $1$ & $0.924$ & $141$ & $111.909$\\
$(154,11,2,1,1)$ & $156$ & $600289$ & $48$ & $48.662$ & $6768$ & $6937.7$ & $1$ & $0.991$ & $141$ & $141.254$\\
$(166,54,5,1,0)$ & $168$ & $597073$ & $48$ & $46.022$ & $6768$ & $6209.1$ & $1$ & $0.941$ & $141$ & $127.022$\\
{$(166,26,6,1,0)$} & {$168$} & {$597073$} & {$48$} & {$48.964$} & {$6768$} & {$7262.2$} & {$1$} & {$1.002$} & {$141$} & {$148.566$}\\
{$(54,40,6,1,0)$} & {$168$} & {$597073$} & {$48$} & {$48.581$} & {$7632$} & {$7291.8$} & {$1$} & {$0.994$} & {$159$} & {$149.172$}\\
$(178,18,7,1,0)$ & $180$ & $592741$ & $48$ & $54.271$ & $6768$ & $9486.3$ & $1$ & $1.118$ & $141$ & $195.404$\\
{$(43,34,3,2,0)$} & {$180$} & {$592741$} & {$48$} & {$48.495$} & {$7632$} & {$8322.8$} & {$1$} & {$0.999$} & {$159$} & {$171.437$}\\
{$(97,20,7,1,0)$} & {$198$} & {$754183$} & {$60$} & {$62.693$} & {$10620$} & {$10664.1$} & {$1$} & {$1.035$} & {$177$} & {$176.118$}\\
{$(103,68,5,1,0)$} & {$210$} & {$600601$} & {$48$} & {$48.274$} & {$6768$} & {$6643.4$} & {$1$} & {$0.982$} & {$141$} & {$135.193$}\\
{$(33,13,12,1,0)$} & {$210$} & {$600601$} & {$48$} & {$49.463$} & {$8208$} & {$8366.5$} & {$1$} & {$1.007$} & {$171$} & {$170.259$}\\
{$(214,25,6,1,0)$} & {$216$} & {$897049$} & {$72$} & {$73.224$} & {$15336$} & {$15662.9$} & {$1$} & {$1.030$} & {$213$} & {$220.405$}\\
{$(218,20,3,2,0)$} & {$220$} & {$1009361$} & {$80$} & {$78.661$} & {$18960$} & {$18369.5$} & {$1$} & {$0.993$} & {$237$} & {$231.932$}\\
{$(238,14,8,1,0)$} & {$240$} & {$813601$} & {$64$} & {$60.613$} & {$12096$} & {$10446.7$} & {$1$} & {$0.933$} & {$189$} & {$160.850$}\\
{$(86,31,6,1,0)$} & {$264$} & {$1027489$} & {$80$} & {$75.012$} & {$20400$} & {$16848.6$} & {$1$} & {$0.932$} & {$255$} & {$209.250$}\\
{$(292,47,5,1,0)$} & {$294$} & {$1068103$} & {$84$} & {$84.782$} & {$20916$} & {$22593.5$} & {$1$} & {$1.017$} & {$249$} & {$270.899$}\\
{$(310,24,6,1,0)$} & {$312$} & {$1283881$} & {$96$} & {$98.757$} & {$27360$} & {$28952.0$} & {$1$} & {$0.999$} & {$285$} & {$292.796$}\\
{$(108,13,9,1,0)$} & {$330$} & {$1012771$} & {$80$} & {$81.662$} & {$23280$} & {$26350.4$} & {$1$} & {$1.028$} & {$291$} & {$331.644$}\\
{$(334,46,5,1,0)$} & {$336$} & {$1259329$} & {$96$} & {$99.348$} & {$27360$} & {$29751.0$} & {$1$} & {$1.023$} & {$285$} & {$306.279$}\\
{$(340,17,7,1,0)$} & {$342$} & {$1430587$} & {$108$} & {$106.350$} & {$34668$} & {$31590.7$} & {$1$} & {$0.974$} & {$321$} & {$289.205$}\\
{$(187,52,5,1,0)$} & {$378$} & {$1432621$} & {$108$} & {$102.097$} & {$34668$} & {$27235.2$} & {$1$} & {$0.933$} & {$321$} & {$248.971$}\\
{$(418,19,3,2,0)$} & {$420$} & {$1275121$} & {$96$} & {$91.919$} & {$27360$} & {$25658.9$} & {$1$} & {$0.935$} & {$285$} & {$261.135$}\\
{$(138,58,5,1,0)$} & {$420$} & {$1275121$} & {$96$} & {$91.237$} & {$30240$} & {$30448.2$} & {$1$} & {$0.929$} & {$315$} & {$309.877$}\\
{$(229,12,9,1,0)$} & {$462$} & {$1579579$} & {$120$} & {$117.110$} & {$42840$} & {$38705.0$} & {$1$} & {$0.978$} & {$357$} & {$323.290$}\\
{$(89,76,5,1,0)$} & {$546$} & {$1931203$} & {$144$} & {$139.127$} & {$66096$} & {$66107.7$} & {$1$} & {$0.965$} & {$459$} & {$458.451$}\\
\end{longtable}
\end{center}

\begin{remark}
Again as a sanity check, we compared  the Sato--Tate moments with the method of Section~\ref{sec:crys} against standard methods with Gaussian periods for all K3 models, for $p<3000$ ($p<4000$ when a model has no split prime below $3000$). A computational issue to keep in mind is that the number of split primes decreases as $m$ increases, so one has to push the prime bound higher. 

\begin{center}
\small
\setlength{\tabcolsep}{3pt}
\begin{longtable}{|l|r|r|r|r||l|r|r|r|r|}
\caption{Comparison of the Sato--Tate moments. The columns give the numbers of split primes and of all primes $p\nmid m$ used (which are the same for both methods) and $\Delta=\lfloor\log_{10}\max|\cdot|\rfloor$ of the largest difference among the moments $E[y^2]$, $E[y^4]$ at split primes and at all primes. Models marked $*$ have no split prime below $3000$ and were compared for $p<4000$.}\label{tab:diagCY3-stcmp}\\
\hline
$\bk$ & $m$ & split & all & $\Delta$ & $\bk$ & $m$ & split & all & $\Delta$\\
\hline
\endfirsthead
\hline
$\bk$ & $m$ & split & all & $\Delta$ & $\bk$ & $m$ & split & all & $\Delta$\\
\hline
\endhead
\hline
\endfoot
$(3,3,3,3,3)$ & $5$ & $103$ & $429$ & $-74$ & $(58,3,3,2,1)$ & $60$ & $20$ & $427$ & $-73$\\
$(4,4,4,4,1)$ & $6$ & $207$ & $428$ & $-75$ & $(28,18,10,1,0)$ & $60$ & $20$ & $427$ & $-73$\\
$(6,6,6,6,0)$ & $8$ & $101$ & $429$ & $-74$ & $(28,18,4,2,0)$ & $60$ & $20$ & $427$ & $-73$\\
$(6,6,2,2,2)$ & $8$ & $101$ & $429$ & $-74$ & $(28,18,2,1,1)$ & $60$ & $20$ & $427$ & $-73$\\
$(7,7,7,1,1)$ & $9$ & $71$ & $429$ & $-73$ & $(18,18,13,1,0)$ & $60$ & $20$ & $427$ & $-72$\\
$(8,8,8,3,0)$ & $10$ & $103$ & $428$ & $-74$ & $(18,10,4,3,0)$ & $60$ & $20$ & $427$ & $-73$\\
$(10,10,10,2,0)$ & $12$ & $99$ & $428$ & $-74$ & $(18,10,3,1,1)$ & $60$ & $20$ & $427$ & $-73$\\
$(10,10,4,4,0)$ & $12$ & $99$ & $428$ & $-74$ & $(18,4,3,2,1)$ & $60$ & $20$ & $427$ & $-72$\\
$(10,10,4,1,1)$ & $12$ & $99$ & $428$ & $-74$ & $(13,10,8,2,0)$ & $60$ & $20$ & $427$ & $-73$\\
$(10,10,2,2,1)$ & $12$ & $99$ & $428$ & $-74$ & $(13,8,2,2,1)$ & $60$ & $20$ & $427$ & $-73$\\
$(10,4,4,2,1)$ & $12$ & $99$ & $428$ & $-74$ & $(31,20,9,1,0)$ & $66$ & $19$ & $427$ & $-73$\\
$(10,4,2,2,2)$ & $12$ & $99$ & $428$ & $-74$ & $(68,5,5,3,0)$ & $70$ & $16$ & $427$ & $-72$\\
$(4,4,4,2,2)$ & $12$ & $99$ & $428$ & $-74$ & $(33,12,3,3,0)$ & $70$ & $16$ & $427$ & $-73$\\
$(12,5,5,5,0)$ & $14$ & $70$ & $428$ & $-73$ & $(70,34,6,1,0)$ & $72$ & $17$ & $428$ & $-72$\\
$(13,13,3,1,1)$ & $15$ & $50$ & $428$ & $-73$ & $(70,22,7,1,0)$ & $72$ & $17$ & $428$ & $-73$\\
$(13,3,3,3,1)$ & $15$ & $50$ & $428$ & $-73$ & $(70,7,6,2,0)$ & $72$ & $17$ & $428$ & $-72$\\
$(14,14,6,2,0)$ & $16$ & $49$ & $429$ & $-73$ & $(76,11,11,1,0)$ & $78$ & $17$ & $427$ & $-72$\\
$(16,16,16,1,0)$ & $18$ & $71$ & $428$ & $-74$ & $(82,82,5,1,0)$ & $84$ & $15$ & $427$ & $-72$\\
$(16,7,4,4,0)$ & $18$ & $71$ & $428$ & $-74$ & $(82,12,10,1,0)$ & $84$ & $15$ & $427$ & $-73$\\
$(16,7,4,1,1)$ & $18$ & $71$ & $428$ & $-74$ & $(82,12,4,2,0)$ & $84$ & $15$ & $427$ & $-73$\\
$(7,7,7,4,0)$ & $18$ & $71$ & $428$ & $-74$ & $(82,12,2,1,1)$ & $84$ & $15$ & $427$ & $-73$\\
$(18,18,3,3,0)$ & $20$ & $48$ & $428$ & $-73$ & $(40,10,5,2,0)$ & $84$ & $15$ & $427$ & $-73$\\
$(18,8,8,2,0)$ & $20$ & $48$ & $428$ & $-73$ & $(40,5,2,2,1)$ & $84$ & $15$ & $427$ & $-72$\\
$(18,3,2,2,2)$ & $20$ & $48$ & $428$ & $-74$ & $(26,19,10,1,0)$ & $84$ & $15$ & $427$ & $-72$\\
$(8,3,3,2,2)$ & $20$ & $48$ & $428$ & $-73$ & $(26,19,4,2,0)$ & $84$ & $15$ & $427$ & $-73$\\
$(19,5,5,1,1)$ & $21$ & $32$ & $428$ & $-73$ & $(26,19,2,1,1)$ & $84$ & $15$ & $427$ & $-73$\\
$(22,22,10,1,0)$ & $24$ & $46$ & $428$ & $-73$ & $(88,16,8,1,0)$ & $90$ & $16$ & $427$ & $-73$\\
$(22,22,4,2,0)$ & $24$ & $46$ & $428$ & $-73$ & $(43,28,7,1,0)$ & $90$ & $16$ & $427$ & $-73$\\
$(22,22,2,1,1)$ & $24$ & $46$ & $428$ & $-74$ & $(43,7,4,3,0)$ & $90$ & $16$ & $427$ & $-72$\\
$(22,10,6,2,0)$ & $24$ & $46$ & $428$ & $-73$ & $(94,30,6,1,0)$ & $96$ & $11$ & $428$ & $-72$\\
$(22,6,4,4,0)$ & $24$ & $46$ & $428$ & $-73$ & $(98,23,3,2,0)$ & $100$ & $10$ & $428$ & $-72$\\
$(22,6,4,1,1)$ & $24$ & $46$ & $428$ & $-73$ & $(108,9,3,3,0)$ & $110$ & $10$ & $427$ & $-72$\\
$(22,6,2,2,1)$ & $24$ & $46$ & $428$ & $-73$ & $(118,28,6,1,0)$ & $120$ & $8$ & $427$ & $-72$\\
$(10,6,6,4,0)$ & $24$ & $46$ & $428$ & $-74$ & $(118,22,3,2,0)$ & $120$ & $8$ & $427$ & $-72$\\
$(10,6,6,1,1)$ & $24$ & $46$ & $428$ & $-74$ & $(118,6,4,3,0)$ & $120$ & $8$ & $427$ & $-71$\\
$(6,6,4,2,1)$ & $24$ & $46$ & $428$ & $-73$ & $(118,6,3,1,1)$ & $120$ & $8$ & $427$ & $-72$\\
$(26,12,5,2,0)$ & $28$ & $35$ & $428$ & $-73$ & $(58,38,6,1,0)$ & $120$ & $8$ & $427$ & $-72$\\
$(28,28,8,1,0)$ & $30$ & $50$ & $427$ & $-73$ & $(38,22,8,1,0)$ & $120$ & $8$ & $427$ & $-72$\\
$(28,13,13,1,0)$ & $30$ & $50$ & $427$ & $-74$ & $(124,61,5,1,0)$ & $126$ & $11$ & $427$ & $-72$\\
$(28,13,3,3,0)$ & $30$ & $50$ & $427$ & $-73$ & $(124,19,7,1,0)$ & $126$ & $11$ & $427$ & $-71$\\
$(28,8,4,3,0)$ & $30$ & $50$ & $427$ & $-73$ & $(138,8,5,2,0)$ & $140$ & $6$ & $427$ & $-72$\\
$(28,8,3,1,1)$ & $30$ & $50$ & $427$ & $-73$ & $(68,26,3,2,0)$ & $140$ & $6$ & $427$ & $-72$\\
$(13,13,4,3,0)$ & $30$ & $50$ & $427$ & $-73$ & $(154,11,10,1,0)$ & $156$ & $8$ & $427$ & $-71$\\
$(13,8,4,4,0)$ & $30$ & $50$ & $427$ & $-73$ & $(154,11,4,2,0)$ & $156$ & $8$ & $427$ & $-71$\\
$(13,8,4,1,1)$ & $30$ & $50$ & $427$ & $-74$ & $(154,11,2,1,1)$ & $156$ & $8$ & $427$ & $-72$\\
$(8,4,3,3,1)$ & $30$ & $50$ & $427$ & $-73$ & $(166,54,5,1,0)$ & $168$ & $7$ & $427$ & $-72$\\
$(34,34,7,1,0)$ & $36$ & $34$ & $428$ & $-73$ & $(166,26,6,1,0)$ & $168$ & $7$ & $427$ & $-73$\\
$(34,16,10,1,0)$ & $36$ & $34$ & $428$ & $-73$ & $(54,40,6,1,0)$ & $168$ & $7$ & $427$ & $-71$\\
$(34,16,4,2,0)$ & $36$ & $34$ & $428$ & $-73$ & $(178,18,7,1,0)$ & $180$ & $7$ & $427$ & $-72$\\
$(34,16,2,1,1)$ & $36$ & $34$ & $428$ & $-73$ & $(43,34,3,2,0)$ & $180$ & $7$ & $427$ & $-72$\\
$(34,7,7,2,0)$ & $36$ & $34$ & $428$ & $-73$ & $(97,20,7,1,0)$ & $198$ & $7$ & $427$ & $-72$\\
$(16,10,7,2,0)$ & $36$ & $34$ & $428$ & $-73$ & $(103,68,5,1,0)$ & $210$ & $8$ & $426$ & $-71$\\
$(16,7,2,2,1)$ & $36$ & $34$ & $428$ & $-73$ & $(33,13,12,1,0)$ & $210$ & $8$ & $426$ & $-72$\\
$(38,38,3,2,0)$ & $40$ & $22$ & $428$ & $-72$ & $(214,25,6,1,0)$ & $216$ & $5$ & $428$ & $-71$\\
$(38,8,6,2,0)$ & $40$ & $22$ & $428$ & $-72$ & $(218,20,3,2,0)$ & $220$ & $4$ & $427$ & $-70$\\
$(18,6,6,3,0)$ & $40$ & $22$ & $428$ & $-72$ & $(238,14,8,1,0)$ & $240$ & $3$ & $427$ & $-72$\\
$(40,12,12,1,0)$ & $42$ & $32$ & $427$ & $-73$ & $(86,31,6,1,0)$ & $264$ & $3$ & $427$ & $-73$\\
$(40,5,4,4,0)$ & $42$ & $32$ & $427$ & $-73$ & $(292,47,5,1,0)$ & $294$ & $3$ & $427$ & $-72$\\
$(40,5,4,1,1)$ & $42$ & $32$ & $427$ & $-73$ & $(310,24,6,1,0)$ & $312$ & $4$ & $427$ & $-71$\\
$(19,19,12,1,0)$ & $42$ & $32$ & $427$ & $-73$ & $(108,13,9,1,0)$ & $330$ & $6$ & $426$ & $-72$\\
$(19,5,5,4,0)$ & $42$ & $32$ & $427$ & $-73$ & $(334,46,5,1,0)$ & $336$ & $5$ & $427$ & $-70$\\
$(43,7,3,1,1)$ & $45$ & $16$ & $428$ & $-72$ & $(340,17,7,1,0)$ & $342$ & $1$ & $427$ & $-72$\\
$(46,46,6,1,0)$ & $48$ & $22$ & $428$ & $-73$ & $(187,52,5,1,0)$ & $378$ & $4$ & $427$ & $-72$\\
$(46,14,10,1,0)$ & $48$ & $22$ & $428$ & $-73$ & $(418,19,3,2,0)$ & $420$ & $2$ & $426$ & $-71$\\
$(46,14,4,2,0)$ & $48$ & $22$ & $428$ & $-73$ & $(138,58,5,1,0)$ & $420$ & $2$ & $426$ & $-71$\\
$(46,14,2,1,1)$ & $48$ & $22$ & $428$ & $-73$ & $(229,12,9,1,0)$ & $462$ & $2$ & $426$ & $-70$\\
$(22,14,14,1,0)$ & $48$ & $22$ & $428$ & $-73$ & $(89,76,5,1,0)$ & $546$ & $3$ & $426$ & $-71$\\
$(52,25,7,1,0)$ & $54$ & $25$ & $428$ & $-73$ & $(598,23,6,1,0)$ & $600$ & $3$ & $427$ & $-71$\\
$(58,28,3,2,0)$ & $60$ & $20$ & $427$ & $-73$ & $(628,43,5,1,0)$ & $630$ & $2$ & $426$ & $-71$\\
$(58,18,8,1,0)$ & $60$ & $20$ & $427$ & $-73$ & $(236,49,5,1,0)$ & $714$ & $3$ & $426$ & $-69$\\
$(58,13,10,1,0)$ & $60$ & $20$ & $427$ & $-72$ & $(922,42,5,1,0)^{*}$ & $924$ & $1$ & $546$ & $-73$\\
$(58,13,4,2,0)$ & $60$ & $20$ & $427$ & $-73$ & $(481,44,5,1,0)$ & $966$ & $2$ & $426$ & $-72$\\
$(58,13,2,1,1)$ & $60$ & $20$ & $427$ & $-73$ & $(1804,41,5,1,0)^{*}$ & $1806$ & $1$ & $546$ & $-72$\\
$(58,10,3,3,0)$ & $60$ & $20$ & $427$ & $-72$ & & & & &\\
\end{longtable}
\end{center}
\end{remark}
\subsection{Models still to be computed}\label{sec:diagCY3-rem}

\begin{any}
All {$6$} remaining models have degree {$m\ge600$}, up to $m=1806$. The cost of the computation grows with $m$ since (a) the Cardy lattice and the descent operators are computed in $\Z[\zeta_m]$, of degree $\varphi(m)$ over $\Z$, from several thousand wedge branes, (b) the holomorphic orbit has $\varphi(m)$ lines, up to $\varphi(1806)=504$. Its Euler factor at a non-split prime has degree up to $\varphi(m)$ and very large coefficients, which makes the numerical Gauss sum check expensive, (c) the split primes $p\equiv1\pmod m$ are at least $m+1$, up to $p=5419$ for $m=1806$. The Gross--Koblitz checks are done modulo $p^6$ in $\Z[\zeta_m]$, and the Sato--Tate statistics see very few split primes, and (d) minimal model factors have levels up to $1804$.\footnote{As mentioned earlier, these are purely computational restrictions and the results for these models will be added to the author's webpage accompanying this paper.}
\end{any}

\begin{table}[H]
\centering
\caption{The {$6$} diagonal Calabi--Yau Gepner models whose results are not yet complete, and thefore not presented here.}\label{tab:diagCY3-rem}
\begin{tabular}{|l|l|r|r|r|}
\hline
$\bk$ & $w$ & $m$ & $|\cR(\bk)|$ & $\varphi(m)$\\
\hline
$(598,23,6,1,0)$ & $(1,24,75,200,300)$ & $600$ & $336$ & $160$\\
$(628,43,5,1,0)$ & $(1,14,90,210,315)$ & $630$ & $528$ & $144$\\
$(236,49,5,1,0)$ & $(3,14,102,238,357)$ & $714$ & $204$ & $192$\\
$(922,42,5,1,0)$ & $(1,21,132,308,462)$ & $924$ & $516$ & $240$\\
$(481,44,5,1,0)$ & $(2,21,138,322,483)$ & $966$ & $276$ & $264$\\
$(1804,41,5,1,0)$ & $(1,42,258,602,903)$ & $1806$ & $504$ & $504$\\
\hline
\end{tabular}
\end{table}

\subsection{Additional cross checks}\label{sec:diagCY3-checks}
The data of Appendices~\ref{sec:diagK3} and~\ref{sec:diagCY3} were checked against independent computations as follows.
\begin{itemize}
\item At every odd tested prime $p\nmid m$ the coefficients $\gamma_p(\ba)$ of Theorem~\ref{thm:crys} were computed from the $p$-adic Gamma function by the Gross--Koblitz formula, independently of the Jacobi sums, and their valuations were compared with the degrees and we found that $v_p(\gamma_p(\ba))=d-\qd(\ba)$ on all lines. 
\item Check of Hodge numbers from twisted sectors, as mentioned in Appendix \ref{sec:twistedsectors}. 
\item For all $155$ models and all $p<200$ the slopes of Corollary~\ref{cor:slopes} were computed from the Frobenius cycles of the labels. At several primes of Table~\ref{tab:diagCY3-ss-extra}, and at a non-supersingular control prime, the Newton polygon of the Euler factor $\det(1-\Frob_pT\mid H^3_{\mathrm{prim}})$ was computed directly and gave the same slopes.
\item Each CM newform was found in the eigenbases of $S_k(\Gamma_0(N),\chi)$, computed with the built-in modular forms functions of Pari/GP, with $\chi$ read off from the Euler factors. It was accepted only if its coefficients $a_n$, for all $n\le60$ prime to $m_O$, agree with those of the $L$-series of the orbit's Hecke character. Independent reconstruction of the $L$-function factorizations reproduces every row of Table~\ref{tab:diagCY3-L}.
\end{itemize}

{\small
\bibliographystyle{amsalphaurl}
\bibliography{etale_rcft}
}
\end{document}